\documentclass[final,3p,times,twocolumn]{elsarticle}
\usepackage{amssymb}
\usepackage{amsmath}
\usepackage{mathtools}
\usepackage{widetext}
\begin{document}

\begin{frontmatter}



\title{CuO monolayer electronic structure: evolution with doping depending on Coulomb interaction parameters} %% Article title

%\author{} %% Author name
\author[1]{I.A.~Makarov}
\author[1]{M.M.~Korshunov}
\author[1]{S.G.~Ovchinnikov}
\affiliation[1]{organization={Kirensky Institute of Physics, Federal Research Center KSC SB RAS},%Department and Organization
            addressline={Akademgorodok, 50, bld. 38}, 
            city={Krasnoyarsk},
            postcode={660036},
            country={Russia}}
            
%% Abstract
\begin{abstract}
We investigate the doping dependence of the band structure, two-dimensional (2D) Fermi surface (FS), and density of states (DOS) of a CuO monolayer using the generalized Hubbard-I approximation with spin-spin and kinematic correlation functions. Two regions with distinct electronic structures are identified in the Coulomb parameter space $U'_d-U'_p$. In region (I), low-energy excitations form a single band derived from Cu $d_{x^2-y^2}$ and O $p_x,p_y$ orbitals. Within region (I), the dispersion of the top of the valence band depends strongly on the $U'_d/U'_p$ ratio through its effect on the strength of spin correlations. At $U'_d=7$ and $U'_p=4$ eV, the valence-band maxima are located at $(\pm\pi,0)$ and $(0,\pm\pi)$. At $U'_d=7$ and $U'_p=4.5$ eV, spin correlations lead to substantial reconstruction of the top of the valence band, driving five successive Lifshitz transitions as hole doping increases and transforming the Fermi surface from small hole pockets into an electron-like contour around $(\pi,\pi)$. The two van Hove peaks identified in the DOS for this set of Coulomb parameters may provide favorable conditions for superconductivity, although their presence alone does not establish the occurrence of a superconducting state. In region (II), the low-energy electronic structure is dominated by pure Cu $d$-bands. Hole doping raises the $d_{3z^2-r^2}$ band while lowering the $d_{xy}$ and $d_{xz},d_{yz}$ bands, transforming the FS from three types of hole pockets near $(\pi/2,\pi/2)$, $(\pi,0)$, and $(\pi,\pi)$ into a large contour around $(0,0)$.
\end{abstract}

%\includegraphics[scale=0.4]{Graph_abst}

%\item Two types of CuO monolayer electronic structure are identified in $U'_d$-$U'_p$ space
%
%\item In region (I), top of valence band is formed by band of $d_{x^2-y^2}$, $p_{x(y)}$ orbitals
%
%\item Doping induces five Lifshitz transitions at $U'_d=7$ and $U'_p=4.5$ eV
%
%\item In region (II), low-energy excitations is formed by $d_{xy}$, $d_{3z^2-r^2}$, $d_{xz(yz)}$ bands
%
%\item Fermi surface evolves from $d_{xy}$, $d_{x(y)z}$ hole pockets to $d_{3z^2-r^2}$ contours with doping

%% Keywords

\end{frontmatter}


\section{Introduction}
\label{Introduction}
It is widely acknowledged that the key processes responsible for high-temperature superconductivity in cuprate superconductors occur within the CuO$_2$ planes. Understanding the nature of the pseudogap state and high-temperature superconductivity requires identifying the specific features of the crystal structure and electronic system of cuprates that give rise to these unique properties. One way to elucidate the role of individual structural and electronic factors is to compare the properties of the normal and superconducting states with those of related systems.

The possibility of synthesizing an atomically thin copper–oxygen CuO layer has been demonstrated in Refs.~\cite{Kano2017,Yin2017}. The stability of the CuO monolayer crystal structure has been confirmed by quantum-mechanical calculations in Refs.~\cite{Kano2017,Yin2017,Kvashnin2019}. Despite the differences between the crystal structures of the CuO monolayer (Fig.~\ref{fig:CuOcs}) and CuO$_2$ layers, these two systems share many common features. Both CuO and CuO$_2$ planes consist of Cu and O atoms arranged in a square planar lattice. Assuming the same valence states as in cuprates, copper and oxygen atoms in the CuO monolayer possess electronic configurations identical to those in CuO$_2$: the Cu $3d$ orbitals contain 9 electrons, while the O $2p$ orbitals are fully occupied. Similar to cuprates, the crystal lattice contains Cu–O–Cu structural units, where copper atoms are connected through oxygen atoms. However, in the CuO monolayer, the Cu–O–Cu bonds are formed between next-nearest-neighbor copper atoms and are therefore rotated by ${45^ \circ }$ with respect to the crystallographic axes.

As is well known, the characteristic properties of cuprate high-temperature superconductors emerge upon doping compounds away from their stoichiometric compositions. Understanding the nature of the processes occurring in the superconducting phase requires knowledge of the transformations of the electronic structure induced by changes in the concentration of doped charge carriers. In cuprates, doping suppresses long-range magnetic order and leads to the development of short-range magnetic correlations. At the same time, a pseudogap state emerges, characterized by a suppression of the low-energy electronic spectral weight that manifests itself in various thermodynamic, transport, magnetic, and optical properties~\cite{Timusk1999,Lee1999,Sadovskii2001,Norman2005}. The most prominent manifestation of the pseudogap is the formation of a 2D FS consisting of arcs near the $(\pi/2,\pi/2)$ point, which expand with increasing doping and eventually evolve into a large contour characteristic of a Fermi-liquid state.

Most common doping methods for cuprate HTSCs are cation substitution or the modification of oxygen content. Since a CuO monolayer lacks a charge reservoir, alternative methods which are employed for other 2D materials should be used. Such doping methods include the field-effect gating~\cite{Xu2020,Abbas2023}, adsorption doping~\cite{Jing2014,Le2021,He2018}, interface charge transfer~\cite{Park2019}. To date, neither experimental nor theoretical studies have investigated the effect of doping on the electronic structure of the CuO monolayer. Such an investigation may reveal whether the characteristic electronic-structure features associated with cuprates are present in this system. This analysis is important for assessing the potential of the CuO monolayer as a material with cuprate-like properties. It remains unclear which type of doping, electron or hole, may lead to unconventional properties of the CuO monolayer. Hole-doped cuprates are more widespread and exhibit higher superconducting transition temperatures, making them particularly interesting. Therefore, in this work, we investigate the effect of hole doping in the range from 0.01 to 0.9 on the band structure, 2D FS, and DOS of the CuO monolayer. 

Furthermore, it remains unclear which orbital states form the low-energy excitation spectrum of the CuO monolayer and what the magnitude of the Coulomb interactions in this system is. We describe the electronic system using an eight-band $p$-$d$ model that includes five Cu $3d$ orbitals and three O $2p$ orbitals. The similarity of the atomic composition to that of CuO$_2$ planes suggests that electron correlations may play an important role in the physics of a CuO monolayer. To properly account for Coulomb interactions in constructing the effective model, we employ the generalized tight-binding method (GTB method)~\cite{Ovchinnikov89,Gavrichkov00,Korshunov05}. Within this approach, the strongest intra-atomic and interatomic Coulomb interactions are treated exactly through the calculation of local multiparticle eigenstates of the cluster. Quasiparticle excitations constructed on the basis of these states form the resulting electronic structure. In our previous studies of the energy spectrum of local states and the electronic structure calculated within the Hubbard-I approximation~\cite{Makarov2025_J,Makarov2025_P}, it was shown that five types of Coulomb interactions considered in the $p$-$d$ model can be divided into two groups according to their effect on the energies of the $d$- and $p$-orbitals. The intra-atomic intra-orbital $U_d$, inter-orbital $V_d$, and Hund's exchange interaction $J_d$ on copper increase the electron energies of the Cu $d$-orbitals. These interactions  can be combined into a single effective parameter $U'_d$. The intra-atomic interactions on oxygen orbitals $U_p$ and the interatomic Coulomb interaction between electrons on the nearest-neighbor Cu and O orbitals $V_{pd}$ increase the electron energy of the O orbitals and are combined into an effective parameter $U'_p$. Four regions were identified in the space of Coulomb parameters $U'_d$-$U'_p$, where the electronic structure exhibits common characteristic features, in particular, the same type of orbital character at the top of the valence band and the same type of band gap ~\cite{Makarov2025_J,Makarov2025_P}. Also it was demonstrated that even relatively small variations of the Coulomb parameters can lead to substantial changes in these electronic characteristics. 

In the present work, the electronic structure of the CuO monolayer is calculated within the generalized Hubbard-I approximation taking into account both spin and kinematic correlation functions. We assume that the Coulomb interaction parameters in the CuO monolayer are of the same order as those in HTSC cuprates. However, DFT calculations for HTSC cuprates yield a considerable spread in the reported values of the Coulomb interaction parameters~\cite{Schluter88,Schluter89,Hybertsen89,Hybertsen90,Mahan90,Grant1992,Gunnarsson1989,Anisimov1991}. Within this range, the electronic structure of the CuO monolayer undergoes fundamental changes, resulting in distinct types of electronic structure. Therefore, among the considered Coulomb parameters, we identify two physically relevant regimes, each characterized by a distinct electronic structure. To encompass these possible types of electronic structure, we consider two sets of Coulomb parameters, $U'_d$ and $U'_p$, in the strong-correlation regime. The spin and kinematic correlation functions are calculated self-consistently for each set of Coulomb parameters and for each doping concentration. The electronic structure is obtained using the equation-of-motion method for Green's functions constructed on the Hubbard operators describing quasiparticle excitations.

This paper is organized into six sections. Section~\ref{sec:method} presents the Hamiltonian of the eight-band $p$-$d$ model, outlines the main stages of the GTB method, and provides details of the equations of motion method used to calculate the electronic structure. Section~\ref{sec:Gen_el_str} examines the map of the Coulomb-parameter space, identifying regions characterized by different types of electronic structure. Section~\ref{sec:RegionI} presents the doping dependence of the electronic structure of the CuO monolayer for Coulomb parameters with a smaller ratio $U'_d/U'_p$. Section~\ref{sec:RegionII} describes the electronic structure and its evolution with doping in the regime characterized by larger $U'_d$ values and a larger $U'_d/U'_p$ ratio. The main results of the paper are summarized in the Conclusion.   
 
\section{Hamiltonian and method for calculating the electronic structure of a CuO monolayer}
\label{sec:method}

\begin{figure}
\includegraphics[width=0.9\linewidth]{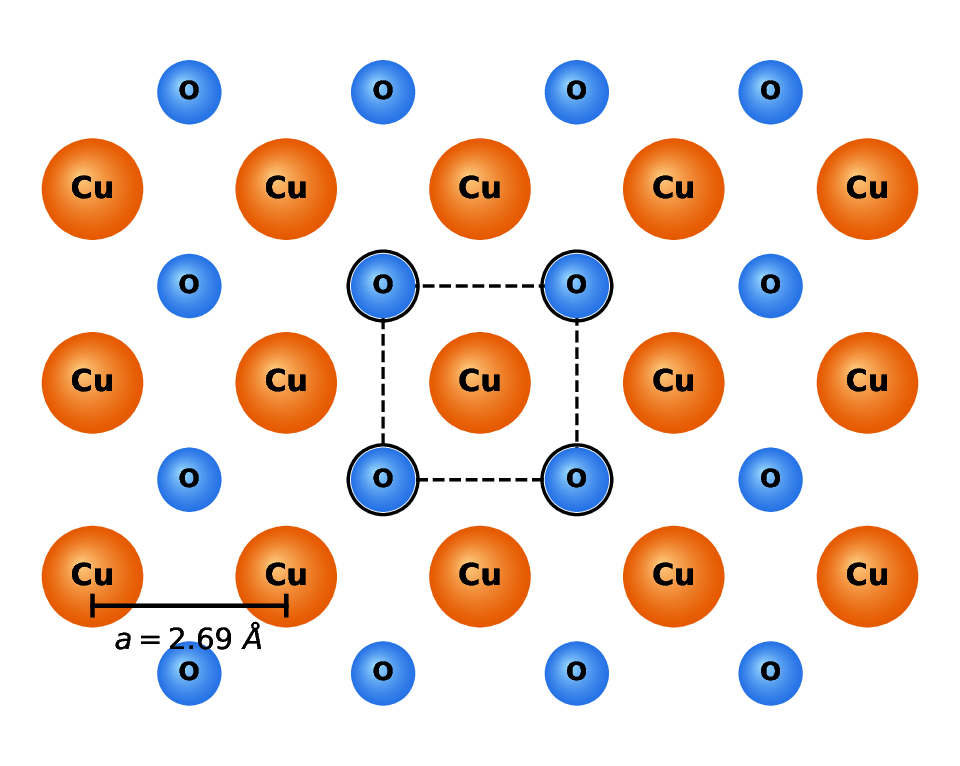}
\caption{\label{fig:CuOcs} (Color online) CuO monolayer crystal structure. Dashed lines indicate the boundaries of the unit cell.}
\end{figure}
The Hamiltonian of the eight-band $p$-$d$ model incorporates the $d_{x^{2}-y^{2}}$, ${d_{3{z^2} - {r^2}}}$, $d_{xy}$, $d_{xz}$, and $d_{yz}$ orbitals on each copper atom, along with the $p_{x}$, $p_{y}$, and $p_{z}$ orbitals on each oxygen atom (the orbital designations are defined with respect to the local coordinate system associated with the Cu-O bonds). In the GTB method, the crystal lattice is partitioned into a set of clusters, and the Hamiltonian is split into a sum of individual cluster Hamiltonians and an interaction Hamiltonian between excitations residing in different clusters. All interactions (on-site energies, hopping integrals, and Coulomb interactions) within each atom and between nearest neighbors are treated exactly by diagonalizing the Hamiltonian of an individual cluster with different particle numbers. Consequently, all strong interaction effects within the system are treated exactly for in the energy and orbital structure of the many-particle eigenstates of an individual cluster. Next, an electron is represented as a sum of quasiparticle excitations between the many-particle eigenstates of the cluster. Mathematically, this is implemented using the algebra of Hubbard $X$-operators. The single-particle creation/annihilation operators are expressed via the relation:
\begin{eqnarray}
\label{eq:a_X}
{a_{\lambda {\bf{f}}\sigma }} = \sum\limits_{mn} {{\gamma _{\lambda \sigma }}\left( {mn} \right)} X_{\bf{f}}^{mn},
\end{eqnarray}
with matrix elements ${\gamma _{\lambda \sigma }}\left( {mn} \right) = \left\langle m \right|{a_{\lambda {\bf{f}}\sigma }}\left| n \right\rangle $ for an electron on the orbital $\lambda$ with the spin projection $\sigma$, and Hubbard operators $X_{\bf{f}}^{mn} = \left| m \right\rangle \left\langle n \right|$. Each Hubbard operator $X_{\bf{f}}^{mn}$ describes a quasiparticle excitation $\left( {mn} \right)$ between the initial state $n$ and final state $m$ of the cluster, with electron (or hole) numbers differ by one. As a result, the total Hamiltonian is rewritten in terms of $X$-operators. The resulting multi-band Hubbard model for quasiparticle excitations is then used to calculate the electronic structure. In this work, the CuO unit cell is chosen as the individual cluster (Fig.~\ref{fig:CuOcs}). To orthogonalize the states of each oxygen atom shared by four unit cells, we employ a generalization of the Shastry procedure~\cite{Shastry89} to the case of three oxygen orbitals~\cite{Makarov2025_J,Makarov2025_P}. The atomic oxygen orbitals $p_{x}$, $p_{y}$, and $p_{z}$ in $k$-space are replaced by molecular orbitals $\alpha_{k}$, $\beta_{k}$, and $\gamma_{k}$. For convenience in describing the eigenstates of a cluster containing 16 electrons, we adopt the hole representation~\cite{Makarov2025_J,Makarov2025_P}. In this representation, the cluster states with zero, one, and two holes are considered. The Hamiltonian of the eight-band $p$-$d$ model with orthogonalized oxygen orbitals in the hole representation has the form:
\widetext
\begin{eqnarray}
{H^{\left( h \right)}}& = &{\varepsilon _0} - \sum\limits_{{\bf{fR}}\zeta \zeta '\sigma } {\left[ {{\delta _{0{\bf{R}}}}\left( {{\varepsilon _{d\zeta }} + U_d^{\left( h \right)} - \mu } \right) + \left( {1 - {\delta _{0{\bf{R}}}}} \right){t_{\zeta \zeta '}}\left( {\bf{R}} \right)} \right]d_{\zeta {\bf{f}}\sigma }^\dag {d_{\zeta '\left( {{\bf{f}} + {\bf{R}}} \right)\sigma }}}  - \\\nonumber
& - &\sum\limits_{{\bf{fR}}ij\sigma } {\left[ {{\delta _{ij}}\left( {\nu _{\bf{R}}^{\left( i \right)} + U_p^{\left( h \right)} - \mu } \right) + \left( {1 - {\delta _{ij}}} \right)\nu _{\bf{R}}^{\left( {ij} \right)}} \right]\rho _{i{\bf{f}}\sigma }^\dag {\rho _{j\left( {{\bf{f}} + {\bf{R}}} \right)\sigma }}}  - \sum\limits_{{\bf{fR}}\lambda j\sigma } {\left[ {\kappa _{\bf{R}}^{\left( {\zeta {\rho _j}} \right)}d_{\zeta {\bf{f}}\sigma }^\dag {\rho _{j\left( {{\bf{f}} + {\bf{R}}} \right)\sigma }} + h.c.} \right]}  + \\\nonumber
& + &\sum\limits_{{\bf{f}}\sigma \sigma '} {\sum\limits_{\zeta \zeta '} {\left\{ {\left[ {{\delta _{\zeta \zeta '}}{\delta _{\sigma \sigma '}}{U_d} + \frac{1}{2}\left( {1 - {\delta _{\zeta \zeta '}}} \right){V_d}} \right]n_{\zeta {\bf{f}}\sigma }^{\left( d \right)}n_{\zeta '{\bf{f}}\sigma '}^{\left( d \right)} - \frac{1}{2}{J_d}d_{\zeta {\bf{f}}\sigma }^\dag {d_{\zeta {\bf{f}}\sigma '}}d_{\zeta '{\bf{f}}\sigma '}^\dag {d_{\zeta '{\bf{f}}\sigma }}} \right\}} }  + \\\nonumber
& + & \sum\limits_{{\bf{fghr}}} {\sum\limits_{ii'jj'} {{U_p}\Psi _{{\bf{fghr}}}^{{\rho _i}{\rho _{i'}}{\rho _j}{\rho _{j'}}}\rho _{i{\bf{f}}\sigma }^\dag {\rho _{i'{\bf{g}}\sigma }}\rho _{j{\bf{h}}\sigma '}^\dag {\rho _{j'{\bf{r}}\sigma '}}} }  + \sum\limits_{{\bf{fgg'}}\zeta ij\sigma \sigma '} {{V_{pd}}\Phi _{{\bf{fgg'}}}^{{\rho _i}{\rho _j}}d_{\zeta {\bf{f}}\sigma }^\dag {d_{\zeta {\bf{f}}\sigma }}\rho _{i{\bf{g}}\sigma '}^\dag {\rho _{j{\bf{g'}}\sigma '}}} ,
\label{eq:Hamiltonian}
\end{eqnarray}
\endwidetext
Here, ${\varepsilon _0}$ is the energy of the cluster with all $d$ and $p$ orbitals fully occupied by electrons, and $\mu$ is the chemical potential. The operators $d_{\zeta {\bf{f}}\sigma }^\dag $ / ${d_{\zeta {\bf{f}}\sigma }}$ ($\rho _{i{\bf{f}}\sigma }^\dag $ / ${\rho _{i{\bf{f}}\sigma }}$) represent the creation/annihilation operators of a hole with spin projection $\sigma$ on the copper orbital ${d_{\zeta}}$ (oxygen orbital $\rho_i$) within the cluster at coordinate ${\bf{f}}$. ${n_{\zeta {\bf{f}}\sigma }^{\left( d \right)}}$ is the particle number operator for ${d_{\zeta}}$ orbital. The term $\varepsilon _{d\zeta }$ is the bare on-site electron energy on the copper orbital $\zeta$. The on-site energy $\nu _{\bf{R}}^{\left( i \right)}$ of the molecular oxygen orbitals incorporates the atomic $2p$ on-site energies $\varepsilon _{p\alpha }$, renormalized by the $pp$ hopping integrals through the orthogonalization procedure~\cite{Makarov2025_J}. In the hole representation, each on-site energy is renormalized by a sum of Coulomb parameters. Specifically, the on-site energy on the copper orbitals is renormalized by $U_d^{\left( h \right)} = {U_d} + 8{V_d} + 8{J_d} + \sum\limits_i {{V_{pd}}\Phi _{000}^{{\rho _i}{\rho _i}}}$, while for the oxygen orbitals, this correction is $U_p^{\left( h \right)} = \sum\limits_j {\left( {2 - {\delta _{ij}}} \right){U_p}\Psi _{0000}^{{\rho _i}{\rho _i}{\rho _j}{\rho _j}}} $. This renormalization arises because the creation of a hole (or, equivalently, the annihilation of an electron) lowers the system's energy not only through the bare on-site energy but also through the interactions involving the annihilated electron (created hole). The structural factors $\Psi _{0000}^{{\rho _i}{\rho _i}{\rho _j}{\rho _j}}$, $\Phi _{000}^{{\rho _i}{\rho _i}}$are given in~\cite{Makarov2025_J}. The terms ${t_{\zeta \zeta '}}\left( {\bf{R}} \right)$ represent the hopping integrals between the copper orbitals ${d_\zeta }$ and ${d_{\zeta '}}$ located in the clusters with the coordinates ${\bf{f}}$ and ${\bf{f}} + {\bf{R}}$. The parameters $\kappa _{\bf{R}}^{\left( {\zeta {\rho _j}} \right)}$ denote the hopping integrals between the atomic copper orbital ${d_\zeta }$ and the molecular oxygen orbital ${\rho _j}$ in clusters separated by the vector ${\bf{R}}$~\cite{Makarov2025_J}. Finally, $\nu _{\bf{R}}^{\left( {ij} \right)}$ signifies the hopping integrals between the molecular oxygen orbitals ${\rho _i}$ and ${\rho _j}$~\cite{Makarov2025_J}. The on-site energies ${\varepsilon _{d\zeta }}$ and ${\varepsilon _{p\alpha }}$, along with the copper–copper, oxygen–oxygen, and copper–oxygen hopping integrals, were obtained from \textit{ab initio} calculations~\cite{Makarov2025_J}.

 The set of Coulomb parameters ${U_d}$, ${V_d}$, ${J_d}$, ${U_p}$, and ${V_{pd}}$ describes all the strongest interactions between copper d electrons and oxygen $2p$ electrons. The primary effect of the Coulomb interactions ${U_d}$, ${V_d}$, and ${J_d}$ (${U_p}$, and ${V_{pd}}$) on the electronic structure is to increase the energies of local states and quasiparticle excitation bands with predominantly copper $d$-orbital (oxygen $p$-orbital) character relative to the corresponding energies of states with predominantly oxygen $p$-orbital (copper $d$-orbital) character. Following this principle, each of these two groups of Hamiltonian parameters is combined into a separate composite parameter. This approach considerably simplifies the analysis of the dependence of the electronic structure on the Coulomb interaction parameters, since investigating changes in the band structure while varying all five parameters independently would be substantially more complicated. Coulomb interactions are defined by two composite parameters ${U'_d} = \left\{ {{U_d},{V_d},{J_d}} \right\}$ and ${U'_p} = \left\{ {{U_p},{V_{pd}}} \right\}$. The values of ${U'_d}$ directly correspond to the values of $U_{d}$, i.e., ${U'_d} = {U_d}$, while the values of ${V_d}$ and ${J_d}$ are coupled to the magnitude of $U_{d}$ (${V_d} = {7 \mathord{\left/
 {\vphantom {7 9}} \right.
 \kern-\nulldelimiterspace} 9}{U_d}$, ${J_d} = {1 \mathord{\left/
 {\vphantom {1 9}} \right.
 \kern-\nulldelimiterspace} 9}{U_d}$). Furthermore, it is assumed that ${U'_p} = {U_p}$ and ${V_{pd}} = {{{U_p}} \mathord{\left/
 {\vphantom {{{U_p}} 3}} \right.
 \kern-\nulldelimiterspace} 3}$, which follows from characteristic relationships obtained in the DFT calculations~\cite{Schluter88,Schluter89,Hybertsen89,Hybertsen90,Mahan90,Grant1992,Gunnarsson1989,Anisimov1991}.

The full Hamiltonian written in terms of Hubbard operators represents a multiband Hubbard model describing 1936 quasiparticle transitions between one zero-hole, 16 one-hole, and 120 two-hole states. The electronic structure in the conductivity band and the upper part of the valence band is described within an effective model, where only the ground-state doublet $\sigma  = \left\{ { \downarrow , \uparrow } \right\}$ is retained in the one-hole sector of the Hilbert space. Each component of this doublet $\sigma$ is the superposition of the copper $d_{{x^{2}-y^{2}\sigma}}$ and molecular oxygen $\beta_{\sigma}$ orbitals: $\left| \sigma  \right\rangle  = c_0^d\left| {{d_{{x^2} - {y^2}\sigma }}} \right\rangle  + c_0^p\left| {{\beta _\sigma }} \right\rangle $. The two-hole sector includes singlet and triplet states $L$ with different symmetries and orbital compositions. Each quasiparticle excitation is characterized by its own set of orbitals that contribute to its spectral density. The Hamiltonian of the multiband Hubbard model is written as follows:
\begin{equation}
\label{eq:Hamiltonian_Xop}
\begin{split}
H &= \sum\limits_{\bf{f}} {{\varepsilon _0}X_{\bf{f}}^{00}}  + \sum\limits_{{\bf{f}}\sigma } {\left( {{\varepsilon _1} - \mu } \right)X_{\bf{f}}^{\sigma \sigma }}  + \sum\limits_{{\bf{f}}L} {\left( {{\varepsilon _{2L}} - 2\mu } \right)X_{\bf{f}}^{LL}}  + \\
 &+ \sum\limits_{{\bf{fR}}\sigma } {{t_{{\bf{ff}} + {\bf{R}}}}\left( {\sigma 0,0\sigma } \right)X_{\bf{f}}^{\sigma 0}X_{{\bf{f}} + {\bf{R}}}^{0\sigma }}  + \\\nonumber
 &+ \sum\limits_{{\bf{fR}}\sigma \sigma 'LL'} {{t_{{\bf{ff}} + {\bf{R}}}}\left( {L\sigma ,\sigma 'L'} \right)X_{\bf{f}}^{L\sigma }X_{{\bf{f}} + {\bf{R}}}^{\sigma 'L'}}  + \\\nonumber
 &+ \sum\limits_{{\bf{fR}}\sigma \sigma 'L} {{t_{{\bf{ff}} + {\bf{R}}}}\left( {\sigma 0,\sigma 'L} \right)X_{\bf{f}}^{\sigma 0}X_{{\bf{f}} + {\bf{R}}}^{\sigma 'L}}  + \\\nonumber
 &+ \sum\limits_{{\bf{fR}}\sigma \sigma 'L} {{t_{{\bf{ff}} + {\bf{R}}}}\left( {L\sigma ,0\sigma '} \right)X_{\bf{f}}^{L\sigma }X_{{\bf{f}} + {\bf{R}}}^{0\sigma '}} ,
\end{split}
\end{equation}
where ${\varepsilon _0}$, ${\varepsilon _1}$, ${\varepsilon _{2L}}$ are the energies of cluster eigenstates with zero, one and two holes. In a spatially homogeneous system, hopping integrals depend only on the distance vector ${\bf{R}}$ between clusters ${\bf{f}}$ and ${\bf{f}} + {\bf{R}}$. Therefore, we replace the quasiparticle hopping integrals ${t_{{\bf{ff}} + {\bf{R}}}}\left( {mm',n'n} \right)$ with ${t_{\bf{R}}}\left( {mm',n'n} \right)$ for any ${\bf{f}}$, which are defined as follows:
\begin{equation}
\label{eq:hoppings_Xabb}
\begin{split}
{t_{\bf{R}}}\left( {mm',n'n} \right) &= \\
&=\sum\limits_{\zeta \zeta '\sigma } {{t_{\zeta \zeta '}}\left( {\bf{R}} \right)\gamma _{\zeta \sigma }^ * \left( {mm'} \right){\gamma _{\zeta '\sigma }}\left( {n'n} \right)}  + \\
&+\sum\limits_{ij\sigma } {\nu _{\bf{R}}^{\left( {ij} \right)}\gamma _{{\rho _i}\sigma }^ * \left( {mm'} \right){\gamma _{{\rho _j}\sigma }}\left( {n'n} \right)}  + \\
&+ \sum\limits_{\zeta i\sigma } {\left( {\kappa _{\bf{R}}^{\left( {\zeta {\rho _i}} \right)}\gamma _{\zeta \sigma }^ * \left( {mm'} \right){\gamma _{{\rho _i}\sigma }}\left( {n'n} \right) + h.c.} \right)}.
\end{split}
\end{equation}
The low-energy excitations region is usually described using an effective model based on a reduced set of quasiparticles. Two effective models are considered depending on the values of the Coulomb interaction parameters: a single-band model, which includes only the lowest-energy two-hole state
\begin{eqnarray}
\label{eq:L0}
{L_0}& \equiv &A_1^S= L_0^{\left( 1 \right)}\left| {{d_{{x^2} - {y^2} \downarrow }}{d_{{x^2} - {y^2} \uparrow }}} \right\rangle  + \\\nonumber
&+& L_0^{\left( 2 \right)}\left( {\left| {{d_{{x^2} - {y^2} \downarrow }}{\beta _ \uparrow }} \right\rangle  - \left| {{d_{{x^2} - {y^2} \uparrow }}{\beta _ \downarrow }} \right\rangle } \right) + \\\nonumber
&+& L_0^{\left( 3 \right)}\left| {{\beta _ \downarrow }{\beta _ \uparrow }} \right\rangle ,\nonumber
\end{eqnarray}
and a full model that includes all 120 two-hole states $L$. The ground two-hole state $A_1^S$ is the analogue of the Zhang–Rice singlet in cuprates.

The electronic structure is calculated using the equations of motion for the retarded Green's function $\hat D\left( {{\bf{j}},t;{\bf{j'}},0} \right) = \left\langle {\left\langle {{{{\hat X}_{\bf{j}}}\left( t \right)}}
 \mathrel{\left | {\vphantom {{{{\hat X}_{\bf{j}}}\left( t \right)} {\hat X_{{\bf{j'}}}^\dag \left( 0 \right)}}}
 \right. \kern-\nulldelimiterspace}
 {{\hat X_{{\bf{j'}}}^\dag \left( 0 \right)}} \right\rangle } \right\rangle $, where ${\hat X_{\bf{j}}}$ is a multicomponent Nambu operator. For the single-band Hubbard model, the Nambu operator consists of two components ${\hat X_{\bf{j}}} = \left\{ {X_{\bf{j}}^{0\sigma },X_{\bf{j}}^{\bar \sigma A_1^S}} \right\}$. For the multi-band Hubbard model, the Nambu operator contains 94 components. These components
\begin{eqnarray}\label{eq:XNambu}
{{\hat X}_{\bf{j}}} = &&\left\{ {X_{\bf{j}}^{0\sigma },X_{\bf{j}}^{\bar \sigma A_1^S},X_{\bf{j}}^{\bar \sigma B_1^{T0}},...,} \right.\\\nonumber
&&\left. {X_{\bf{j}}^{\bar \sigma B_N^S},X_{\bf{j}}^{0\bar \sigma },X_{\bf{j}}^{\sigma A_1^S},X_{\bf{j}}^{\sigma B_1^{T0}},...,X_{\bf{j}}^{\sigma B_N^S}} \right\}
\end{eqnarray}
correspond to all possible quasiparticle excitations for which the transition matrix elements are nonzero. The matrix representation of the Green's function is written as:
\\
\\
\\
\widetext
\begin{eqnarray}\label{eq:matrix_Green}
\hat D\left( {{\bf{j}},t;{\bf{j'}},0} \right) = \left[ {\begin{array}{*{20}{c}}
{\left\langle {\left\langle {{X_{\bf{j}}^{0\sigma }\left( t \right)}}
 \mathrel{\left | {\vphantom {{X_{\bf{j}}^{0\sigma }\left( t \right)} {X_{\bf{j'}}^{\sigma 0}}}}
 \right. \kern-\nulldelimiterspace}
 {{X_{\bf{j'}}^{\sigma 0}}} \right\rangle } \right\rangle }&{\left\langle {\left\langle {{X_{\bf{j}}^{0\sigma }\left( t \right)}}
 \mathrel{\left | {\vphantom {{X_j^{0\sigma }\left( t \right)} {X_{\bf{j'}}^{A_1^S\bar \sigma }}}}
 \right. \kern-\nulldelimiterspace}
 {{X_{\bf{j'}}^{A_1^S\bar \sigma }}} \right\rangle } \right\rangle }&{...}&{\left\langle {\left\langle {{X_{\bf{j}}^{0\sigma }\left( t \right)}}
 \mathrel{\left | {\vphantom {{X_j^{0\sigma }\left( t \right)} {X_{\bf{j'}}^{B_N^S\bar \sigma }}}}
 \right. \kern-\nulldelimiterspace}
 {{X_{\bf{j'}}^{B_N^S\bar \sigma }}} \right\rangle } \right\rangle }\\
{\left\langle {\left\langle {{X_{\bf{j}}^{\bar \sigma A_1^S}\left( t \right)}}
 \mathrel{\left | {\vphantom {{X_{\bf{j}}^{\bar \sigma A_1^S}\left( t \right)} {X_{\bf{j'}}^{\sigma 0}}}}
 \right. \kern-\nulldelimiterspace}
 {{X_{\bf{j'}}^{\sigma 0}}} \right\rangle } \right\rangle }&{\left\langle {\left\langle {{X_{\bf{j}}^{\bar \sigma A_1^S}\left( t \right)}}
 \mathrel{\left | {\vphantom {{X_{\bf{j}}^{\bar \sigma A_1^S}\left( t \right)} {X_{\bf{j'}}^{A_1^S\bar \sigma }}}}
 \right. \kern-\nulldelimiterspace}
 {{X_{\bf{j'}}^{A_1^S\bar \sigma }}} \right\rangle } \right\rangle }&{...}&{\left\langle {\left\langle {{X_{\bf{j}}^{\bar \sigma A_1^S}\left( t \right)}}
 \mathrel{\left | {\vphantom {{X_{\bf{j}}^{\bar \sigma A_1^S}\left( t \right)} {X_{\bf{j'}}^{B_N^S\bar \sigma }}}}
 \right. \kern-\nulldelimiterspace}
 {{X_{\bf{j'}}^{B_N^S\bar \sigma }}} \right\rangle } \right\rangle }\\
{...}&{...}&{...}&{...}\\
{\left\langle {\left\langle {{X_{\bf{j}}^{\bar \sigma B_N^S}\left( t \right)}}
 \mathrel{\left | {\vphantom {{X_{\bf{j}}^{\bar \sigma B_N^S}\left( t \right)} {X_{\bf{j'}}^{\sigma 0}}}}
 \right. \kern-\nulldelimiterspace}
 {{X_{\bf{j'}}^{\sigma 0}}} \right\rangle } \right\rangle }&{\left\langle {\left\langle {{X_{\bf{j}}^{\bar \sigma B_N^S}\left( t \right)}}
 \mathrel{\left | {\vphantom {{X_{\bf{j}}^{\bar \sigma B_N^S}\left( t \right)} {X_{\bf{j'}}^{A_1^S\bar \sigma }}}}
 \right. \kern-\nulldelimiterspace}
 {{X_{\bf{j'}}^{A_1^S\bar \sigma }}} \right\rangle } \right\rangle }&{...}&{\left\langle {\left\langle {{X_{\bf{j}}^{\bar \sigma B_N^S}\left( t \right)}}
 \mathrel{\left | {\vphantom {{X_{\bf{j}}^{\bar \sigma B_N^S}\left( t \right)} {X_{\bf{j'}}^{B_N^S\bar \sigma }}}}
 \right. \kern-\nulldelimiterspace}
 {{X_{\bf{j'}}^{B_N^S\bar \sigma }}} \right\rangle } \right\rangle }
\end{array}} \right]
\end{eqnarray}
\endwidetext
The general form of the system of equations of motion for the components of the Green's function $\hat D\left( {{\bf{j}},t;{\bf{j'}},0} \right)$ in the $k$-space is given by
\begin{align}\label{eq:Dyson}
\omega {D^{\left( {pq} \right)\left( {q'p'} \right)}}\left( {{\bf{j}},t;{\bf{j'}},0} \right)& = {\delta _{pp'}}{\delta _{qq'}}F\left( {pq} \right) + \nonumber \\
&+ \Omega \left( {pq} \right){D^{\left( {pq} \right)\left( {q'p'} \right)}}\left( {{\bf{j}},t;{\bf{j'}},0} \right)\\\nonumber
& + {L^{\left( {pq} \right)\left( {q'p'} \right)}}\left( {{\bf{j}},t;{\bf{j'}},0} \right),
\end{align}
where $\Omega \left( {pq} \right)=\varepsilon_{np}-\varepsilon_{\left( {n-1} \right)q}$ is the quasiparticle excitation energy, $F\left( {pq} \right) = \left\langle {{X^{pp}}} \right\rangle  + \left\langle {{X^{qq}}} \right\rangle $ is the filling factor, ${L^{\left( {pq} \right)\left( {q'p'} \right)}}\left( {{\bf{j}},t;{\bf{j'}},0} \right) = \left\langle {\left\langle {{L_{\bf{j}}^{\left( {pq} \right)}\left( t \right)}}
 \mathrel{\left | {\vphantom {{L_{\bf{j}}^{\left( {pq} \right)}\left( t \right)} {X_{{\bf{j'}}}^{\left( {q'p'} \right)}}}}
 \right. \kern-\nulldelimiterspace}
 {{X_{{\bf{j'}}}^{\left( {q'p'} \right)}}} \right\rangle } \right\rangle$ includes higher-order Green's functions. The system of equations (\ref{eq:Dyson}) for all components of the matrix Green's function $\hat D\left( {{\bf{j}},t;{\bf{j'}},0} \right)$ is decoupled within the generalized mean-field approximation using a projection technique similar to the Mori–Zwanzig formalism~\cite{Plakida2003,Dzebisashvili05}. In this approach, the operators are represented as a sum of reducible and irreducible parts. The reducible part can be linearized over the basis of the initial Green's functions:
\begin{eqnarray}
L_{\bf{j}}^{\left( {pq} \right)\left( {q'p'} \right)} = \sum\limits_{\bf{s}} {T_{{\bf{js}}}^{\left( {pq} \right)(mn)}X_{\bf{s}}^{(mn)\left( {q'p'} \right)}}  + L_{\bf{j}}^{\left( {pq} \right)\left( {irr} \right)}
\label{eq:Mori_proj}
\end{eqnarray}
where $T_{{\bf{js}}}^{\left( {pq} \right)\left( {mn} \right)} = {{\left\langle {\left\{ {L_{\bf{j}}^{\left( {pq} \right)},X_{\bf{s}}^{nm}} \right\}} \right\rangle } \mathord{\left/
 {\vphantom {{\left\langle {\left\{ {L_{\bf{j}}^{\left( {pq} \right)},X_{\bf{s}}^{nm}} \right\}} \right\rangle } {\left\langle {\left\{ {{\rm X}_{\bf{s}}^{mn},X_{\bf{s}}^{nm}} \right\}} \right\rangle }}} \right.
 \kern-\nulldelimiterspace} {\left\langle {\left\{ {{\rm X}_{\bf{s}}^{mn},X_{\bf{s}}^{nm}} \right\}} \right\rangle }}$ are the linearization coefficients. The terms $T_{{\bf{js}}}^{\left( {pq} \right)\left( {mn} \right)}$ define the self-energy operator; they contain hopping, kinematic, and spin-spin correlation functions within the generalized Hubbard I approximation.
The kinematic correlation functions are obtained directly from the Green's functions using the spectral theorem as a result of a self-consistent calculation together with the chemical potential. There are four types of kinematic correlation functions in the case of the single-band Hubbard model: $K_{\bf{R}}^{vv} = \left\langle {X_0^{A_1^S\bar \sigma }X_{\bf{R}}^{\bar \sigma A_1^S}} \right\rangle $, associated with quasiparticle transitions within the valence band; $K_{\bf{R}}^{cc} = \left\langle {X_0^{\sigma 0}X_{\bf{R}}^{0\sigma }} \right\rangle $, related to quasiparticle transitions within the conductivity band; and the correlation functions $K_{\bf{R}}^{cv} = \left\langle {X_0^{\sigma 0}X_{\bf{R}}^{\bar \sigma A_1^S}} \right\rangle $, $K_{\bf{R}}^{vc} = \left\langle {X_0^{A_1^S\bar \sigma }X_{\bf{R}}^{0\sigma }} \right\rangle $ between the valence and conductivity bands. 
For the multiband Hubbard model, the groups of correlation functions describing excitations within the valence band and between the valence and conductivity bands contain numerous contributions of the form $K_{\bf{R}}^{vv} = \left\langle {X_0^{L\sigma }X_{\bf{R}}^{\sigma 'L'}} \right\rangle $ and $K_{\bf{R}}^{cv} = \left\langle {X_0^{\sigma 0}X_{\bf{R}}^{\sigma 'L'}} \right\rangle $. The correlators $K^{vc}_{\bf R}$ have the same magnitude as $K^{cv}_{\bf R}$, but the opposite sign, therefore only the correlators $K_{\bf{R}}^{cv}$ will be considered. The spin-spin correlation functions for the multiband Hubbard model are calculated within the second-order equation-of-motion approximation for the Green's functions $\left\langle {\left\langle {{X_{\bf{j}}^{\sigma \bar \sigma }}}
 \mathrel{\left | {\vphantom {{X_{\bf{j}}^{\sigma \bar \sigma }} {X_{{\bf{j'}}}^{\bar \sigma \sigma }}}}
 \right. \kern-\nulldelimiterspace}
 {{X_{{\bf{j'}}}^{\bar \sigma \sigma }}} \right\rangle } \right\rangle$; details of the calculation method are given in Appendix~\ref{app:spincor}. The spin-spin correlation functions are calculated separately for each doping level and a set of Coulomb interaction parameters.
 
 The self-consistent calculation of the Fermi level and kinematic correlators was performed using a $200\times200$ $k$-point grid, while the spin correlators were calculated using a $50\times50$ grid. At each self-consistency cycle in the calculation of the Fermi level, $15$ additional inner self-consistency iterations were performed to calculate the kinematic correlators. The Fermi surface was calculated using a dense $700\times700$ $k$-point grid. The density of states was calculated using a denser $2000\times2000$ $k$-point grid, with an energy step of approximately $0.001$ eV. Calculations performed using denser grids showed no significant changes in the results.

\section{Types of band structures in various regions of the Coulomb parameter space ${U'_d} - {U'_p}$}\label{sec:Gen_el_str}

\begin{figure*}
\includegraphics[width=0.49\linewidth]{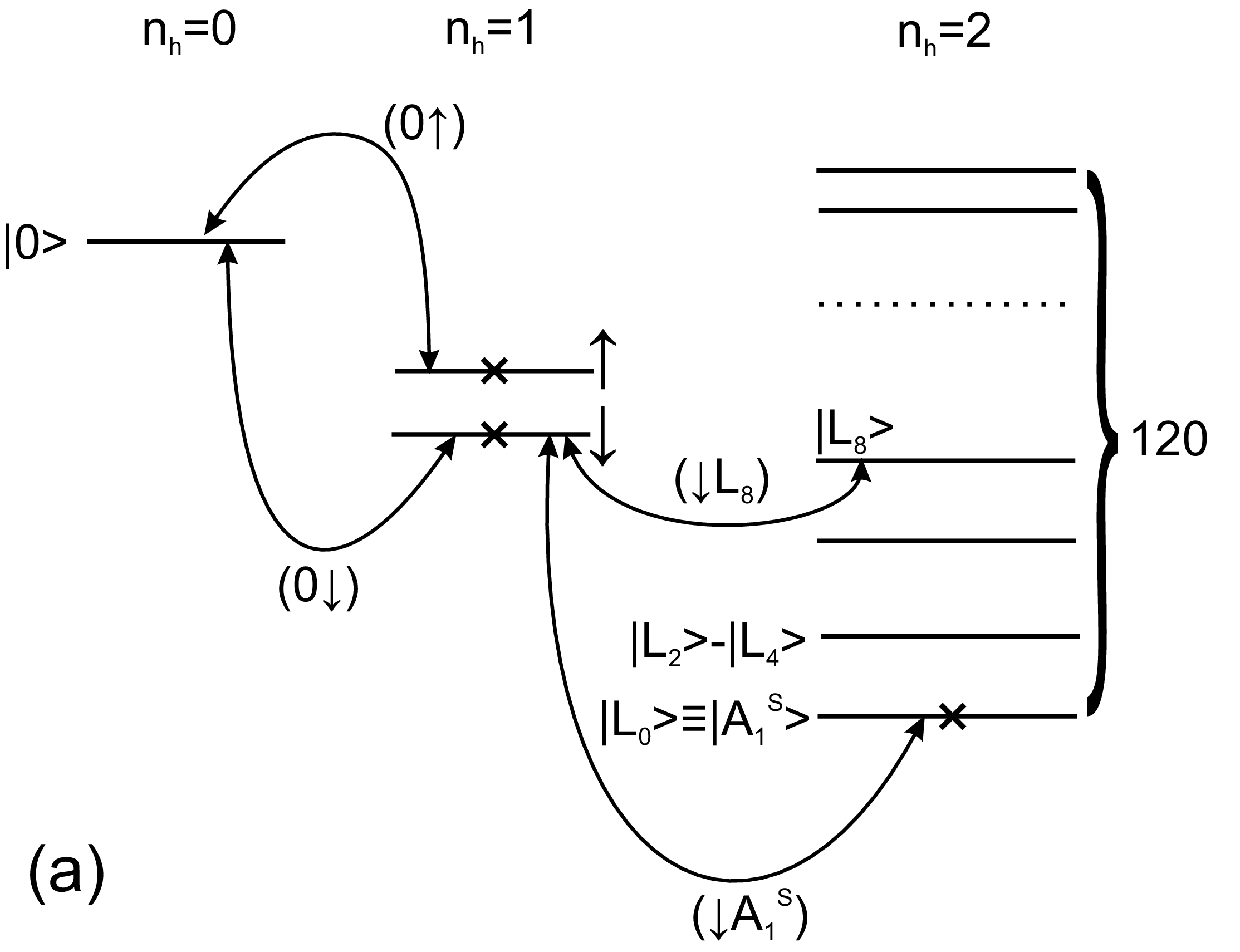}
\includegraphics[width=0.49\linewidth]{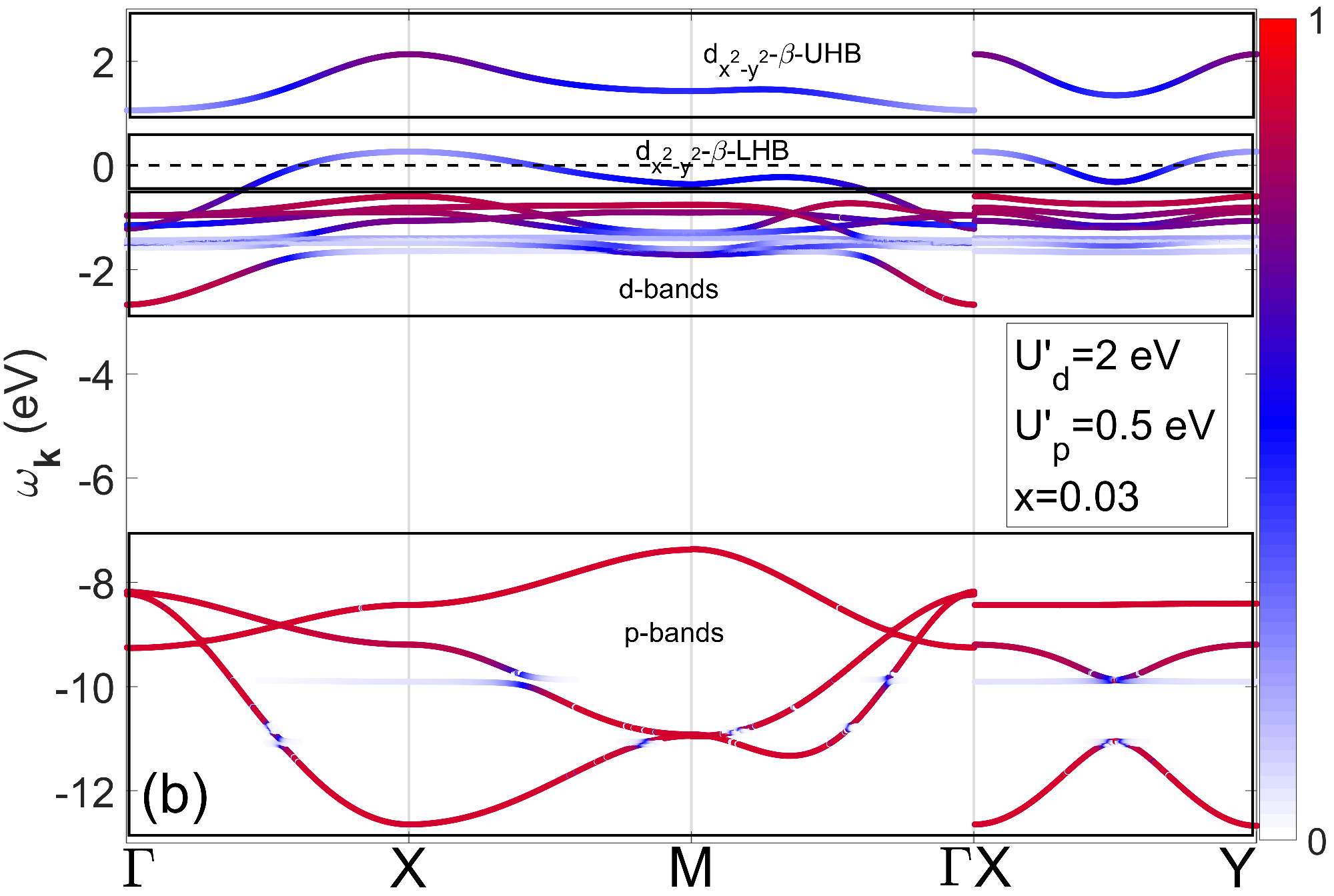}
\caption{\label{fig:bs_Ud2_Up05} (Color online) (a) Schematic illustration of the energy spectrum of cluster eigenstates with $n_h = 0, 1, 2$ holes (horizontal lines) and Fermi-type quasiparticle excitations between them (arrows). The cross marks the states with non-zero occupation. (b) Four blocks of the bands of quasiparticle excitations in the CuO monolayer at Coulomb parameters ${U'_d} = 2$ and  ${U'_p} = 0.5$ eV. The color scale indicates the spectral density $A\left( {{\bf{k}},{\omega _{\bf{k}}}} \right)$ at the wave vector ${\bf{k}}$ and energy ${\omega _{\bf{k}}}$.}
\end{figure*}

\begin{figure}
\includegraphics[width=0.9\linewidth]{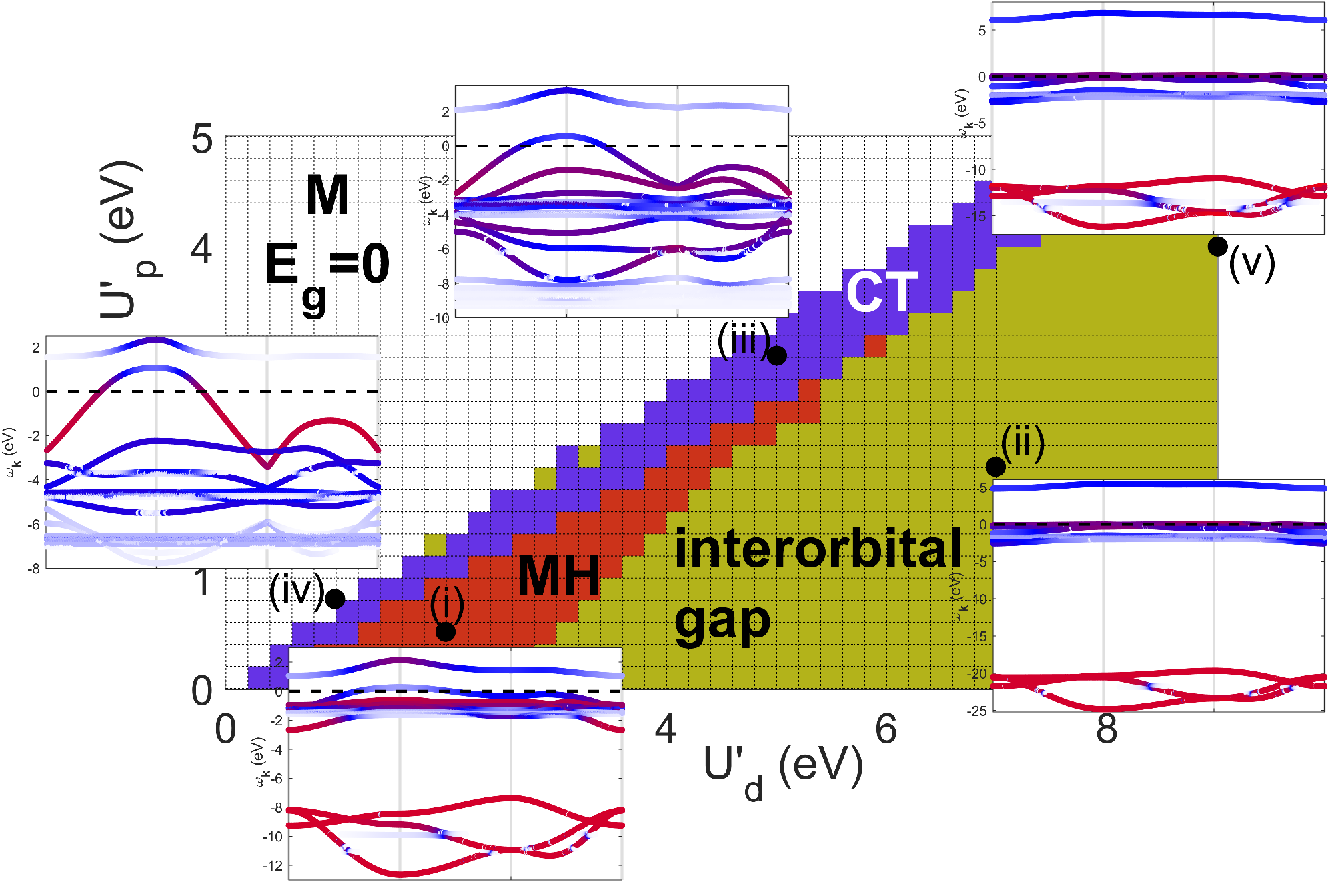}
\caption{\label{fig:bandgapmap} (Color online) The background shows a map of band gap types in a CuO monolayer in the space of the Coulomb parameters ${U'_d}$ and ${U'_p}$. The band structures corresponding to the points (i)-(v) shown in the foreground were calculated taking into account kinematic correlations within the framework of the multi-band Hubbard model (including the full set of two-hole states) for characteristic points corresponding to the metallic state ($E_g=0$), as well as for regions with a Mott-Hubbard (MH) gap, a charge-transfer (CT) gap, and an interorbital gap.}
\end{figure}

\begin{figure}
\includegraphics[width=0.9\linewidth]{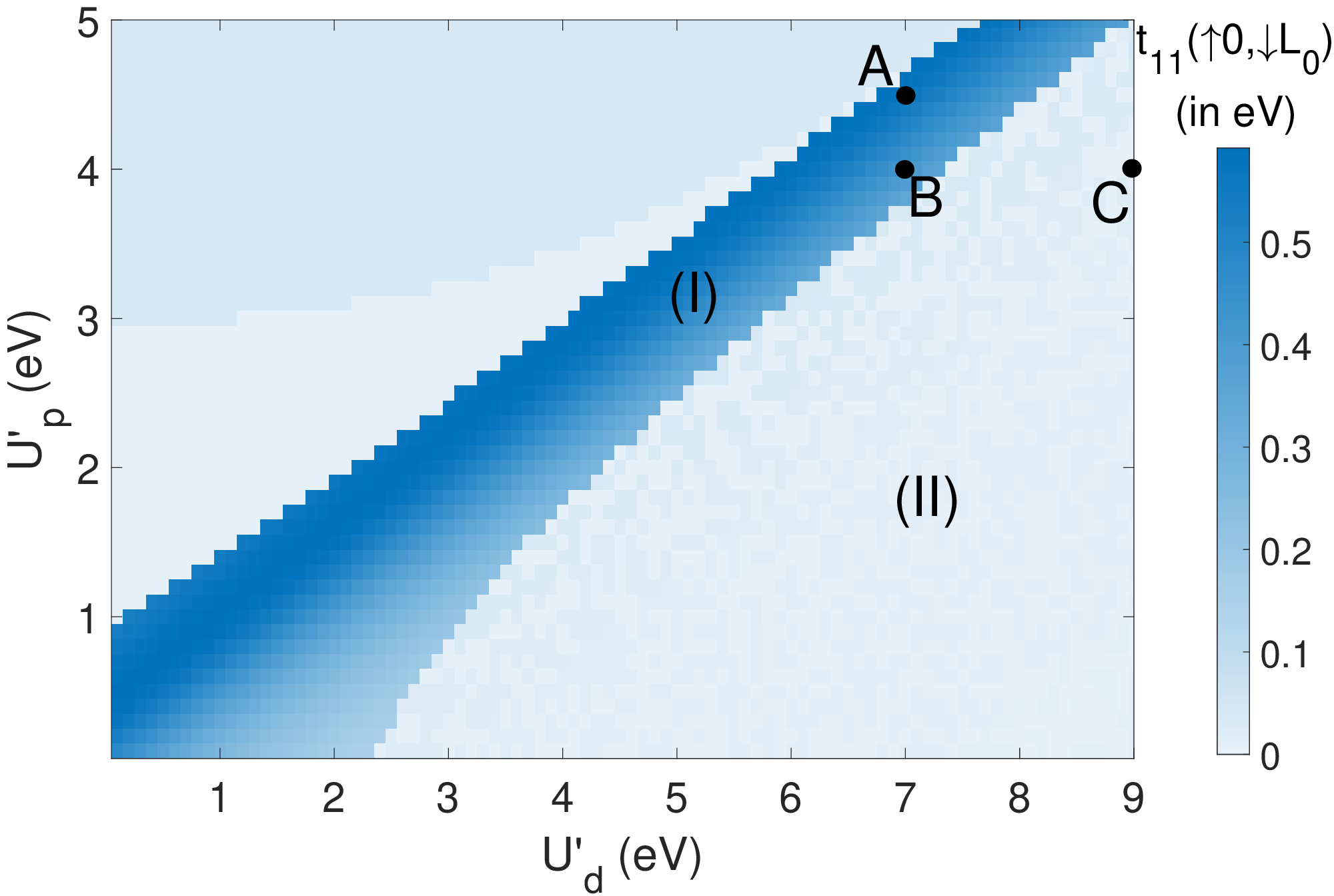}
\caption{\label{fig:t11map} (Color online) Map of the quasiparticle hopping integral ${t_{11}}\left( {\sigma 0,\bar \sigma {L_0}} \right)$ magnitude, where $L_0$ is the ground two-hole cluster eigenstate, in the space of Coulomb parameters ${U'_d}$ and ${U'_p}$. A dark blue region is clearly visible in which the electronic structure of low-energy excitations is determined by a single band ${d_{{x^2} - {y^2}}} - \beta  - LHB$ (region (I)). The black points show the Coulomb parameters at which the electronic structure will be analyzed in the text, the points ($A$) and ($B$) are in the region (I), the point ($C$) is in the region (II).}
\end{figure}

The electronic structure of a CuO monolayer without taking into account Coulomb interactions consists of eight bands. The band structure calculated within the multiband Hubbard model using the GTB method without Coulomb interactions fully coincides with the band structure obtained within the DFT approach, from which the parameters of Hamiltonian (\ref{eq:Hamiltonian}) were derived. Accounting for Coulomb interactions splits these eight bands into a larger number of subbands. This occurs in a manner analogous to that in the single-orbital Hubbard model, where the inclusion of Coulomb interactions splits a single band into two excitation subbands corresponding to transitions between zero-particle and one-particle states and between one-particle and two-particle states. The upper Hubbard band (UHB) corresponds to the conductivity band, while the lower Hubbard band (LHB) represents the valence band. The energy associated with the creation or annihilation of a particle in an orbital of a particular cluster depends on the initial and final states involved in the corresponding cluster transition. In a multi-orbital model, in addition to excitations between states with different particle numbers, distinct excitation branches arise from transitions between cluster eigenstates that differ in their orbital composition, symmetry, spin, or spin projection. The energy of each two-particle state depends not only on the on-site energies and hopping integrals of the orbitals comprising the state, but also on the corresponding Coulomb interaction parameters. As a result, the band structure of the CuO monolayer within the multiband Hubbard model is formed by 94 quasiparticle excitations, 93 of which are located in the valence band (Fig.~\ref{fig:bs_Ud2_Up05}a).

The spectral density $A\left( {{\bf{k}},{\omega _{\bf{k}}}} \right)$ of the states in each band contains different contributions from the five Cu $d$ orbitals and three O $p$ orbitals. According to their symmetry, all bands can be divided into three groups. The first group consists of two bands corresponding to the ${d_{{x^2} - {y^2}}}$ and $\beta $ orbitals. The admixture of other $d$- and $p$-states into these ${d_{{x^2} - {y^2}}} - \beta $-bands is negligibly small.
The second large group of hybridized bands is formed by the Cu ${d_{xz}}$, ${d_{yz}}$, and O molecular orbitals $\alpha$ and $\gamma$. The third group consists of the ${d_{xy}}$, ${d_{3{z^2} - {r^2}}}$ orbitals and $\alpha$, $\gamma$ orbitals, where the $d$ orbitals are more strongly hybridized with each other and less strongly with the oxygen orbitals.

The position and orbital composition of the bands, the degree of hybridization between the $d$- and $p$-states, as well as the distribution of spectral density among the different bands and within individual bands in $k$-space strongly depend on the Coulomb parameters ${U'_d}$, ${U'_p}$, and on their ratio. Based on the behavior of the bands under variation of the Coulomb parameters, the band structure of the CuO monolayer can be divided into four blocks: (1) ${d_{{x^2} - {y^2}}} - \beta  - UHB$ and (2) ${d_{{x^2} - {y^2}}} - \beta  - LHB$, (3) the $d$-bands of the ${d_{xy}}$, ${d_{3{z^2} - {r^2}}}$, ${d_{xz}}$, ${d_{yz}}$ orbitals, and (4) the $p$-bands of the $\alpha $, $\beta$, $\gamma $ orbitals (Fig.~\ref{fig:bs_Ud2_Up05}). 

In Ref.~\cite{Makarov2026_JSNM}, it was shown within the Hubbard-I approximation that four regions of the Coulomb parameter space can be distinguished. These regions are characterized by a specific nature of the states at the top of the valence band and by different types of band gap. In the unrealistic case when ${U'_p}$ is only slightly smaller or even larger than ${U'_d}$, the system is in a metallic state (white region (M) in Fig.~\ref{fig:bandgapmap}), and the top of the valence band is formed by oxygen bands. For small ${U'_d}$ and ${U'_p}$ values, the system exhibits a Mott–Hubbard (MH) band gap between ${d_{{x^2} - {y^2}}} - \beta  - UHB$ and ${d_{{x^2} - {y^2}}} - \beta  - LHB$ (red region in Fig.~\ref{fig:bandgapmap}). For larger ${U'_p}$ values, the oxygen $\alpha$ and $\gamma$ orbitals forming the ${d_{xz}} - {d_{yz}} - \alpha  - \gamma $ bands shift to the top of the valence band, transforming the band gap into a charge-transfer (CT) gap (purple region in Fig.~\ref{fig:bandgapmap}). At the same time, ${d_{{x^2} - {y^2}}} - \beta  - LHB$ remains close to the top of the valence band. The points with large ${U'_d}$ values, exceeding ${U'_p}$ by a multiple, form a fourth region (olive region in Fig.~\ref{fig:bandgapmap}). In this region, the $p$-bands in the valence band are separated from the $d$-bands; the $p$-bands are located deep in the valence band. As a result, oxygen states have almost no influence on the $d$-states near the Fermi level. The top of the valence band is formed by the Cu atomic orbitals ${d_{xy}}$, ${d_{3{z^2} - {r^2}}}$, ${d_{xz}}$, ${d_{zy}}$ (points (ii), (v) in the olive-colored region of Fig.~\ref{fig:bandgapmap}). In this parameter regime, the effect of $pd$-hybridization for the ${d_{{x^2} - {y^2}}}$ and $\beta$ orbitals is weak. The spectral density of the lower Hubbard subband is almost completely determined by the Cu ${d_{{x^2} - {y^2}}}$ orbital, while the admixture of the oxygen orbital is very small. The ${d_{{x^2} - {y^2}}} - \beta -LHB$ shifts to the lower part of the group of $d$-bands. The band gap is of an interorbital type (IG). The interorbital gap is defined as the gap between Cu $d$ orbitals of different symmetries, namely, between the ${d_{{x^2} - {y^2}}}$-orbital in the subband ${d_{{x^2} - {y^2}}} - \beta - UHB $ and one of the orbitals ${d_{xy}}$, ${d_{3{z^2} - {r^2}}}$, ${d_{xz}}$, ${d_{zy}}$ located in the upper part of the valence band.

Calculations within the generalized Hubbard-I approximation, including kinematic and spin correlations, show that the (M) and (IG) regions are preserved, whereas the (MH) and (CT) regions merge into a single region (I). In this region, only one band ${d_{{x^2} - {y^2}}} - \beta  - LHB$ is located at the top of the valence band. As can be seen from Fig.~\ref{fig:bandgapmap} (points (i), (iii), and (iv)), the band structures in the (MH) and (CT) regions, calculated by taking into account only kinematic correlations within the multiband Hubbard model including the full set of two-hole cluster eigenstates, exhibit similar dispersion behavior, where the chemical potential crosses only a single band. Apparently, taking kinematic correlations into account leads to an increase in the energy of the ${d_{{x^2} - {y^2}}} - \beta  - LHB$ band and separates it from the other d-bands. This position of the ${d_{{x^2} - {y^2}}} - \beta  - LHB$ band remains unchanged when spin correlations are also taken into account. Addition of the spin and kinematic correlators does not significantly affect the region with an interorbital gap. In this region, the top of the valence band is still formed by the ${d_{xy}}$, ${d_{3{z^2} - {r^2}}}$, ${d_{xz}}$, ${d_{zy}}$ orbitals with only extremely weak admixture of oxygen states. 

Thus, based on the investigation of band structures for different Coulomb parameter values within the ranges $0 \leq U'_d \leq 9$ eV and $0 \leq U'_p \leq 5$ eV, using the multiband Hubbard model, we find that the electronic structure of low-energy excitations belongs to one of the two distinct types: in the first region of the ${U'_d}$–${U'_p}$ parameter space, region (I) $2{U'_p}-2$~eV~$\lesssim {U'_d} \lesssim 1.4{U'_p} + 2$ eV, the top of the valence band is formed by ${d_{{x^2} - {y^2}}} - \beta$ orbitals, while in the region (II), defined by the condition $U'_d \gtrsim 1.4U'_p + 2$ eV, the top of the valence band is formed by the ${d_{xy}}$, ${d_{3{z^2} - {r^2}}}$, ${d_{xz}}$, ${d_{zy}}$ orbitals with only extremely weak admixture of oxygen states. To characterize the electronic structure near the top of the valence band in regions (I) and (II), it is therefore sufficient to examine one [for the region (II)] or two [for the region (I)] representative points within each region. The region $U'_d < 2{U'_p}-2$~eV, which largely coincides with the metallic region M in the band-gap-type map for stoichiometric CuO (the white region in Fig.~\ref{fig:bandgapmap}), is excluded from consideration because this parameter regime is physically unrealistic. 

To describe the dispersion of low-energy excitations in region (I), it is sufficient to use an effective Hubbard model that includes the subbands ${d_{{x^2} - {y^2}}} - \beta  - UHB$ and ${d_{{x^2} - {y^2}}} - \beta  - LHB$. The dispersion of ${d_{{x^2} - {y^2}}} - \beta  - LHB$ is mainly determined by the largest hopping integral ${t_{11}}\left( {\sigma 0,\bar \sigma {A_1^S}} \right)$ between quasiparticles located in clusters with coordinates $\left( {0,0} \right)$ and $\left( { \pm 1, \pm 1} \right)$. To describe the band structure near the Fermi level in the region (II), it is necessary to consider the full multi-band Hubbard model, since the dispersion of the dense bundle of d-bands is highly sensitive to the number of quasiparticle excitations in the basis of the effective model. In region (II), as well as in the metallic state region (M), the ground two-particle state $L_0$ has a different orbital composition, symmetry, and spin structure. As a consequence, in region (II) (and in the metallic region), the hopping integral ${t_{11}}\left( {\sigma 0,\bar \sigma {L_0}} \right)$ has a significantly smaller value (light-blue region in Fig.~\ref{fig:t11map}). Therefore, the values of the Coulomb parameters corresponding to the maximum magnitude of the hopping integral ${t_{11}}\left( {\sigma 0,\bar \sigma {A_1^S}} \right)$ can be used as indicators of region (I) (dark-blue region in Fig.~\ref{fig:t11map}).

Even relatively small changes in the Coulomb parameters that result in a transition from region (I) to region (II) lead to substantial changes in the electronic structure. The main reason for these changes is the crossover between the dominant two-hole states. In region (I), the dominant local two-hole state contributing to the formation of the valence-band maximum is a Zhang–Rice singlet analogue involving only the ${d_{{x^2} - {y^2}}} - \beta$ orbitals. In region (II), the dominant two-hole state becomes a triplet state with substantial contributions from the ${d_{xy}}$, ${d_{3z^2-r^2}}$, ${d_{xz}}$, and ${d_{yz}}$ orbitals. As a result, the electronic excitations at the valence-band maximum acquire the character of these $d$ orbitals.

When the Coulomb parameters are varied within either region (I) or region (II), the effect associated with the crossover between the dominant two-hole states disappears. The electronic structure near the Fermi level under hole doping is formed by a single quasiparticle excitation band ${d_{{x^2} - {y^2}}} - \beta  - LHB$ for all Coulomb parameters within region (I). When kinematic correlators are taken into account, this band becomes energetically well separated from the other bands lying deeper within the valence band. As the hole concentration increases from $0$ to $1$, the Fermi level remains within this single quasiparticle excitation band of ${d_{{x^2} - {y^2}}} - \beta$ character. Therefore, the single-band Hubbard model remains applicable throughout this doping range. 
	
Within region (I), variations in the ratio of the Coulomb parameters are associated with changes in the strength of spin correlations, which depend on the ratio ${{{{U'}_d}} \mathord{\left/
 {\vphantom {{{{U'}_d}} {{{U'}_p}}}} \right.
 \kern-\nulldelimiterspace} {{{U'}_p}}}$. The most significant changes in the electronic structure occur when the ratio ${{{{U'}_d}} \mathord{\left/
 {\vphantom {{{{U'}_d}} {{{U'}_p}}}} \right.
 \kern-\nulldelimiterspace} {{{U'}_p}}}$ is varied from the left boundary of region (I) (Fig.~\ref{fig:t11map}) to the right boundary, or vice versa, i.e., in a direction perpendicular to these boundaries. Moving from the left to the right boundary of region (I) (Fig.~\ref{fig:t11map}), the ratio ${{{{U'}_d}} \mathord{\left/
 {\vphantom {{{{U'}_d}} {{{U'}_p}}}} \right.
 \kern-\nulldelimiterspace} {{{U'}_p}}}$ increases, the band gap increases, and the hybridization between ${d_{{x^2} - {y^2}}} - \beta  - UHB$ and ${d_{{x^2} - {y^2}}} - \beta  - LHB$ decreases. Since the magnitude of spin correlations is determined by interband hopping integrals (Eq.~(\ref{eq:SC13}) in~\ref{app:spincor}), the reconstruction of the band structure at the top of the valence band caused by spin correlations is most pronounced for the Coulomb parameters located at the left boundary of region (I) and is almost suppressed for the points at the right boundary. In contrast, when the parameters $U'_d$ and $U'_p$ are varied in such a way that one moves along either the left or the right boundary, the changes in the electronic structure are minimal. In the Supplementary Material, we present the band structures at six points in region (I), three along its left boundary and three along its right boundary, for different hole concentrations (Figs.~\ref{fig:S3} and~\ref{fig:S4}). Figure~\ref{fig:S3} of the Supplementary Material shows that the ${d_{{x^2} - {y^2}}} - \beta  - LHB$ band exhibits the same general type of dispersion along the left boundary. The differences are limited to the values of the band gap and the bandwidth, as well as to the hole concentrations $x$ at which characteristic changes induced by doping occur. Figure~\ref{fig:S4} of the Supplementary Material clearly demonstrates that the dispersion of the ${d_{{x^2} - {y^2}}} - \beta  - LHB$ band is even more uniform along the right boundary, with the band structures differing predominantly in the magnitude of the band gap. Therefore, to obtain an overview of the electronic structure in region (I), it is sufficient to investigate representative points: (A) $U'_d = 7$ eV and $U'_p = 4.5$ eV, located at the left boundary of region (I) (Fig.~\ref{fig:t11map}) and (B) $U'_d = 7$ eV and $U'_p = 4$ eV, located at the right boundary of region (I) (Fig.~\ref{fig:t11map}). The same pattern of the electronic structure transformation upon doping as that obtained for point (A) [(B)] is preserved for all points along the left [right] boundary of region (I).

The dispersion of the bands at the top of the valence band remains essentially unchanged throughout region (II). A comparison of the dispersions of the top of the valence band for two widely separated points in region (II), corresponding to $U'_d=9$, $U'_p=4$ eV and $U'_d=7$, $U'_p=2$, is presented in Fig.~\ref{fig:S2} of the Supplementary Material. As a representative point for characterizing the electronic structure in region (II), we select point (C) with parameters $U'_d = 9$ eV and $U'_p = 4$ eV (see Fig.~\ref{fig:t11map}). This choice is motivated by proximity of point (C) to the Coulomb parameter values characteristic of high-$T_c$ cuprates. Comparing similar systems using the same parameter values is a logical starting point when investigating a new compound such as the CuO monolayer. In region (I), points (A) and (B) (see Fig. 4) were chosen to describe the electronic structure due to their proximity to point (C) and, consequently, their proximity to the values of the Coulomb parameter characteristic of cuprates.

\begin{figure*}
\includegraphics[width=0.49\linewidth]{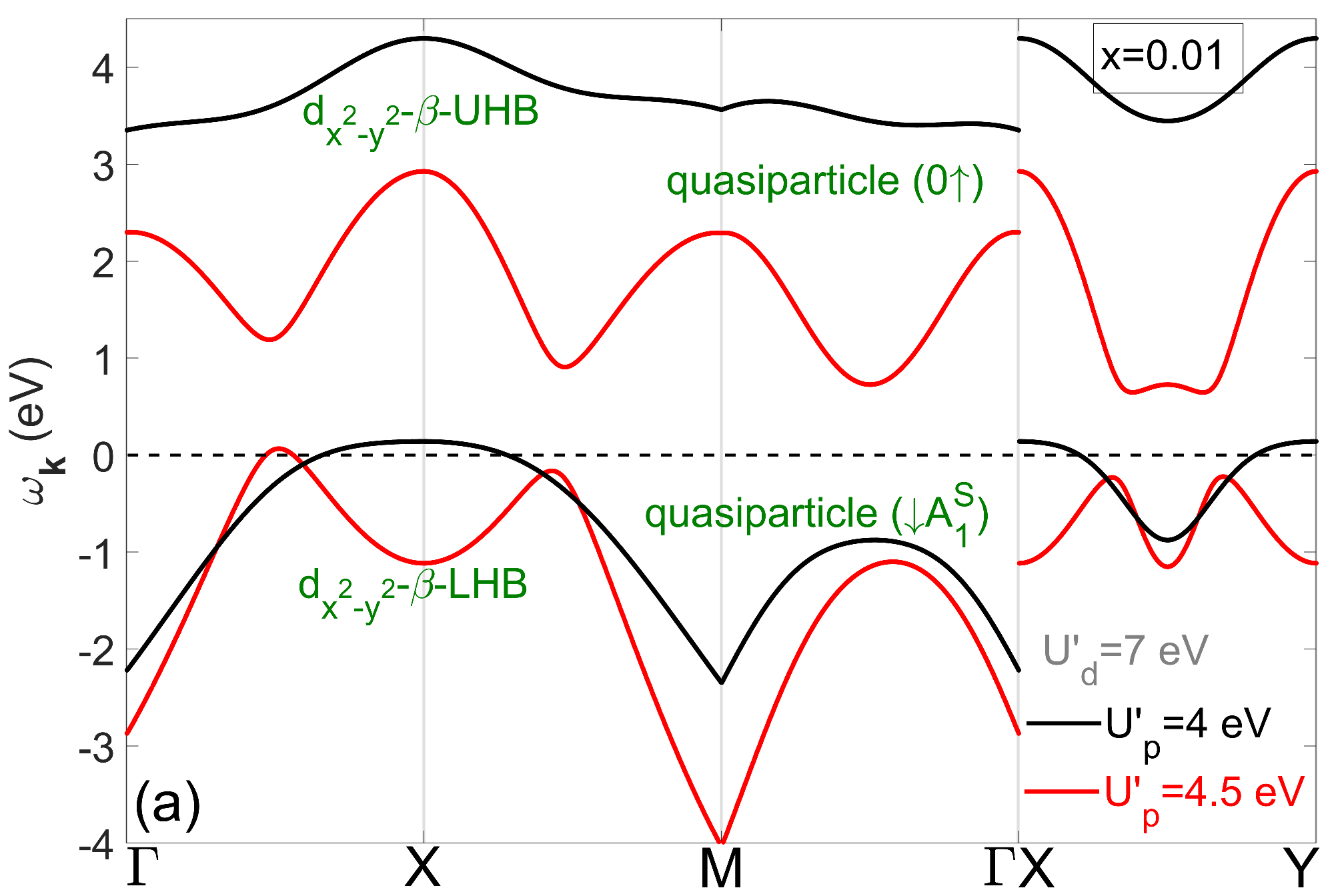}
\includegraphics[width=0.49\linewidth]{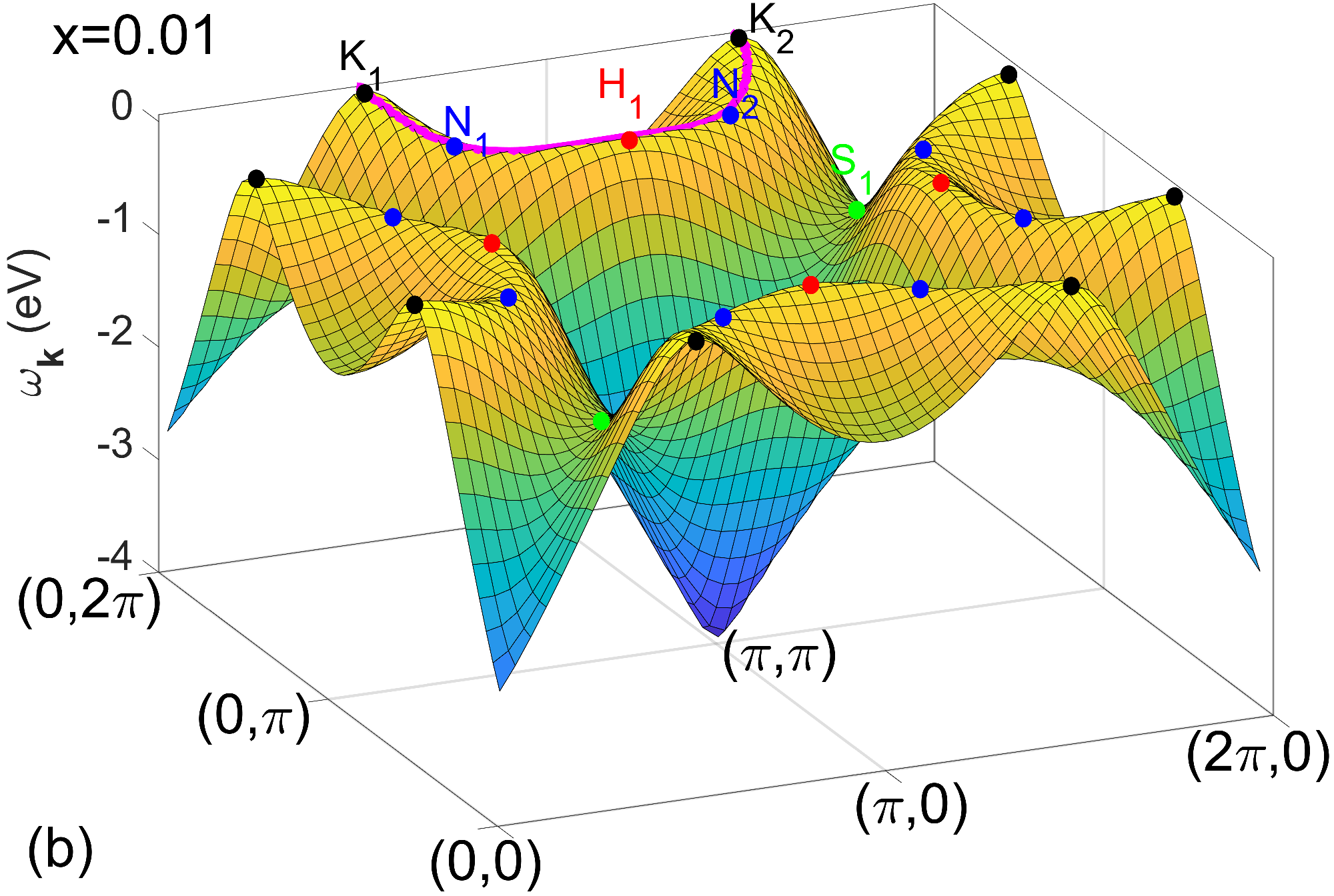}
\includegraphics[width=0.49\linewidth]{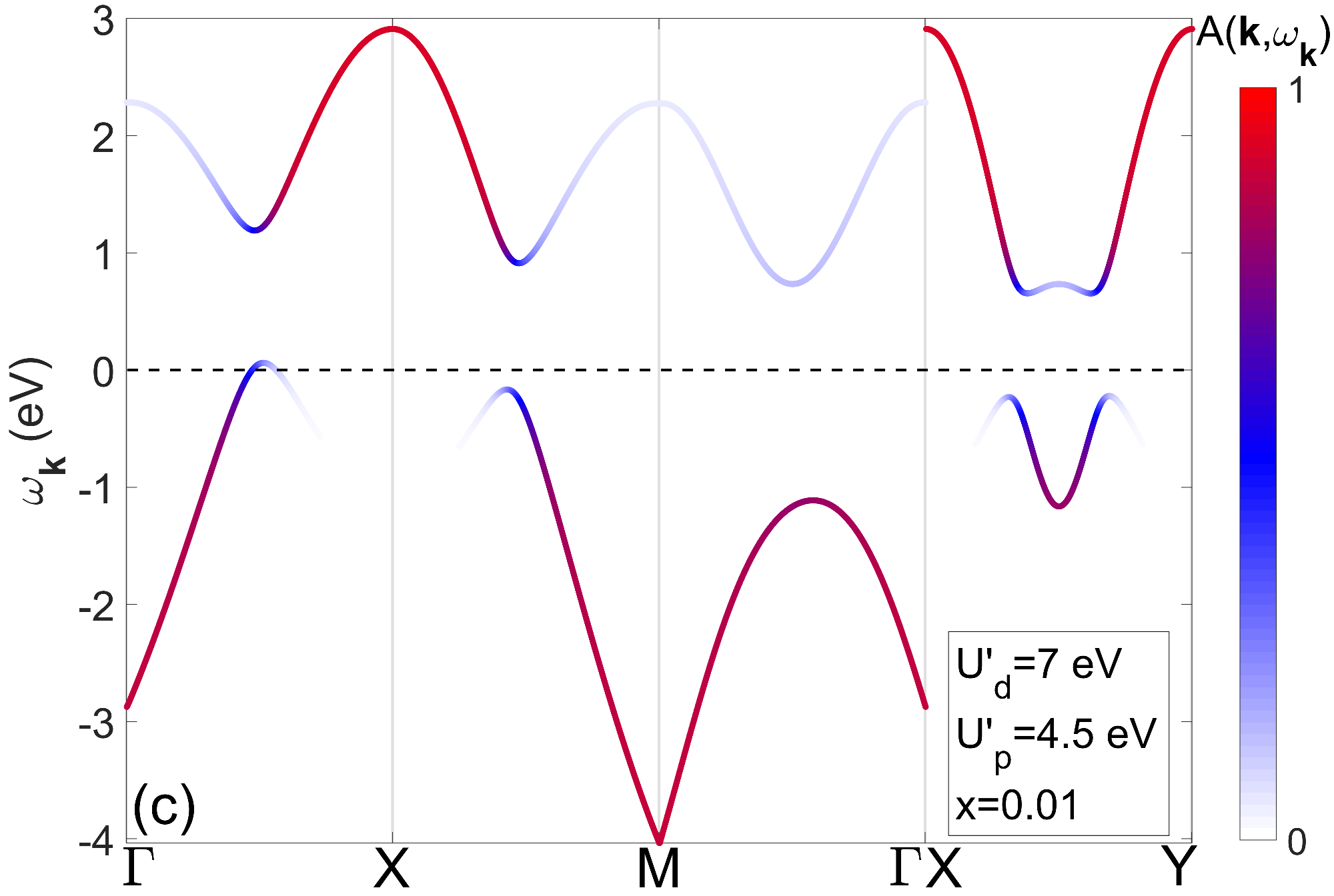}
\includegraphics[width=0.49\linewidth]{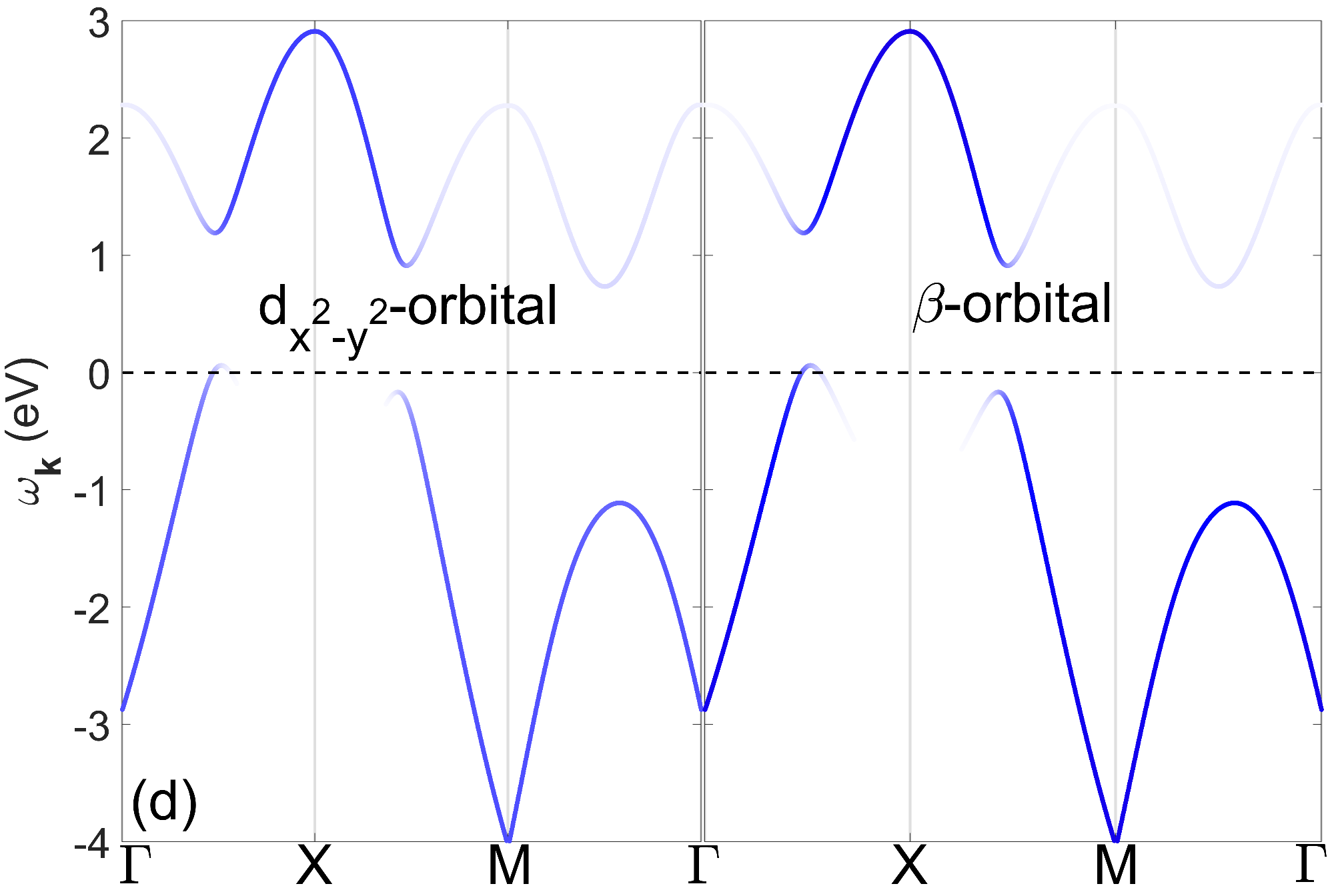}
\caption{\label{fig:w8less_bs} (Color online) (a) Dispersion of quasiparticle excitations in a CuO monolayer for the Coulomb interaction on Cu ${U'_d} = 7$ eV and Coulomb interactions on oxygen ${U'_p} = 4$ (black line) and ${U'_p} = 4.5$ eV (red line). (b) Dispersion of the ${d_{{x^2} - {y^2}}} - \beta  - LHB$ (valence band) at ${U'_d} = 7$, ${U'_p} = 4.5$ eV and $x=0.01$. The purple line indicates the ridge line around the cavity. The color dots indicate maxima and minima on this ridge line. (c) The total $A\left( {{\bf{k}},{\omega _{\bf{k}}}} \right)$ and (d) partial $A_{\lambda}\left( {{\bf{k}},{\omega _{\bf{k}}}} \right)$ spectral density of $\lambda$ orbital ($\lambda  = {d_{{x^2} - {y^2}}},\beta $) for ${U'_d} = 7$, ${U'_p} = 4.5$ eV and $x=0.01$.}
\end{figure*}
 
\section{Evolution of the electronic structure in the region (I) $2{U'_p}-2$~eV~$\lesssim {U'_d} \lesssim 1.4{U'_p} + 2$ eV}\label{sec:RegionI}
\begin{figure*}
\includegraphics[width=0.4\linewidth]{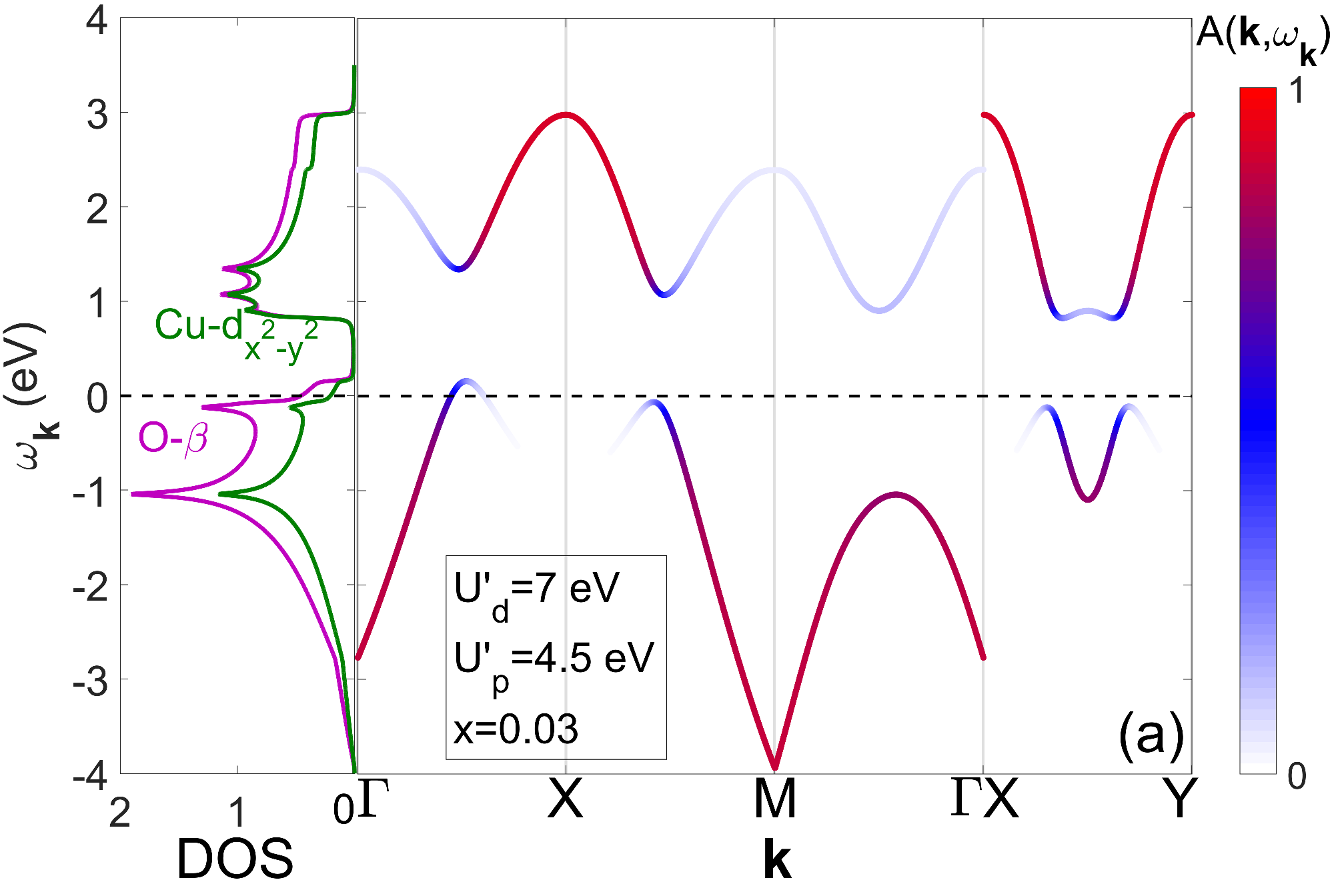}
\includegraphics[width=0.4\linewidth]{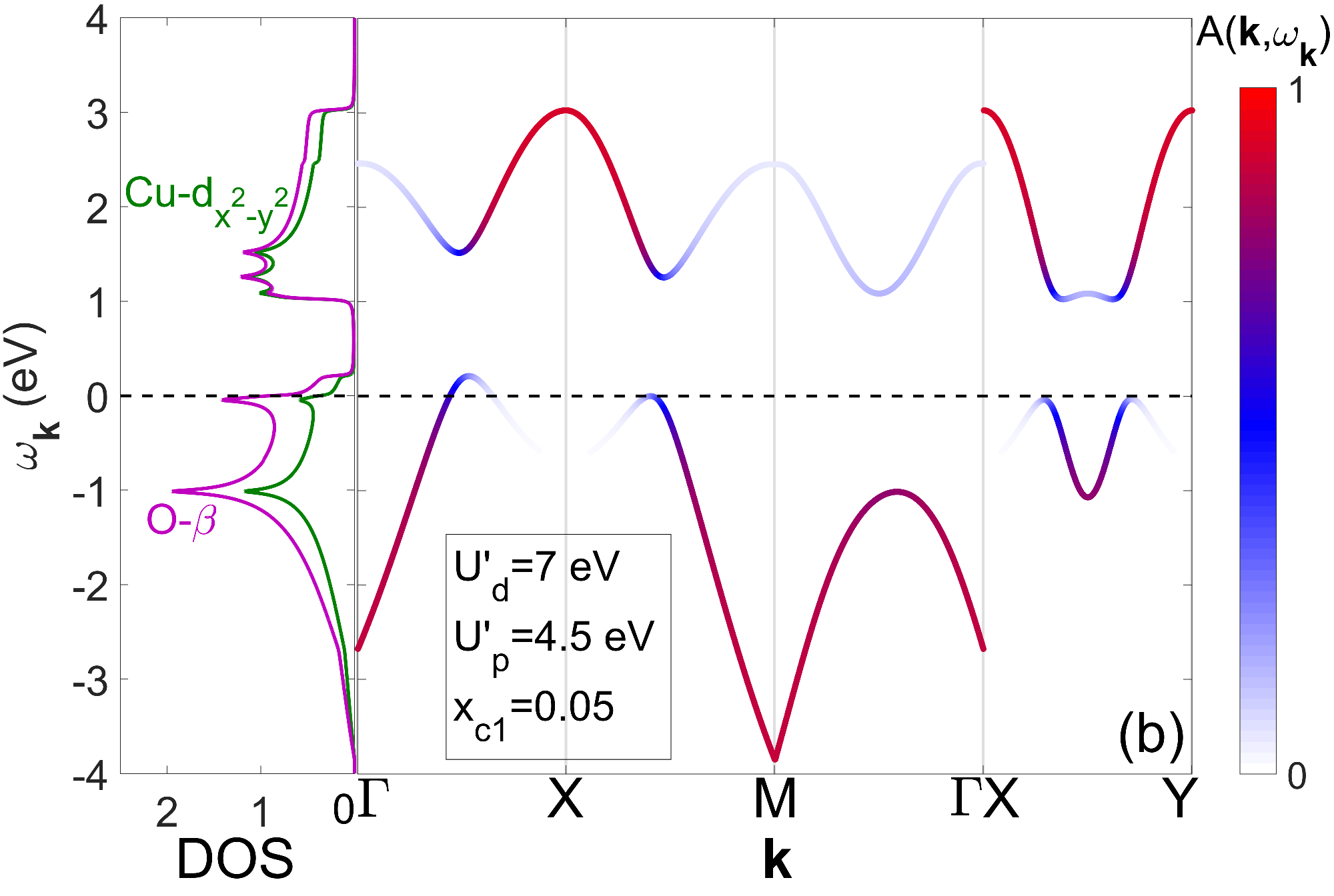}
\includegraphics[width=0.4\linewidth]{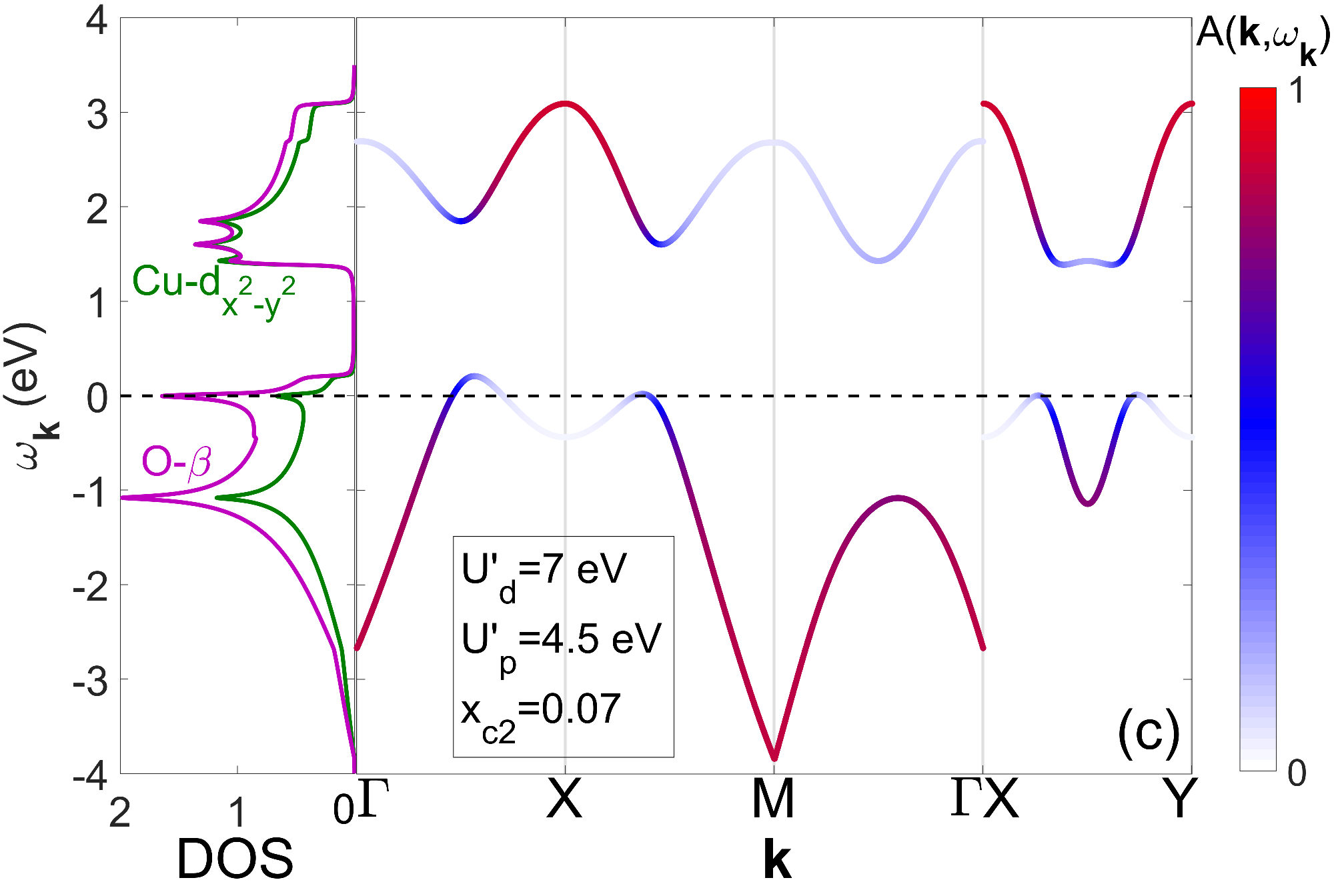}
\includegraphics[width=0.4\linewidth]{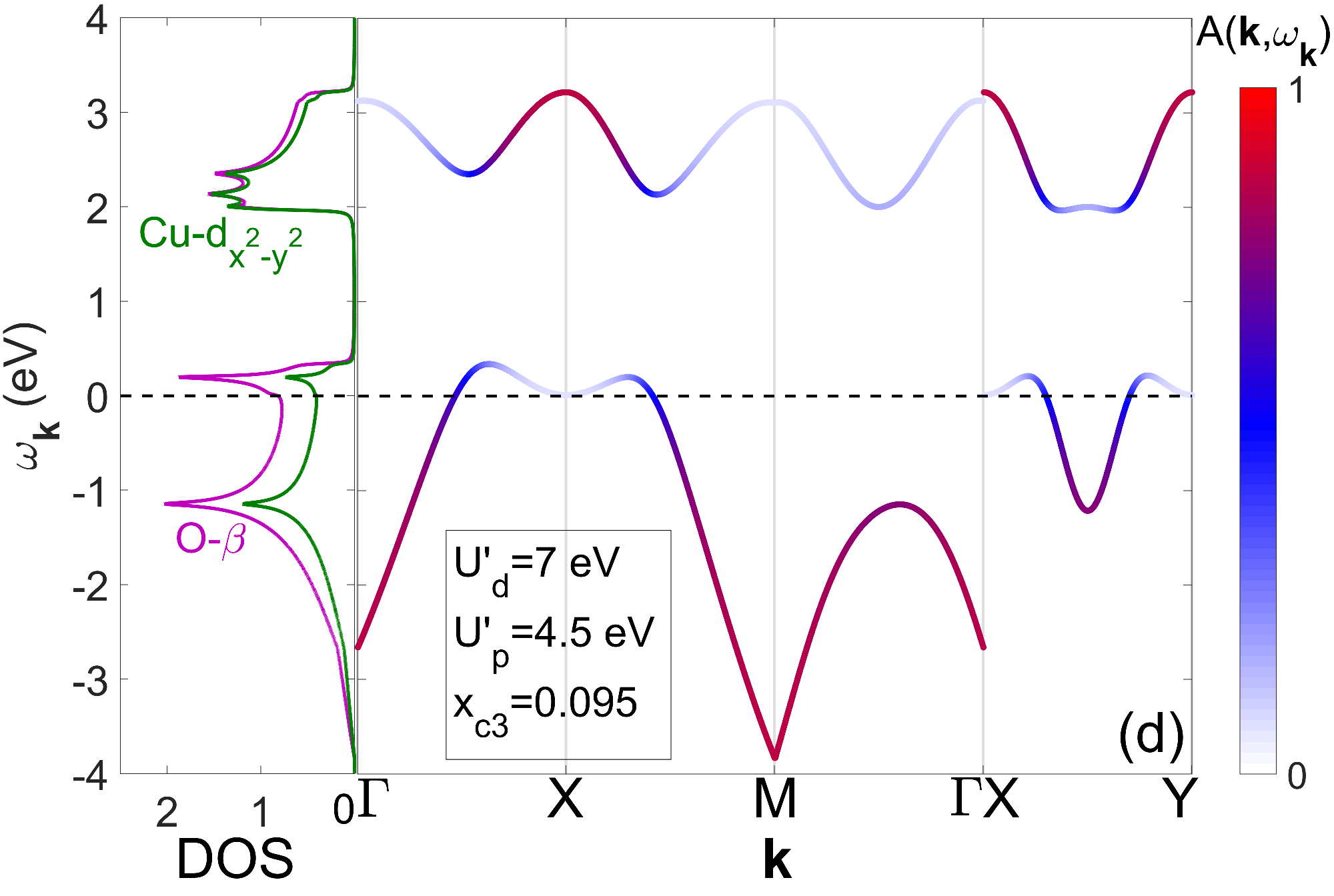}
\includegraphics[width=0.4\linewidth]{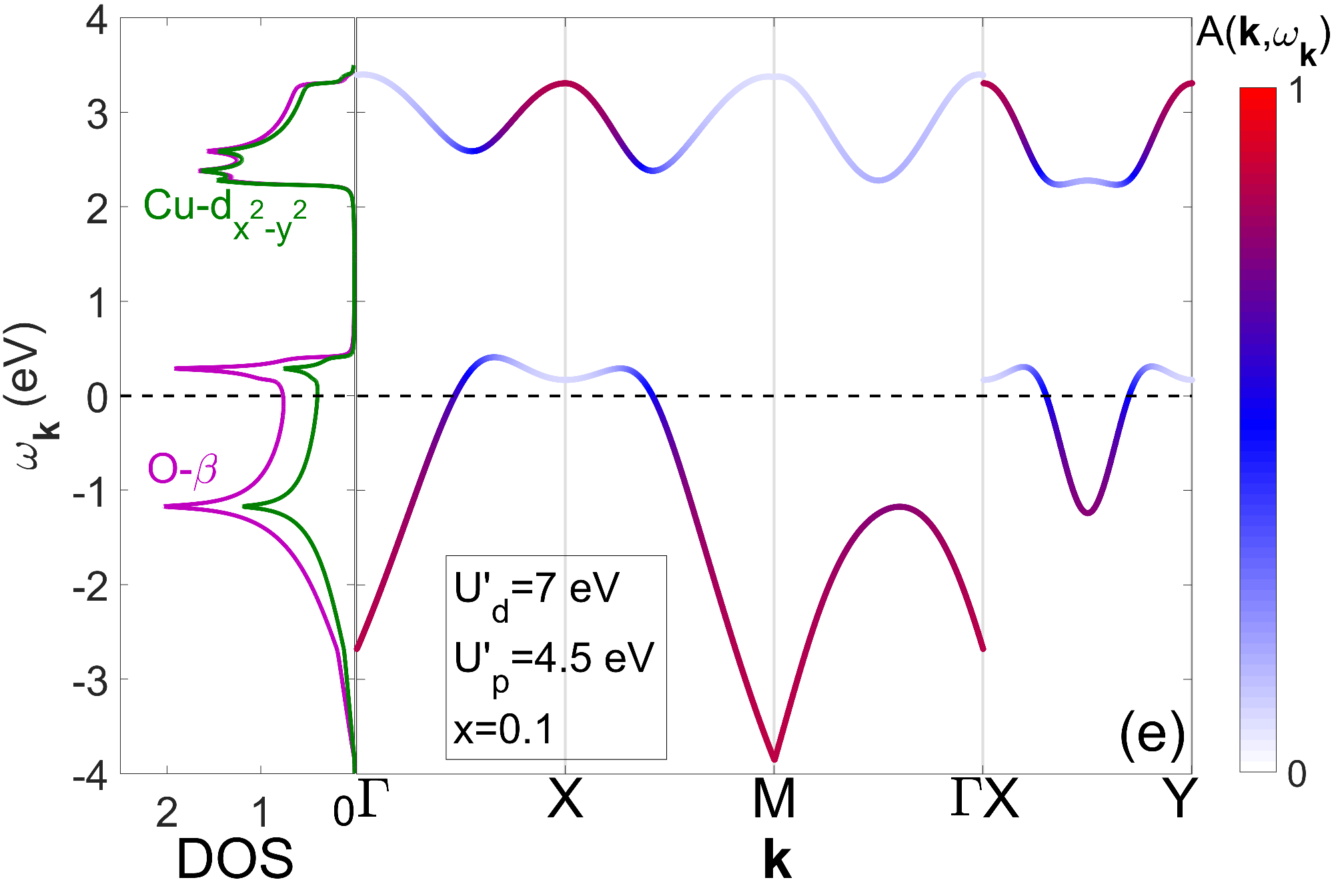}
\includegraphics[width=0.4\linewidth]{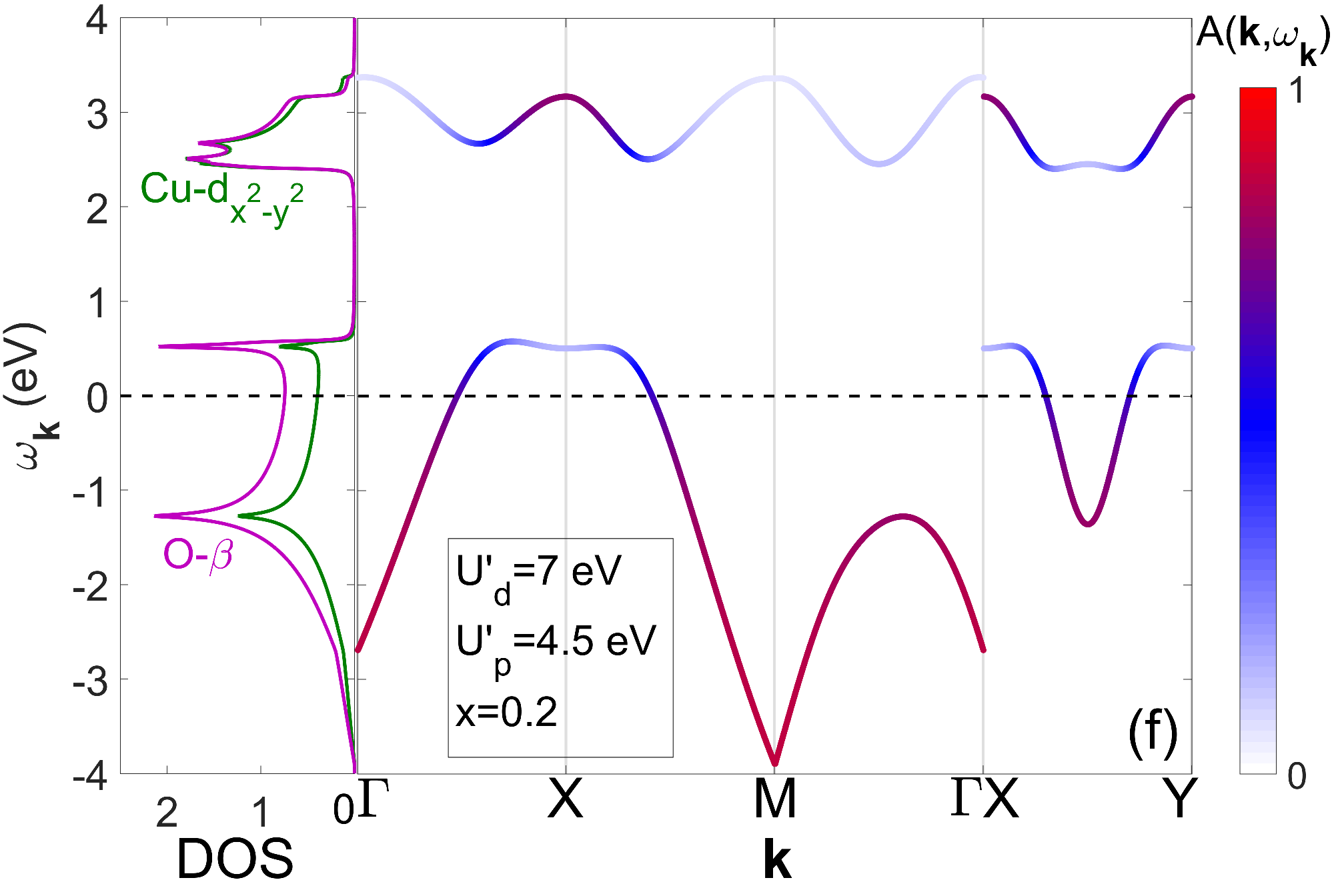}
\includegraphics[width=0.4\linewidth]{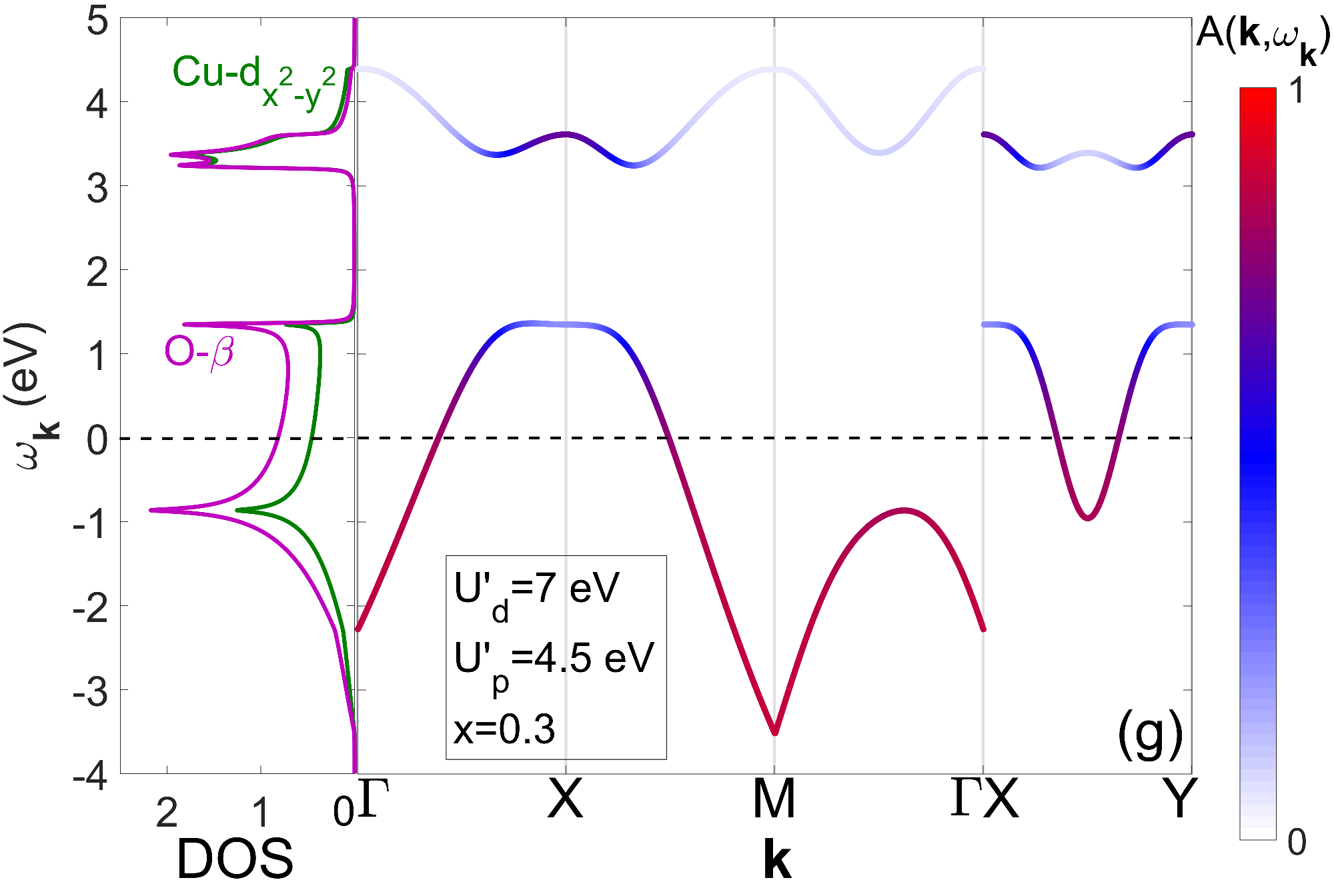}
\includegraphics[width=0.4\linewidth]{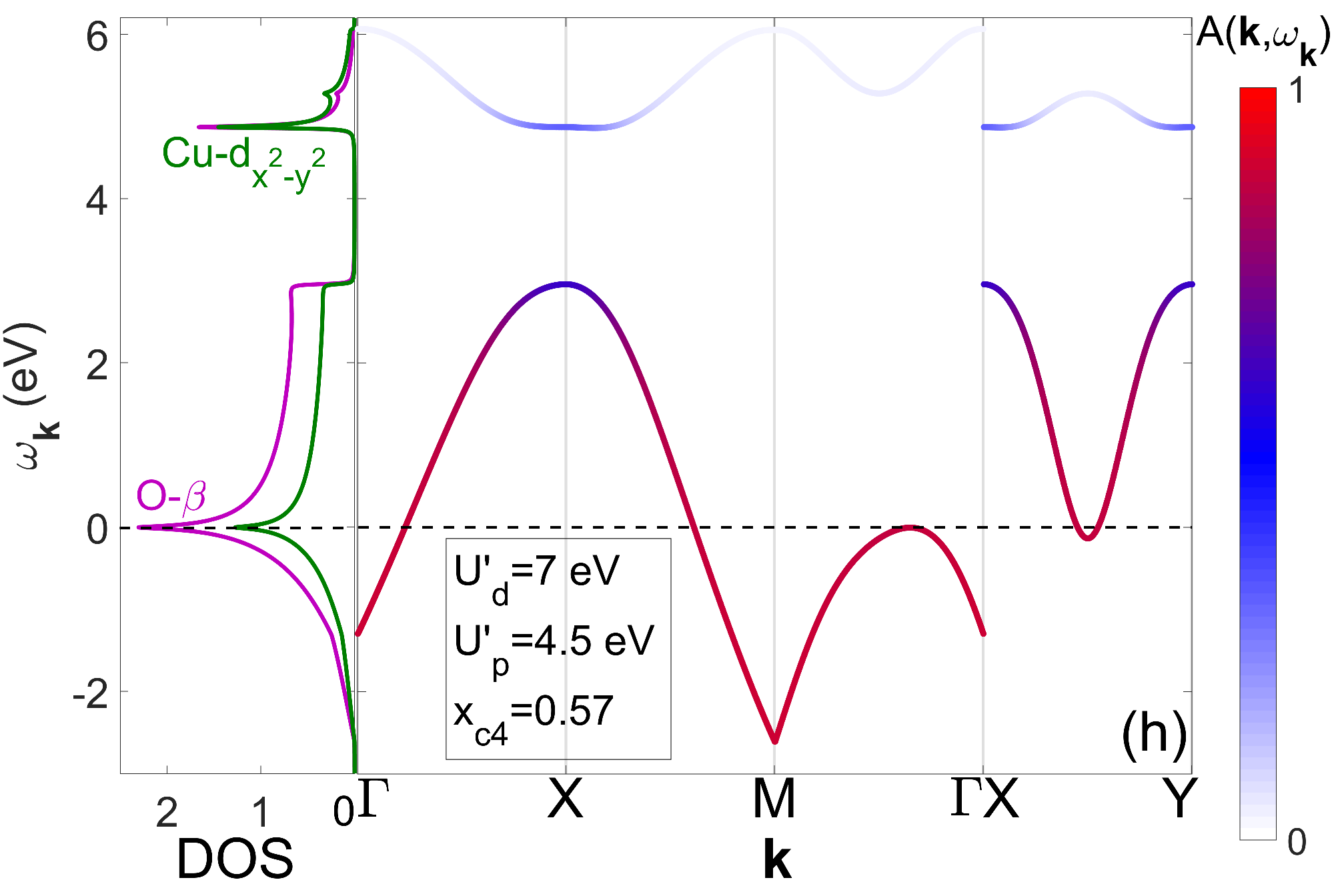}
\includegraphics[width=0.4\linewidth]{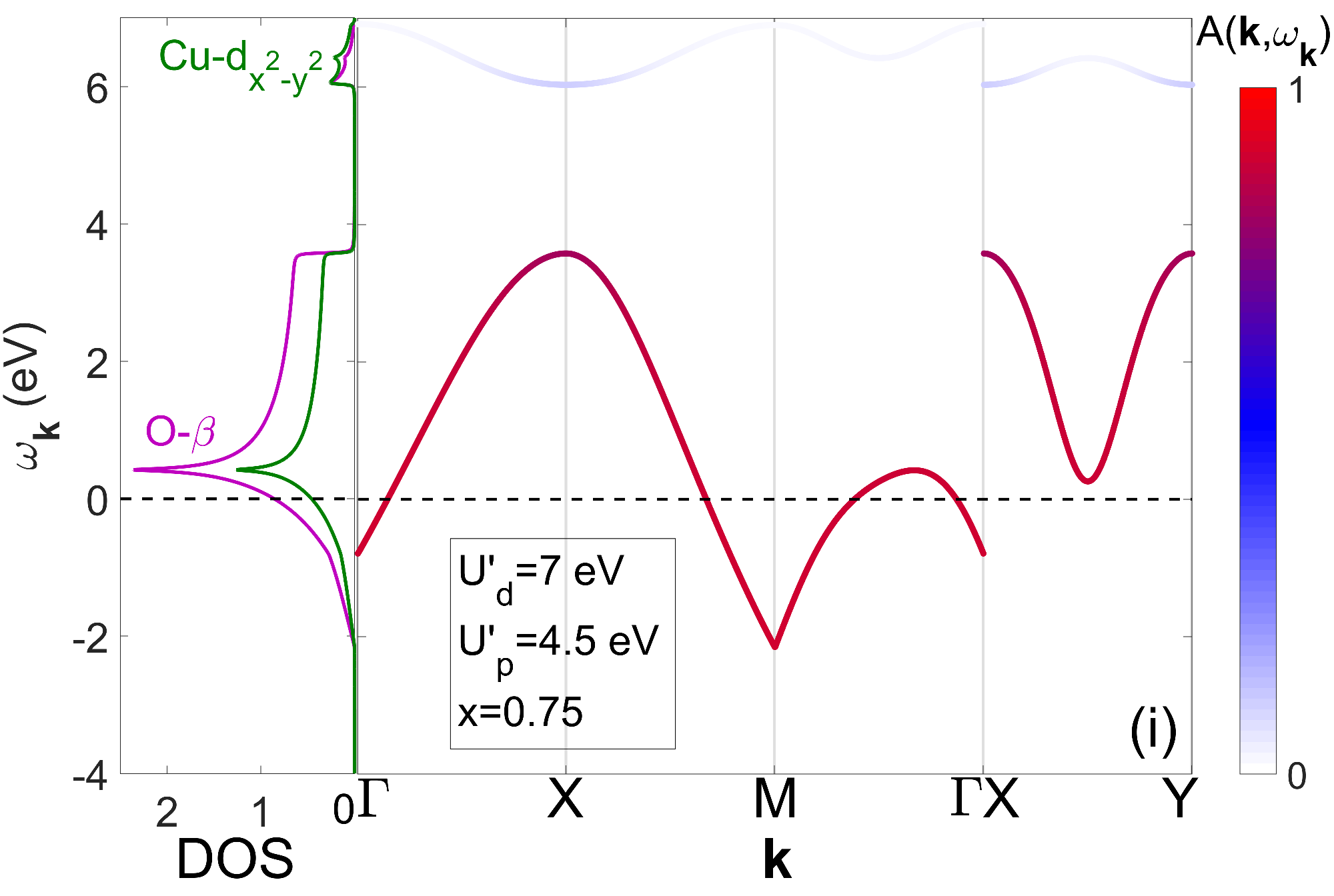}
\includegraphics[width=0.4\linewidth]{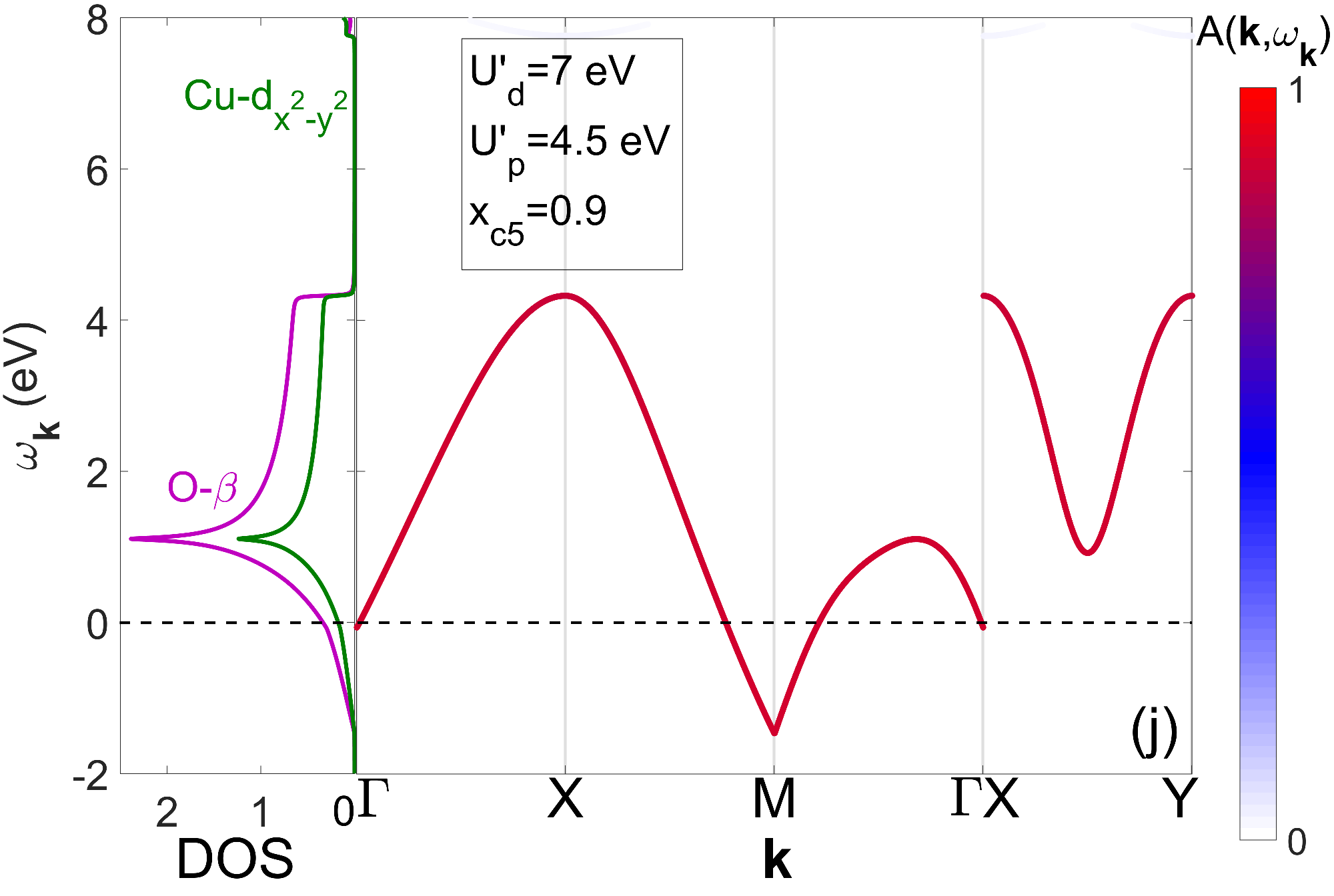}
\caption{\label{fig:bss_I} (Color online) Band structure of quasiparticle excitations in a CuO monolayer for $U'_d = 7$ eV, $U'_p = 4.5$ eV at different doping levels. The color scale indicates the total the spectral density $A\left( {{\bf{k}},{\omega _{\bf{k}}}} \right)$ at the wave vector ${\bf{k}}$ and energy ${\omega _{\bf{k}}}$.}
\end{figure*}

\begin{figure*}
\includegraphics[width=0.99\linewidth]{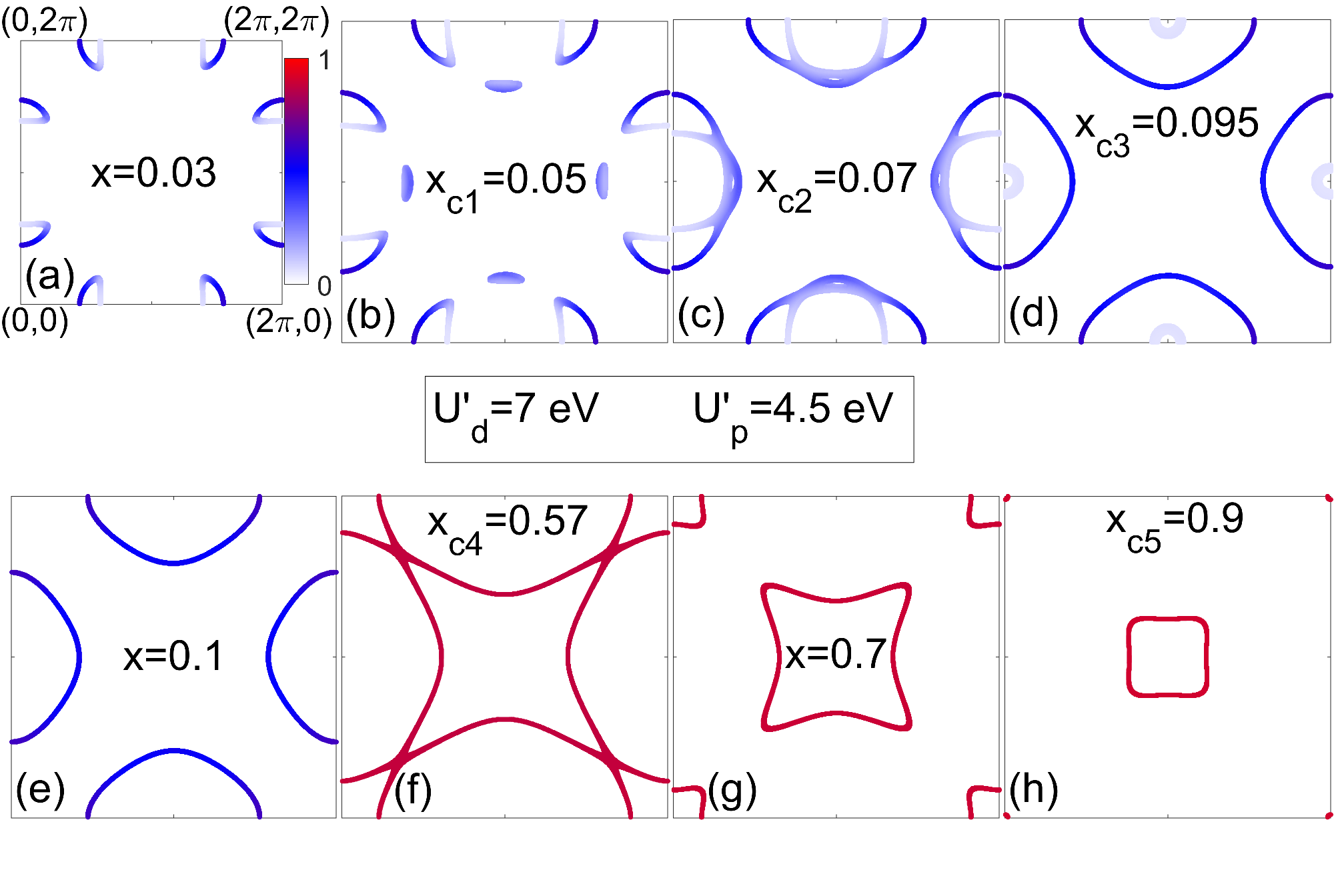}
\caption{\label{fig:FS_I} (Color online) 2D Fermi surface in a CuO monolayer for ${U'_d} = 7$ eV, ${U'_p} = 4.5$ eV at different doping levels. The color scale indicates the total the spectral density $A\left( {{\bf{k}},{\omega _{\bf{k}}}} \right)$ with wave vector ${\bf{k}}$ and energy ${\omega _{\bf{k}}}$.}
\end{figure*}

The ${d_{{x^2} - {y^2}}} - \beta  - LHB$ band is predominantly formed by the $\left( {\bar \sigma A_1^S} \right)$ quasiparticle excitation (Fig.~\ref{fig:w8less_bs}a, red line); however, due to hybridization, it also contains contributions from the $\left( {0\sigma } \right)$ excitations, which mainly form the conductivity band (or ${d_{{x^2} - {y^2}}} - \beta  - UHB$). In a CuO monolayer, the nearest neighbors of each Cu atom along the $x$ and $y$ directions are other Cu atoms. However, the overlap between Cu $d$ orbitals is not as strong as the $pd$-hopping along the diagonal directions between the Cu ${d_{{x^2} - {y^2}}}$ and O ${p_x}$, ${p_y}$ orbitals (${t_{{d_{{x^2} - {y^2}}}{p_{x\left( y \right)}}}} = {t_{pd}} = 1.349$ eV)~\cite{Makarov2025_J}, whose main electron density distribution is oriented at an angle of $45^\circ$ with respect to the crystallographic axes. Therefore, the largest quasiparticle hopping integral ${t_{\bf{R}}}\left( {\sigma 0,\bar \sigma A_1^S} \right)$ in the CuO monolayer occur between cluster states separated by the vectors ${\bf{R}}=\left( { \pm 1, \pm 1} \right)$. The ${d_{{x^2} - {y^2}}} - \beta  - LHB$ has a bandwidth of approximately 4 eV for the set ($A$), the band gap is equal to $1$ eV. For the set ($B$), the ${d_{{x^2} - {y^2}}} - \beta  - LHB$ bandwidth shrinks to $2$ eV and the band gap increases up to $3$ eV. The spectral density is inhomogeneously distributed over the states of the subbands ${d_{{x^2} - {y^2}}} - \beta  - UHB$ and ${d_{{x^2} - {y^2}}} - \beta  - LHB$ (Fig.~\ref{fig:w8less_bs}c). The largest contribution to the spectral density of this band comes from the O $\beta$ orbitals although the contribution from the Cu ${d_{{x^2} - {y^2}}}$ orbital is not much smaller as demonstrated by the distribution of the partial spectral density of both orbitals in the $k$-space (Fig.~\ref{fig:w8less_bs}d) and by the partial density of states (left panel of Fig.~\ref{fig:bss_I}a). For parameter set (B), the global maximum of the ${d_{{x^2} - {y^2}}} - \beta  - LHB$ band is located at the symmetry-equivalent points $X = \left( {\pi ,0} \right)$, $Y=\left( {0,\pi } \right)$, $\left( {-\pi ,0 } \right)$, and $\left( {0 ,-\pi } \right)$ (Fig.~\ref{fig:w8less_bs}a, black line). Hereafter, the term "$X$ points" collectively refers to all symmetry-equivalent copies of the $X = \left( {\pi ,0} \right)$ point in the repeated-zone scheme. 

The most representative form of the dispersion of the top of the valence band in region (I) is found at point (A). Therefore, this Section~\ref{sec:RegionI} primarily focuses on the reconstruction of the dispersion upon doping for the set of Coulomb parameters corresponding to point (A). For the parameter set ($A$), spin correlations lead to a decrease in the energy of the ${d_{{x^2} - {y^2}}} - \beta  - LHB$ subband around the $X$ points, resulting in the formation of local depressions around these points (Fig.~\ref{fig:w8less_bs}a-d). In other words, the global maximum at the points $X$ develops into a cavity surrounded by a ring-like ridge (Fig.~\ref{fig:w8less_bs}b). There are four cavities in the reciprocal-space unit cell $0<k_x<2\pi$, $0<k_y<2\pi$  (Fig.~\ref{fig:w8less_bs}b). Each cavity ridge has a complex corrugated structure. The ridge line is the line of local maxima on the top of this ridge (Fig.~\ref{fig:w8less_bs}b, purple line). Maxima and minima can be identified among the many points on this very ridge line (Fig.~\ref{fig:w8less_bs}b, color dots on the purple line). There are two types of maxima, global and local, and local minimum of the ridge line (Fig.~\ref{fig:w8less_bs}b). The first type of maxima appears at the ${K_1} - {K_8}$ points along the $k$-directions $\left( {0,0} \right) - \left( {2\pi ,0} \right)$, $\left( {2\pi ,0} \right) - \left( {2\pi ,2\pi } \right)$, $\left( {2\pi ,2\pi } \right) - \left( {0,2\pi } \right)$, and $\left( {0,2\pi } \right) - \left( {0,0} \right)$, located slightly to the left and right of the $X$ points (black dots in Fig.~\ref{fig:w8less_bs}b). The second type of maxima appears at the ${H_1} - {H_4}$ points along the directions $\left( {0,\pi } \right) - \left( {2\pi ,\pi } \right)$ and $\left( {\pi ,0} \right) - \left( {\pi ,2\pi } \right)$ (red dots in Fig.~\ref{fig:w8less_bs}b). One of the maxima $K_i$ and $H_j$ of the ridge line is the global maximum of the entire dispersion surface, while the other is a local maximum for both the dispersion surface and the ridge line. The depth of the cavities in the $X$ points, the topology of the ridges around these points, and the degree of spectral-density suppression for the states inside the cavities are determined by the magnitude of the spin correlations, which in turn depends on the Coulomb parameters ${U'_d}$ and ${U'_p}$. In particular, the energies of two types of maxima, ${K_i}$ and ${H_j}$, and their ratio are determined by values of the Coulomb parameters ${U'_d}$ and ${U'_p}$. For example, the ${K_i}$ maxima become global for the ratio ${U'_d}=7$ and ${U'_p}=4.5$ eV, whereas for ${U'_d}=1$ and ${U'_p}=0$ eV, the ${H_j}$ maxima become global. The minima ${N_1} - {N_8}$ of the ridge line are always located between the maxima ${K_i}$ and ${H_j}$ (blue dots in Fig.~\ref{fig:w8less_bs}b). The points ${N_i}$ are saddle points of the dispersion surface. The spectral density of the states within the cavities is strongly suppressed (Fig.~\ref{fig:w8less_bs}c,d).
 
Hole doping shifts the Fermi level into the valence band (Fig.~\ref{fig:bss_I}a). Depending on the topology of the cavity ridge, hole pockets emerge on the 2D FS either around the points ${K_i}$ or ${H_j}$. At  ${U'_d} = 7$ and ${U'_p} = 4.5$ eV, a small amount of hole doping leads to the appearance of eight small hole pockets around the ${K_1} - {K_8}$ points, as shown in Fig.~\ref{fig:FS_I}a. At the doping ${x_{c1}}=0.05$, the Fermi level falls into first critical point that is the local maxima $H_j$ (Fig.~\ref{fig:bss_I}b; red dots in Fig.~\ref{fig:w8less_bs}b), results in the formation of the four pockets around ${H_j}$ points (Fig.~\ref{fig:FS_I}b). This transformation of the two-dimensional Fermi surface represents the first of five Lifshitz transitions occurring as the doping concentration $x$ varies from $0.01$ to $0.9$ for Coulomb interaction parameter set (A), corresponding to the ${d_{{x^2} - {y^2}}} - \beta$ band. These Lifshitz transitions occur when the Fermi level crosses each of the five symmetry-inequivalent critical points that can be identified in Fig.~\ref{fig:w8less_bs}b: the maximum at $H_j$, the saddle point at $N_i$, the minimum at $\left( {\pi ,0 } \right)$, the saddle point at $S_j$, and the minimum at $\left( {\pi ,\pi } \right)$. The crossing of the Fermi level through any of these critical points is accompanied by a change in the Fermi surface topology, manifested as a change in the number of Fermi-surface contours due to the appearance or disappearance of contours (pockets), the formation or breaking of necks connecting different contours (pockets), or a change in the character of a Fermi-surface contour from electron-like to hole-like or vice versa. At ${x_{c2}}=0.07$, the Fermi level reaches eight saddle points ${N_i}$ of the ridge line (blue dots in Fig.~\ref{fig:w8less_bs}b). The ${N_i}$ states at which the chemical potential is located at ${x_{c2}}$ give rise to a peak in the density of states (left panel in Fig.~\ref{fig:bss_I}c). At $x_{c2}$, the ${K_i}$ and ${H_i}$ pockets merge (Fig.~\ref{fig:FS_I}c), resulting in the formation of four large hole pockets with higher spectral density $A\left( {{\bf{k}},{\omega _{\bf{k}}} = \mu } \right)$ and four small low-intensity electron pockets around the $X$ points (Fig.~\ref{fig:FS_I}d). With further doping, the electron pockets decreases in size and eventually disappears at ${x_{c3}} = 0.095$, when the Fermi level crosses the bottom of the cavities at the $X$ points (Fig.~\ref{fig:bss_I}d; Fig.~\ref{fig:w8less_bs}b), and only the four large hole contours around $X$ points remain (Fig.~\ref{fig:FS_I}e). $x_{c3}$ is the hole concentration at which the third Lifshitz transition occurs.

\begin{figure*}
\includegraphics[width=0.49\linewidth]{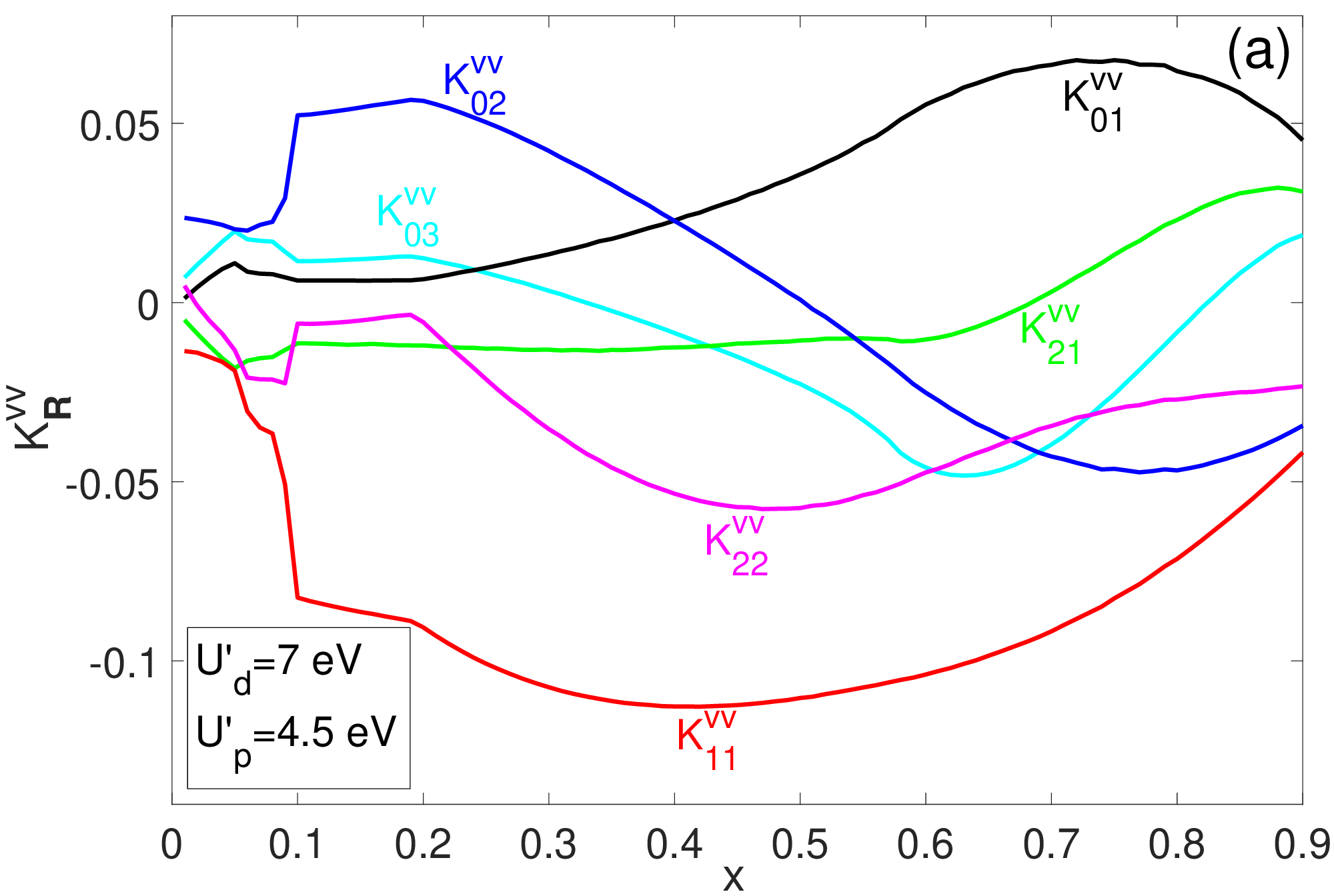}
\includegraphics[width=0.49\linewidth]{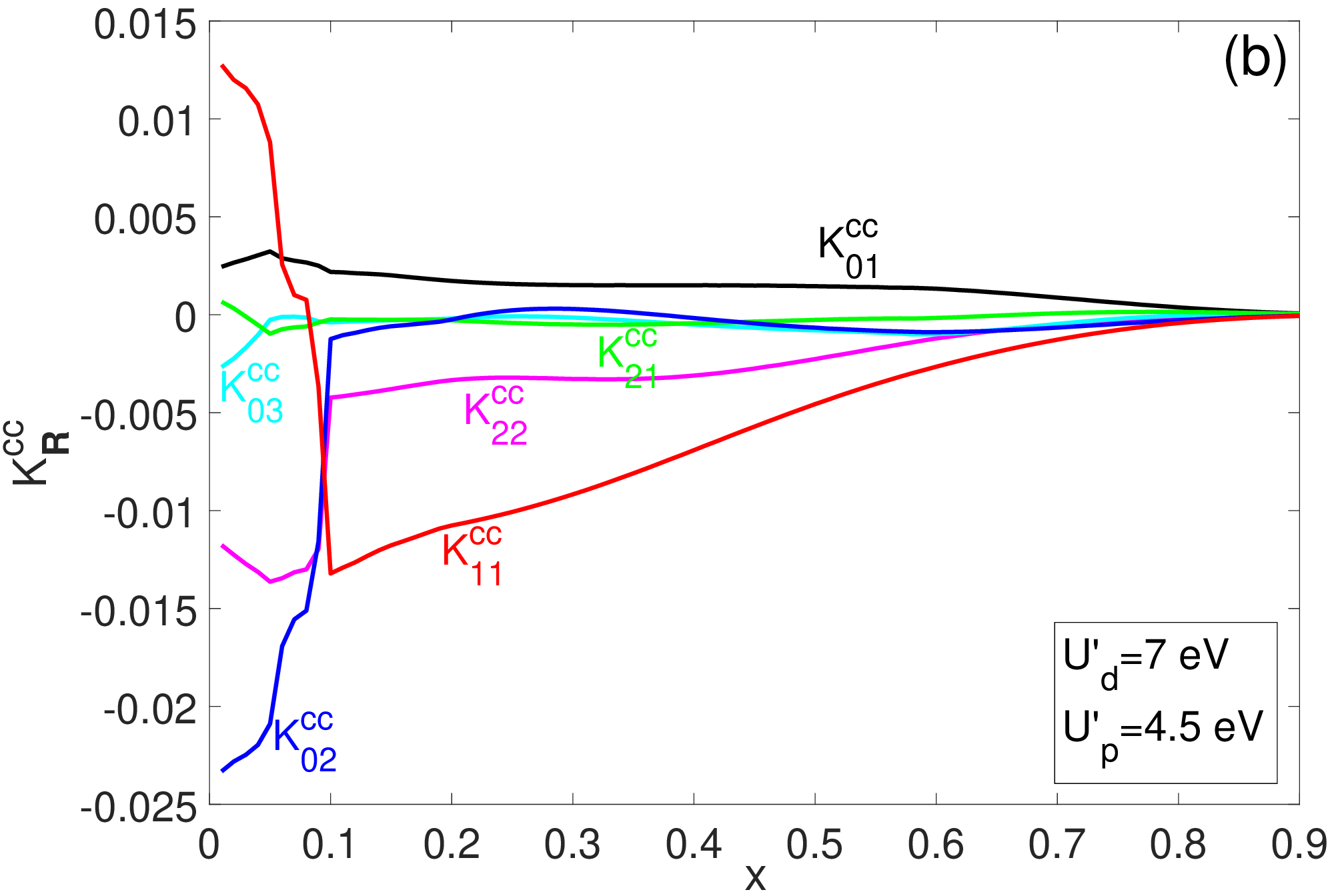}
\includegraphics[width=0.49\linewidth]{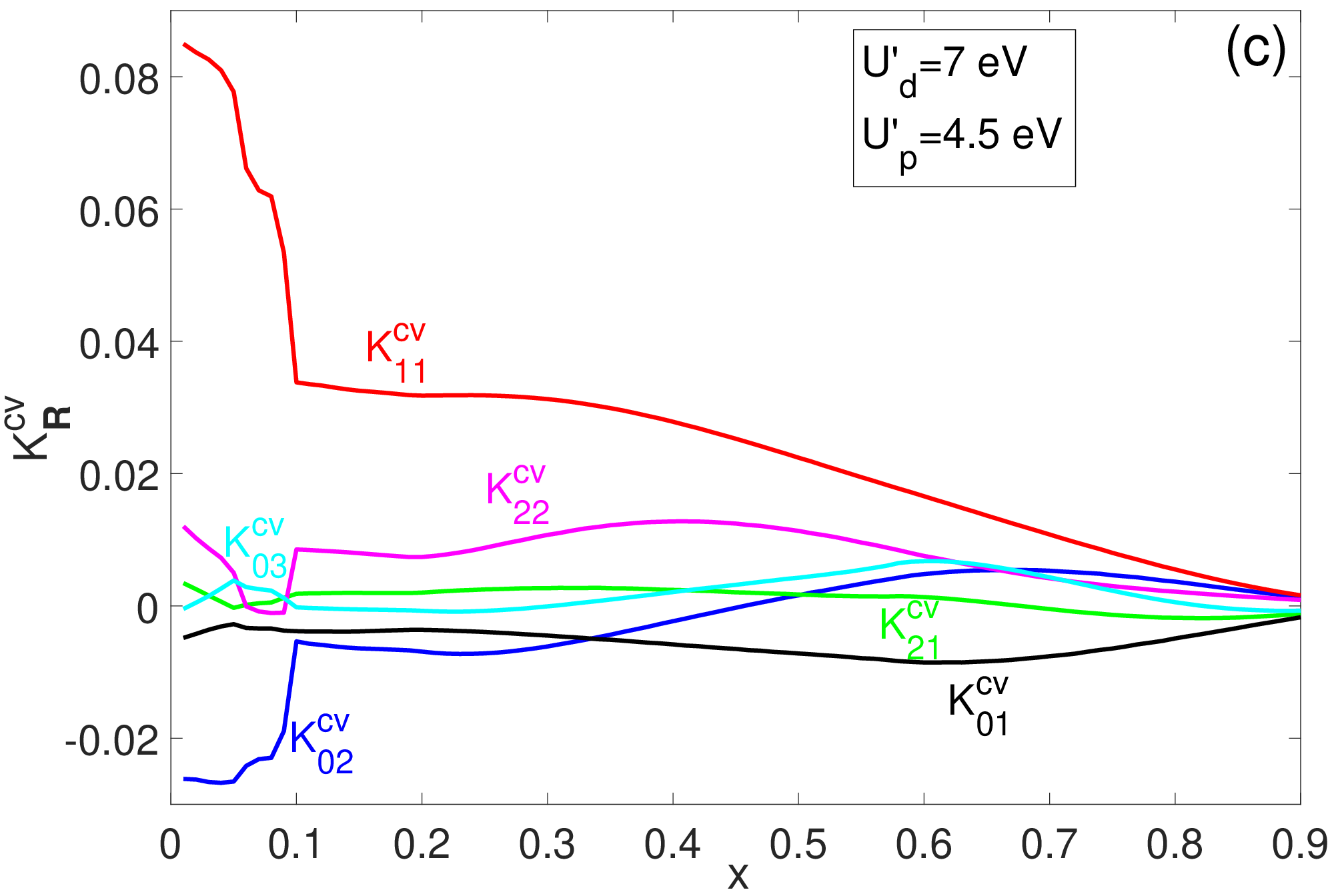}
\includegraphics[width=0.49\linewidth]{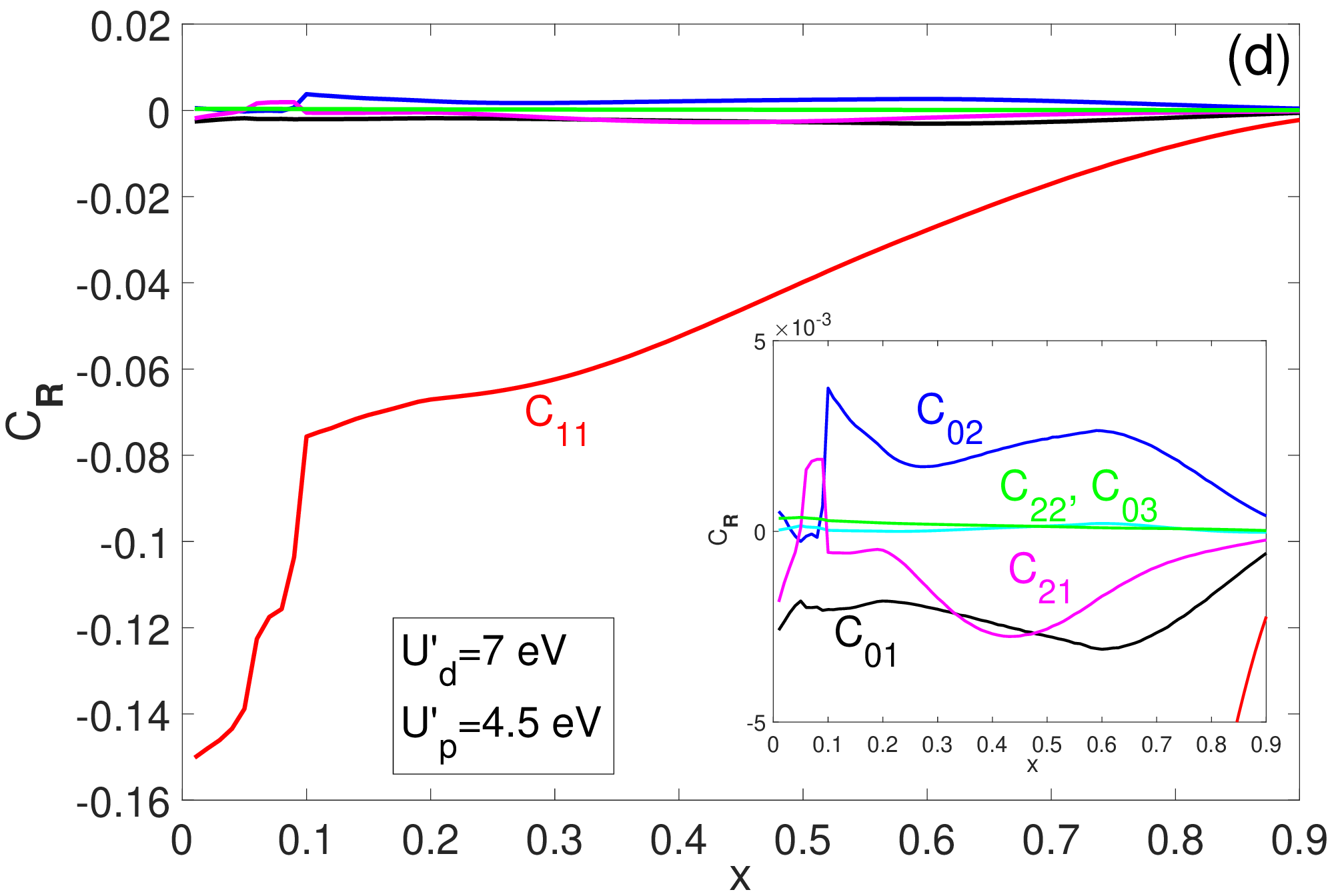}
\caption{\label{fig:KK_I} (Color online) Concentration dependence of kinematic (a) $K_{\bf{R}}^{vv}$, (b) $K_{\bf{R}}^{cc}$,(c) $K_{\bf{R}}^{cv}$ and (d) spin-spin correlation functions in a CuO monolayer for ${U'_d} = 7$ eV and ${U'_p} = 4.5$ eV.}
\end{figure*}

It can be seen that once the chemical potential drops below the minimum at the $X$ points at $x=0.1$ (Fig.~\ref{fig:bss_I}e), the doping dependence of the kinematic correlators $K_{11}$, $K_{22}$, $K_{02}$ changes drastically (Fig.~\ref{fig:KK_I}a-c). For $x<x_{c3}$, the absolute value of the largest kinematic correlator $K_{11}^{vv}$ for the valence band increases rapidly, whereas for $x>x_{c3}$, its increase becomes much slower (Fig.~\ref{fig:KK_I}a, red line). The largest kinematic correlator $K_{11}^{cc}$ for the conductivity band decreases as $x$ increases up to 0.08, then changes sign and starts to increase rapidly up to $x=0.1$, after which it gradually decreases with further increasing $x$ (Fig.~\ref{fig:KK_I}b). The concentration dependences of the correlators within valence band $K^{vv}_{\bf{R}}$ (Fig.~\ref{fig:KK_I}a), within the conductivity band $K^{cc}_{\bf{R}}$ (Fig.~\ref{fig:KK_I}b), and between these bands $K^{cv}_{\bf{R}}$ (Fig.~\ref{fig:KK_I}c) have different form. The drastic change in $K_{11}\left( x \right)$ and $K_{22}\left( x \right)$ at $x=0.1$ (Fig.~\ref{fig:KK_I}a-c) is apparently related to the fact that quasiparticle hopping along diagonal directions plays a crucial role in determining the dispersion of the valence band, where a sharp reconstruction of the low-energy electronic excitation spectrum occurs at this doping. It is worth noting that the correlators $K^{vv}_{11}$ and $K^{vv}_{22}$ ($K^{vv}_{01}$) retain a constant negative (positive) sign (Fig.~\ref{fig:KK_I}a), whereas $K^{cv}_{11}$ and $K^{cv}_{22}$ ($K^{cv}_{01}$) exhibit the opposite behavior, namely a positive (negative) sign (Fig.~\ref{fig:KK_I}c). Over a wide doping range, the conductivity band correlators $K^{cc}_{11}$ and $K^{cc}_{22}$ remain negative although $K^{cc}_{11}$ changes sign at $x_{c2}$, while $K^{cc}_{01}$ is always positive (Fig.~\ref{fig:KK_I}b). The remaining correlators exhibit more complex behavior with increasing $x$, including several sign changes.

For quasiparticles within the valence band, the kinematic correlators corresponding to different neighbors demonstrate a non-monotonic dependence on $x$ (Fig.~\ref{fig:KK_I}a). At $x=0.4$, the diagonal correlator $K^{vv}_{11}$, which has the largest absolute value, reaches a maximum and then gradually decreases with further doping (Fig.~\ref{fig:KK_I}a). The maximum absolute values of the correlators corresponding to different neighbors are reached at different hole concentrations. Specifically, the maximum of $K^{vv}_{22}$ occurs at $x=0.46$, whereas the maxima of $K^{vv}_{01}$ and $K^{vv}_{02}$ are observed at $x=0.73$ and $x=0.77$, respectively (Fig.~\ref{fig:KK_I}a). The kinematic correlators $K^{cc}_{\bf{R}}$ and $K^{cv}_{\bf{R}}$ ($K^{vc}_{\bf{R}}$) have smaller absolute values than $K^{vv}_{\bf{R}}$ over the greater part of the doping range ($x > 0.1$) (Fig.~\ref{fig:KK_I}a-c). The concentration dependences of $K^{cc}_{\bf{R}}$ and $K^{cv}_{\bf{R}}$ have an overall tendency to decrease toward zero with increasing $x$ although individual correlators for specific neighbors exhibit a non-monotonic behavior (Fig.~\ref{fig:KK_I}a-c). 
In region (I), the spin correlation function ${C_{11}}$ between the spin moments in clusters separated by the vectors $\left( { \pm 1, \pm 1} \right)$ has the largest magnitude (Fig.~\ref{fig:KK_I}d). It can be seen that the spin correlation functions ${C_{01}}$, ${C_{02}}$, ${C_{21}}$ and ${C_{22}}$, ${C_{03}}$ are smaller than the maximum ${C_{11}}$ value by one and two orders of magnitude, respectively(Fig.~\ref{fig:KK_I}d, inset). The spin correlator $C_{11}$ decrease monotonically with increasing $x$ (Fig.~\ref{fig:KK_I}d, red line). It is the reduction in $C_{11}$ with increasing doping that is responsible for the decrease in the depth of the cavities around the $X$ points. At $x=0.1$, a sharp change in the concentration dependence is also observed for the spin correlator $C_{11}$. $C_{11}$ decreases rapidly as $x$ increases up to 0.1, whereas for $x > 0.1$, it decreases slowly.

The energies of the maxima $K_i$ and $H_j$, the saddle points $N_i$, and the bottoms of the cavities at the $X$ points gradually converge with doping (Fig.~\ref{fig:bss_I}f), and at approximately $x=0.28$, a flat band forms at the top of the valence band in the vicinity of the $X$ point (Fig.~\ref{fig:bss_I}g). This flat band does not affect the properties of low-energy excitations since the chemical potential is located much deeper within the valence band. At even larger $x$ values, the top of the valence band develops maxima around the $X$ points (Fig.~\ref{fig:bss_I}g,h), resembling the shape of the top of the valence band obtained for Coulomb parameter set (B), for which spin correlations are weak (Fig.~\ref{fig:w8less_bs}a). The spin correlations have a much weaker effect on the part of the ${d_{{x^2} - {y^2}}} - \beta  - LHB$ band located below the bottoms of the cavities at the $X$ points. The energies of states at some $k$-points in the lower part of the ${d_{{x^2} - {y^2}}} - \beta  - LHB$ band can change significantly when spin correlations are taken into account. However, the topology remains unchanged, as can be seen by comparing the band structures obtained for weak (set ($B$)) and strong (set ($A$)) spin correlations (black and red lines in Fig.~\ref{fig:w8less_bs}a). In other words, no new extrema appear in the lower part of the valence-band dispersion surface, and the evolution of the 2D FS involves no additional transformations or changes in the number of contours upon doping at $x > 0.1$, as we transition from the regime of strong spin correlations to that of weak spin correlations.
 
For $x > {x_{c3}}$, the remaining four large hole-like contours gradually expand with increasing doping and eventually come into contact, leading to the fourth Lifshitz transition at ${x_{c4}}=0.57$ (Fig.~\ref{fig:FS_I}f). The states in the saddle points ${S_1} - {S_4}$ along the directions $\left( {\pi ,0} \right) - \left( {0,\pi } \right)$, $\left( {0,\pi } \right) - \left( {\pi ,2\pi } \right)$, $\left( {\pi ,2\pi } \right) - \left( {2\pi ,\pi } \right)$, and $\left( {2\pi ,\pi } \right) - \left( {\pi ,0} \right)$ (green dots in Fig.~\ref{fig:w8less_bs}b), through which the chemical potential passes at ${x_{c4}}$ (Fig.~\ref{fig:bss_I}h), give rise to a second peak in the density of states (Fig.~\ref{fig:bss_I}a-j). This peak is more pronounced than the peak at which $\mu$ lies at $x_{c2}$ (Fig.~\ref{fig:bss_I}c). The origin and shape of the two peaks in the density of states are the same as those of the peaks obtained for the HTSC cuprate La$_{2-x}$Sr$_x$CuO$_4$ in~\cite{Makarov19}.
 
As already mentioned in the Introduction, both the CuO$_2$ planes of high-$T_c$ cuprates and the CuO monolayers contain Cu-O-Cu structural units. In terms of the electronic structure, these units in the undoped parent cuprates can be approximately described in terms of localized spin-1/2 moments associated with the Cu ${d_{{x^2} - {y^2}}}$ orbitals, while the O $2p$ orbitals are nominally fully occupied. Virtual hopping processes between Cu and O sites, described by the three-band $p$-$d$ model~\cite{Emery1987}, give rise to an antiferromagnetic superexchange interaction $J$ between copper spin moments. In the low-energy limit, the model can be mapped onto an effective single-band $t$-$J$ Hamiltonian~\cite{Chao1977,Zhang1988}. In many theoretical approaches to cuprate superconductors~\cite{Anderson1987,Spalek1988,Scalapino1995,Plakida2003,Mahony2022}, the kinetic exchange interaction is considered as a key ingredient of the pairing mechanism, favoring the nearest-neighbor spin-singlet pairing with a $d$-wave symmetry of the superconducting order parameter. The doping dependence of the superconducting critical temperature $T_c$ in cuprates is also influenced by the evolution of the electronic density of states, particularly by van Hove singularities that may approach or cross the Fermi level upon doping. The presence of Cu–O–Cu structural units in the CuO monolayer suggests that superexchange interaction may also arise in this system. If the electronic configurations of Cu and O atoms are similar to those in the parent cuprates, these interactions may have an antiferromagnetic character. Furthermore, van Hove singularities can enhance the electronic density of states near the Fermi level, potentially favoring superconducting pairing.

As a result of the Lifshitz transition at ${x_{c4}} = 0.57$ (Fig.~\ref{fig:FS_I}f), the four large hole pockets disappear and five electron pockets emerge: one electron pocket around $M = \left( {\pi ,\pi } \right)$ and four electron pockets centered around the points $\Gamma  = \left( {0,0} \right)$, $\left( {2\pi ,0} \right)$, $\left( {0,2\pi } \right)$, and $\left( {2\pi ,2\pi } \right)$ (Fig.~\ref{fig:FS_I}g). With increasing doping, the electron pocket around $M$ acquires a square-like shape and decreases in size. The other four electron pockets also shrink and eventually disappear at $x_{c5}=0.9$, giving rise to the fifth Lifshitz transition (Figs.~\ref{fig:FS_I}h and~\ref{fig:bss_I}j). As $x$ increases, the width of the conductivity band and the spectral density of the states within it decrease (Fig.~\ref{fig:bss_I}a-j). Additional band structures and DOS at intermediate doping concentrations are presented in Figs.~\ref{fig:S5} and~\ref{fig:S6} in the Supplementary Material. The evolution of the dispersion surface, which contains the Fermi contours, as a function of the doping level is shown in Fig.~\ref{fig:S7} in the Supplementary Material.

The main difference between the band structures obtained for Coulomb parameter sets ($A$) and ($B$) lies in the dispersion of the top of the valence band ${d_{{x^2} - {y^2}}} - \beta  - LHB$ (Fig.~\ref{fig:w8less_bs}a). It has a crucial effect on the low-energy excitation spectrum under doping. For parameter set ($B$), the top of the valence band is formed by the maximum at the $X$ points, similar to that observed for the set ($A$) at $x>0.28$. The valence band topology remain qualitatively unchanged with doping for the Coulomb parameters ($B$). For $x<0.1$, the FS consists of hole-like contours around the $X$ and $Y$ points that grow with increasing doping, whereas for $x>0.1$, the sequence of Fermi-surface transformations is similar to that observed for $U'_d=7$ and $U'_p=4.5$ eV. The only possible differences concern the critical doping levels $x_{c4}$ and $x_{c5}$ at which the corresponding Lifshitz transition occur. The three Lifshitz transitions occurring at ${x_{c1}}$, ${x_{c2}}$, $x_{c3}$ do not appear for the set ($B$). For intermediate values of $U'_d$ and $U'_p$ between points (A) and (B), the electronic structures differ in that the doping interval over which the first three Lifshitz transitions occur becomes narrower as the parameters are varied from (A) to (B).
\section{Evolution of the electronic structure in the region (II) ${U'_d} \gtrsim 1.4{U'_p} + 2 $ eV}\label{sec:RegionII}

\begin{figure}
\includegraphics[width=0.9\linewidth]{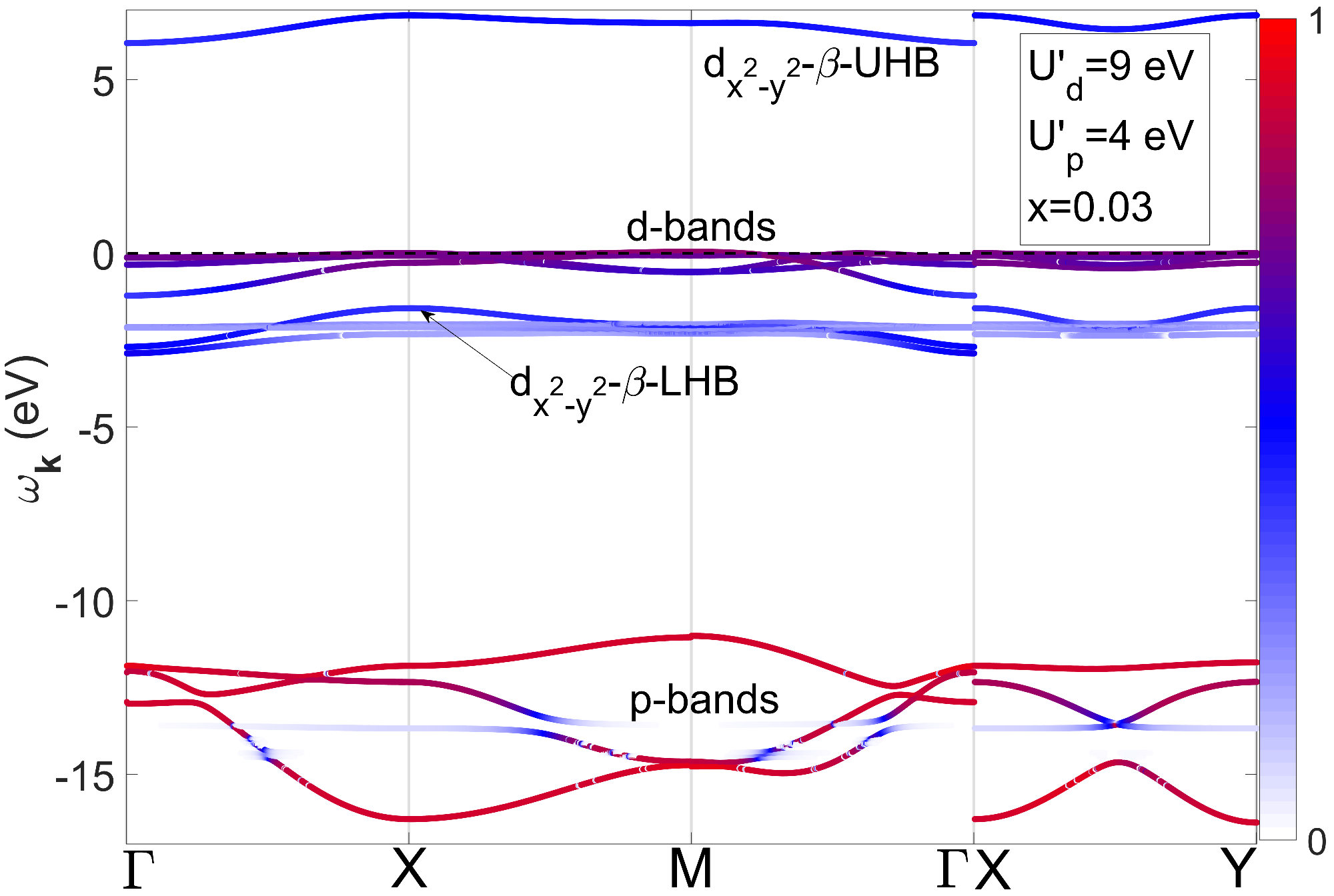}
\caption{\label{fig:bss_II} (Color online) The band structure of quasiparticle excitations in a CuO monolayer for the Coulomb parameters ${U'_d} = 9$ eV and ${U'_p} = 4$ eV (point ($C$) in Fig.~\ref{fig:t11map}).}
\end{figure}

\begin{figure*}
\includegraphics[width=0.49\linewidth]{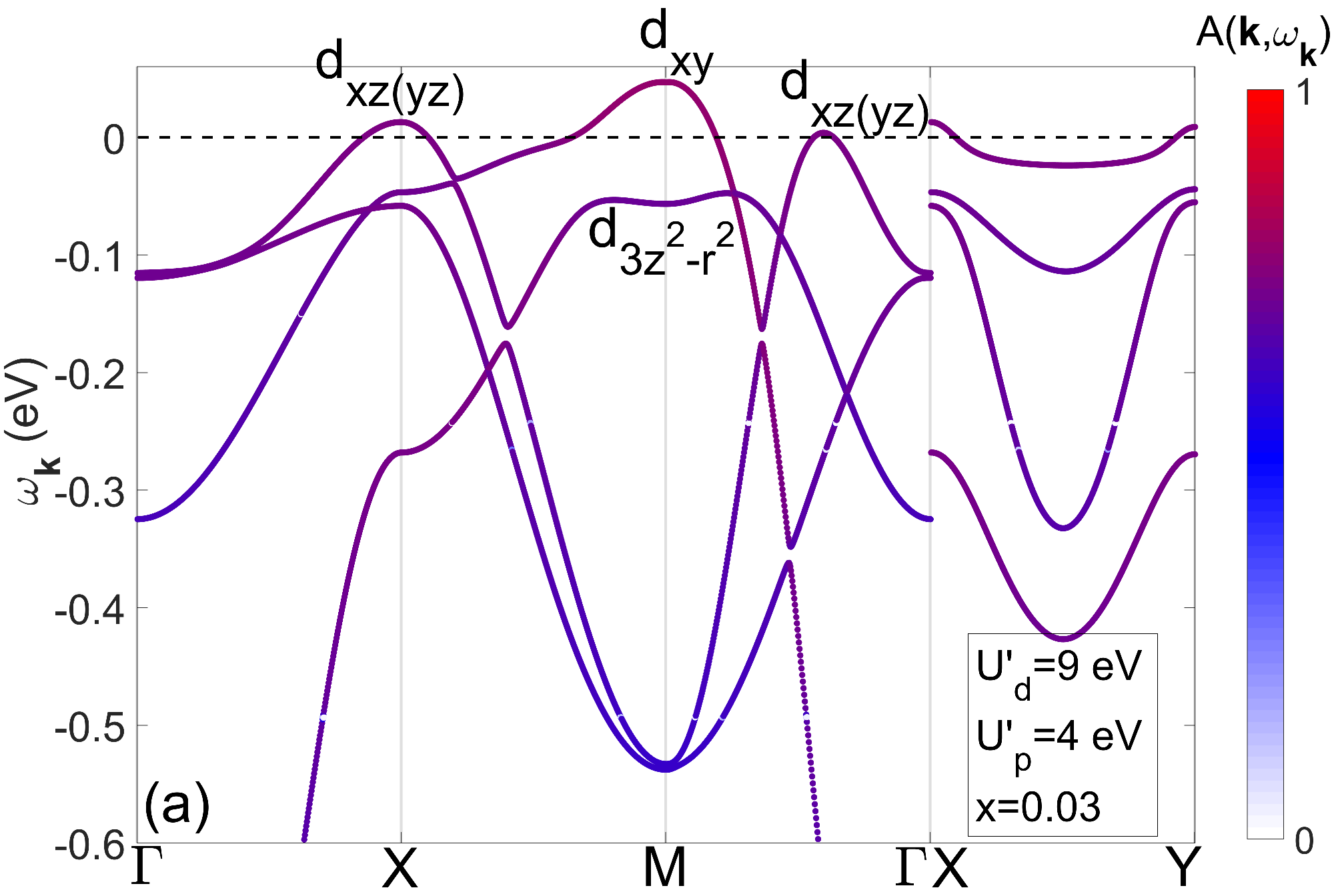}
\includegraphics[width=0.49\linewidth]{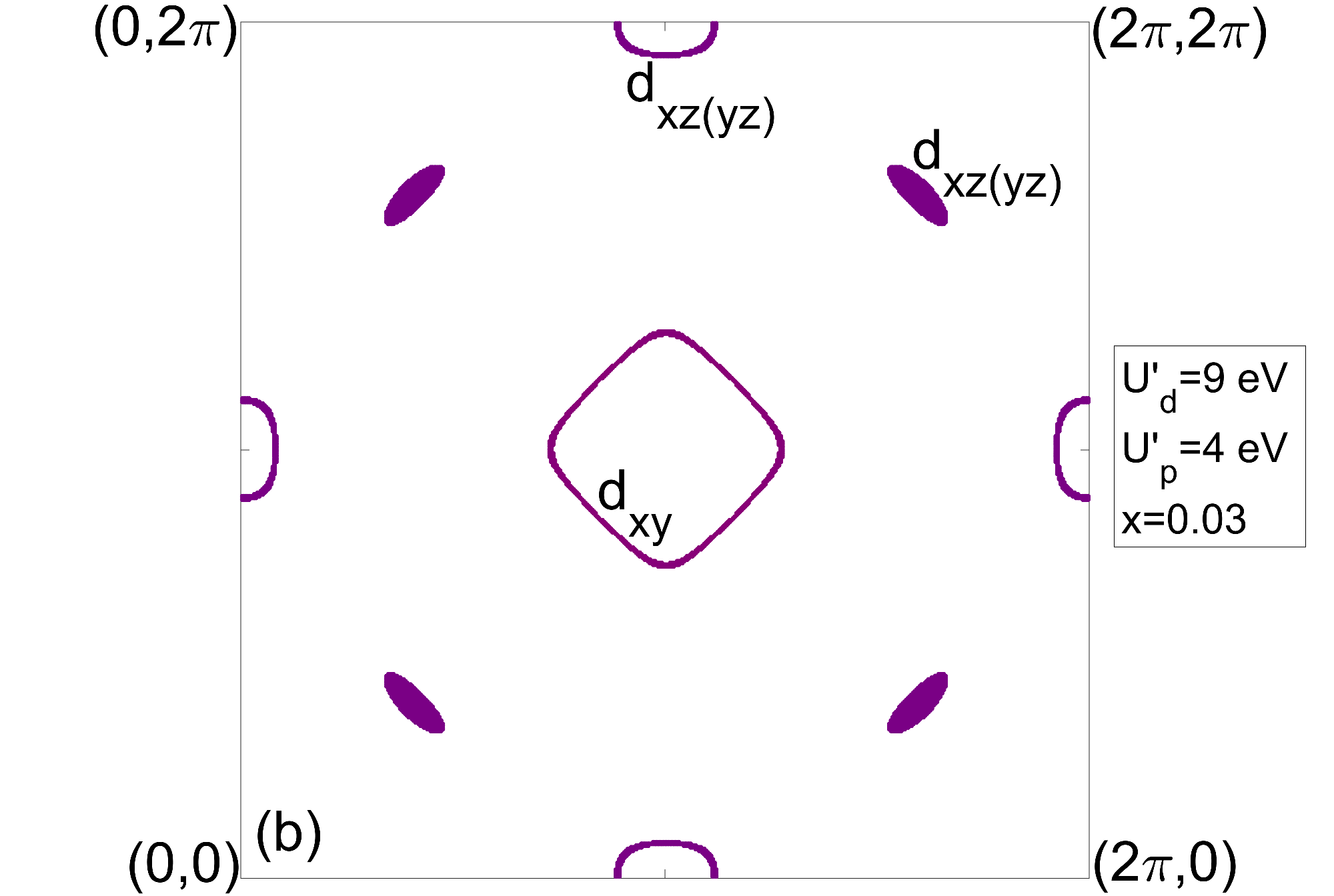}
\includegraphics[width=0.49\linewidth]{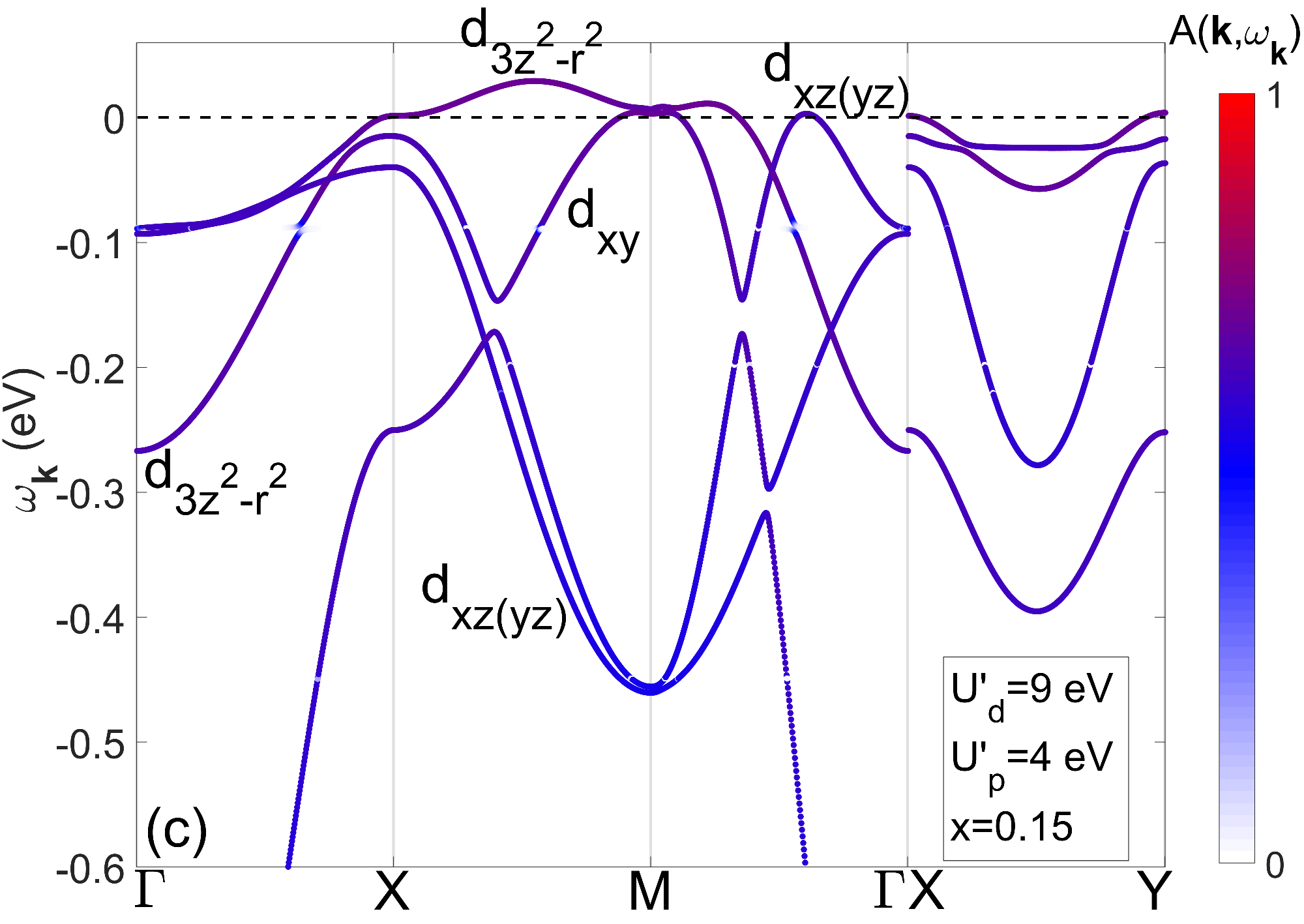}
\includegraphics[width=0.49\linewidth]{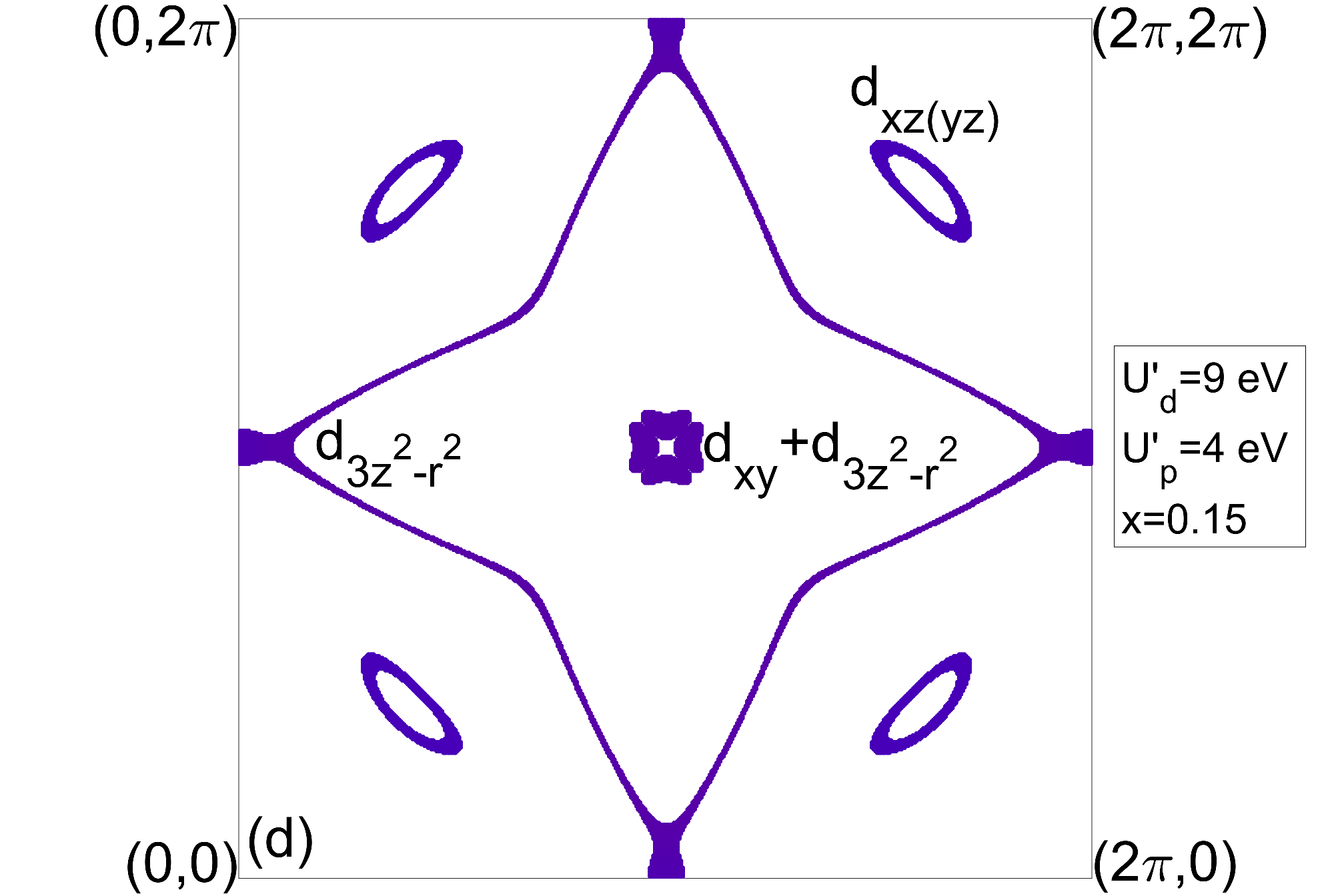}
\includegraphics[width=0.49\linewidth]{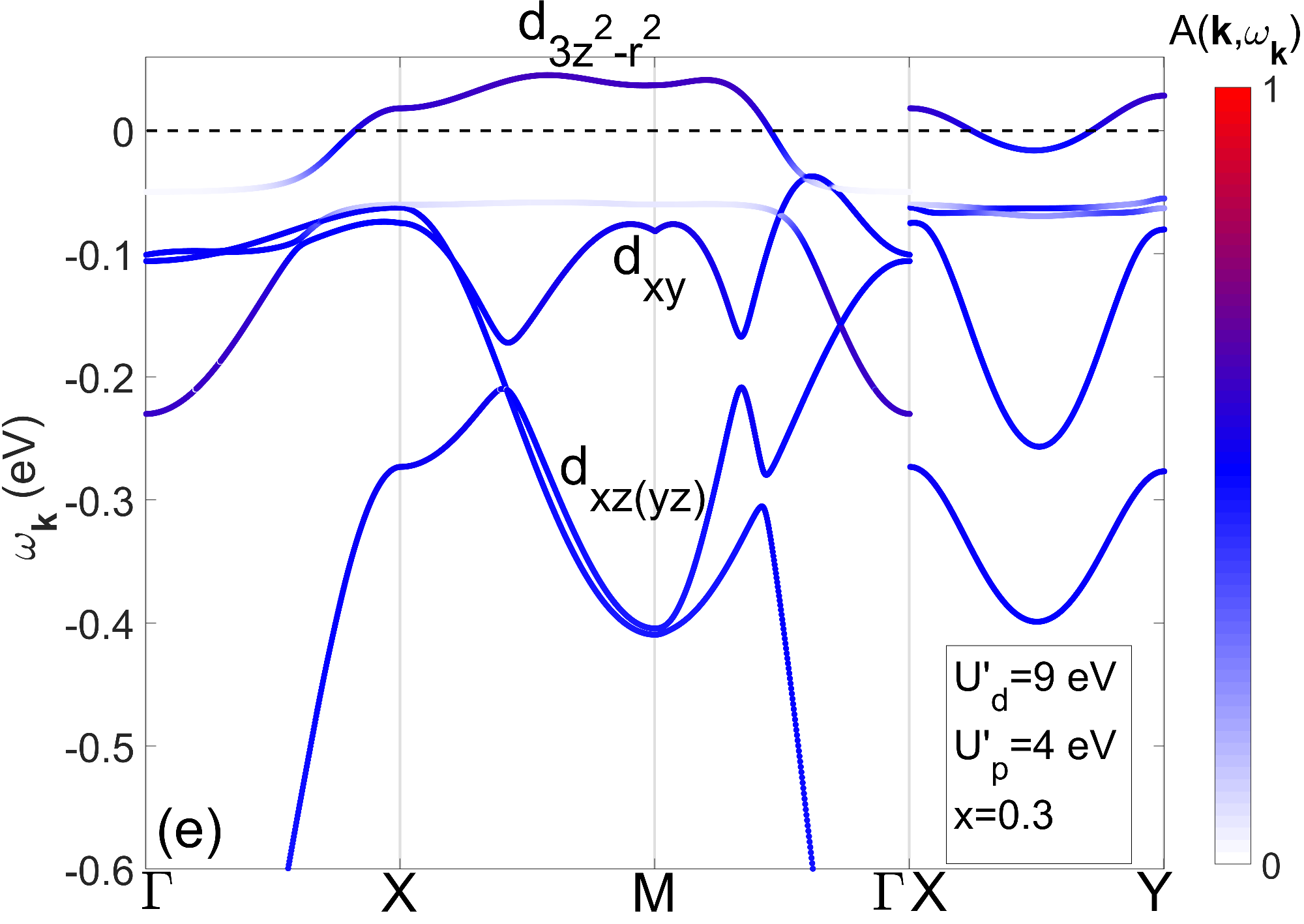}
\includegraphics[width=0.49\linewidth]{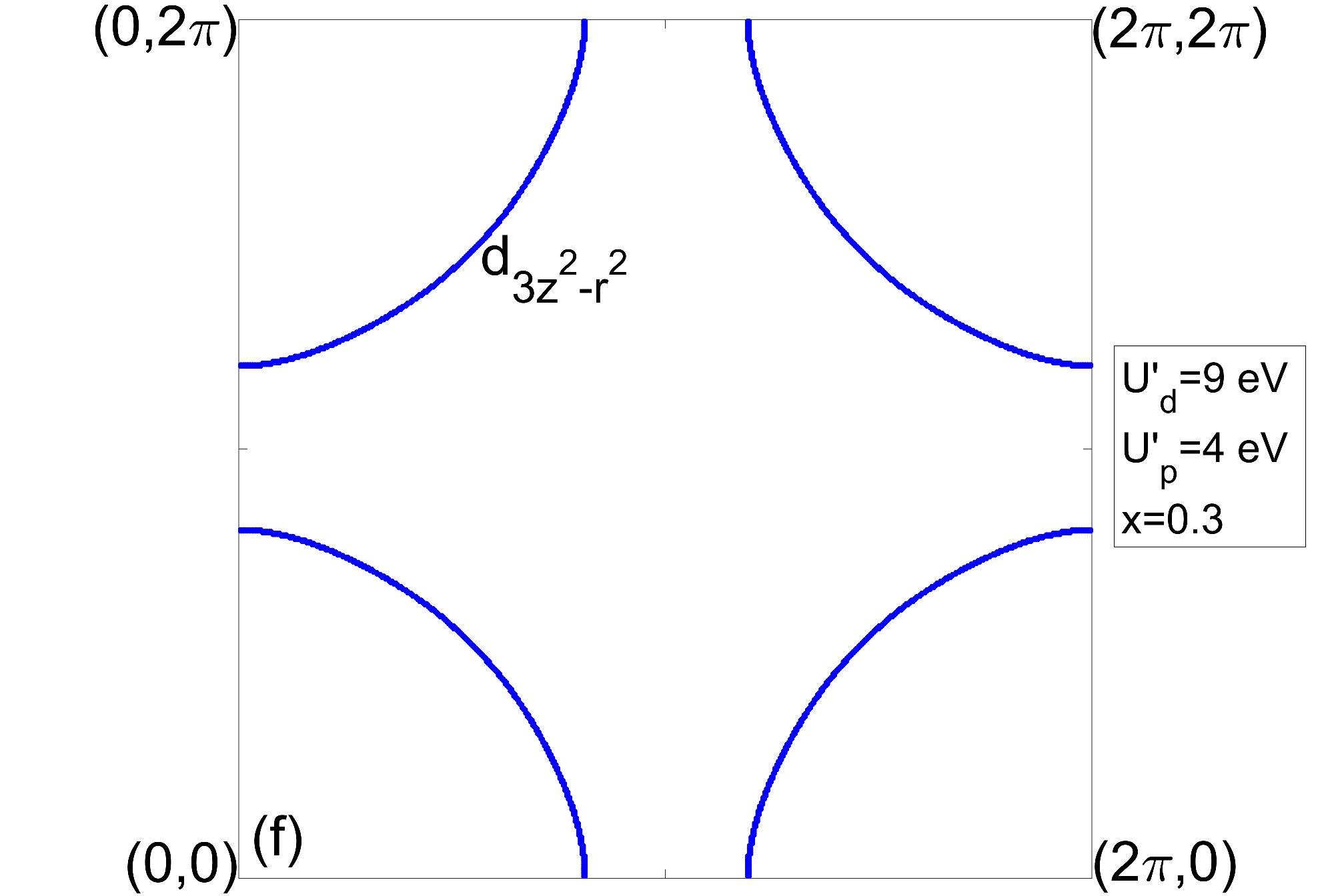}
\caption{\label{fig:bss_FS_II_x} (Color online) (a),(c),(e) The band structures near the Fermi level and (b),(d),(f) 2D Fermi surfaces of quasiparticle excitations in a CuO monolayer for the Coulomb parameters ${U'_d} = 9$ and ${U'_p} = 4$ eV (point ($C$) in Fig.~\ref{fig:t11map}).}
\end{figure*}
The electronic structure changes much more significantly when $U'_d$ is increased to $9$ eV at $U'_p = 4$ eV; this parameter set belongs to region (II), in particular, the point ($C$) in Fig.~\ref{fig:t11map}. In region (II), where $U'_d>1.4U'_p+2$ eV, the Fermi level intersects the $d$-bands derived from the $d_{xy}$, $d_{3z^2-r^2}$, $d_{xz}$, and $d_{yz}$ orbitals (Fig.~\ref{fig:bss_II}, Fig.~\ref{fig:bss_FS_II_x}a,c,e). The $p$-bands are shifted deep into the valence band (Fig.~\ref{fig:bss_II}). Due to the large value of $U_d$, the $d_{x^2-y^2}-LHB$ band associated with the half-filled $d_{x^2-y^2}$ orbital is strongly separated from the $d_{x^2-y^2}-UHB$ band and is in the lower-energy parts of the $d$-bands group (Fig.~\ref{fig:bss_II}). In region (II), the band gap is $4$–$6$ eV.

The dispersion of the $d$-bands is determined by $dd$-hopping processes. At a low doping level $x=0.03$, the highest-energy states in the valence band are located at and near the $M=\left( {\pi ,\pi } \right)$ point and belong to a band with a predominant $d_{xy}$ orbital character (Fig.~\ref{fig:bss_FS_II_x}a). This $d_{xy}$ band also exhibits a shoulder at the $X$ points, and its dispersion resembles that of the valence band of the CuO$_2$ plane calculated within the tight-binding model. This band gives rise to a hole pocket centered at the $M$ point on the 2D FS (Fig.~\ref{fig:bss_FS_II_x}b). The $d_{xz}$ and $d_{yz}$ bands have global maxima at the $X$ points and local maxima near the $\Lambda=\left( {{\pi  \mathord{\left/
 {\vphantom {\pi  2}} \right.
 \kern-\nulldelimiterspace} 2}{{,\pi } \mathord{\left/
 {\vphantom {{,\pi } 2}} \right.
 \kern-\nulldelimiterspace} 2}} \right)$, $\left( {{{3\pi } \mathord{\left/
 {\vphantom {{3\pi } 2}} \right.
 \kern-\nulldelimiterspace} 2}{{,\pi } \mathord{\left/
 {\vphantom {{,\pi } 2}} \right.
 \kern-\nulldelimiterspace} 2}} \right)$, $\left( {{\pi  \mathord{\left/
 {\vphantom {\pi  2}} \right.
 \kern-\nulldelimiterspace} 2}{{,3\pi } \mathord{\left/
 {\vphantom {{,3\pi } 2}} \right.
 \kern-\nulldelimiterspace} 2}} \right)$, $\left( {{{3\pi } \mathord{\left/
 {\vphantom {{3\pi } 2}} \right.
 \kern-\nulldelimiterspace} 2}{{,3\pi } \mathord{\left/
 {\vphantom {{,3\pi } 2}} \right.
 \kern-\nulldelimiterspace} 2}} \right)$ points (Fig.~\ref{fig:bss_FS_II_x}a). The $d_{xz}$ and $d_{yz}$ bands appear at the FS in the form of four small hole pockets near the $\Lambda$ points and four pockets around the $X$ points (Fig.~\ref{fig:bss_FS_II_x}b). At $x=0.03$, the $d_{3z^2-r^2}$ orbital band lies below the Fermi level. 

With increasing doping, the energy of band formed by the $d_{3z^2-r^2}$ orbital along the $\left( {\pi ,0} \right) - \left( {\pi ,2\pi } \right)$ and $\left( {0,\pi } \right) - \left( {\pi ,2\pi } \right)$ directions increase, causing these states to move above the Fermi level. The dispersion of the $d_{3z^2-r^2}$-band transforms into a configuration with global maxima at the $k$-points of the directions $\left( {\pi ,0} \right) - \left( {\pi ,2\pi } \right)$ and $\left( {0,\pi } \right) - \left( {\pi ,2\pi } \right)$ (Fig.~\ref{fig:bss_FS_II_x}c). As a result, four large contours around the points $\Gamma$, $\left( {2\pi ,0} \right)$, $\left( {0,2\pi } \right)$, and $\left( {2\pi ,2\pi } \right)$, merging in the $X$ points at $x=0.15$, appear on the 2D FS (Fig.~\ref{fig:bss_FS_II_x}d). The band of hybridized $d_{3z^2-r^2}$ and $d_{xy}$ orbitals leads to the small hole pocket with a complex shape around the point $M$ (Fig.~\ref{fig:bss_FS_II_x}d). The larger part of the $d_{xy}$-band shifts below the Fermi level with doping (Fig.~\ref{fig:bss_FS_II_x}c). The energies of the states in the $d_{xz}$ and $d_{yz}$ bands near the $X$ points decrease (Fig.~\ref{fig:bss_FS_II_x}c), causing the corresponding pockets to disappear from the FS (Fig.~\ref{fig:bss_FS_II_x}d). The $d$-band dispersions undergo significantly changes with a further increase in doping. At $x=0.3$, only states belonging to the $d_{3z^2-r^2}$ band remain at the Fermi level, while the $d_{xy}$, $d_{xz}$, and $d_{yz}$ bands shift deeper into the valence band (Fig.~\ref{fig:bss_FS_II_x}e). The 2D FS consists of the contour around the points $\Gamma$, $\left( {2\pi ,0} \right)$, $\left( {0,2\pi } \right)$, and $\left( {2\pi ,2\pi } \right)$ (Fig.~\ref{fig:bss_FS_II_x}f).

Small variations in the parameters $U'_d$ and $U'_p$ within region (II) do not lead to noticeable changes in the electronic structure. A substantial change in the ratio ${{{{U'}_d}} \mathord{\left/
 {\vphantom {{{{U'}_d}} {{{U'}_p}}}} \right.
 \kern-\nulldelimiterspace} {{{U'}_p}}}$, however, may slightly shift some bands relative to others. The strength of p–d hybridization differs for different d orbitals, for example, $d_{xy}$ and $d_{xz}$, $d_{yz}$. Variations in ${{{{U'}_d}} \mathord{\left/
 {\vphantom {{{{U'}_d}} {{{U'}_p}}}} \right.
 \kern-\nulldelimiterspace} {{{U'}_p}}}$ change the magnitude of the hybridization effects. Although $p$–$d$ hybridization is very weak in region (II), even a small energy shift can noticeably affect the Fermi surface when the corresponding $d$ orbitals have similar energies. In the Supplementary Material, we show shows the dispersions of the bands forming the top of the valence band at two points of region (II): $U'_d=9$ eV, $U'_p=4$ eV and $U'_d=7$ eV, $U'_p=2$ eV (Fig.~\ref{fig:S3}). These points are located far apart in the $U'_d-U'_p$ parameter space, and the corresponding ratios ${{{{U'}_d}} \mathord{\left/
 {\vphantom {{{{U'}_d}} {{{U'}_p}}}} \right.
 \kern-\nulldelimiterspace} {{{U'}_p}}}$ differ substantially, being $2.25$ and $3.5$, respectively. Nevertheless, the band structures are very similar. Characteristic features of the bands derived from each of the $d_{xy}$, $d_{3z^2-r^2}$, $d_{xz}$, and $d_{yz}$ orbitals are located in the same regions of wave vectors and energies, and their dispersions remain almost unchanged. Some shifts of the bands relative to one another and to the Fermi level can be observed, but the overall band structures are very similar. Therefore, we assume that studying a single set of Coulomb parameter values within region (II) provides a reliable representation of the electronic structure and its doping dependence. It is worth noting that the band structures obtained for regions (I) and (II) differ from those calculated within the DFT+U approach in Refs.~\cite{Kano2017,Yin2017} which report the synthesis of CuO monolayers. Furthermore, the band structures reported in Refs.~\cite{Kano2017} and~\cite{Yin2017} also differ from each other. It is not surprising since both DFT and DFT+U fails to describe similar strongly correlated system of high-Tc cuprates due to the complicated nature of correlations, which requires complicated approaches like DFT+DMFT (dynamical mean-field theory) or even DFT+DCA (dynamical cluster approach).

\section{Conclusion}\label{sec:conclusion}

In this work, we have studied the evolution of the band structure, 2D Fermi surface, and density of states of a hole-doped CuO monolayer. The ${U'_d}$–${U'_p}$ parameter space can be divided into two regions with different characteristic electronic properties. In the region (I), $2{U'_p}-2$~eV~$\lesssim {U'_d} \lesssim 1.4{U'_p} + 2$ eV,  low-energy excitations are formed by the single band of the Cu $d_{x^2-y^2}$, O $p_x$ and $p_y$ orbitals within the valence band, as in p-type cuprates. Since the largest $pd$ hopping integral in the CuO monolayer occurs along the $\left[ {110} \right]$ direction, characteristic features of the band dispersion appear in different regions of the Brillouin zone than those in cuprates. The dispersion of the upper part of the valence band depends on the Coulomb parameters within region (I), particularly on the ratio $U'_d/U'_p$. Lower values of $U'_d/U'_p$ (e.g., parameter set ($A$), with $U'_d=7$ and $U'_p=4.5$ eV) lead to strong spin correlations that significantly reconstruct the top of the valence band. In contrast, for higher values of $U'_d/U'_p$ (e.g., parameter set ($B$) with $U'_d=7$ and $U'_p=4$ eV), spin correlations are suppressed and the valence-band maximum is located at the $X$ points. Spin correlations lower the energies of quasiparticle excitations at the $X$ points, analogous to the effect observed at the $M$ point in cuprates. The shape of the cavities at the $X$ points and the surrounding ridges, as well as their evolution with hole doping, governs the evolution of the 2D Fermi surface for $x<0.1$. Two types of small hole pockets merge at $x_{c2}=0.07$ evolving into hole- and electron-like contours around the $X$ points, and the electron pocket disappears at at $x_{c3}=0.095$. As the doping level increases further, spin correlations weaken, and the associated dispersion of the top of the valence band with cavities and ridges gradually vanishes. For $x>0.3$, the band structure remains qualitatively similar throughout region (I). Upon further doping, the large hole-like contours around the $X$ points become connected at $x_{c4}=0.57$, leading to the formation of the small electron pockets around the points $\Gamma$, $\left( {2\pi ,0} \right)$, $\left( {0,2\pi } \right)$, and $\left( {2\pi ,2\pi } \right)$ and the hole pocket around the $M$ point. At doping levels of $x_{c2}=0.07$ and $x_{c4}=0.57$, the chemical potential coincides with van Hove singularities in the density of states. In cuprates, antiferromagnetic superexchange interactions and van Hove singularities near the Fermi level are commonly discussed as factors that may favor high-$T_c$ superconductivity. Both features are found in the CuO monolayer. However, their presence does not necessarily imply the emergence of superconductivity, and further investigations, including explicit calculations of the superconducting instability, are required to assess the possibility of superconductivity in this system.

In the parameter region (II), ${U'_d} \gtrsim 1.4{U'_p} + 2$ eV, the top of the valence band is formed by the $d_{xy}$, $d_{3z^2-r^2}$, $d_{xz}$, and $d_{yz}$ orbitals. Its dispersion changes substantially upon doping: the contribution of the $d_{3z^2-r^2}$ orbital at the Fermi level increases, while the contributions of the other $d$-orbitals decrease. The two-dimensional Fermi surface evolves from several small electron and hole pockets with different orbital character into a large hole-like contour around the $\Gamma$ point.

\section*{CRediT authorship contribution statement}
\textbf{Makarov I.A.}: Conceptualization, Data curation, Formal analysis, Investigation, Methodology, Resources, Software, Visualization, Writing – original draft, Writing – review and editing. \textbf{Korshunov M.M.}: Formal analysis, Funding acquisition, Project administration, Validation, Writing – review and editing. \textbf{Ovchinnikov S.G.}: Formal analysis, Methodology, Supervision, Validation, Writing – review and editing.

\section*{Declaration of competing interest}
The authors declare that they have no known competing financial interests or personal relationships that could have appeared to influence the work reported in this paper.

\section*{Data availability}
The data that support the findings of this article are openly available~\cite{MakarovCuOx}.

\section*{Acknowledgments}
%\begin{acknowledgments}
The study was supported by the grant of the Russian Science Foundation № 25-22-20043, https://rscf.ru/project/25-22-20043/, the grant of the Krasnoyarsk Regional Fund of Science.
%\end{acknowledgments}

\appendix
\section{Spin correlation functions within the multiband Hubbard model}\label{app:spincor}
The spin correlation functions $\left\langle {X_{\bf{g}}^{\sigma \bar \sigma }X_{\bf{f}}^{\bar \sigma \sigma }} \right\rangle $ are calculated using the equations of motion for the Green's function $\left\langle {\left\langle {{X_{\bf{f}}^{\bar \sigma \sigma }}}
 \mathrel{\left | {\vphantom {{X_{\bf{f}}^{\bar \sigma \sigma }} {X_{\bf{g}}^{\sigma \bar \sigma }}}}
 \right. \kern-\nulldelimiterspace}
 {{X_{\bf{g}}^{\sigma \bar \sigma }}} \right\rangle } \right\rangle $ within the framework of the multiband eight-band Hubbard model (\ref{eq:Hamiltonian}). The first equation of motion for the Green's function $\left\langle {\left\langle {{X_{\bf{j}}^{\bar \sigma \sigma }}}
 \mathrel{\left | {\vphantom {{X_{\bf{j}}^{\bar \sigma \sigma }} {X_{{\bf{j'}}}^{\sigma \bar \sigma }}}}
 \right. \kern-\nulldelimiterspace}
 {{X_{{\bf{j'}}}^{\sigma \bar \sigma }}} \right\rangle } \right\rangle $ has the following form:
\widetext
\begin{eqnarray}
&&\omega \left\langle {\left\langle {{X_{\bf{j}}^{\bar \sigma \sigma }}}
 \mathrel{\left | {\vphantom {{X_{\bf{j}}^{\bar \sigma \sigma }} {X_{{\bf{j'}}}^{\sigma \bar \sigma }}}}
 \right. \kern-\nulldelimiterspace}
 {{X_{{\bf{j'}}}^{\sigma \bar \sigma }}} \right\rangle } \right\rangle  = \sum\limits_{\bf{R}} {{t_{{\bf{jj}} + {\bf{R}}}}\left( {\sigma 0,0\sigma } \right)\left\langle {\left\langle {{X_{\bf{j}}^{\bar \sigma 0}X_{{\bf{j}} + {\bf{R}}}^{0\sigma }}}
 \mathrel{\left | {\vphantom {{X_{\bf{j}}^{\bar \sigma 0}X_{{\bf{j}} + {\bf{R}}}^{0\sigma }} {X_{{\bf{j'}}}^{\sigma \bar \sigma }}}}
 \right. \kern-\nulldelimiterspace}
 {{X_{{\bf{j'}}}^{\sigma \bar \sigma }}} \right\rangle } \right\rangle }  - \sum\limits_{\bf{R}} {{t_{{\bf{j}} - {\bf{Rj}}}}\left( {\bar \sigma 0,0\bar \sigma } \right)\left\langle {\left\langle {{X_{{\bf{j}} - {\bf{R}}}^{\bar \sigma 0}X_{\bf{j}}^{0\sigma }}}
 \mathrel{\left | {\vphantom {{X_{{\bf{j}} - {\bf{R}}}^{\bar \sigma 0}X_{\bf{j}}^{0\sigma }} {X_{{\bf{j'}}}^{\sigma \bar \sigma }}}}
 \right. \kern-\nulldelimiterspace}
 {{X_{{\bf{j'}}}^{\sigma \bar \sigma }}} \right\rangle } \right\rangle }  + \\\nonumber
&& + \sum\limits_{{\bf{R}}L} {{t_{{\bf{jj}} + {\bf{R}}}}\left( {\sigma 0,\bar \sigma L} \right)\left\langle {\left\langle {{X_{\bf{j}}^{\bar \sigma 0}X_{{\bf{j}} + {\bf{R}}}^{\bar \sigma L}}}
 \mathrel{\left | {\vphantom {{X_{\bf{j}}^{\bar \sigma 0}X_{{\bf{j}} + {\bf{R}}}^{\bar \sigma L}} {X_{{\bf{j'}}}^{\sigma \bar \sigma }}}}
 \right. \kern-\nulldelimiterspace}
 {{X_{{\bf{j'}}}^{\sigma \bar \sigma }}} \right\rangle } \right\rangle }  + \sum\limits_{{\bf{R}}L} {{t_{{\bf{j}} - {\bf{Rj}}}}\left( {\bar \sigma 0,\sigma L} \right)\left\langle {\left\langle {{X_{{\bf{j}} - {\bf{R}}}^{\bar \sigma 0}X_{\bf{j}}^{\bar \sigma L}}}
 \mathrel{\left | {\vphantom {{X_{{\bf{j}} - {\bf{R}}}^{\bar \sigma 0}X_{\bf{j}}^{\bar \sigma L}} {X_{{\bf{j'}}}^{\sigma \bar \sigma }}}}
 \right. \kern-\nulldelimiterspace}
 {{X_{{\bf{j'}}}^{\sigma \bar \sigma }}} \right\rangle } \right\rangle }  - \\\nonumber
&& - \sum\limits_{{\bf{R}}L} {{t_{{\bf{jj}} + {\bf{R}}}}\left( {L\bar \sigma ,0\sigma } \right)\left\langle {\left\langle {{X_{\bf{j}}^{L\sigma }X_{{\bf{j}} + {\bf{R}}}^{0\sigma }}}
 \mathrel{\left | {\vphantom {{X_{\bf{j}}^{L\sigma }X_{{\bf{j}} + {\bf{R}}}^{0\sigma }} {X_{{\bf{j'}}}^{\sigma \bar \sigma }}}}
 \right. \kern-\nulldelimiterspace}
 {{X_{{\bf{j'}}}^{\sigma \bar \sigma }}} \right\rangle } \right\rangle }  - \sum\limits_{{\bf{R}}L} {{t_{{\bf{j}} - {\bf{Rj}}}}\left( {L\sigma ,0\bar \sigma } \right)\left\langle {\left\langle {{X_{{\bf{j}} - {\bf{R}}}^{L\sigma }X_{\bf{j}}^{0\sigma }}}
 \mathrel{\left | {\vphantom {{X_{{\bf{j}} - {\bf{R}}}^{L\sigma }X_{\bf{j}}^{0\sigma }} {X_{{\bf{j'}}}^{\sigma \bar \sigma }}}}
 \right. \kern-\nulldelimiterspace}
 {{X_{{\bf{j'}}}^{\sigma \bar \sigma }}} \right\rangle } \right\rangle }  - \\\nonumber
&& - \sum\limits_{{\bf{R}}LL'} {{t_{{\bf{jj}} + {\bf{R}}}}\left( {L\bar \sigma ,\bar \sigma L'} \right)\left\langle {\left\langle {{X_{\bf{j}}^{L\sigma }X_{{\bf{j}} + {\bf{R}}}^{\bar \sigma L'}}}
 \mathrel{\left | {\vphantom {{X_{\bf{j}}^{L\sigma }X_{{\bf{j}} + {\bf{R}}}^{\bar \sigma L'}} {X_{{\bf{j'}}}^{\sigma \bar \sigma }}}}
 \right. \kern-\nulldelimiterspace}
 {{X_{{\bf{j'}}}^{\sigma \bar \sigma }}} \right\rangle } \right\rangle }  + \sum\limits_{{\bf{R}}LL'} {{t_{{\bf{j}} - {\bf{Rj}}}}\left( {L\sigma ,\sigma L'} \right)\left\langle {\left\langle {{X_{{\bf{j}} - {\bf{R}}}^{L\sigma }X_{\bf{j}}^{\bar \sigma L'}}}
 \mathrel{\left | {\vphantom {{X_{{\bf{j}} - {\bf{R}}}^{L\sigma }X_{\bf{j}}^{\bar \sigma L'}} {X_{{\bf{j'}}}^{\sigma \bar \sigma }}}}
 \right. \kern-\nulldelimiterspace}
 {{X_{{\bf{j'}}}^{\sigma \bar \sigma }}} \right\rangle } \right\rangle } 
\label{eq:SC1}
\end{eqnarray}
For each of the higher-order Green's functions appearing in this equation, the corresponding equations of motion are also written. For example, the equation of motion for the Green's function $\left\langle {\left\langle {{X_{\bf{j}}^{\bar \sigma 0}X_{{\bf{j}} + {\bf{R}}}^{\bar \sigma L}}}
 \mathrel{\left | {\vphantom {{X_{\bf{j}}^{\bar \sigma 0}X_{{\bf{j}} + {\bf{R}}}^{\bar \sigma L}} {X_{{\bf{j'}}}^{\sigma \bar \sigma }}}}
 \right. \kern-\nulldelimiterspace}
 {{X_{{\bf{j'}}}^{\sigma \bar \sigma }}} \right\rangle } \right\rangle $ has the form:
\newpage
\begin{equation}
\label{eq:SC2}
\begin{split}
&\omega \left\langle {\left\langle {{X_{\bf{j}}^{\bar \sigma 0}X_{{\bf{j}} + {\bf{R}}}^{\bar \sigma L}}}
 \mathrel{\left | {\vphantom {{X_{\bf{j}}^{\bar \sigma 0}X_{{\bf{j}} + {\bf{R}}}^{\bar \sigma L}} {X_{{\bf{j'}}}^{\sigma \bar \sigma }}}}
 \right. \kern-\nulldelimiterspace}
 {{X_{{\bf{j'}}}^{\sigma \bar \sigma }}} \right\rangle } \right\rangle  =  - {\delta _{{\bf{jj'}}}}\left\langle {X_{\bf{j}}^{\sigma 0}X_{{\bf{j}} + {\bf{R}}}^{\bar \sigma L}} \right\rangle  + {\Theta _L} \left\langle {\left\langle {{X_{\bf{j}}^{\bar \sigma 0}X_{{\bf{j}} + {\bf{R}}}^{\bar \sigma L}}}
 \mathrel{\left | {\vphantom {{X_{\bf{j}}^{\bar \sigma 0}X_{{\bf{j}} + {\bf{R}}}^{\bar \sigma L}} {X_{{\bf{j'}}}^{\sigma \bar \sigma }}}}
 \right. \kern-\nulldelimiterspace}
 {{X_{{\bf{j'}}}^{\sigma \bar \sigma }}} \right\rangle } \right\rangle  + \\
&+ \sum\limits_{{\bf{R'}}} {{t_{{\bf{j}} + {\bf{Rj}} + {\bf{R}} + {\bf{R'}}}}\left( {L\sigma ,0\bar \sigma } \right)\left\langle {\left\langle {{X_{\bf{j}}^{\bar \sigma 0}X_{{\bf{j}} + {\bf{R}}}^{\bar \sigma \sigma }X_{{\bf{j}} + {\bf{R}} + {\bf{R'}}}^{0\bar \sigma }}}
 \mathrel{\left | {\vphantom {{X_{\bf{j}}^{\bar \sigma 0}X_{{\bf{j}} + {\bf{R}}}^{\bar \sigma \sigma }X_{{\bf{j}} + {\bf{R}} + {\bf{R'}}}^{0\bar \sigma }} {X_{{\bf{j'}}}^{\sigma \bar \sigma }}}}
 \right. \kern-\nulldelimiterspace}
 {{X_{{\bf{j'}}}^{\sigma \bar \sigma }}} \right\rangle } \right\rangle }  + \sum\limits_{{\bf{R'}}} {{t_{{\bf{j}} + {\bf{Rj}} + {\bf{R}} + {\bf{R'}}}}\left( {L\bar \sigma ,0\sigma } \right)\left\langle {\left\langle {{X_{\bf{j}}^{\bar \sigma 0}\left( {X_{{\bf{j}} + {\bf{R}}}^{\bar \sigma \bar \sigma } + X_{{\bf{j}} + {\bf{R}}}^{LL}} \right)X_{{\bf{j}} + {\bf{R}} + {\bf{R'}}}^{0\sigma }}}
 \mathrel{\left | {\vphantom {{X_{\bf{j}}^{\bar \sigma 0}\left( {X_{{\bf{j}} + {\bf{R}}}^{\bar \sigma \bar \sigma } + X_{{\bf{j}} + {\bf{R}}}^{LL}} \right)X_{{\bf{j}} + {\bf{R}} + {\bf{R'}}}^{0\sigma }} {X_{{\bf{j'}}}^{\sigma \bar \sigma }}}}
 \right. \kern-\nulldelimiterspace}
 {{X_{{\bf{j'}}}^{\sigma \bar \sigma }}} \right\rangle } \right\rangle }  - \\
& - \sum\limits_{{\bf{R'}}} {{t_{{\bf{jj}} + {\bf{R'}}}}\left( {L\bar \sigma ,0\sigma } \right)\left\langle {\left\langle {{X_{{\bf{j}} - {\bf{R'}}}^{L\bar \sigma }X_{\bf{j}}^{\bar \sigma \sigma }X_{{\bf{j}} + {\bf{R}}}^{\bar \sigma L}}}
 \mathrel{\left | {\vphantom {{X_{{\bf{j}} - {\bf{R'}}}^{L\bar \sigma }X_{\bf{j}}^{\bar \sigma \sigma }X_{{\bf{j}} + {\bf{R}}}^{\bar \sigma L}} {X_{{\bf{j'}}}^{\sigma \bar \sigma }}}}
 \right. \kern-\nulldelimiterspace}
 {{X_{{\bf{j'}}}^{\sigma \bar \sigma }}} \right\rangle } \right\rangle }  - \sum\limits_{{\bf{R'}}} {{t_{{\bf{j}} - {\bf{R'j}}}}\left( {\sigma 0,0\sigma } \right)\left\langle {\left\langle {{X_{{\bf{j}} - {\bf{R'}}}^{\sigma 0}X_{\bf{j}}^{\bar \sigma \sigma }X_{{\bf{j}} + {\bf{R}}}^{\bar \sigma L}}}
 \mathrel{\left | {\vphantom {{X_{{\bf{j}} - {\bf{R'}}}^{\sigma 0}X_{\bf{j}}^{\bar \sigma \sigma }X_{{\bf{j}} + {\bf{R}}}^{\bar \sigma L}} {X_{{\bf{j'}}}^{\sigma \bar \sigma }}}}
 \right. \kern-\nulldelimiterspace}
 {{X_{{\bf{j'}}}^{\sigma \bar \sigma }}} \right\rangle } \right\rangle }  - \\
& - \sum\limits_{{\bf{R'}}} {{t_{{\bf{j}} + {\bf{R}} - {\bf{R'j}} + {\bf{R}}}}\left( {\bar \sigma 0,0\bar \sigma } \right)\left\langle {\left\langle {{X_{\bf{j}}^{\bar \sigma 0}X_{{\bf{j}} + {\bf{R}} - {\bf{R'}}}^{\bar \sigma 0}X_{{\bf{j}} + {\bf{R}}}^{0L}}}
 \mathrel{\left | {\vphantom {{X_{\bf{j}}^{\bar \sigma 0}X_{{\bf{j}} + {\bf{R}} - {\bf{R'}}}^{\bar \sigma 0}X_{{\bf{j}} + {\bf{R}}}^{0L}} {X_{{\bf{j'}}}^{\sigma \bar \sigma }}}}
 \right. \kern-\nulldelimiterspace}
 {{X_{{\bf{j'}}}^{\sigma \bar \sigma }}} \right\rangle } \right\rangle }  - \sum\limits_{{\bf{R'}}} {{t_{{\bf{j}} - {\bf{R'j}}}}\left( {\bar \sigma 0,0\bar \sigma } \right)\left\langle {\left\langle {{X_{{\bf{j}} - {\bf{R'}}}^{\bar \sigma 0}\left( {X_{\bf{j}}^{00} + X_{\bf{j}}^{\bar \sigma \bar \sigma }} \right)X_{{\bf{j}} + {\bf{R}}}^{\bar \sigma L}}}
 \mathrel{\left | {\vphantom {{X_{{\bf{j}} - {\bf{R'}}}^{\bar \sigma 0}\left( {X_{\bf{j}}^{00} + X_{\bf{j}}^{\bar \sigma \bar \sigma }} \right)X_{{\bf{j}} + {\bf{R}}}^{\bar \sigma L}} {X_{{\bf{j'}}}^{\sigma \bar \sigma }}}}
 \right. \kern-\nulldelimiterspace}
 {{X_{{\bf{j'}}}^{\sigma \bar \sigma }}} \right\rangle } \right\rangle } - \\
 & - \sum\limits_{{\bf{R'}}} {{t_{{\bf{j}} + {\bf{R}} - {\bf{R'j}} + {\bf{R}}}}\left( {L\sigma ,0\bar \sigma } \right)\left\langle {\left\langle {{X_{\bf{j}}^{\bar \sigma 0}X_{{\bf{j}} + {\bf{R}} - {\bf{R'}}}^{L\sigma }X_{{\bf{j}} + {\bf{R}}}^{0L}}}
 \mathrel{\left | {\vphantom {{X_{\bf{j}}^{\bar \sigma 0}X_{{\bf{j}} + {\bf{R}} - {\bf{R'}}}^{L\sigma }X_{{\bf{j}} + {\bf{R}}}^{0L}} {X_{{\bf{j'}}}^{\sigma \bar \sigma }}}}
 \right. \kern-\nulldelimiterspace}
 {{X_{{\bf{j'}}}^{\sigma \bar \sigma }}} \right\rangle } \right\rangle }  - \sum\limits_{\bf{R}} {{t_{{\bf{j}} - {\bf{R'j}}}}\left( {L\sigma ,0\bar \sigma } \right)\left\langle {\left\langle {{X_{{\bf{j}} - {\bf{R'}}}^{L\sigma }\left( {X_{\bf{j}}^{00} + X_{\bf{j}}^{\bar \sigma \bar \sigma }} \right)X_{{\bf{j}} + {\bf{R}}}^{\bar \sigma L}}}
 \mathrel{\left | {\vphantom {{X_{{\bf{j}} - {\bf{R'}}}^{L\sigma }\left( {X_{\bf{j}}^{00} + X_{\bf{j}}^{\bar \sigma \bar \sigma }} \right)X_{{\bf{j}} + {\bf{R}}}^{\bar \sigma L}} {X_{{\bf{j'}}}^{\sigma \bar \sigma }}}}
 \right. \kern-\nulldelimiterspace}
 {{X_{{\bf{j'}}}^{\sigma \bar \sigma }}} \right\rangle } \right\rangle }  + \\
& + \sum\limits_{{\bf{R'}}} {{t_{{\bf{jj}} + {\bf{R'}}}}\left( {L\bar \sigma ,0\sigma } \right)\left\langle {\left\langle {{X_{\bf{j}}^{L0}X_{{\bf{j}} + {\bf{R'}}}^{0\sigma }X_{{\bf{j}} + {\bf{R}}}^{\bar \sigma L}}}
 \mathrel{\left | {\vphantom {{X_{\bf{j}}^{L0}X_{{\bf{j}} + {\bf{R'}}}^{0\sigma }X_{{\bf{j}} + {\bf{R}}}^{\bar \sigma L}} {X_{{\bf{j'}}}^{\sigma \bar \sigma }}}}
 \right. \kern-\nulldelimiterspace}
 {{X_{{\bf{j'}}}^{\sigma \bar \sigma }}} \right\rangle } \right\rangle }  + \sum\limits_{{\bf{R'}}} {{t_{{\bf{j}} + {\bf{Rj}} + {\bf{R}} + {\bf{R'}}}}\left( {L\sigma ,\sigma L} \right)\left\langle {\left\langle {{X_{\bf{j}}^{\bar \sigma 0}X_{{\bf{j}} + {\bf{R}}}^{\bar \sigma \sigma }X_{{\bf{j}} + {\bf{R}} + {\bf{R'}}}^{\sigma L}}}
 \mathrel{\left | {\vphantom {{X_{\bf{j}}^{\bar \sigma 0}X_{{\bf{j}} + {\bf{R}}}^{\bar \sigma \sigma }X_{{\bf{j}} + {\bf{R}} + {\bf{R'}}}^{\sigma L}} {X_{{\bf{j'}}}^{\sigma \bar \sigma }}}}
 \right. \kern-\nulldelimiterspace}
 {{X_{{\bf{j'}}}^{\sigma \bar \sigma }}} \right\rangle } \right\rangle }  + \\
 &+ \sum\limits_{{\bf{R'}}} {{t_{{\bf{j}} + {\bf{Rj}} + {\bf{R}} + {\bf{R'}}}}\left( {L\bar \sigma ,\bar \sigma L} \right)\left\langle {\left\langle {{X_{\bf{j}}^{\bar \sigma 0}\left( {X_{{\bf{j}} + {\bf{R}}}^{\bar \sigma \bar \sigma } + X_{{\bf{j}} + {\bf{R}}}^{LL}} \right)X_{{\bf{j}} + {\bf{R}} + {\bf{R'}}}^{\bar \sigma L}}}
 \mathrel{\left | {\vphantom {{X_{\bf{j}}^{\bar \sigma 0}\left( {X_{{\bf{j}} + {\bf{R}}}^{\bar \sigma \bar \sigma } + X_{{\bf{j}} + {\bf{R}}}^{LL}} \right)X_{{\bf{j}} + {\bf{R}} + {\bf{R'}}}^{\bar \sigma L}} {X_{{\bf{j'}}}^{\sigma \bar \sigma }}}}
 \right. \kern-\nulldelimiterspace}
 {{X_{{\bf{j'}}}^{\sigma \bar \sigma }}} \right\rangle } \right\rangle }  + \sum\limits_{{\bf{R'}}} {{t_{{\bf{jj}} + {\bf{R'}}}}\left( {L\bar \sigma ,\bar \sigma L} \right)\left\langle {\left\langle {{X_{\bf{j}}^{L0}X_{{\bf{m}} + {\bf{R'}}}^{\bar \sigma L}X_{{\bf{j}} + {\bf{R}}}^{\bar \sigma L}}}
 \mathrel{\left | {\vphantom {{X_{\bf{j}}^{L0}X_{{\bf{m}} + {\bf{R'}}}^{\bar \sigma L}X_{{\bf{j}} + {\bf{R}}}^{\bar \sigma L}} {X_{{\bf{j'}}}^{\sigma \bar \sigma }}}}
 \right. \kern-\nulldelimiterspace}
 {{X_{{\bf{j'}}}^{\sigma \bar \sigma }}} \right\rangle } \right\rangle }  
\end{split}
\end{equation}
where ${\Theta _L} = {\varepsilon _{2L}} - 2{\varepsilon _1}$ is the Coulomb interaction energy of two holes in the state $L$. The terms in the last five lines of this equation either mutually cancel out or are neglected due to the potentially small values of the corresponding averages. Only the first five terms remain. An analogous expression is obtained for the Green's function constructed for other cluster coordinates,
\begin{equation}
\label{eq:SC3}
\begin{split}
&\omega \left\langle {\left\langle {{X_{{\bf{j}} - {\bf{R}}}^{\bar \sigma 0}X_{\bf{j}}^{\bar \sigma L}}}
 \mathrel{\left | {\vphantom {{X_{{\bf{j}} - {\bf{R}}}^{\bar \sigma 0}X_{\bf{j}}^{\bar \sigma L}} {X_{{\bf{j'}}}^{\sigma \bar \sigma }}}}
 \right. \kern-\nulldelimiterspace}
 {{X_{{\bf{j'}}}^{\sigma \bar \sigma }}} \right\rangle } \right\rangle  =  - {\delta _{{\bf{j}} - {\bf{Rj'}}}}\left\langle {X_{{\bf{j'}}}^{\sigma 0}X_{\bf{j}}^{\bar \sigma L}} \right\rangle  + {\Theta _L} \left\langle {\left\langle {{X_{{\bf{j}} - {\bf{R}}}^{\bar \sigma 0}X_{\bf{j}}^{\bar \sigma L}}}
 \mathrel{\left | {\vphantom {{X_{{\bf{j}} - {\bf{R}}}^{\bar \sigma 0}X_{\bf{j}}^{\bar \sigma L}} {X_{{\bf{j'}}}^{\sigma \bar \sigma }}}}
 \right. \kern-\nulldelimiterspace}
 {{X_{{\bf{j'}}}^{\sigma \bar \sigma }}} \right\rangle } \right\rangle  + \\
& + \sum\limits_{{\bf{R'}}} {{t_{{\bf{jj}} + {\bf{R'}}}}\left( {L\bar \sigma ,0\sigma } \right)\left\langle {\left\langle {{X_{{\bf{j}} - {\bf{R}}}^{\bar \sigma 0}\left( {X_{\bf{j}}^{\bar \sigma \bar \sigma } + X_{\bf{j}}^{LL}} \right)X_{{\bf{j}} + {\bf{R'}}}^{0\sigma }}}
 \mathrel{\left | {\vphantom {{X_{{\bf{j}} - {\bf{R}}}^{\bar \sigma 0}\left( {X_{\bf{j}}^{\bar \sigma \bar \sigma } + X_{\bf{j}}^{LL}} \right)X_{{\bf{j}} + {\bf{R'}}}^{0\sigma }} {X_{{\bf{j'}}}^{\sigma \bar \sigma }}}}
 \right. \kern-\nulldelimiterspace}
 {{X_{{\bf{j'}}}^{\sigma \bar \sigma }}} \right\rangle } \right\rangle }  + \sum\limits_{{\bf{R'}}} {{t_{{\bf{jj}} + {\bf{R'}}}}\left( {L\sigma ,0\bar \sigma } \right)} \left\langle {\left\langle {{X_{{\bf{j}} - {\bf{R}}}^{\bar \sigma 0}X_{\bf{j}}^{\bar \sigma \sigma }X_{{\bf{j}} + {\bf{R'}}}^{0\bar \sigma }}}
 \mathrel{\left | {\vphantom {{X_{{\bf{j}} - {\bf{R}}}^{\bar \sigma 0}X_{\bf{j}}^{\bar \sigma \sigma }X_{{\bf{j}} + {\bf{R'}}}^{0\bar \sigma }} {X_{{\bf{j'}}}^{\sigma \bar \sigma }}}}
 \right. \kern-\nulldelimiterspace}
 {{X_{{\bf{j'}}}^{\sigma \bar \sigma }}} \right\rangle } \right\rangle  - \\
& - \sum\limits_{{\bf{R'}}} {{t_{{\bf{j}} - {\bf{R}} - {\bf{R'j}} - {\bf{R}}}}\left( {L\bar \sigma ,0\sigma } \right)} \left\langle {\left\langle {{X_{{\bf{j}} - {\bf{R}} - {\bf{R'}}}^{L\bar \sigma }X_{{\bf{j}} - {\bf{R}}}^{\bar \sigma \sigma }X_{\bf{j}}^{\bar \sigma L}}}
 \mathrel{\left | {\vphantom {{X_{{\bf{j}} - {\bf{R}} - {\bf{R'}}}^{L\bar \sigma }X_{{\bf{j}} - {\bf{R}}}^{\bar \sigma \sigma }X_{\bf{j}}^{\bar \sigma L}} {X_{{\bf{j'}}}^{\sigma \bar \sigma }}}}
 \right. \kern-\nulldelimiterspace}
 {{X_{{\bf{j'}}}^{\sigma \bar \sigma }}} \right\rangle } \right\rangle 
\end{split}
\end{equation}
Only the higher-order Green's functions $\left\langle {\left\langle {{X_{\bf{j}}^{\bar \sigma 0}X_{{\bf{j}} + {\bf{R}}}^{\bar \sigma L}}}
 \mathrel{\left | {\vphantom {{X_{\bf{j}}^{\bar \sigma 0}X_{{\bf{j}} + {\bf{R}}}^{\bar \sigma L}} {X_{{\bf{j'}}}^{\sigma \bar \sigma }}}}
 \right. \kern-\nulldelimiterspace}
 {{X_{{\bf{j'}}}^{\sigma \bar \sigma }}} \right\rangle } \right\rangle $, $\left\langle {\left\langle {{X_{{\bf{j}} - {\bf{R}}}^{\bar \sigma 0}X_{\bf{j}}^{\bar \sigma L}}}
 \mathrel{\left | {\vphantom {{X_{{\bf{j}} - {\bf{R}}}^{\bar \sigma 0}X_{\bf{j}}^{\bar \sigma L}} {X_{{\bf{j'}}}^{\sigma \bar \sigma }}}}
 \right. \kern-\nulldelimiterspace}
 {{X_{{\bf{j'}}}^{\sigma \bar \sigma }}} \right\rangle } \right\rangle $, $\left\langle {\left\langle {{X_{\bf{j}}^{L\sigma }X_{{\bf{j}} + {\bf{R}}}^{0\sigma }}}
 \mathrel{\left | {\vphantom {{X_{\bf{j}}^{L\sigma }X_{{\bf{j}} + {\bf{R}}}^{0\sigma }} {X_{{\bf{j'}}}^{\sigma \bar \sigma }}}}
 \right. \kern-\nulldelimiterspace}
 {{X_{{\bf{j'}}}^{\sigma \bar \sigma }}} \right\rangle } \right\rangle$, $\left\langle {\left\langle {{X_{{\bf{j}} - {\bf{R}}}^{L\sigma }X_{\bf{j}}^{0\sigma }}}
 \mathrel{\left | {\vphantom {{X_{{\bf{j}} - {\bf{R}}}^{L\sigma }X_{\bf{j}}^{0\sigma }} {X_{{\bf{j'}}}^{\sigma \bar \sigma }}}}
 \right. \kern-\nulldelimiterspace}
 {{X_{{\bf{j'}}}^{\sigma \bar \sigma }}} \right\rangle } \right\rangle $, which arise from hopping processes between the lower and upper Hubbard subbands, are involved in the closure of the equations of motion for the Green's function $\left\langle {\left\langle {{X_{\bf{j}}^{\bar \sigma \sigma }}}
 \mathrel{\left | {\vphantom {{X_{\bf{j}}^{\bar \sigma \sigma }} {X_{{\bf{j'}}}^{\sigma \bar \sigma }}}}
 \right. \kern-\nulldelimiterspace}
 {{X_{{\bf{j'}}}^{\sigma \bar \sigma }}} \right\rangle } \right\rangle $. Within the approximation ${\bf{R}} = {\bf{R'}}$, we obtain the equations of motion in the general form:
\newpage
\begin{equation}
\label{eq:SC4}
\begin{split}
&\omega \left\langle {\left\langle {{X_{\bf{j}}^{\bar \sigma \sigma }\left( t \right)}}
 \mathrel{\left | {\vphantom {{X_{\bf{j}}^{\bar \sigma \sigma }\left( t \right)} {X_{{\bf{j'}}}^{\sigma \bar \sigma }\left( 0 \right)}}}
 \right. \kern-\nulldelimiterspace}
 {{X_{{\bf{j'}}}^{\sigma \bar \sigma }\left( 0 \right)}} \right\rangle } \right\rangle  = \frac{1}{\omega }\sum\limits_{\bf{R}} {{t_{{\bf{jj}} + {\bf{R}}}}\left( {\sigma 0,0\sigma } \right)\left( {{\delta _{{\bf{j'j}} + {\bf{R}}}}\left\langle {X_{\bf{j}}^{\bar \sigma 0}X_{{\bf{j}} + {\bf{R}}}^{0\bar \sigma }} \right\rangle  - {\delta _{{\bf{jj'}}}}\left\langle {X_{{\bf{j'}}}^{\sigma 0}X_{{\bf{j}} + {\bf{R}}}^{0\sigma }} \right\rangle } \right)}  - \\
& - \frac{1}{\omega }\sum\limits_{\bf{R}} {{t_{{\bf{j}} - {\bf{Rj}}}}\left( {\bar \sigma 0,0\bar \sigma } \right)\left( {{\delta _{{\bf{jj'}}}}\left\langle {X_{{\bf{j}} - {\bf{R}}}^{\bar \sigma 0}X_{\bf{j}}^{0\bar \sigma }} \right\rangle  - {\delta _{{\bf{j'j}} - {\bf{R}}}}\left\langle {X_{{\bf{j}} - {\bf{R}}}^{\sigma 0}X_{\bf{j}}^{0\sigma }} \right\rangle } \right)}  - \\
& - \sum\limits_{{\bf{R}}L} {\frac{1}{{\omega  - {\Theta _L}}}\left( {\sum\limits_{\sigma '} {{\delta _{{\bf{jj'}}}}{t_{{\bf{jj}} + {\bf{R}}}}\left( {\sigma 0,\sigma 'L} \right)\left\langle {X_{\bf{j}}^{\sigma 0}X_{{\bf{j}} + {\bf{R}}}^{\sigma 'L}} \right\rangle }  + {\delta _{{\bf{j}} - {\bf{Rj'}}}}{t_{{\bf{j}} - {\bf{Rj}}}}\left( {\bar \sigma 0,\sigma L} \right)\left\langle {X_{{\bf{j'}}}^{\sigma 0}X_{\bf{j}}^{\bar \sigma L}} \right\rangle } \right)}  - \\
& - \sum\limits_{{\bf{R}}L} {\frac{1}{{\omega  + {\Theta _L}}}\left( {{\delta _{{\bf{j}} + {\bf{Rj'}}}}{t_{{\bf{jj}} + {\bf{R}}}}\left( {L\bar \sigma ,0\sigma } \right)\left\langle {X_{\bf{j}}^{L\sigma }X_{{\bf{j'}}}^{0\bar \sigma }} \right\rangle  + \sum\limits_{\sigma '} {{\delta _{{\bf{jj'}}}}{t_{{\bf{j}} - {\bf{Rj}}}}\left( {L\sigma ',0\bar \sigma } \right)\left\langle {X_{{\bf{j}} + {\bf{R}}}^{L\sigma '}X_{{\bf{j'}}}^{0\bar \sigma }} \right\rangle } } \right)}  + \\
& + \sum\limits_{{\bf{R}}\sigma '\sigma ''L''} {\frac{1}{{\omega  - {\Theta _{L''}}}}{t_{{\bf{jj}} + {\bf{R}}}}\left( {\sigma 0,\sigma 'L} \right){t_{{\bf{j}} + {\bf{Rj}}}}\left( {L''\sigma '',0\sigma } \right)\left\langle {\left( {{\delta _{LL''}}X_{{\bf{j}} + {\bf{R}}}^{\sigma '\sigma ''} + {\delta _{\sigma '\sigma ''}}X_{{\bf{j}} + {\bf{R}}}^{L''L}} \right)} \right\rangle \left\langle {\left\langle {{X_{\bf{j}}^{\bar \sigma \sigma }\left( t \right)}}
 \mathrel{\left | {\vphantom {{X_{\bf{j}}^{\bar \sigma \sigma }\left( t \right)} {X_{{\bf{j'}}}^{\sigma \bar \sigma }\left( 0 \right)}}}
 \right. \kern-\nulldelimiterspace}
 {{X_{{\bf{j'}}}^{\sigma \bar \sigma }\left( 0 \right)}} \right\rangle } \right\rangle }  + \\
& + \sum\limits_{{\bf{R}}\sigma 'L''L'} {\frac{1}{{\omega  - {\Theta _{L''}}}}{t_{{\bf{j}} - {\bf{Rj}}}}\left( {\bar \sigma 0,\sigma L''} \right){t_{{\bf{jj}} - {\bf{R}}}}\left( {L'\sigma ',0\sigma } \right)\left\langle {\left( {{\delta _{L''L'}}X_{\bf{j}}^{\bar \sigma \sigma '} + {\delta _{\bar \sigma \sigma '}}X_{\bf{j}}^{L'L''}} \right)} \right\rangle \left\langle {\left\langle {{X_{{\bf{j}} - {\bf{R}}}^{\bar \sigma \sigma }\left( t \right)}}
 \mathrel{\left | {\vphantom {{X_{{\bf{j}} - {\bf{R}}}^{\bar \sigma \sigma }\left( t \right)} {X_{{\bf{j'}}}^{\sigma \bar \sigma }\left( 0 \right)}}}
 \right. \kern-\nulldelimiterspace}
 {{X_{{\bf{j'}}}^{\sigma \bar \sigma }\left( 0 \right)}} \right\rangle } \right\rangle }  - \\
& + \sum\limits_{{\bf{R}}L'\sigma ''L''} {\frac{1}{{\omega  + {\Theta _{L'}}}}{t_{{\bf{jj}} + {\bf{R}}}}\left( {L'\bar \sigma ,0\sigma } \right){t_{{\bf{j}} + {\bf{Rj}}}}\left( {\bar \sigma 0,\sigma ''L''} \right)\left\langle {\left( {{\delta _{L'L''}}X_{\bf{j}}^{\sigma ''\sigma } + {\delta _{\sigma \sigma ''}}X_{\bf{j}}^{L'L''}} \right)} \right\rangle \left\langle {\left\langle {{X_{{\bf{j}} + {\bf{R}}}^{\bar \sigma \sigma }\left( t \right)}}
 \mathrel{\left | {\vphantom {{X_{{\bf{j}} + {\bf{R}}}^{\bar \sigma \sigma }\left( t \right)} {X_{{\bf{j'}}}^{\sigma \bar \sigma }\left( 0 \right)}}}
 \right. \kern-\nulldelimiterspace}
 {{X_{{\bf{j'}}}^{\sigma \bar \sigma }\left( 0 \right)}} \right\rangle } \right\rangle }  + \\
& + \sum\limits_{{\bf{R}}\sigma 'L'\sigma ''L''} {\frac{1}{{\omega  + {\Theta _{L'}}}}{t_{{\bf{j}} - {\bf{Rj}}}}\left( {L'\sigma ',0\bar \sigma } \right){t_{{\bf{jj}} - {\bf{R}}}}\left( {\bar \sigma 0,\sigma ''L''} \right)\left\langle {\left( {{\delta _{L'L''}}X_{{\bf{j}} - {\bf{R}}}^{\sigma ''\sigma '} + {\delta _{\sigma '\sigma ''}}X_{{\bf{j}} - {\bf{R}}}^{L'L''}} \right)} \right\rangle \left\langle {\left\langle {{X_{\bf{j}}^{\bar \sigma \sigma }\left( t \right)}}
 \mathrel{\left | {\vphantom {{X_{\bf{j}}^{\bar \sigma \sigma }\left( t \right)} {X_{{\bf{j'}}}^{\sigma \bar \sigma }\left( 0 \right)}}}
 \right. \kern-\nulldelimiterspace}
 {{X_{{\bf{j'}}}^{\sigma \bar \sigma }\left( 0 \right)}} \right\rangle } \right\rangle }
\end{split}
\end{equation}
In particular, for the single-band Hubbard model in $k$-space, this equation takes the form:
\begin{equation}
\label{eq:SC5}
\begin{split}
&\omega \left\langle {\left\langle {{X_{\bf{k}}^{\bar \sigma \sigma }}}
 \mathrel{\left | {\vphantom {{X_{\bf{k}}^{\bar \sigma \sigma }} {X_{\bf{k}}^{\sigma \bar \sigma }}}}
 \right. \kern-\nulldelimiterspace}
 {{X_{\bf{k}}^{\sigma \bar \sigma }}} \right\rangle } \right\rangle  = \frac{1}{\omega }\sum\limits_{\bf{q}} {{t_{\bf{q}}}\left( {\sigma 0,0\sigma } \right)\left( {{K_{{\bf{q}} - {\bf{k}}}}\left( {\bar \sigma 0,0\bar \sigma } \right) - {K_{\bf{q}}}\left( {\sigma 0,0\sigma } \right)} \right)}  - \\\nonumber
& - \frac{1}{\omega }\sum\limits_{\bf{q}} {{t_{\bf{q}}}\left( {\bar \sigma 0,0\bar \sigma } \right)\left( {{K_{\bf{q}}}\left( {\bar \sigma 0,0\bar \sigma } \right) - {K_{{\bf{q}} + {\bf{k}}}}\left( {\sigma 0,0\sigma } \right)} \right)}  - \\\nonumber
& - \frac{1}{{\omega  - {\Theta _0}}}\sum\limits_{\bf{q}} {\left( {{t_{\bf{q}}}\left( {\sigma 0,\bar \sigma {L_0}} \right){K_{\bf{q}}}\left( {\sigma 0,\bar \sigma {L_0}} \right) + {t_{\bf{q}}}\left( {\bar \sigma 0,\sigma {L_0}} \right){K_{{\bf{k}} + {\bf{q}}}}\left( {\sigma 0,\bar \sigma {L_0}} \right)} \right)}  - \\\nonumber
& - \frac{1}{{\omega  + {\Theta _0}}}\sum\limits_{\bf{q}} {\left( {{t_{\bf{q}}}\left( {{L_0}\bar \sigma ,0\sigma } \right){K_{{\bf{q}} - {\bf{k}}}}\left( {{L_0}\sigma ,0\bar \sigma } \right) + {t_{\bf{q}}}\left( {{L_0}\sigma ,0\bar \sigma } \right){K_{\bf{q}}}\left( {{L_0}\sigma ,0\bar \sigma } \right)} \right)}  + \\
& + \frac{{F\left( {\bar \sigma {L_0}} \right)}}{{\omega  - {\Theta _0}}}\sum\limits_{\bf{q}} {{t_{\bf{q}}}\left( {\sigma 0,\bar \sigma {L_0}} \right){t_{\bf{q}}}\left( {{L_0}\bar \sigma ,0\sigma } \right)\left\langle {\left\langle {{X_{\bf{k}}^{\bar \sigma \sigma }}}
 \mathrel{\left | {\vphantom {{X_{\bf{k}}^{\bar \sigma \sigma }} {X_{\bf{k}}^{\sigma \bar \sigma }}}}
 \right. \kern-\nulldelimiterspace}
 {{X_{\bf{k}}^{\sigma \bar \sigma }}} \right\rangle } \right\rangle }  + \frac{{F\left( {\bar \sigma {L_0}} \right)}}{{\omega  - {\Theta _0}}}\sum\limits_{\bf{q}} {{t_{\bf{q}}}\left( {\bar \sigma 0,\sigma {L_0}} \right){t_{{\bf{q}} + {\bf{k}}}}\left( {{L_0}\bar \sigma ,0\sigma } \right)\left\langle {\left\langle {{X_{\bf{k}}^{\bar \sigma \sigma }}}
 \mathrel{\left | {\vphantom {{X_{\bf{k}}^{\bar \sigma \sigma }} {X_{\bf{k}}^{\sigma \bar \sigma }}}}
 \right. \kern-\nulldelimiterspace}
 {{X_{\bf{k}}^{\sigma \bar \sigma }}} \right\rangle } \right\rangle }  + \\
& + \frac{{\left\langle {X_{\bf{j}}^{\bar \sigma \bar \sigma }} \right\rangle }}{{\omega  - {\Theta _0}}}\sum\limits_{\bf{q}} {{t_{\bf{q}}}\left( {\sigma 0,\bar \sigma L} \right){t_{{\bf{q}} - {\bf{k}}}}\left( {L\sigma ,0\bar \sigma } \right)\left\langle {\left\langle {{X_{\bf{k}}^{\bar \sigma \sigma }}}
 \mathrel{\left | {\vphantom {{X_{\bf{k}}^{\bar \sigma \sigma }} {X_{\bf{k}}^{\sigma \bar \sigma }}}}
 \right. \kern-\nulldelimiterspace}
 {{X_{\bf{k}}^{\sigma \bar \sigma }}} \right\rangle } \right\rangle }  - \frac{{\left\langle {X_{{\bf{j}} + {\bf{R}}}^{{L_0}{L_0}}} \right\rangle }}{{\omega  - {\Theta _0}}}\sum\limits_{\bf{q}} {{t_{\bf{q}}}\left( {\sigma 0,\bar \sigma {L_0}} \right){t_{\bf{q}}}\left( {{L_0}\bar \sigma ,0\sigma } \right)} \left\langle {\left\langle {{X_{\bf{k}}^{\bar \sigma \sigma }}}
 \mathrel{\left | {\vphantom {{X_{\bf{k}}^{\bar \sigma \sigma }} {X_{\bf{k}}^{\sigma \bar \sigma }}}}
 \right. \kern-\nulldelimiterspace}
 {{X_{\bf{k}}^{\sigma \bar \sigma }}} \right\rangle } \right\rangle  + \\
& + \frac{{\left\langle {X_{{\bf{j}} - {\bf{R}}}^{\bar \sigma \bar \sigma }} \right\rangle }}{{\omega  - {\Theta _0}}}\sum\limits_{\bf{q}} {{t_{\bf{q}}}\left( {\bar \sigma 0,\sigma L} \right){t_{\bf{q}}}\left( {L\sigma ,0\bar \sigma } \right)} \left\langle {\left\langle {{X_{\bf{k}}^{\bar \sigma \sigma }}}
 \mathrel{\left | {\vphantom {{X_{\bf{k}}^{\bar \sigma \sigma }} {X_{\bf{k}}^{\sigma \bar \sigma }}}}
 \right. \kern-\nulldelimiterspace}
 {{X_{\bf{k}}^{\sigma \bar \sigma }}} \right\rangle } \right\rangle  - \frac{{\left\langle {X_{\bf{j}}^{LL}} \right\rangle }}{{\omega  - {\Theta _0}}}\sum\limits_{\bf{q}} {{t_{\bf{q}}}\left( {\bar \sigma 0,\sigma {L_0}} \right){t_{{\bf{q}} + {\bf{k}}}}\left( {{L_0}\bar \sigma ,0\sigma } \right)} \left\langle {\left\langle {{X_{\bf{k}}^{\bar \sigma \sigma }}}
 \mathrel{\left | {\vphantom {{X_{\bf{k}}^{\bar \sigma \sigma }} {X_{\bf{k}}^{\sigma \bar \sigma }}}}
 \right. \kern-\nulldelimiterspace}
 {{X_{\bf{k}}^{\sigma \bar \sigma }}} \right\rangle } \right\rangle  - \\
& - \frac{{F\left( {\sigma {L_0}} \right)}}{{\omega  + {\Theta _0}}}\sum\limits_{\bf{q}} {{t_{\bf{q}}}\left( {{L_0}\bar \sigma ,0\sigma } \right){t_{{\bf{q}} - {\bf{k}}}}\left( {\bar \sigma 0,\sigma {L_0}} \right)\left\langle {\left\langle {{X_{\bf{k}}^{\bar \sigma \sigma }}}
 \mathrel{\left | {\vphantom {{X_{\bf{k}}^{\bar \sigma \sigma }} {X_{\bf{k}}^{\sigma \bar \sigma }}}}
 \right. \kern-\nulldelimiterspace}
 {{X_{\bf{k}}^{\sigma \bar \sigma }}} \right\rangle } \right\rangle }  - \frac{{F\left( {\sigma {L_0}} \right)}}{{\omega  + {\Theta _0}}}\sum\limits_{\bf{q}} {{t_{\bf{q}}}\left( {{L_0}\sigma ,0\bar \sigma } \right){t_{\bf{q}}}\left( {\bar \sigma 0,\sigma {L_0}} \right)\left\langle {\left\langle {{X_{\bf{k}}^{\bar \sigma \sigma }}}
 \mathrel{\left | {\vphantom {{X_{\bf{k}}^{\bar \sigma \sigma }} {X_{\bf{k}}^{\sigma \bar \sigma }}}}
 \right. \kern-\nulldelimiterspace}
 {{X_{\bf{k}}^{\sigma \bar \sigma }}} \right\rangle } \right\rangle }  + \\
& + \frac{{\left\langle {X_{{\bf{j}} + {\bf{R}}}^{\sigma \sigma }} \right\rangle }}{{\omega  + {\Theta _0}}}\sum\limits_{\bf{q}} {{t_{\bf{q}}}\left( {{L_0}\bar \sigma ,0\sigma } \right){t_{\bf{q}}}\left( {\sigma 0,\bar \sigma {L_0}} \right)} \left\langle {\left\langle {{X_{\bf{k}}^{\bar \sigma \sigma }}}
 \mathrel{\left | {\vphantom {{X_{\bf{k}}^{\bar \sigma \sigma }} {X_{\bf{k}}^{\sigma \bar \sigma }}}}
 \right. \kern-\nulldelimiterspace}
 {{X_{\bf{k}}^{\sigma \bar \sigma }}} \right\rangle } \right\rangle  - \frac{{\left\langle {X_{\bf{j}}^{{L_0}{L_0}}} \right\rangle }}{{\omega  + {\Theta _0}}}\sum\limits_{\bf{q}} {{t_{\bf{q}}}\left( {{L_0}\bar \sigma ,0\sigma } \right){t_{{\bf{q}} - {\bf{k}}}}\left( {\bar \sigma 0,\sigma {L_0}} \right)} \left\langle {\left\langle {{X_{\bf{k}}^{\bar \sigma \sigma }}}
 \mathrel{\left | {\vphantom {{X_{\bf{k}}^{\bar \sigma \sigma }} {X_{\bf{k}}^{\sigma \bar \sigma }}}}
 \right. \kern-\nulldelimiterspace}
 {{X_{\bf{k}}^{\sigma \bar \sigma }}} \right\rangle } \right\rangle  + \\
& + \frac{{\left\langle {X_{\bf{j}}^{\sigma \sigma }} \right\rangle }}{{\omega  + {\Theta _0}}}\sum\limits_{\bf{q}} {{t_{\bf{q}}}\left( {{L_0}\sigma ,0\bar \sigma } \right){t_{{\bf{q}} + {\bf{k}}}}\left( {\sigma 0,\bar \sigma {L_0}} \right)\left\langle {\left\langle {{X_{\bf{k}}^{\bar \sigma \sigma }}}
 \mathrel{\left | {\vphantom {{X_{\bf{k}}^{\bar \sigma \sigma }} {X_{\bf{k}}^{\sigma \bar \sigma }}}}
 \right. \kern-\nulldelimiterspace}
 {{X_{\bf{k}}^{\sigma \bar \sigma }}} \right\rangle } \right\rangle }  - \frac{{\left\langle {X_{{\bf{j}} - {\bf{R}}}^{{L_0}{L_0}}} \right\rangle }}{{\omega  + {\Theta _0}}}\sum\limits_{\bf{q}} {{t_{\bf{q}}}\left( {{L_0}\sigma ,0\bar \sigma } \right){t_{\bf{q}}}\left( {\bar \sigma 0,\sigma {L_0}} \right)} \left\langle {\left\langle {{X_{\bf{k}}^{\bar \sigma \sigma }}}
 \mathrel{\left | {\vphantom {{X_{\bf{k}}^{\bar \sigma \sigma }} {X_{\bf{k}}^{\sigma \bar \sigma }}}}
 \right. \kern-\nulldelimiterspace}
 {{X_{\bf{k}}^{\sigma \bar \sigma }}} \right\rangle } \right\rangle, 
\end{split}
\end{equation}
\endwidetext
where ${\Theta _0} $ is the Coulomb interaction energy in the ground two-hole state ${L_0}$. The expression for the Green's function in the single-band Hubbard model is:
\begin{eqnarray}
\left\langle {\left\langle {{X_{\bf{k}}^{\bar \sigma \sigma }}}
 \mathrel{\left | {\vphantom {{X_{\bf{k}}^{\bar \sigma \sigma }} {X_{\bf{k}}^{\sigma \bar \sigma }}}}
 \right. \kern-\nulldelimiterspace}
 {{X_{\bf{k}}^{\sigma \bar \sigma }}} \right\rangle } \right\rangle  = \frac{{B\left( {{\bf{k}},\omega } \right)}}{{\left( {\omega  - {\omega _{1{\bf{k}}}}} \right)\left( {\omega  - {\omega _{2{\bf{k}}}}} \right)}}
 \label{eq:SC6}
\end{eqnarray}
where ${\omega _{1,2{\bf{k}}}} =  \pm \sqrt {\Theta _0^2 + 2\sum\limits_{i,j = 1}^{2,3} {C_j^{\left( i \right)}} }$ are the spin excitation energies with coefficients
\begin{equation}
\label{eq:SC7}
\begin{split}
&C_1^{\left( 1 \right)} = {F}\left( {\bar \sigma L} \right)\sum\limits_{\bf{q}} {{t_{\bf{q}}}\left( {\sigma 0,\bar \sigma L} \right){t_{\bf{q}}}\left( {L\bar \sigma ,0\sigma } \right)} ,\\
&C_2^{\left( 1 \right)} =  - \left\langle {X_{{\bf{j}} + {\bf{R}}}^{LL}} \right\rangle \sum\limits_{\bf{q}} {{t_{\bf{q}}}\left( {\sigma 0,\bar \sigma L} \right){t_{\bf{q}}}\left( {L\bar \sigma ,0\sigma } \right)} ,\\
&C_3^{\left( 1 \right)} = \left\langle {X_{{\bf{j}} - {\bf{R}}}^{\bar \sigma \bar \sigma }} \right\rangle \sum\limits_{\bf{q}} {{t_{\bf{q}}}\left( {\bar \sigma 0,\sigma L} \right){t_{\bf{q}}}\left( {L\sigma ,0\bar \sigma } \right)} ,\\
&C_1^{\left( 2 \right)} = {F}\left( {\bar \sigma L} \right)\sum\limits_{\bf{q}} {{t_{\bf{q}}}\left( {\bar \sigma 0,\sigma L} \right){t_{{\bf{q}} + {\bf{k}}}}\left( {L\bar \sigma ,0\sigma } \right)} ,\\
&C_2^{\left( 2 \right)} = \left\langle {X_{\bf{j}}^{\bar \sigma \bar \sigma }} \right\rangle \sum\limits_{\bf{q}} {{t_{\bf{q}}}\left( {\sigma 0,\bar \sigma L} \right){t_{{\bf{q}} - {\bf{k}}}}\left( {L\sigma ,0\bar \sigma } \right)} ,\\
&C_3^{\left( 2 \right)} =  - \left\langle {X_{\bf{j}}^{LL}} \right\rangle \sum\limits_{\bf{q}} {{t_{\bf{q}}}\left( {\bar \sigma 0,\sigma L} \right){t_{{\bf{q}} + {\bf{k}}}}\left( {L\bar \sigma ,0\sigma } \right)}.
\end{split}
\end{equation}
\begin{equation}
\label{eq:SC8}
\begin{split}
&B\left( {{\bf{k}},\omega } \right) = \left( {\omega  - {\Theta _0}} \right)\left( {\omega  + {\Theta _0}} \right)\left( {{B_1} - {B_2}} \right) - \\
&\omega \left( {\omega  + {\Theta _0}} \right){B_3} - \omega \left( {\omega  - {\Theta _0}} \right){B_4}
\end{split}
\end{equation}
is the spectral density of spin excitations where
\begin{equation}
\label{eq:SC9}
\begin{split}
{B_1}& = \sum\limits_{\bf{q}} {{t_{\bf{q}}}\left( {\sigma 0,0\sigma } \right)\left( {{K_{{\bf{q}} - {\bf{k}}}}\left( {\bar \sigma 0,0\bar \sigma } \right) - {K_{\bf{q}}}\left( {\sigma 0,0\sigma } \right)} \right)} \\
{B_2}& = \sum\limits_{\bf{q}} {{t_{\bf{q}}}\left( {\bar \sigma 0,0\bar \sigma } \right)\left( {{K_{\bf{q}}}\left( {\bar \sigma 0,0\bar \sigma } \right) - {K_{{\bf{q}} + {\bf{k}}}}\left( {\sigma 0,0\sigma } \right)} \right)} \\
{B_3}& = \sum\limits_{\bf{q}} {{t_{\bf{q}}}\left( {\sigma 0,\bar \sigma L} \right){K_{\bf{q}}}\left( {\sigma 0,\bar \sigma L} \right)}  + \\
& + \sum\limits_{\bf{q}} {{t_{\bf{q}}}\left( {\bar \sigma 0,\sigma L} \right){K_{{\bf{k}} + {\bf{q}}}}\left( {\sigma 0,\bar \sigma L} \right)} \\
{B_4}& = \sum\limits_{\bf{q}} {{t_{\bf{q}}}\left( {L\bar \sigma ,0\sigma } \right){K_{{\bf{q}} - {\bf{k}}}}\left( {L\sigma ,0\bar \sigma } \right)}  + \\
&+\sum\limits_{\bf{q}} {{t_{\bf{q}}}\left( {L\sigma ,0\bar \sigma } \right){K_{\bf{q}}}\left( {L\sigma ,0\bar \sigma } \right)} 
\end{split}
\end{equation}
After the transformations, the spin Green's function is given by:
\begin{equation}
\label{eq:SC10}
\begin{split}
\left\langle {\left\langle {{X_{\bf{k}}^{\bar \sigma \sigma }}}
 \mathrel{\left | {\vphantom {{X_{\bf{k}}^{\bar \sigma \sigma }} {X_{\bf{k}}^{\sigma \bar \sigma }}}}
 \right. \kern-\nulldelimiterspace}
 {{X_{\bf{k}}^{\sigma \bar \sigma }}} \right\rangle } \right\rangle  = \frac{{B\left( {{\bf{k}},\omega } \right)}}{{\left[ {{\omega ^2} - \Theta _0^2 - 2\left( {{C^{\left( 1 \right)}} + C_{\bf{k}}^{\left( 2 \right)}} \right)} \right]}}.
\end{split}
\end{equation}
with the coefficients in the denominator:
\begin{equation}
\label{eq:SC11}
\begin{split}
&{C^{\left( 1 \right)}} = 2\left\langle {{X^{\bar \sigma \bar \sigma }}} \right\rangle \sum\limits_{\bf{r}} {{t_{\bf{r}}}\left( {\sigma 0,\bar \sigma L} \right){t_{\bf{r}}}\left( {L\bar \sigma ,0\sigma } \right)} \\
&C_{\bf{k}}^{\left( 2 \right)}  =  2\left\langle {{X^{\bar \sigma \bar \sigma }}} \right\rangle \sum\limits_{\bf{r}} {{t_{\bf{r}}}\left( {\bar \sigma 0,\sigma L} \right){t_{\bf{r}}}\left( {L\bar \sigma ,0\sigma } \right){e^{i{\bf{kr}}}}}.
\end{split}
\end{equation}
After applying the spectral theorem, the spin correlator is written as:
\begin{equation}
\label{eq:SC12}
\begin{split}
&\left\langle {X_{\bf{k}}^{\sigma \bar \sigma }X_{\bf{k}}^{\bar \sigma \sigma }} \right\rangle  =\\
 &=\int {\left( { - \frac{1}{\pi }} \right){\mathop{\rm Im}\nolimits} {{\left\langle {\left\langle {{X_{\bf{k}}^{\bar \sigma \sigma }}}
 \mathrel{\left | {\vphantom {{X_{\bf{k}}^{\bar \sigma \sigma }} {X_{\bf{k}}^{\sigma \bar \sigma }}}}
 \right. \kern-\nulldelimiterspace}
 {{X_{\bf{k}}^{\sigma \bar \sigma }}} \right\rangle } \right\rangle }_{\omega  + i\delta }}\frac{1}{{{e^{{\omega  \mathord{\left/
 {\vphantom {\omega  {kT}}} \right.
 \kern-\nulldelimiterspace} {kT}}}} - 1}}d\omega }  = \\
& = \frac{1}{{2{\omega _{1{\bf{k}}}}}}\left( {\frac{{B\left( {{\bf{k}},{\omega _{1{\bf{k}}}}} \right)}}{{{e^{{{{\omega _{1{\bf{k}}}}} \mathord{\left/
 {\vphantom {{{\omega _{1{\bf{k}}}}} {kT}}} \right.
 \kern-\nulldelimiterspace} {kT}}}} - 1}} - \frac{{B\left( {{\bf{k}}, - {\omega _{1{\bf{k}}}}} \right)}}{{{e^{{{ - {\omega _{1{\bf{k}}}}} \mathord{\left/
 {\vphantom {{ - {\omega _{1{\bf{k}}}}} {kT}}} \right.
 \kern-\nulldelimiterspace} {kT}}}} - 1}}} \right) =\\
&  =\frac{{B\left( {{\bf{k}},{\omega _{1{\bf{k}}}}} \right)}}{{2{\omega _{1{\bf{k}}}}}}\coth \left( {{{{\omega _{1{\bf{k}}}}} \mathord{\left/
 {\vphantom {{{\omega _{1{\bf{k}}}}} {2kT}}} \right.
 \kern-\nulldelimiterspace} {2kT}}} \right),
\end{split}
\end{equation}
given that $A\left( {{\bf{k}},{\omega _{1{\bf{k}}}}} \right) = A\left( {{\bf{k}}, - {\omega _{1{\bf{k}}}}} \right)$.

The spin correlations predominantly originate from the superexchange interaction of Cu atoms with oxygen atoms in between. Therefore, they are proportional to the hopping integrals ${t_{pd}}$ between copper and oxygen atoms located at the corners of the unit cells $\left( {{1 \mathord{\left/
 {\vphantom {1 2}} \right.
 \kern-\nulldelimiterspace} 2},{1 \mathord{\left/
 {\vphantom {1 2}} \right.
 \kern-\nulldelimiterspace} 2}} \right)$, $\left( {{1 \mathord{\left/
 {\vphantom {1 2}} \right.
 \kern-\nulldelimiterspace} 2}, - {1 \mathord{\left/
 {\vphantom {1 2}} \right.
 \kern-\nulldelimiterspace} 2}} \right)$, etc., and inversely proportional to the energy ${\Theta _L}$, $J \sim {{t_{pd}^2} \mathord{\left/
 {\vphantom {{t_{pd}^2} {{\Theta _L}}}} \right.
 \kern-\nulldelimiterspace} {{\Theta _L}}}$. The spin correlation function has a negative sign, indicating a tendency toward antiparallel alignment of spin moments.  The values of spin correlation functions, in particular ${C_{11}}$, strongly depend on the Coulomb parameters ${U'_d}$ and ${U'_p}$ and on their ratio. The smaller the ratio ${{{{U'}_d}} \mathord{\left/
 {\vphantom {{{{U'}_d}} {{{U'}_p}}}} \right.
 \kern-\nulldelimiterspace} {{{U'}_p}}}$, the higher the energy of the $p$-bands relative to the $d$-bands. The higher the energy of the $p$-bands, the larger the probability amplitude of finding a hole on oxygen orbitals and, consequently, the larger the matrix elements of quasiparticle transitions ${\gamma _p}\left( {nn'} \right)$ between the states $n$ and $n'$ with predominantly oxygen-orbital character.
The increase of these matrix elements leads to an enhancement of the quasiparticle hoppings $t\left( {mm',nn'} \right) = \gamma _d^ * \left( {mm'} \right){\gamma _p}\left( {nn'} \right){t_{pd}}$. As a result of the increase of $t\left( {mm',nn'} \right)$, the superexchange components
\begin{equation}
{J_L}\left( {mm',nn';ll',hh'} \right) \sim {{{t_{pd}}\left( {mm',nn'} \right){t_{pd}}\left( {ll',hh'} \right)} \mathord{\left/
 {\vphantom {{{t_{pd}}\left( {mm',nn'} \right){t_{pd}}\left( {ll',hh'} \right)} {{\Theta _L}}}} \right.
 \kern-\nulldelimiterspace} {{\Theta _L}}}
\label{eq:SC13}
\end{equation}
and the corresponding spin correlation functions increase in the region of Coulomb parameters with smaller ratios ${{{{U'}_d}} \mathord{\left/
 {\vphantom {{{{U'}_d}} {{{U'}_p}}}} \right.
 \kern-\nulldelimiterspace} {{{U'}_p}}}$.
Therefore, the largest spin correlation values are obtained for sets of Coulomb parameters with relatively large ${U'_p}$ compared with ${U'_d}$. Nevertheless, the magnitude of ${\Theta _L}$ also increases significantly at large absolute values of ${U'_d}$. The increase in the magnitude of components ${J_L}\left( {mm',nn';ll',hh'} \right)$ at large ${U'_d}$ is partially compensated due to the competition between the energy parameters in the numerator and denominator of the superexchange constant.

The concentration dependence of spin-spin correlation functions at ${U'_d} = 7$ and ${U'_d} = 4.5$ eV is shown in Fig.~\ref{fig:KK_I}d. It can be seen that the absolute value of the correlation function decreases with increasing $x$, qualitatively reproducing the tendency toward weakening of spin correlations with doping known for high-$T_c$ cuprates. For Coulomb parameters belonging to region (II), the dependence of spin correlations on distance differs from the corresponding dependence in region (I). The largest value is obtained for the correlation function ${C_{01}}$ between spins in the nearest-neighbor clusters. The absolute values of $\left| {{C_{01}}} \right|$ ($\sim 0.01$) in the region (II) are much smaller than the absolute values of ${C_{11}}$ ($\sim 0.1$) in the region (I). The predominance of the spin correlator ${C_{01}}$ magnitude over those for more distant neighbors in region (II) is most likely related to the fact that the top of the valence band is formed by pure $d$-orbitals. $dd$-hopping processes contribute to the superexchange mechanism, and these hopping amplitudes have the largest values for nearest neighbors. This correlation function also has a negative sign, reflecting the tendency toward antiferromagnetic ordering.  The decrease of the correlation-function magnitude with distance is much weaker than in region (I). In region (II), the spin correlation functions ${C_{22}}$ and ${C_{03}}$ are only about three times smaller than the maximum value of ${C_{01}}$.

%\clearpage
%\begin{center}
%    \textbf{\Large Supplementary Material for "CuO monolayer electronic structure: evolution with doping depending on Coulomb interaction parameters"}
%\end{center}
%\vspace{1em}
\clearpage
\onecolumn
\begin{center}
    \textbf{\Large Supplementary Material for "CuO monolayer electronic structure: evolution with doping depending on Coulomb interaction parameters"}
\end{center}
\vspace{1.5em}

% Сброс счётчиков и добавление префикса S
\setcounter{equation}{0}
\setcounter{figure}{0}
\setcounter{table}{0}
\setcounter{section}{0}
\setcounter{page}{1}

\renewcommand{\theequation}{S\arabic{equation}}
\renewcommand{\thefigure}{S\arabic{figure}}
\renewcommand{\thetable}{S\arabic{table}}
\renewcommand{\thesection}{S\arabic{section}}

\section{Band structure for region (II)}\label{sec:bands_II}
\begin{figure}[htb!]
\includegraphics[width=0.9\linewidth]{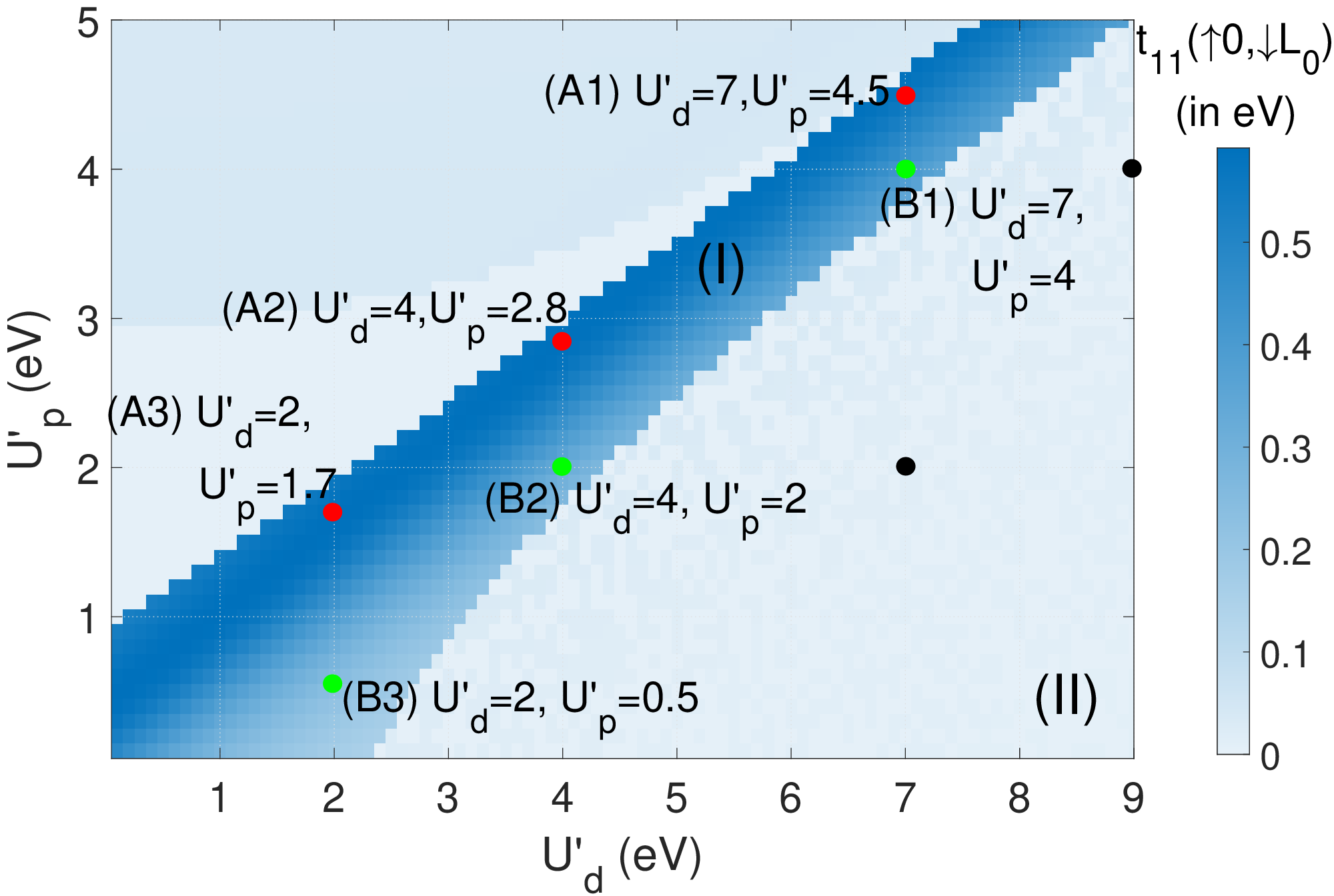}
\caption{\label{fig:S1} (Color online) Map of the quasiparticle hopping integral ${t_{11}}\left( {\sigma 0,\bar \sigma {L_0}} \right)$ magnitude, where $L_0$ is the ground two-hole cluster eigenstate, in the space of Coulomb parameters ${U'_d}$ and ${U'_p}$. Black dots are the points for which a comparison of the bands structure is provided in the Fig.~\ref{fig:S2}. Red dots are the points for which a comparison of the bands structure is provided in the Fig.~\ref{fig:S3}. Green dots are the points for which a comparison of the bands structure is provided in the Fig.~\ref{fig:S4}.}
\end{figure}

\begin{figure*}
\includegraphics[width=0.45\linewidth]{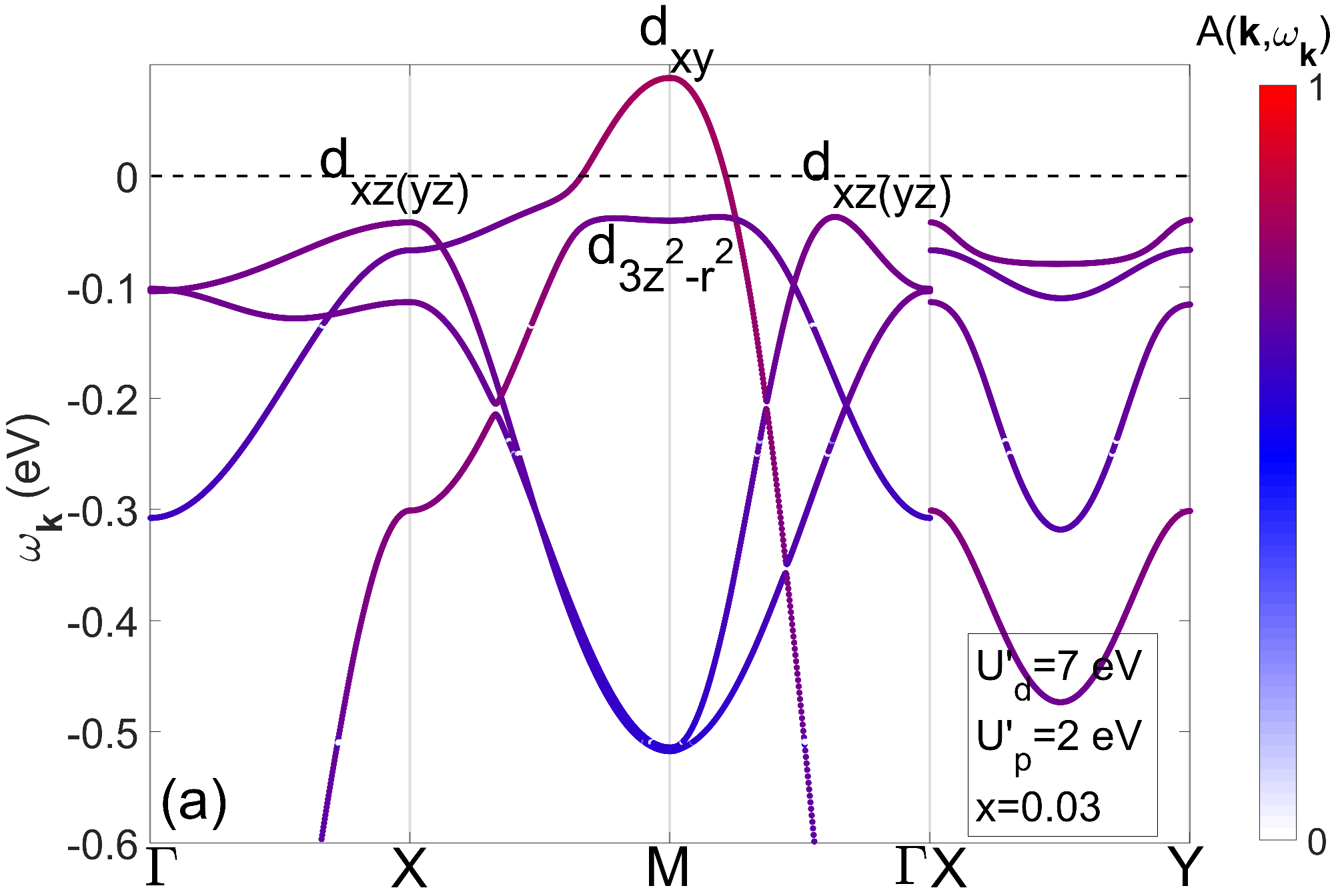}
\includegraphics[width=0.45\linewidth]{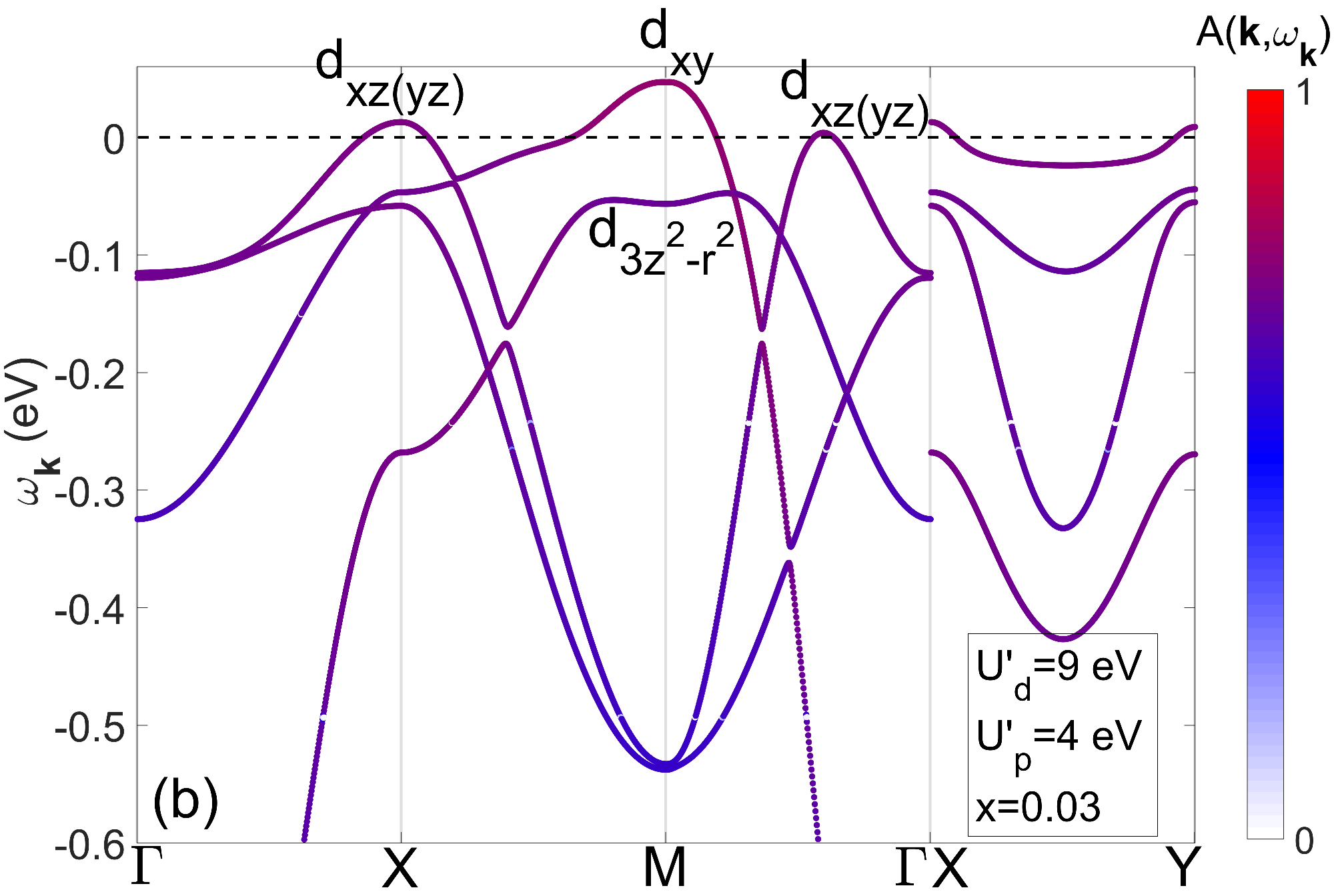}
\caption{\label{fig:S2} (Color online) Band structure of quasiparticle excitations in a CuO monolayer at two points of the region (II): (a) $U'_d = 7$ eV, $U'_p = 2$ eV, (b) $U'_d = 9$ eV, $U'_p = 4$ eV.  The color scale indicates the total the spectral density $A\left( {{\bf{k}},{\omega _{\bf{k}}}} \right)$ at the wave vector ${\bf{k}}$ and energy ${\omega _{\bf{k}}}$.}
\end{figure*}

Fig.~\ref{fig:S2}a,b provides a comparison of the band structures with the dispersion of the similar type in two different points of the region (II) of the Fig.~\ref{fig:t11map} in the main article. The top of the valence band is formed by the same ${d_{xy}}$, ${d_{3{z^2} - {r^2}}}$, ${d_{xz}}$, ${d_{yz}}$ orbitals which occupy the same regions of momentum space, and their dispersions remain practically unchanged. There are some shifts of individual bands relative to one another and to the Fermi level, but the overall band structures are very similar.  
\section{Band structure for region (I)}\label{sec:bands_I}

\begin{figure*}
\includegraphics[width=0.3\linewidth]{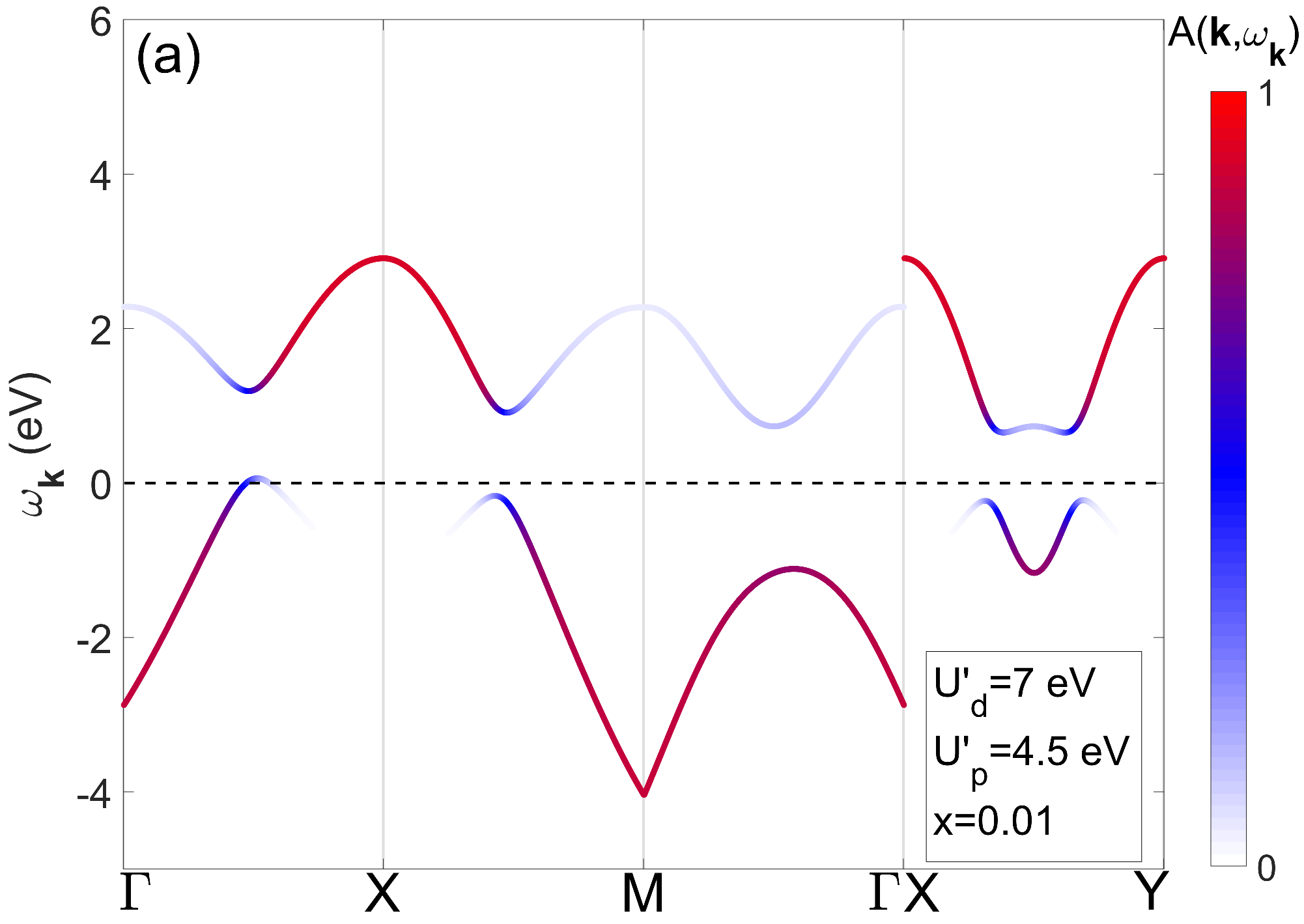}
\includegraphics[width=0.3\linewidth]{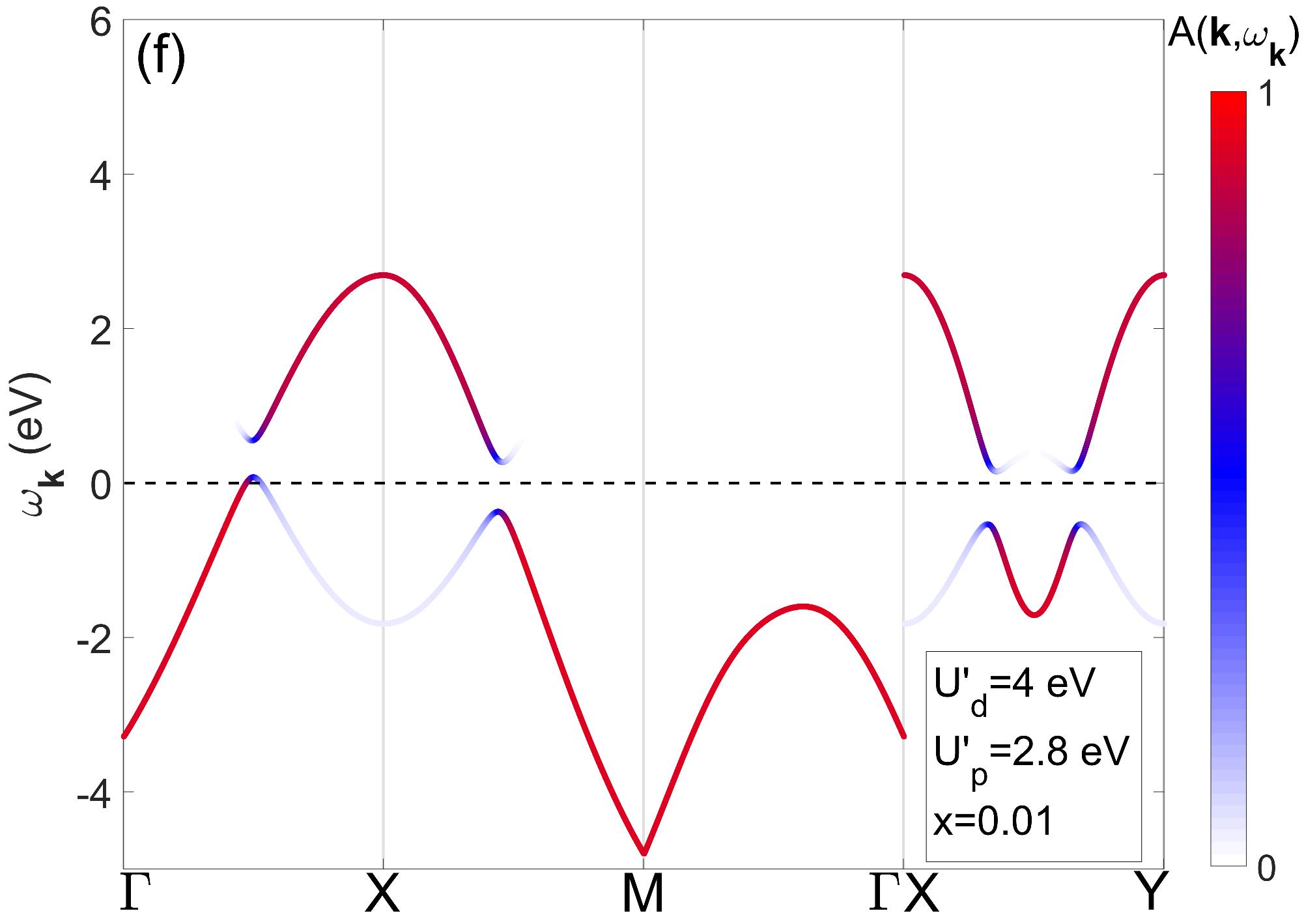}
\includegraphics[width=0.3\linewidth]{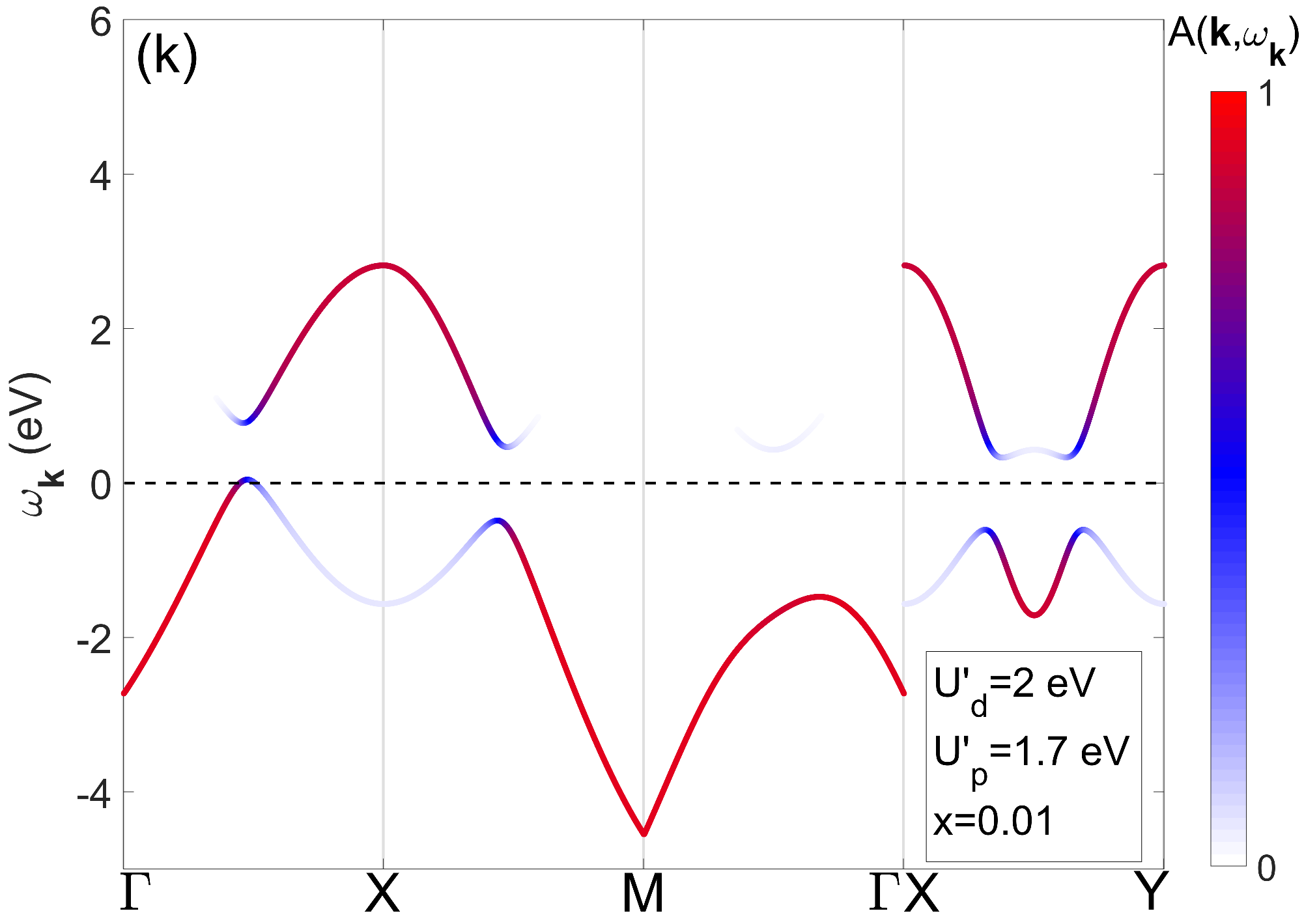}
\includegraphics[width=0.3\linewidth]{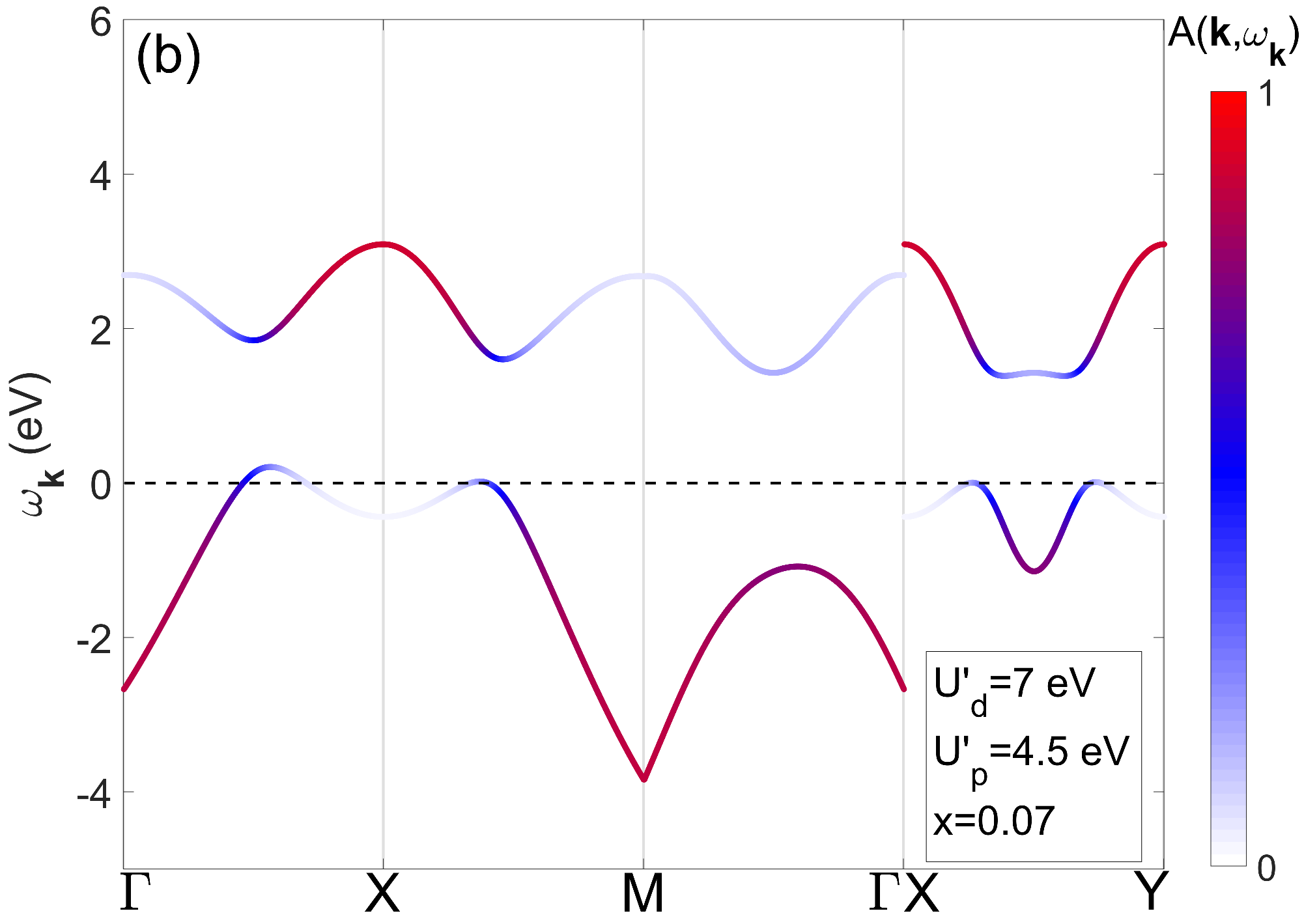}
\includegraphics[width=0.3\linewidth]{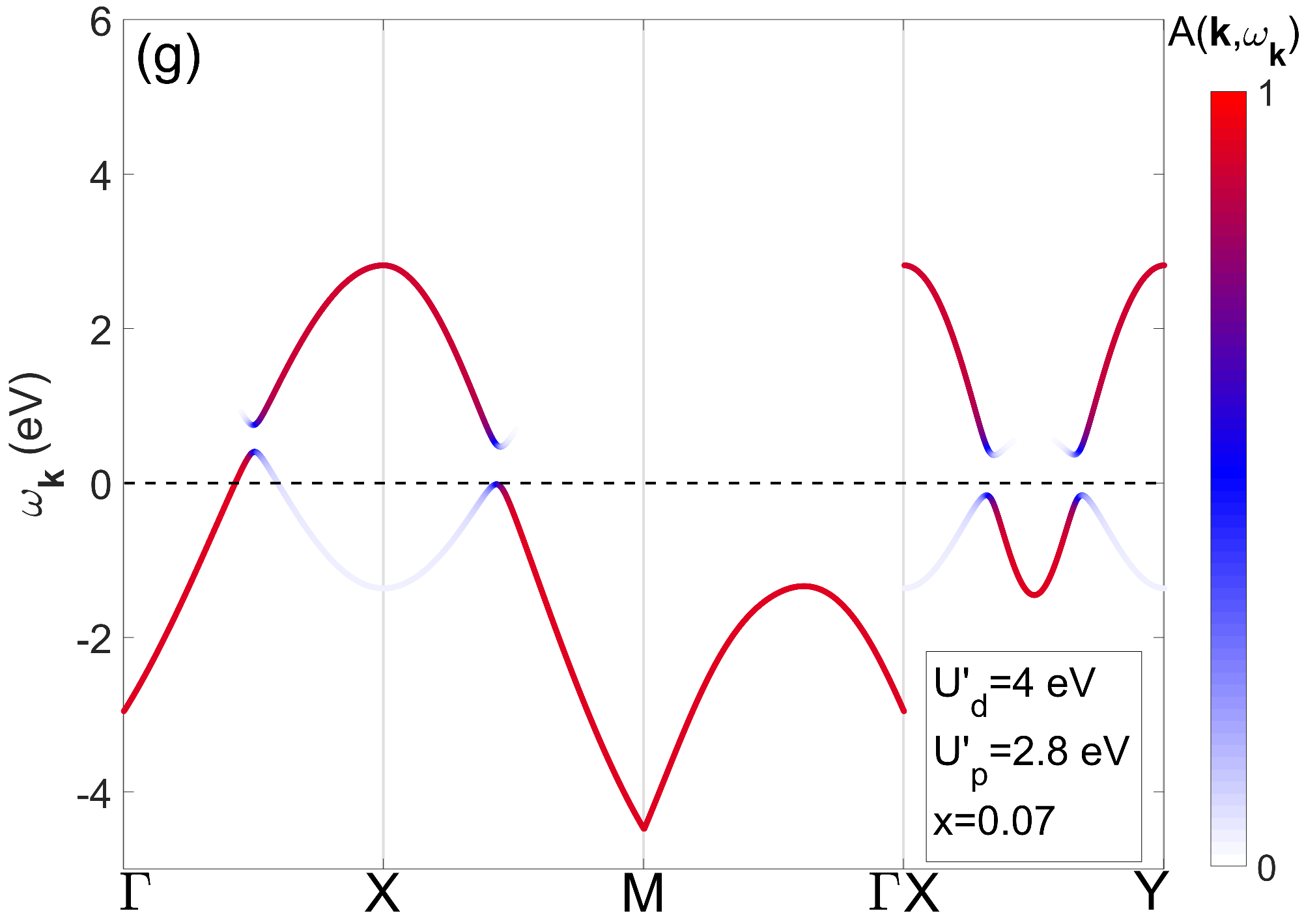}
\includegraphics[width=0.3\linewidth]{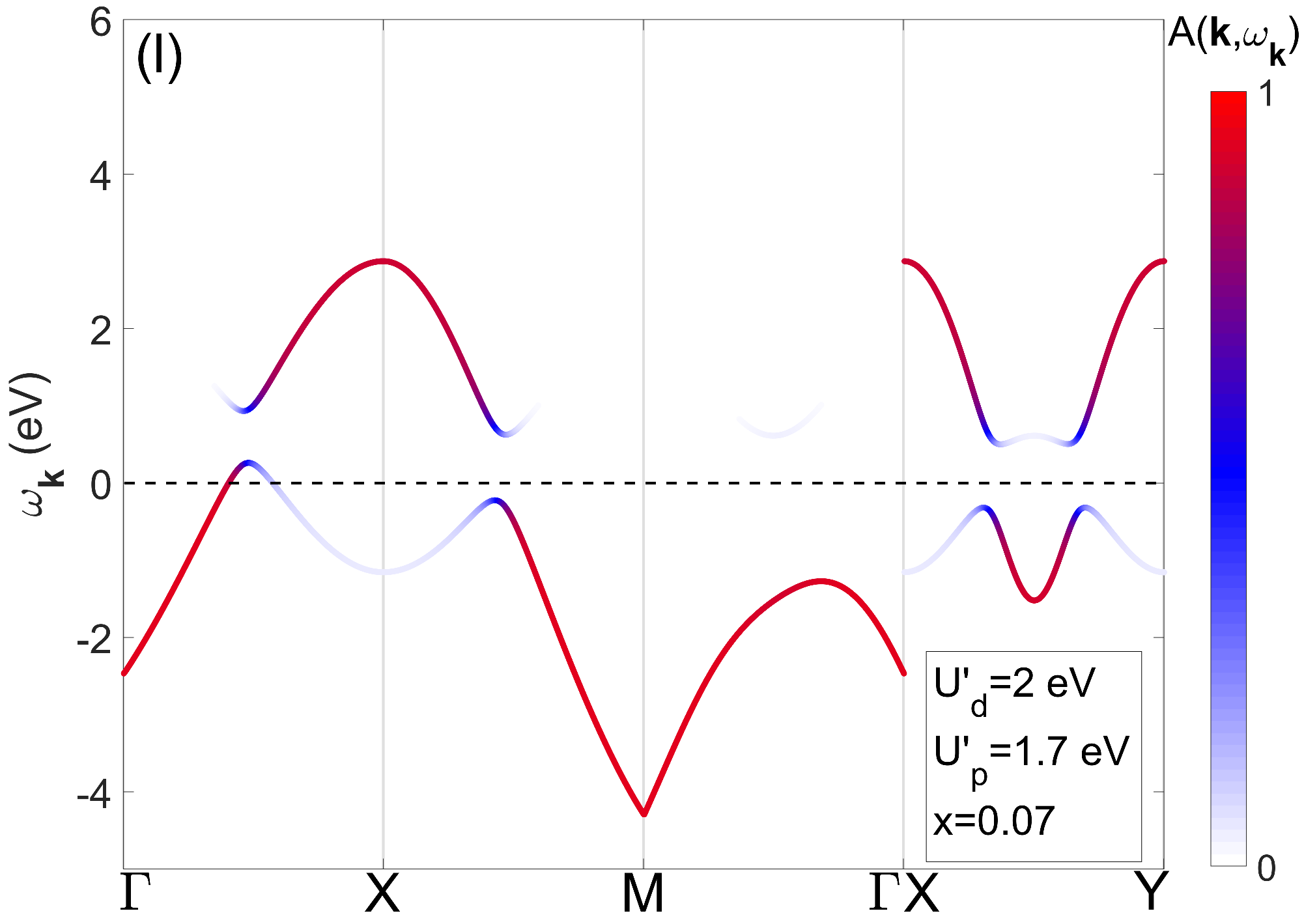}
\includegraphics[width=0.3\linewidth]{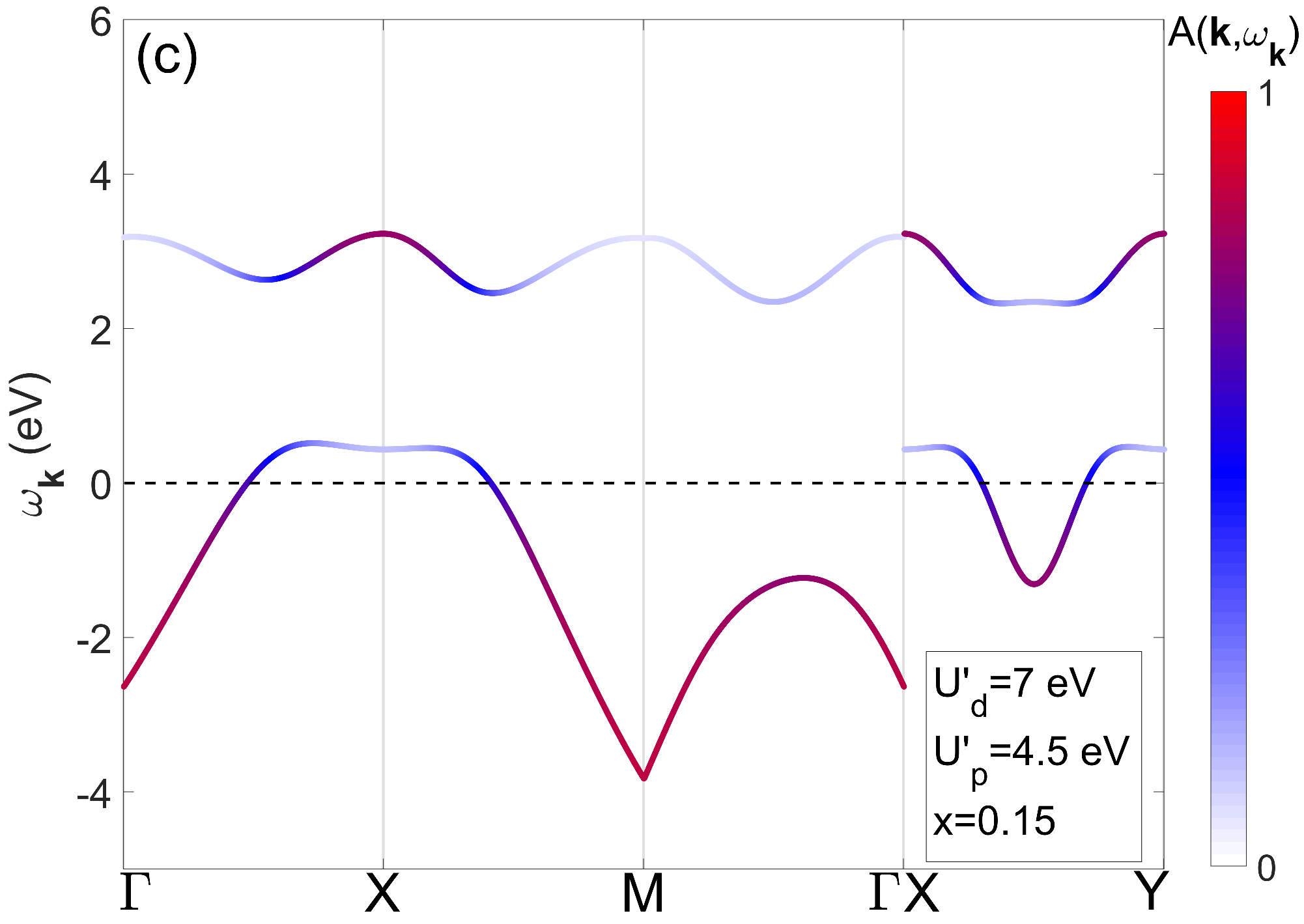}
\includegraphics[width=0.3\linewidth]{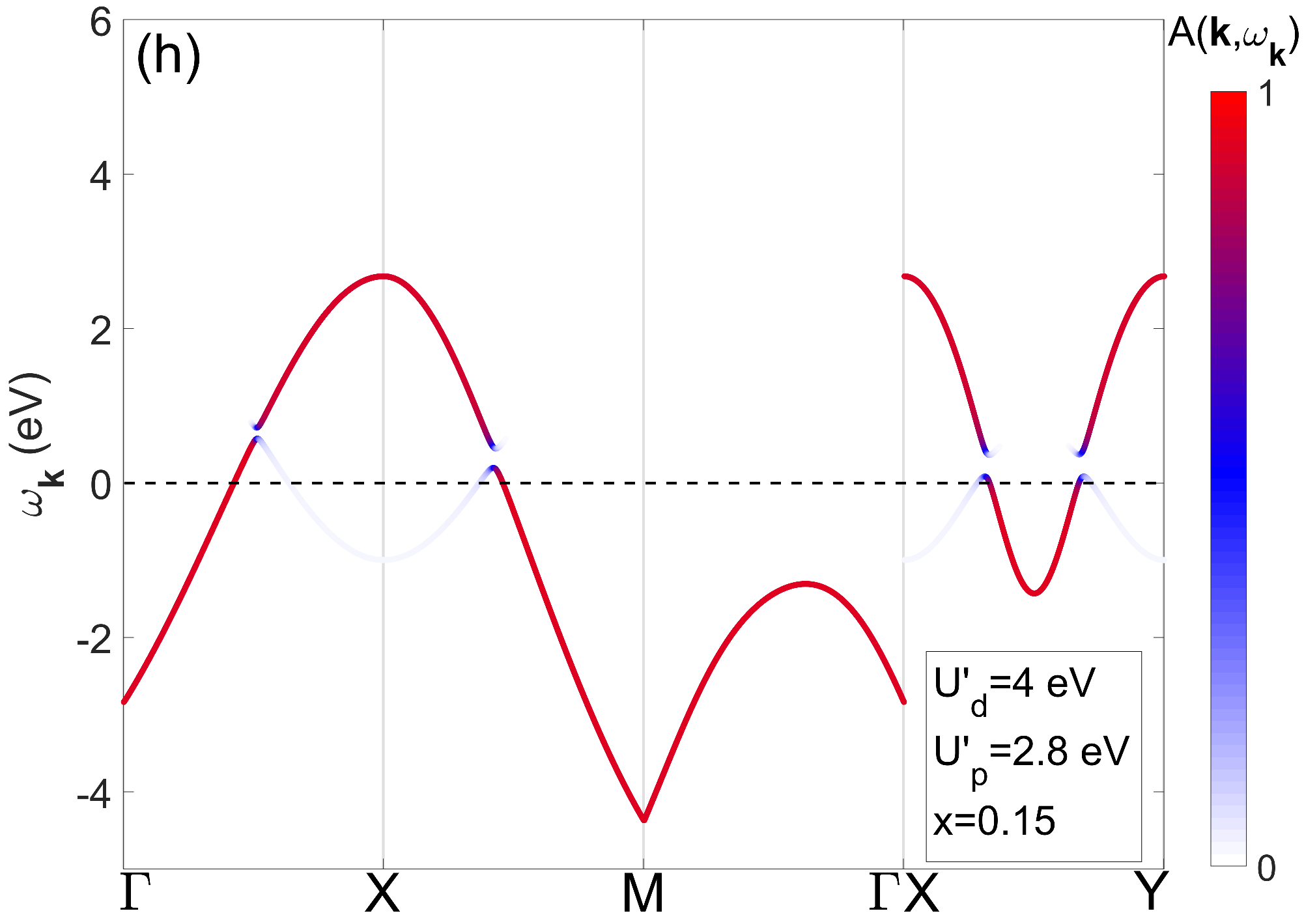}
\includegraphics[width=0.3\linewidth]{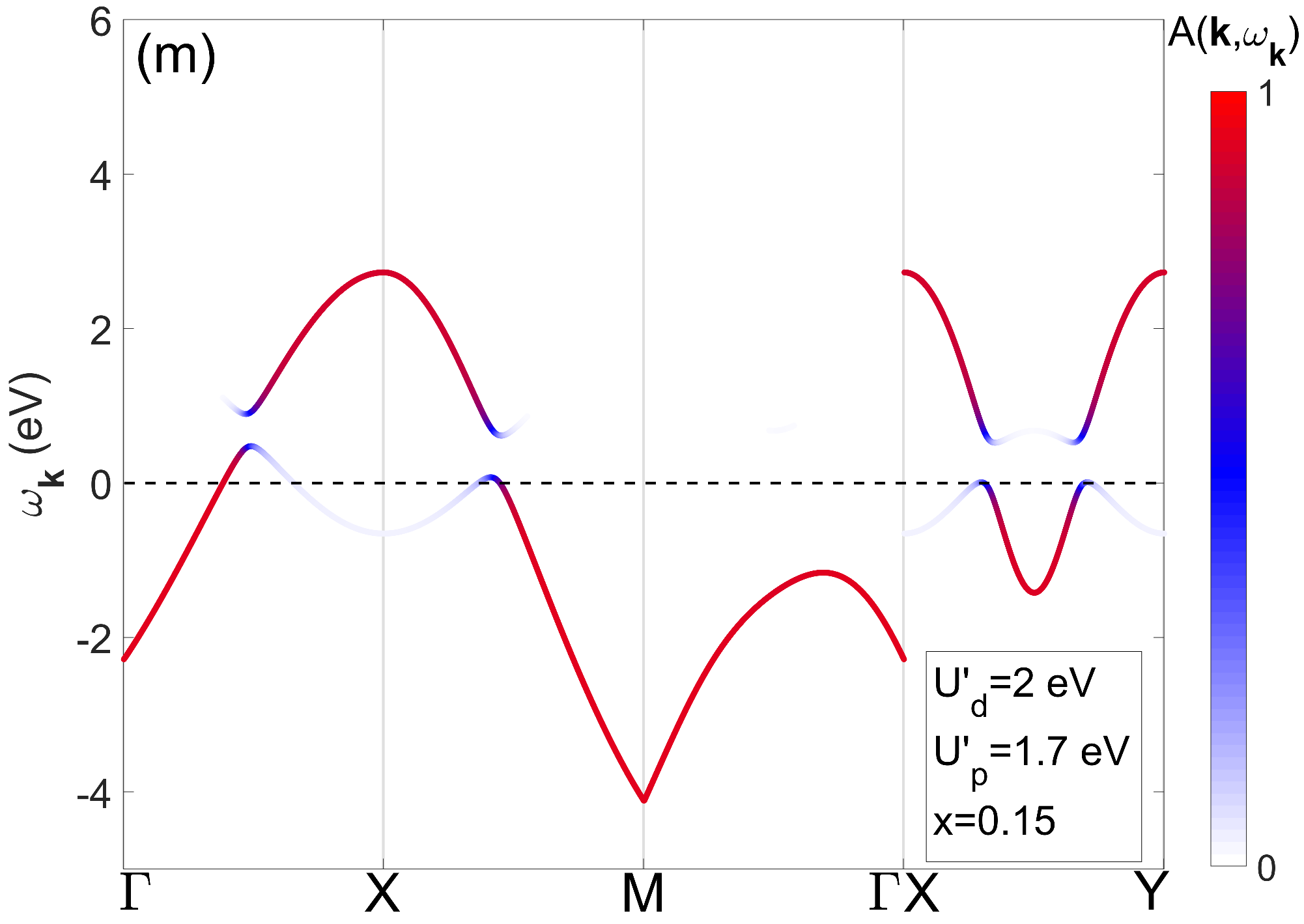}
\includegraphics[width=0.3\linewidth]{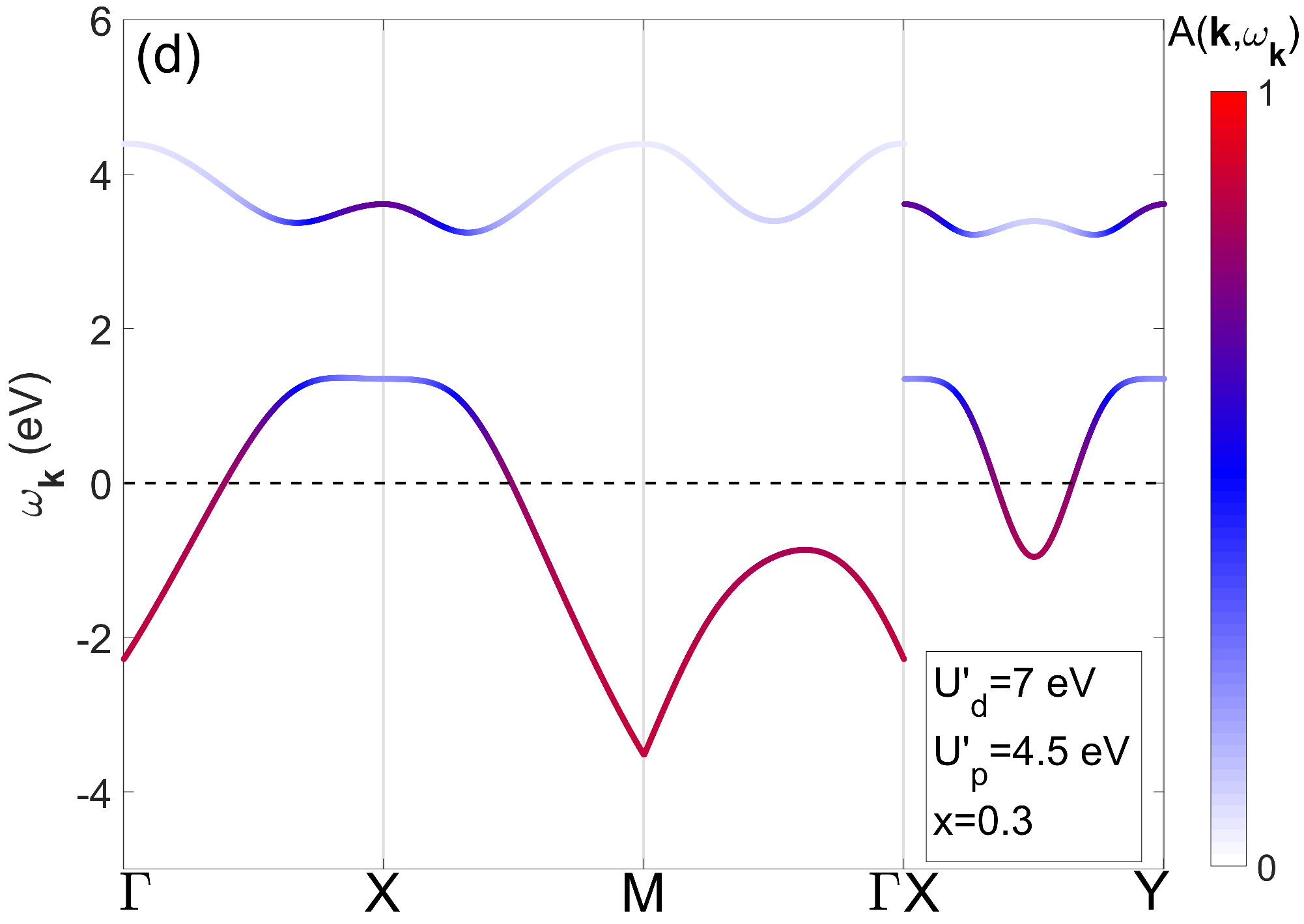}
\includegraphics[width=0.3\linewidth]{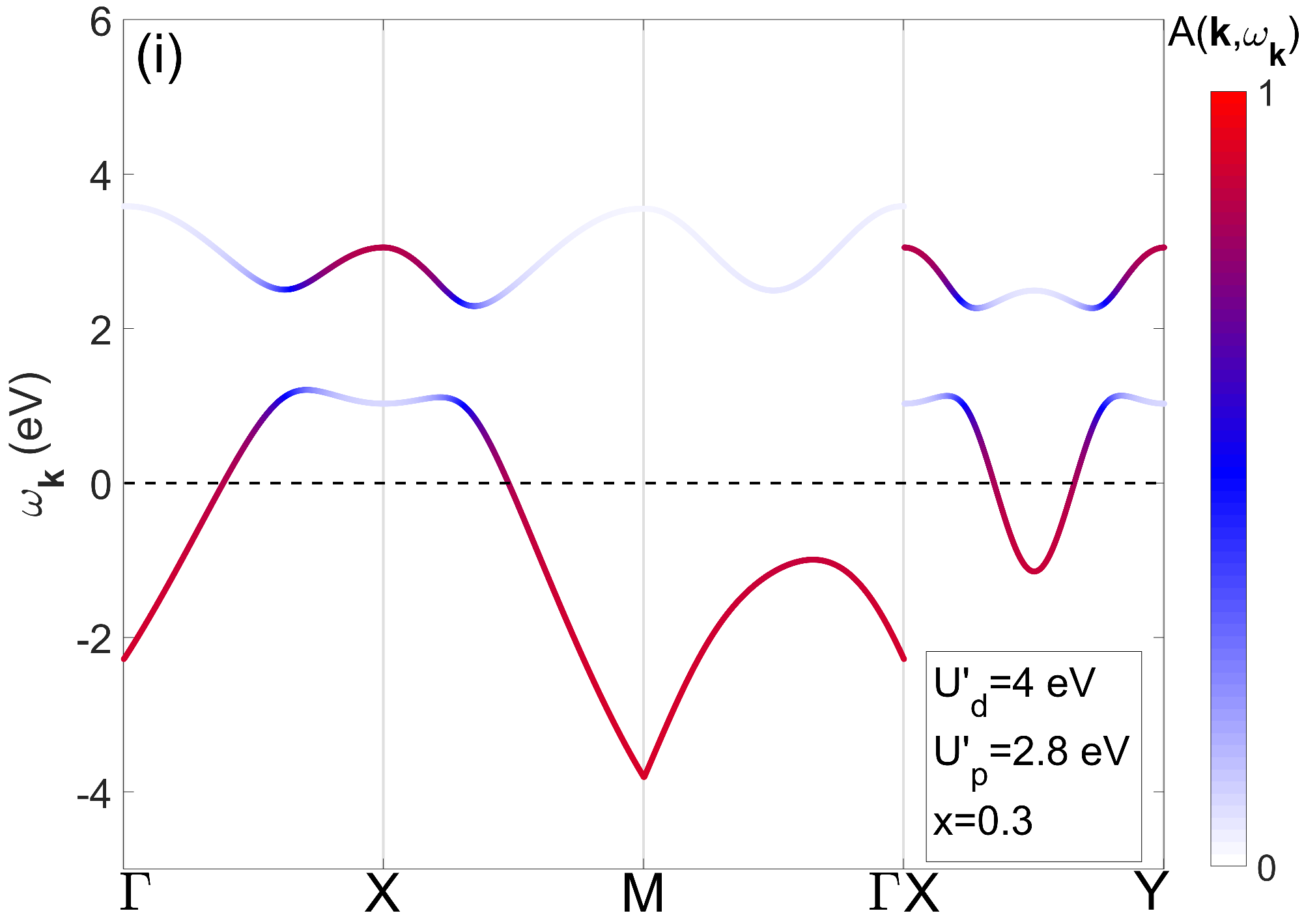}
\includegraphics[width=0.3\linewidth]{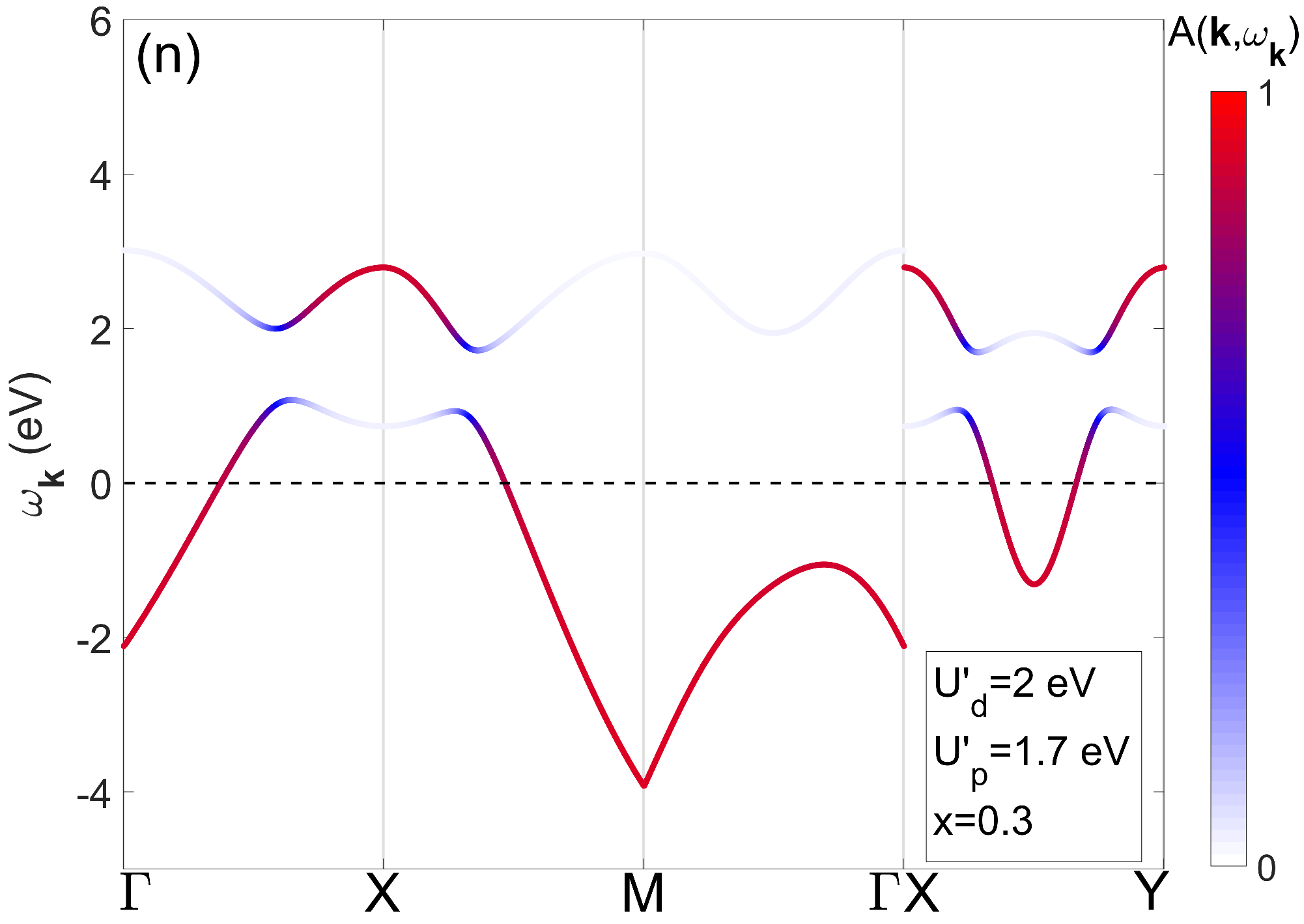}
\includegraphics[width=0.3\linewidth]{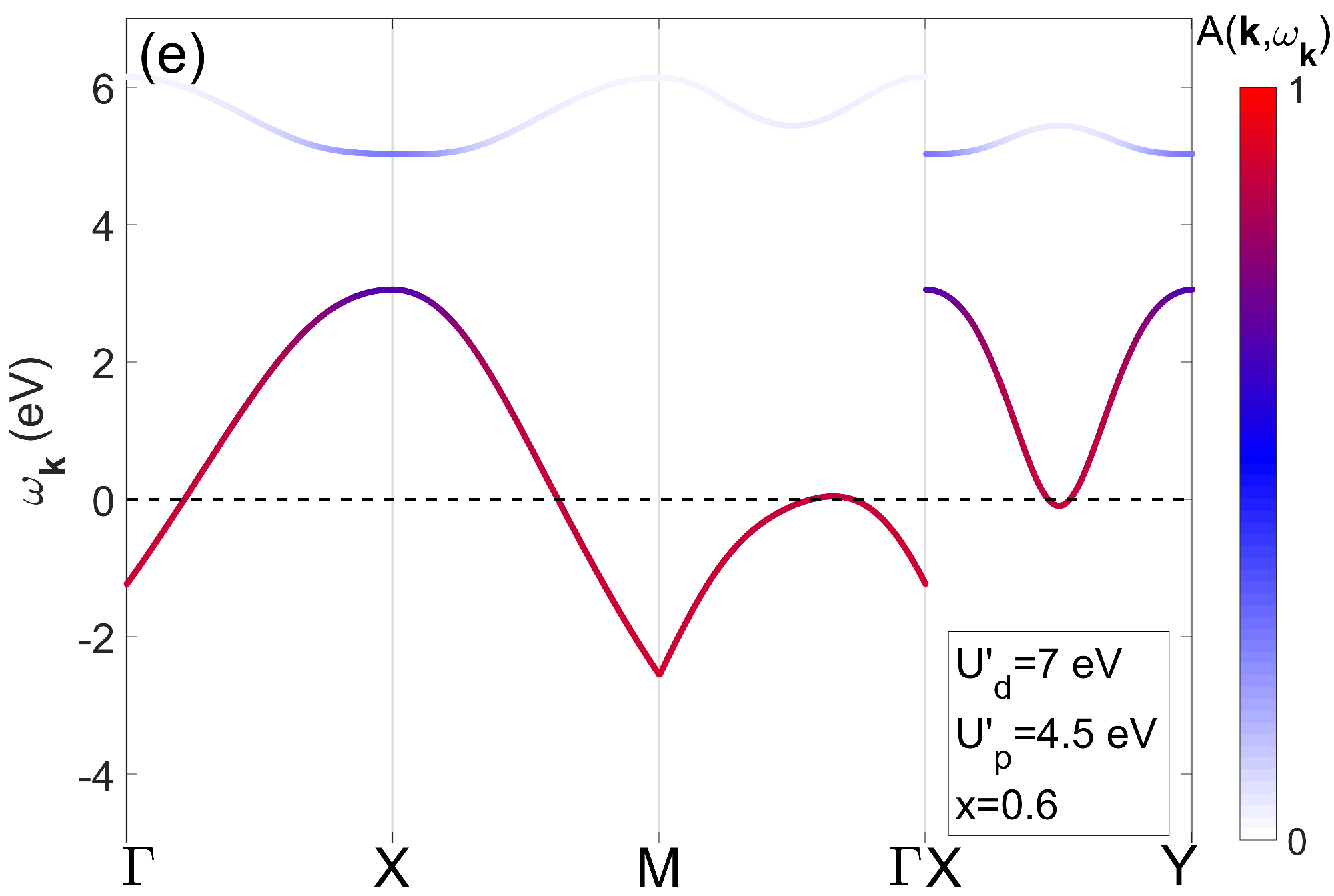}
\includegraphics[width=0.3\linewidth]{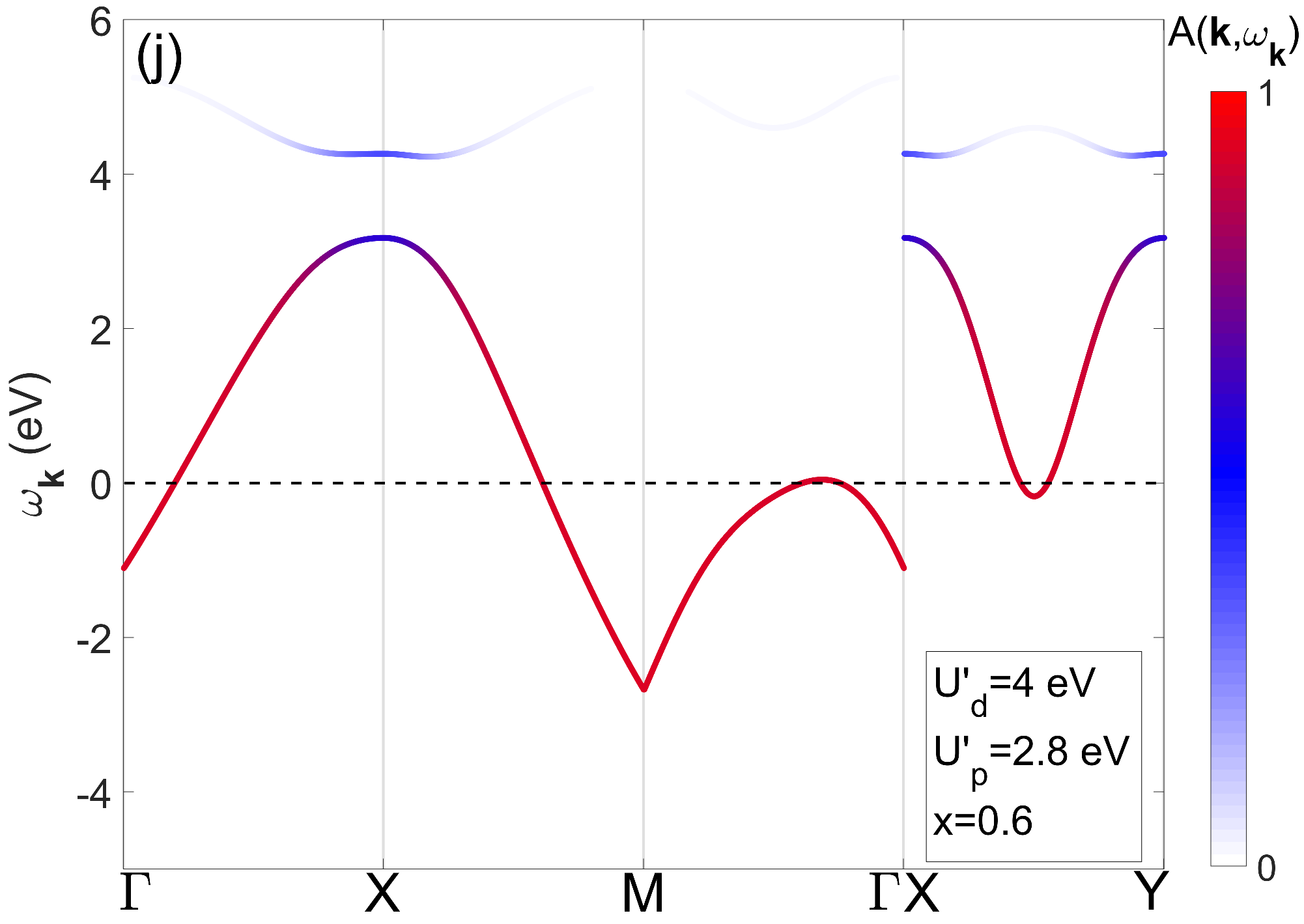}
\includegraphics[width=0.3\linewidth]{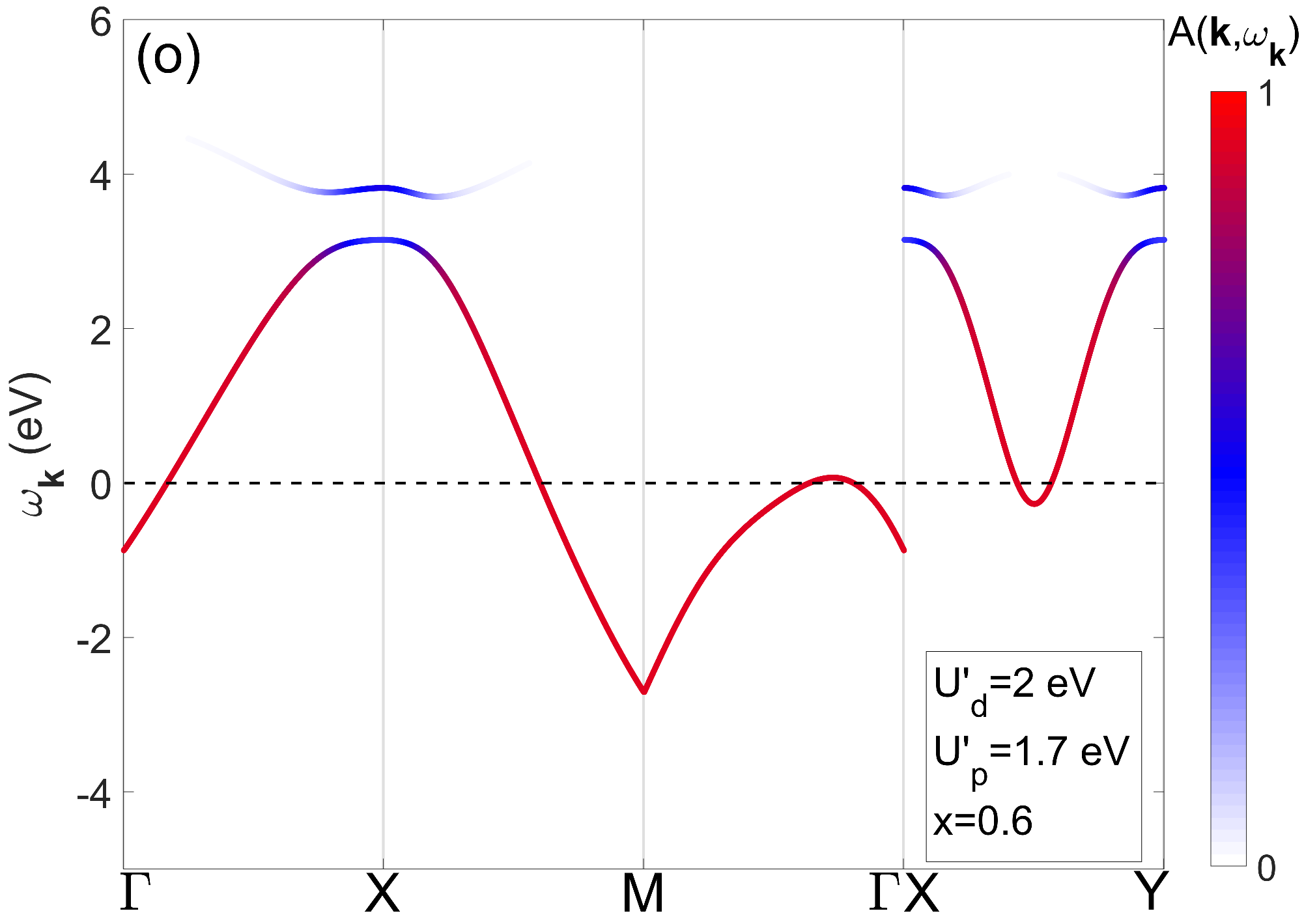}
\caption{\label{fig:S3} (Color online) Band structure of quasiparticle excitations in a CuO monolayer at the points (A1) $U'_d = 7$ eV, $U'_p = 4.5$ eV, (A2) $U'_d = 4$ eV, $U'_p = 2.8$ eV, (A3) $U'_d = 2$ eV, $U'_p = 1.7$ eV at hole concentrations $x=0.01$ (a,f,k), $0.07$ (b,g,l), $0.15$ (c,h,m), $0.3$ (d,i,n), $0.6$ (e,j,o). The color scale indicates the total the spectral density $A\left( {{\bf{k}},{\omega _{\bf{k}}}} \right)$ at the wave vector ${\bf{k}}$ and energy ${\omega _{\bf{k}}}$.}
\end{figure*}
Fig.~\ref{fig:S3} provides the band structures with the dispersion of the similar type characterized by the effects of the spin correlations in three points of the region (I) of the Fig. 4 in the main article. For various sets of Coulomb parameters, the dispersion relation has a similar form with dispersion at the point (A) of the main article (first column of subfigures in Fig.~\ref{fig:S3}a,b,c,d,e), although the magnitude of the band gap decreases significantly as the Coulomb parameters are reduced. It is seen that effects of the spin correlations prevents up to higher concentrations $x=0.15$ (Fig.~\ref{fig:S3}h,m) and $x=0.3$ (Fig.~\ref{fig:S3}l,n) at smaller $U'_d$ and $U'_p$.

\begin{figure*}
\includegraphics[width=0.3\linewidth]{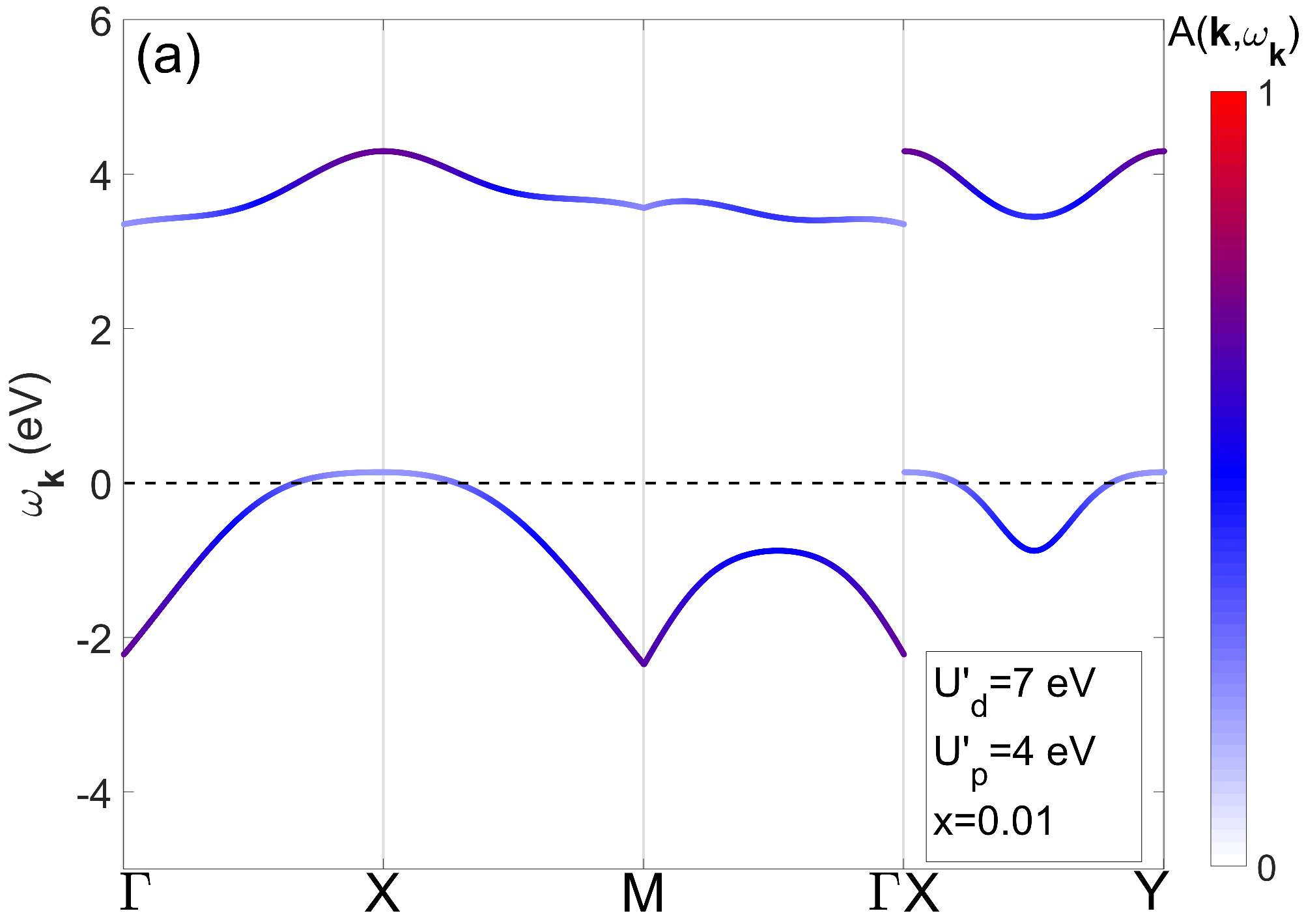}
\includegraphics[width=0.3\linewidth]{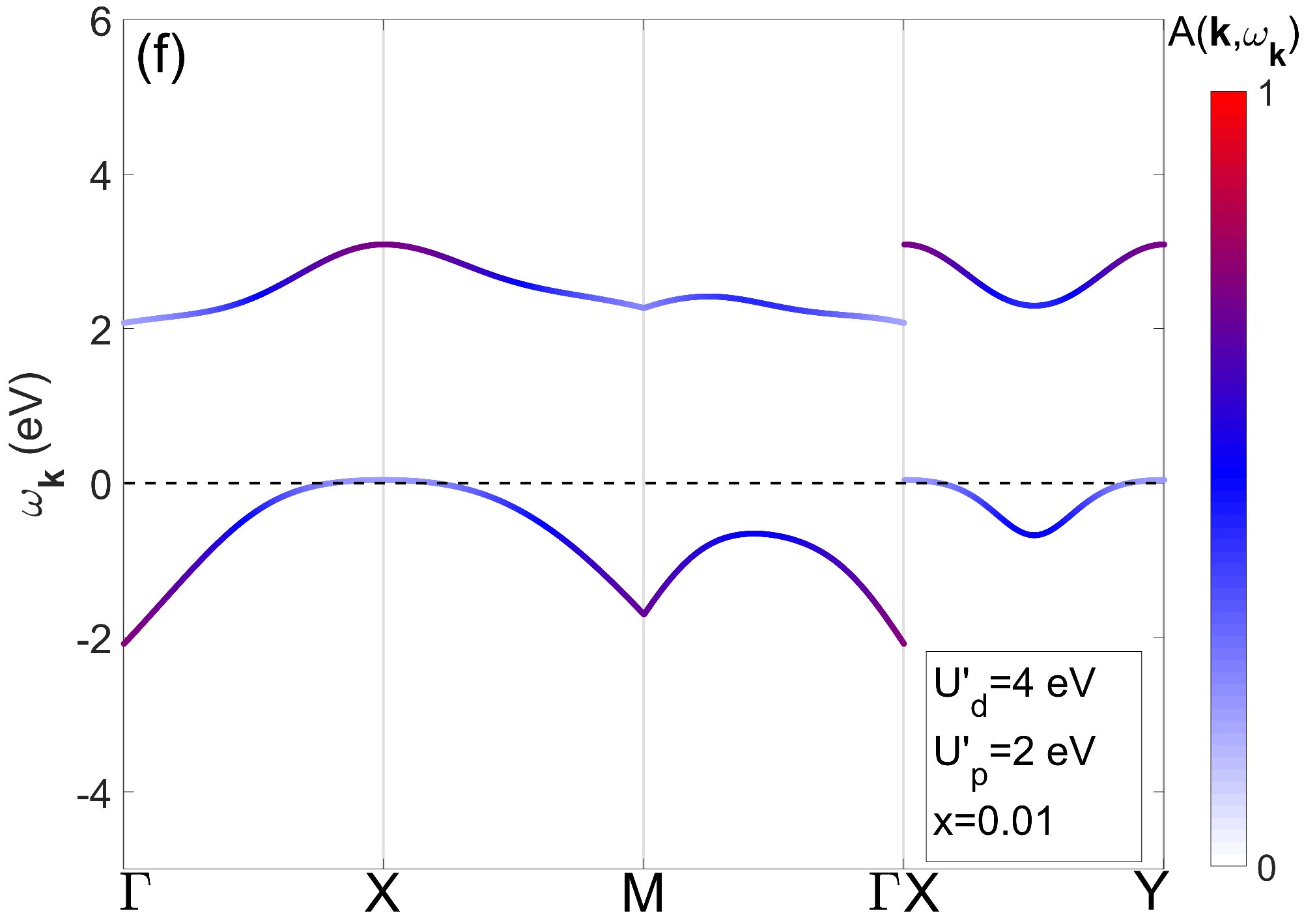}
\includegraphics[width=0.3\linewidth]{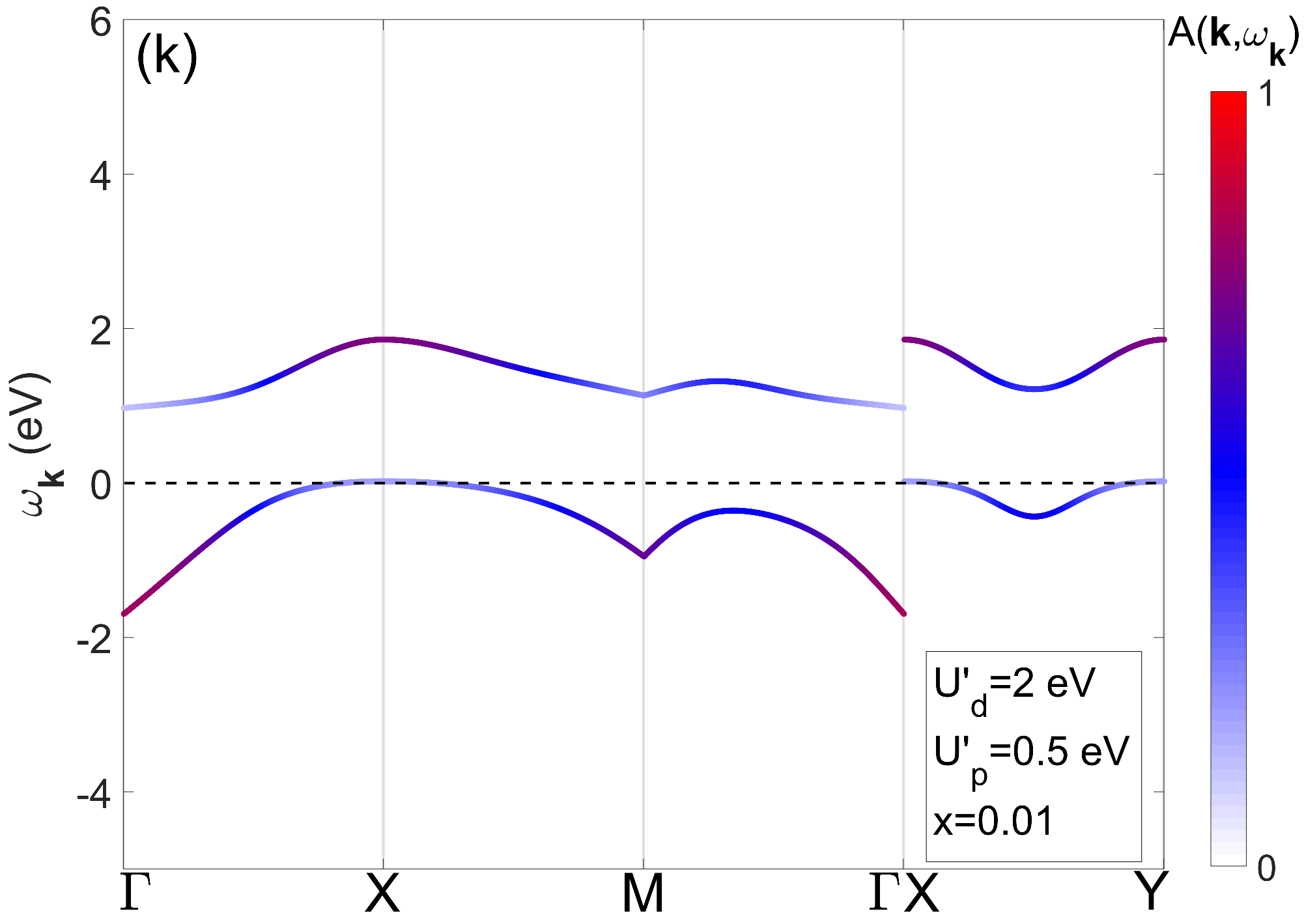}
\includegraphics[width=0.3\linewidth]{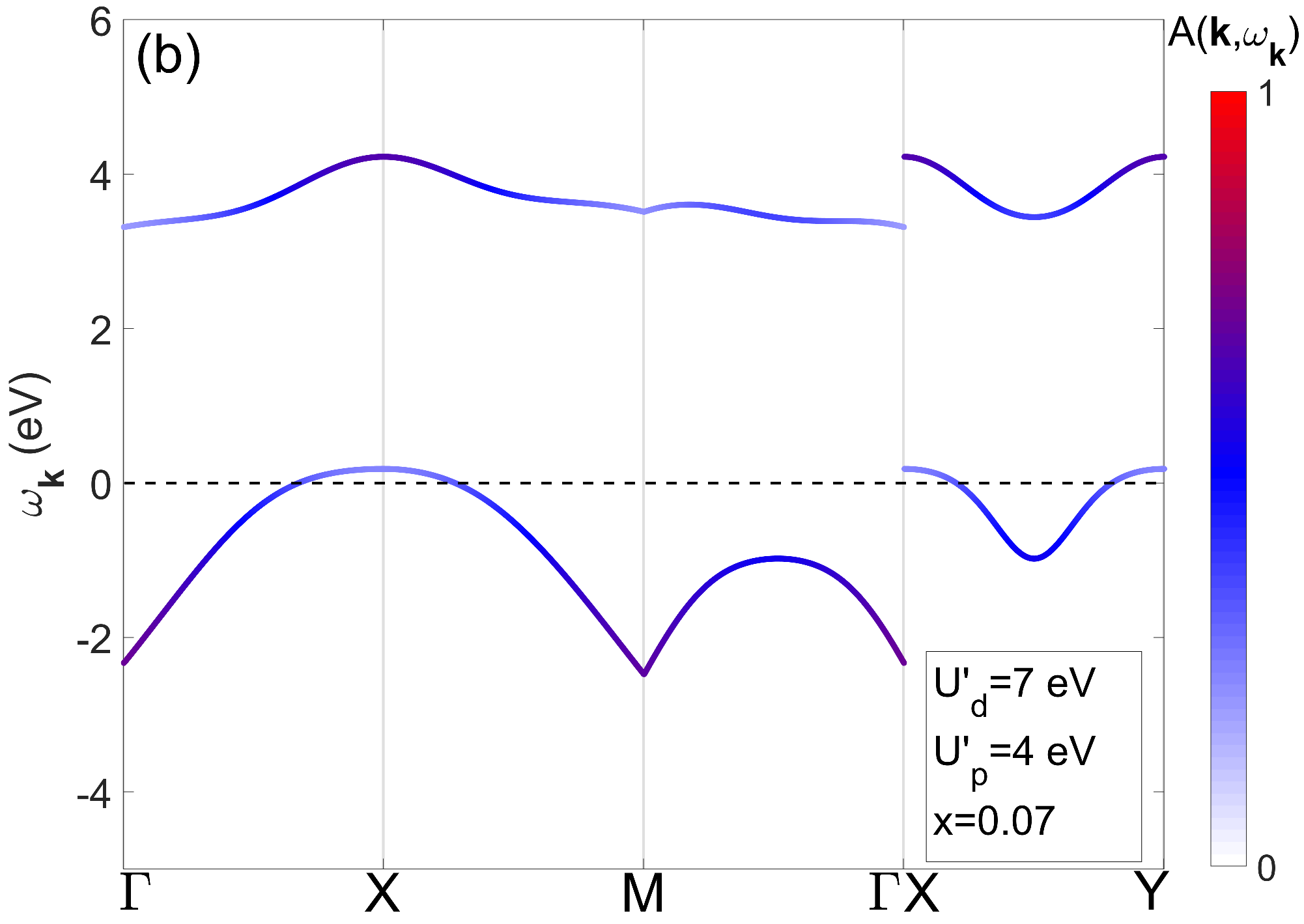}
\includegraphics[width=0.3\linewidth]{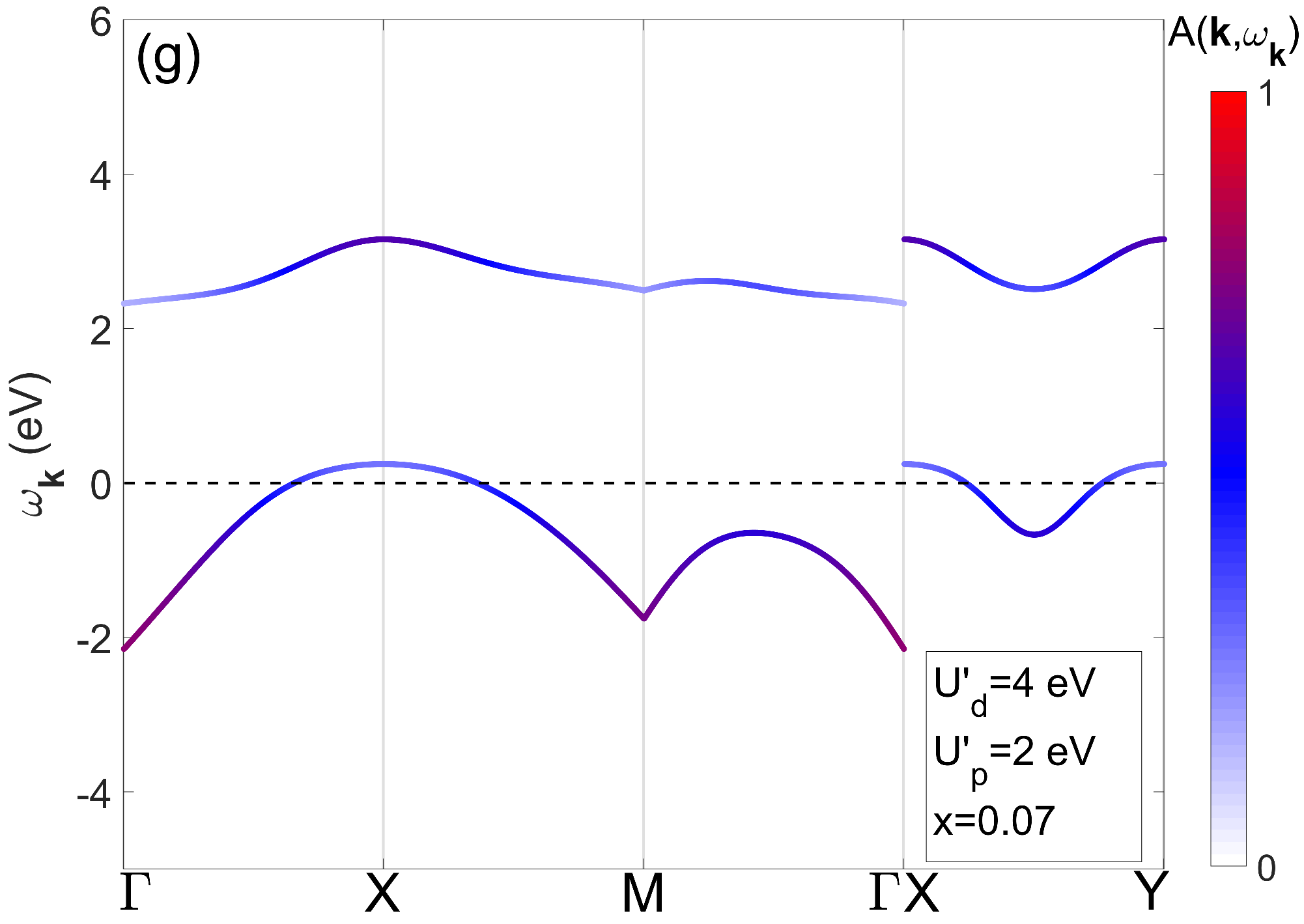}
\includegraphics[width=0.3\linewidth]{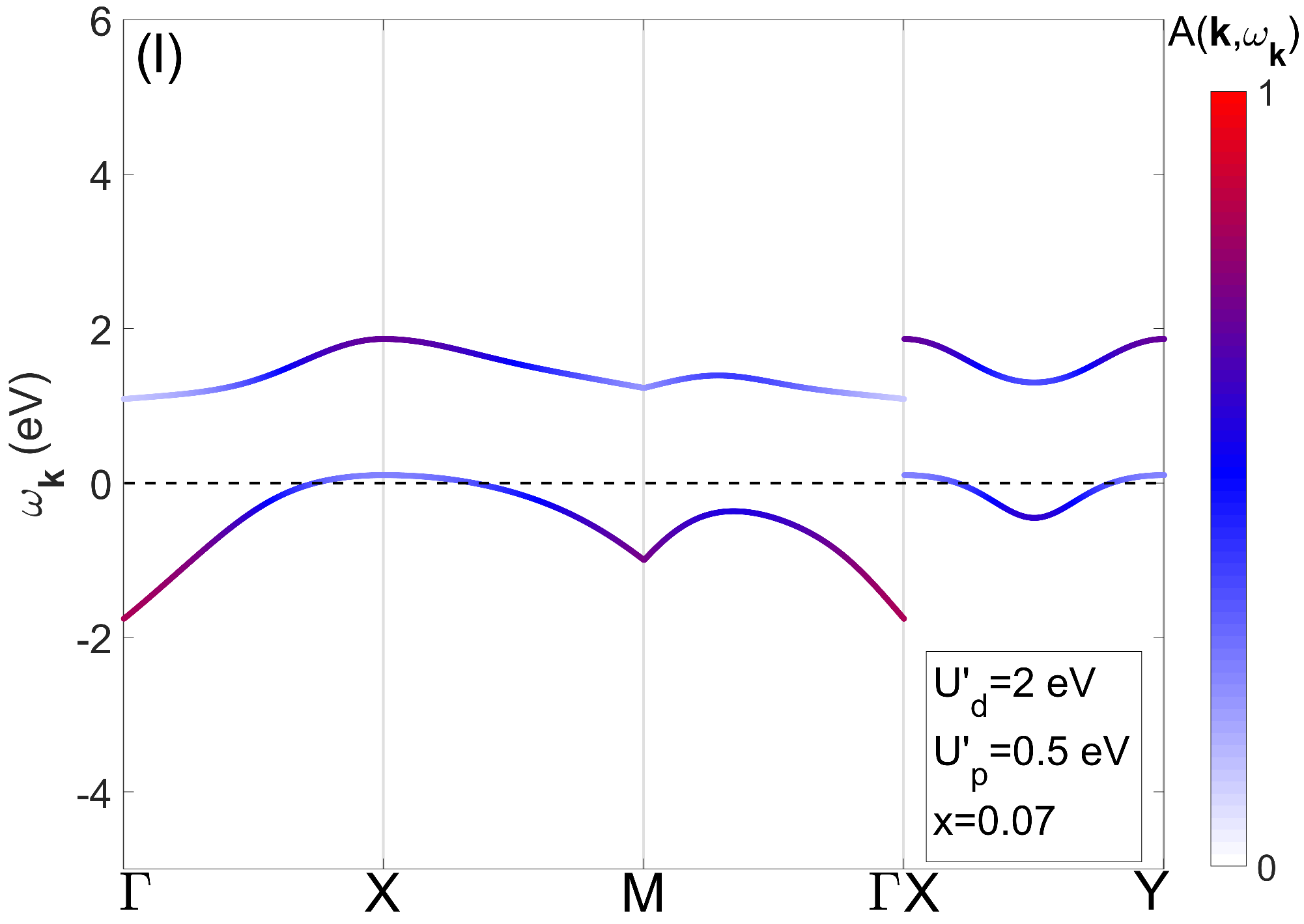}
\includegraphics[width=0.3\linewidth]{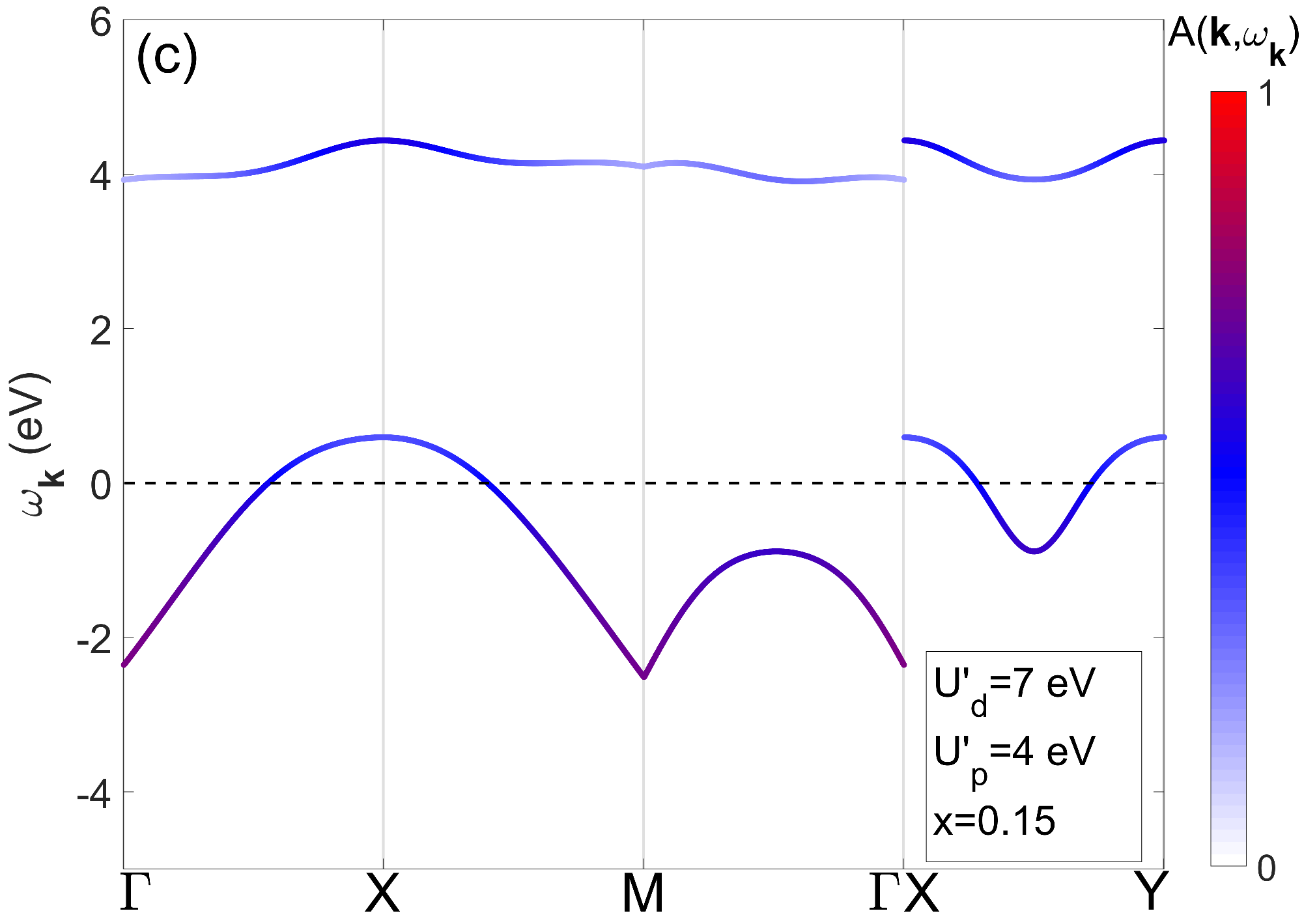}
\includegraphics[width=0.3\linewidth]{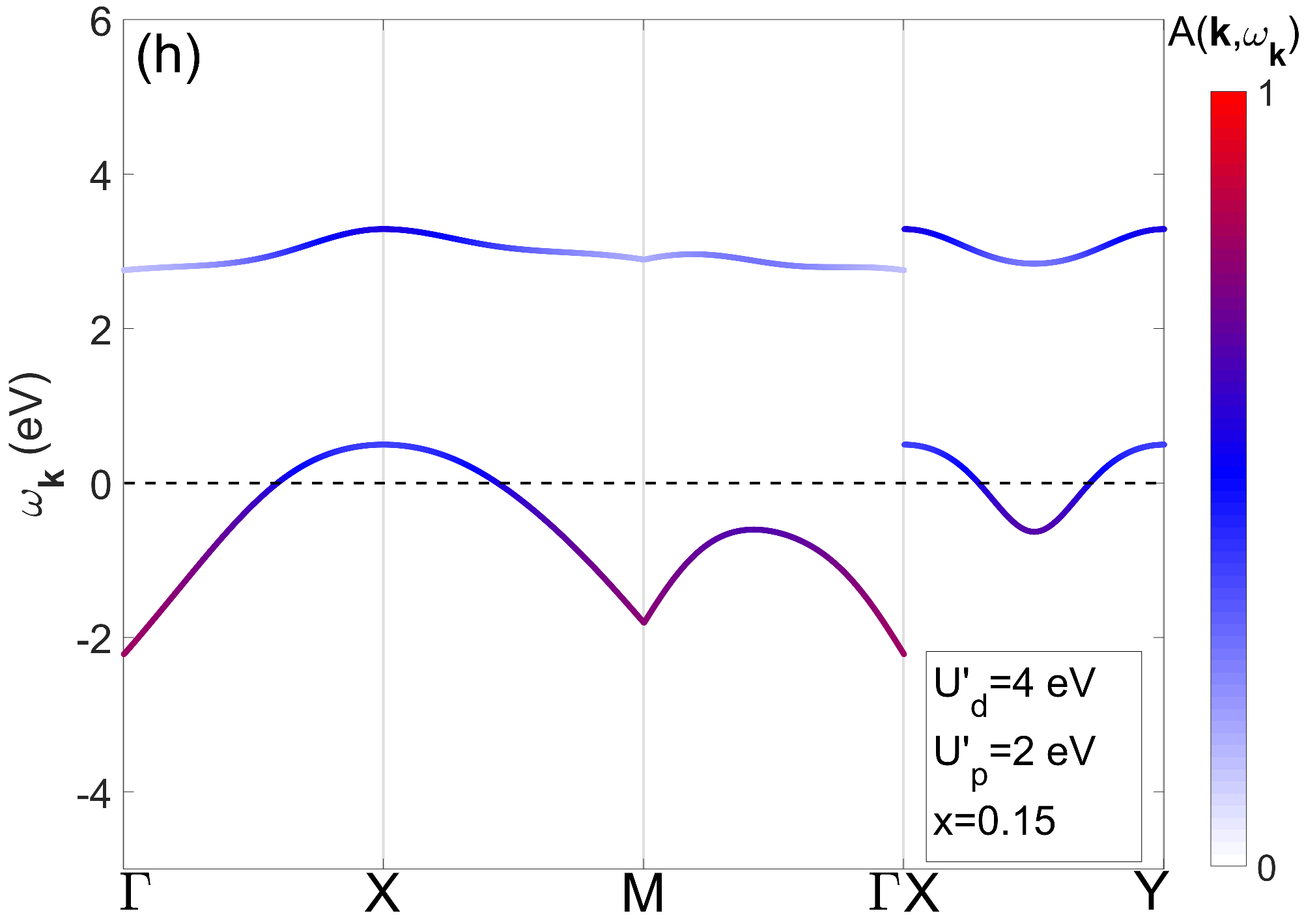}
\includegraphics[width=0.3\linewidth]{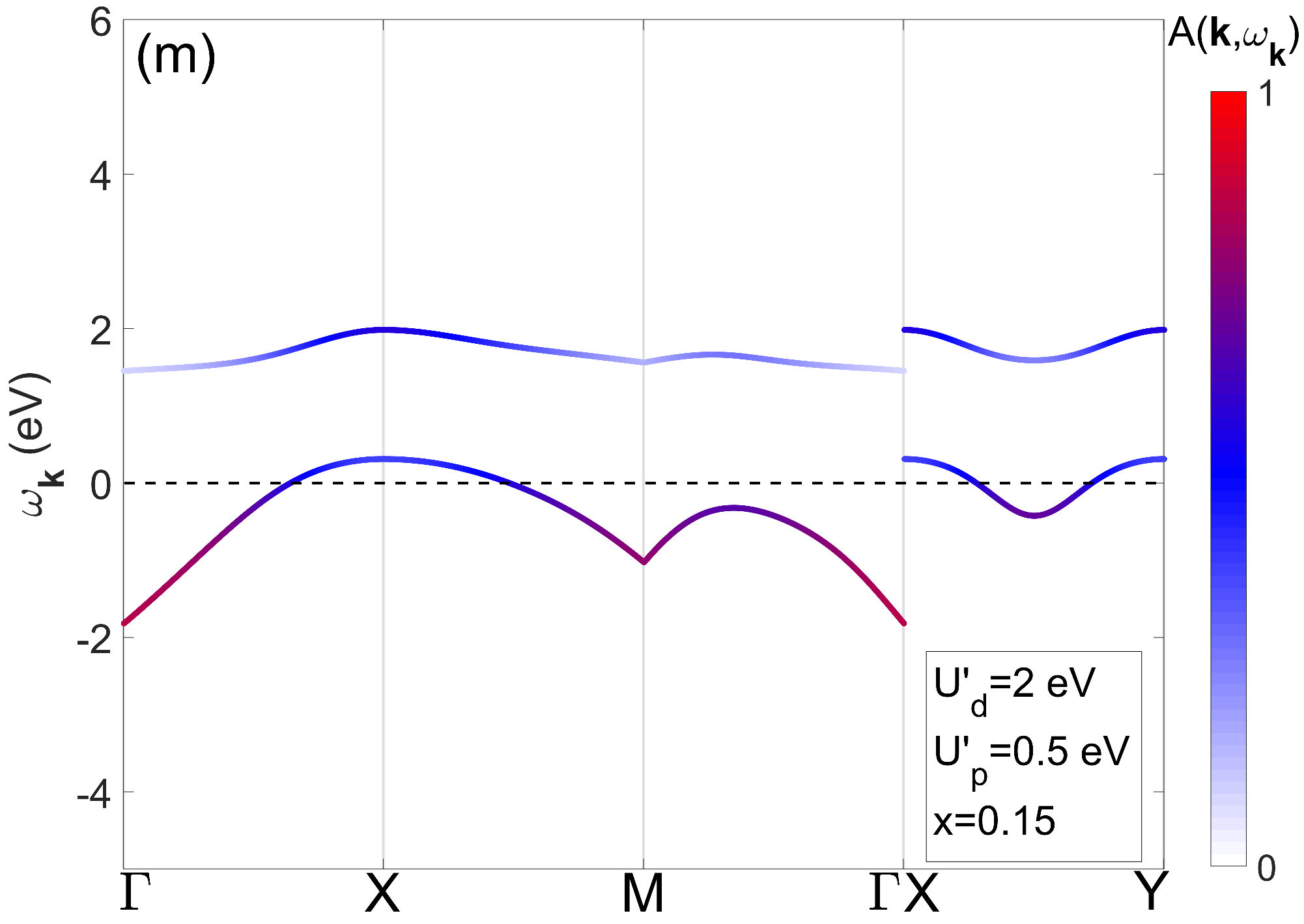}
\includegraphics[width=0.3\linewidth]{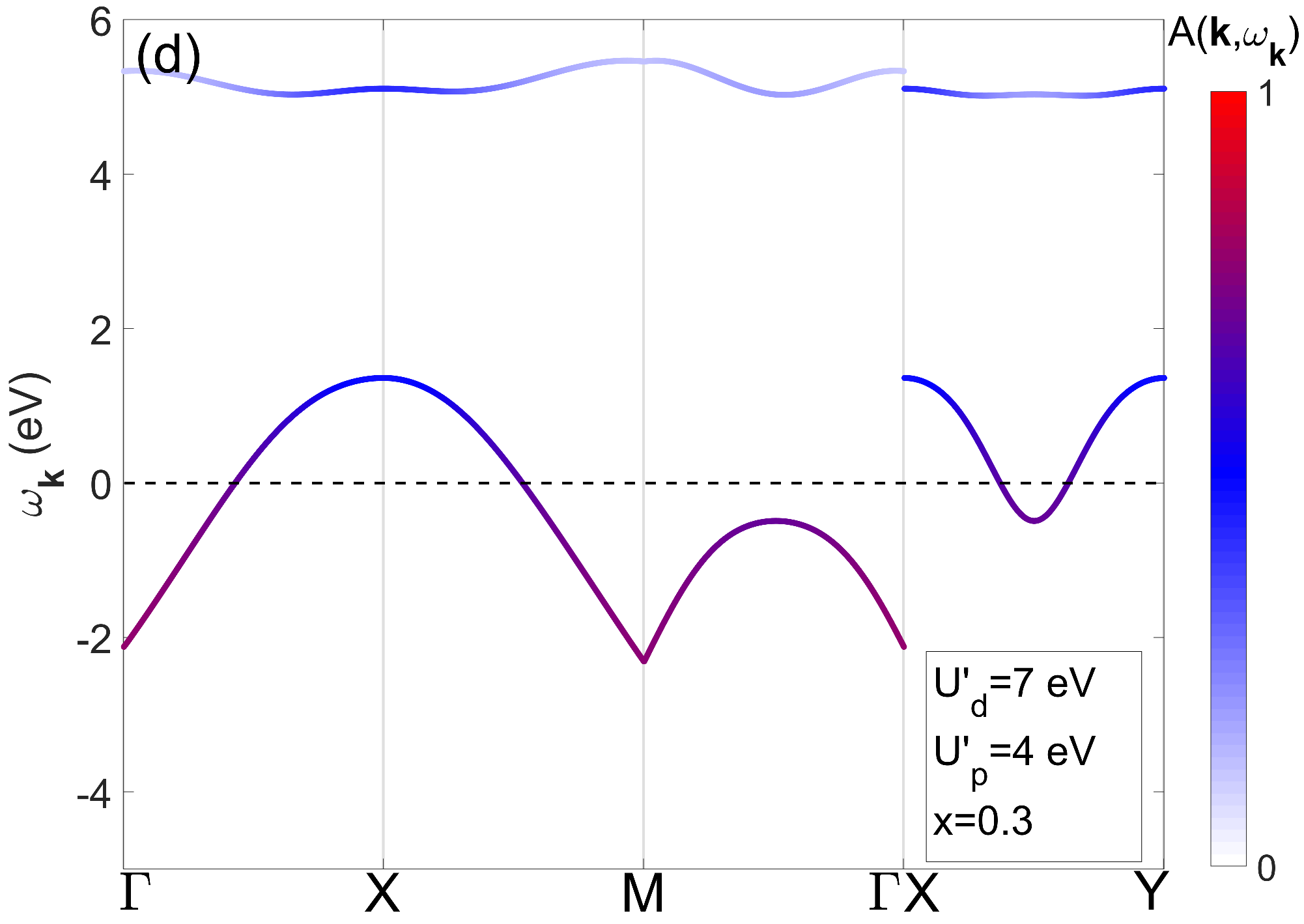}
\includegraphics[width=0.3\linewidth]{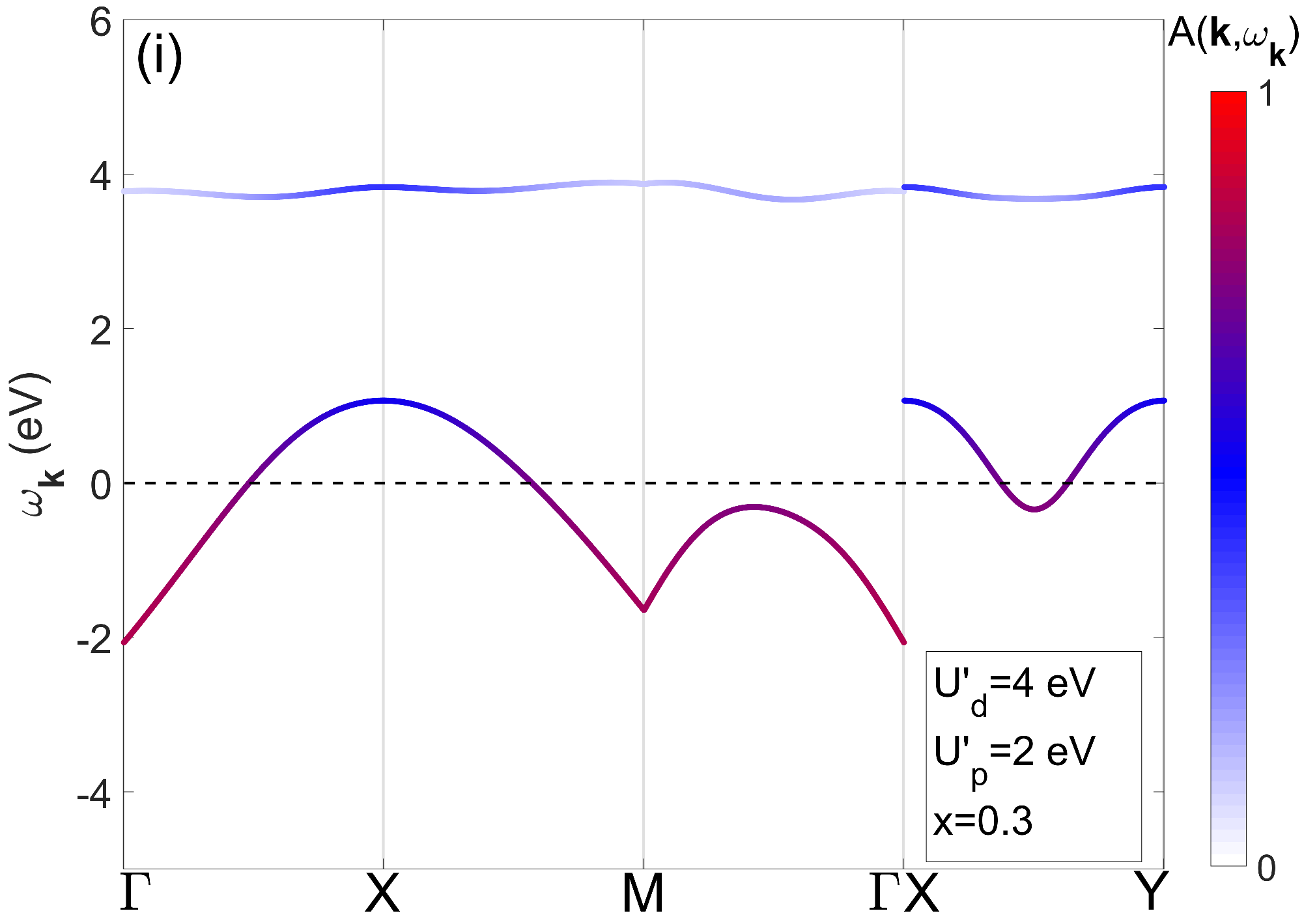}
\includegraphics[width=0.3\linewidth]{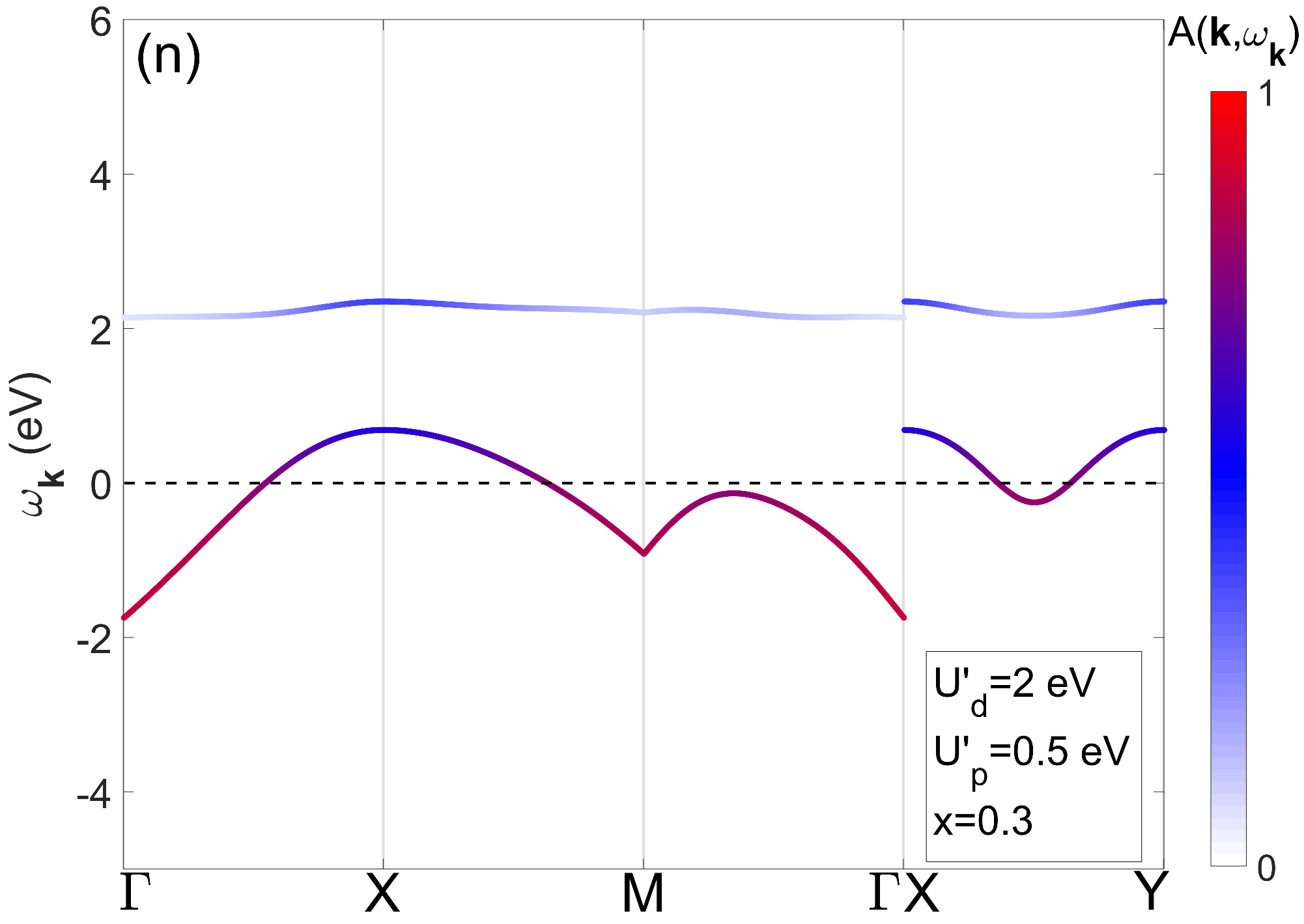}
\includegraphics[width=0.3\linewidth]{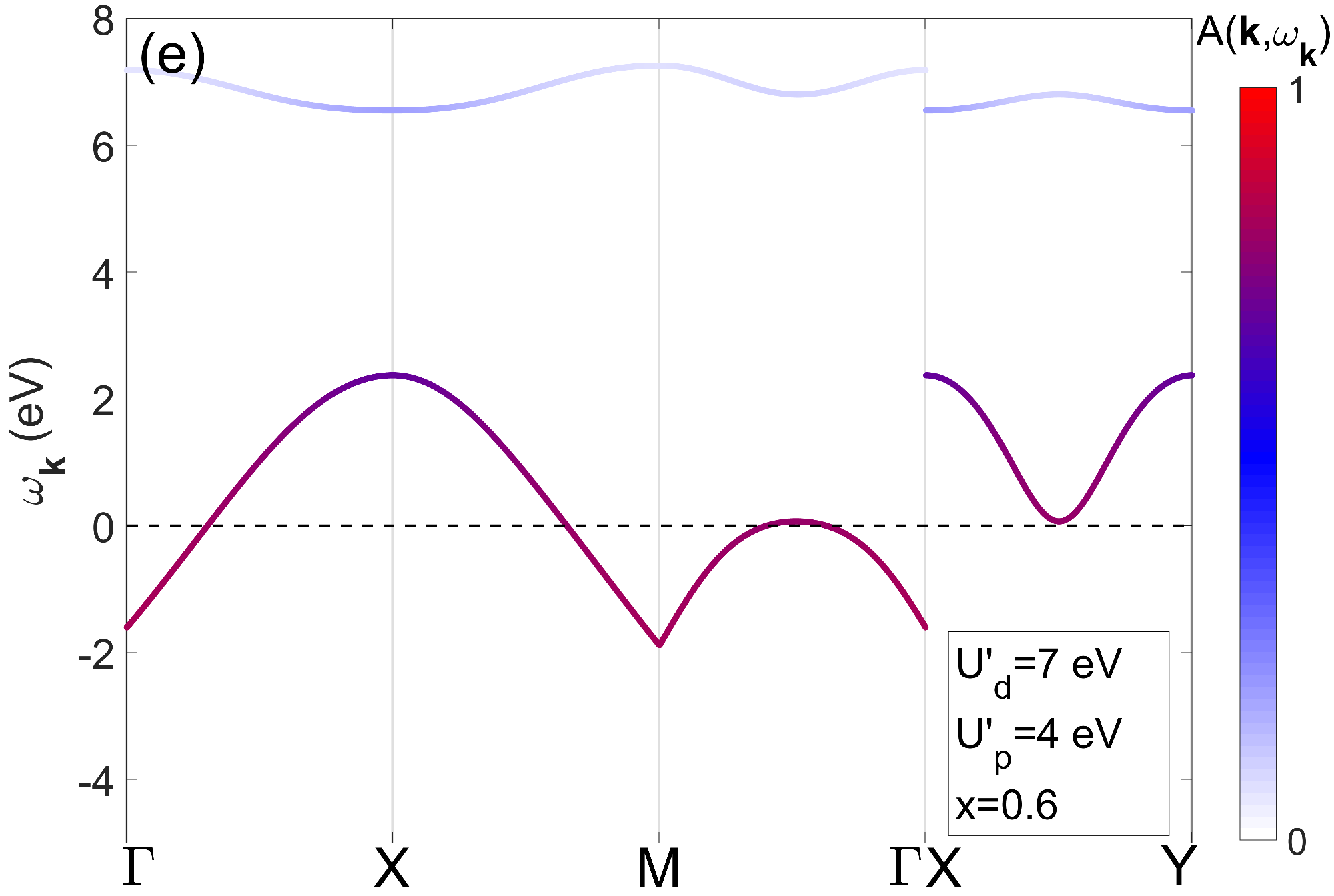}
\includegraphics[width=0.3\linewidth]{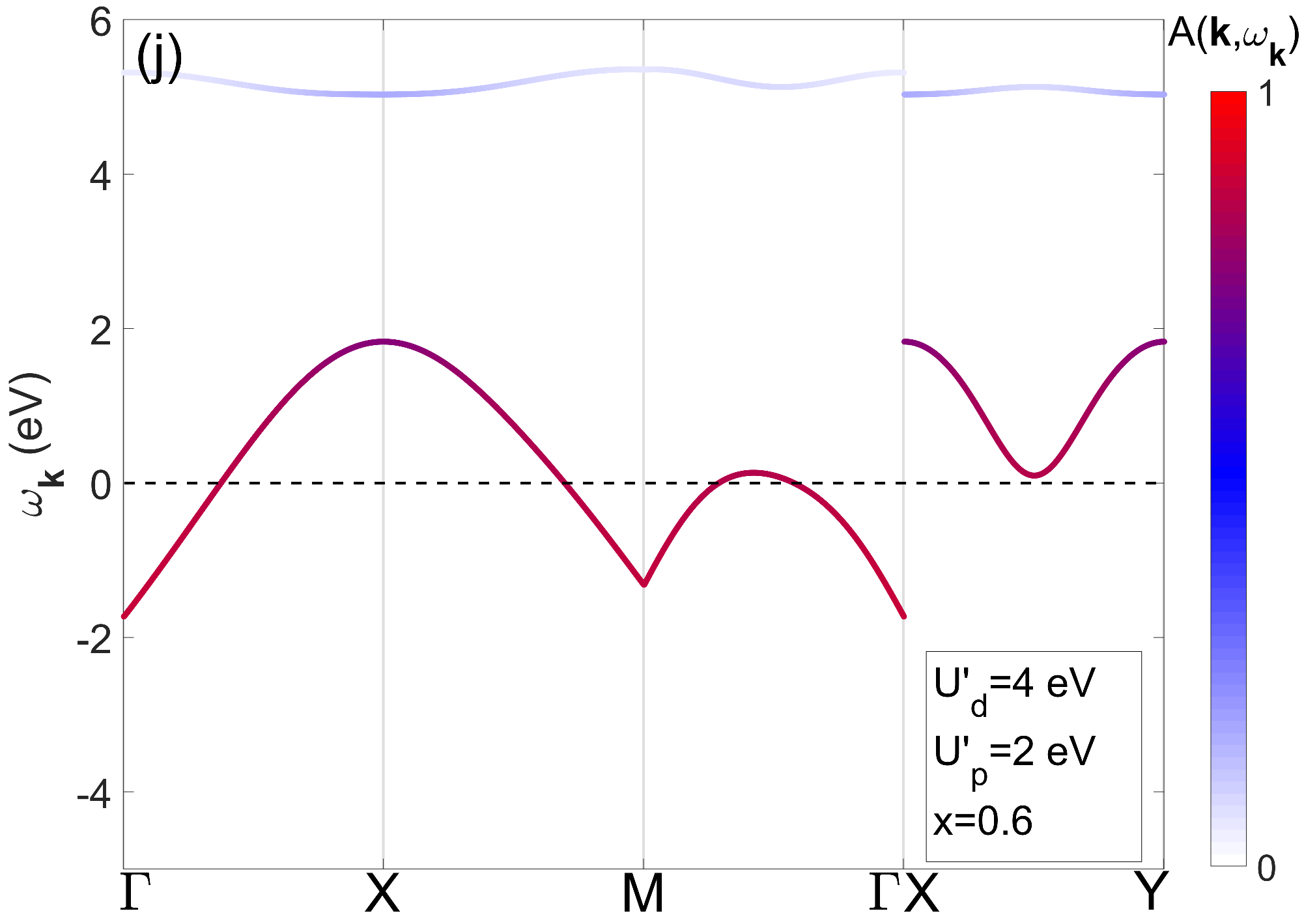}
\includegraphics[width=0.3\linewidth]{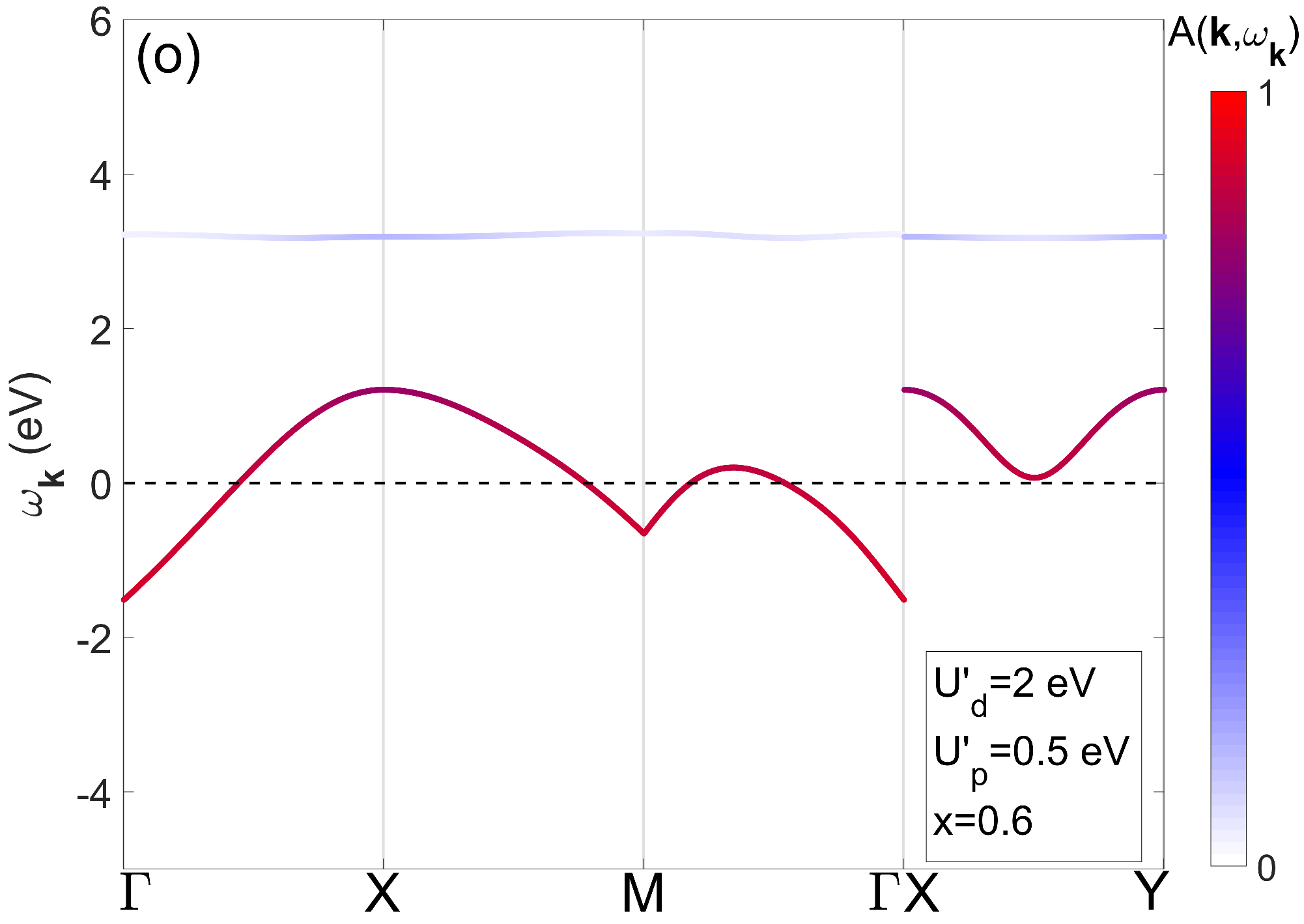}
\caption{\label{fig:S4} (Color online) Band structure of quasiparticle excitations in a CuO monolayer at the points (B1) $U'_d = 7$ eV, $U'_p = 4$ eV, (B2) $U'_d = 4$ eV, $U'_p = 2$ eV, (B3) $U'_d = 2$ eV, $U'_p = 0.5$ eV at hole concentrations $x=0.01$ (a,f,k), $0.07$ (b,g,l), $0.15$ (c,h,m), $0.3$ (d,i,n), $0.6$ (e,j,o). The color scale indicates the total the spectral density $A\left( {{\bf{k}},{\omega _{\bf{k}}}} \right)$ at the wave vector ${\bf{k}}$ and energy ${\omega _{\bf{k}}}$.}
\end{figure*}
%Fig.~\ref{fig:bs_BI} provides the band structures with the dispersion of the similar type characterized by the lack of the effects of the spin correlations in three points (B1), (B2), (B3) of the region (I). Dispersion is similar to dispersion at the point (B) of the main article. A comparison of the band structures presented in the rows of each of the three subfigures сorresponding to three different sets of Coulomb parameters reveals an almost identical appearance at each doping level (which varies as one moves along the columns). 

\begin{figure*}
\includegraphics[width=0.3\linewidth]{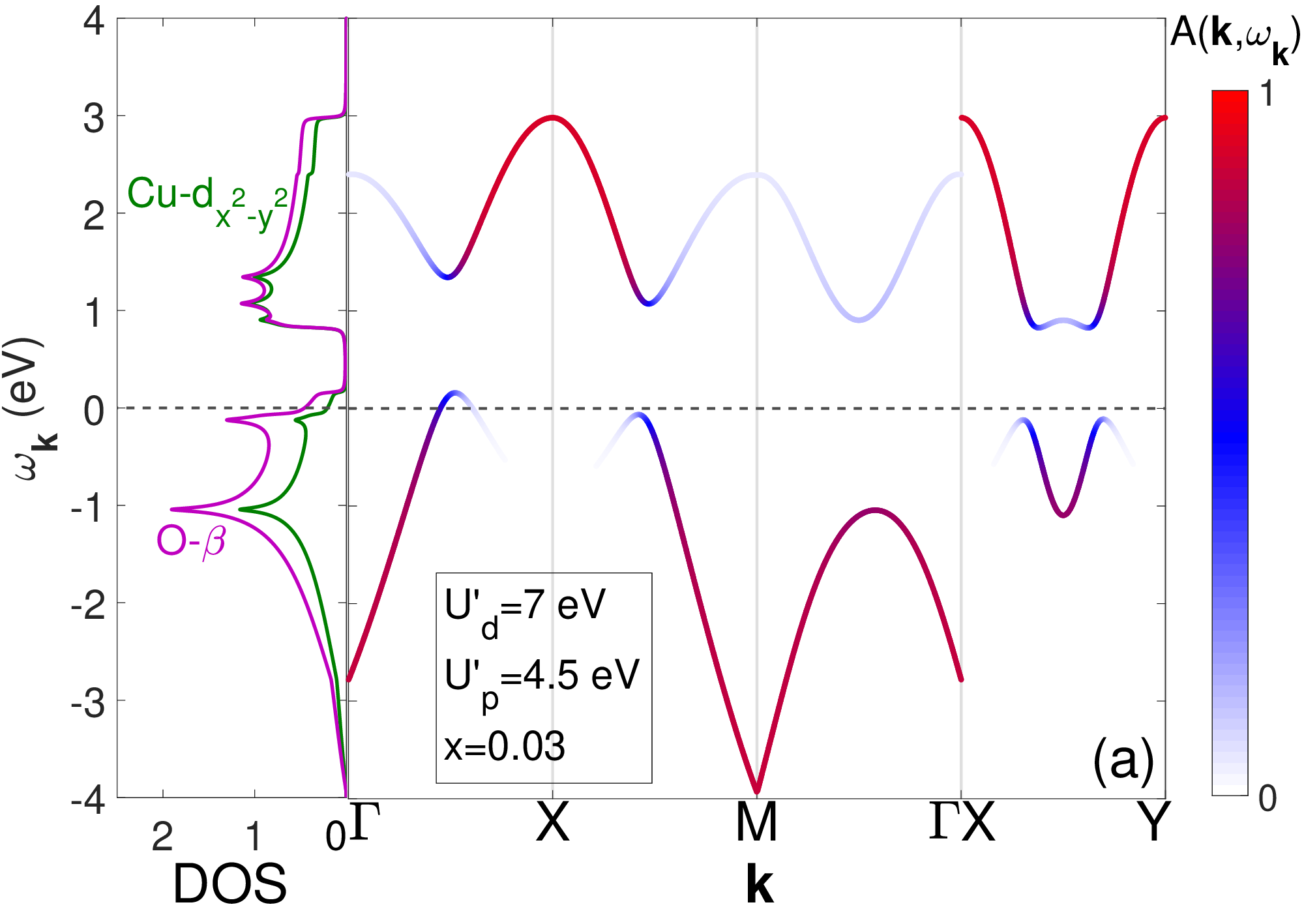}
\includegraphics[width=0.3\linewidth]{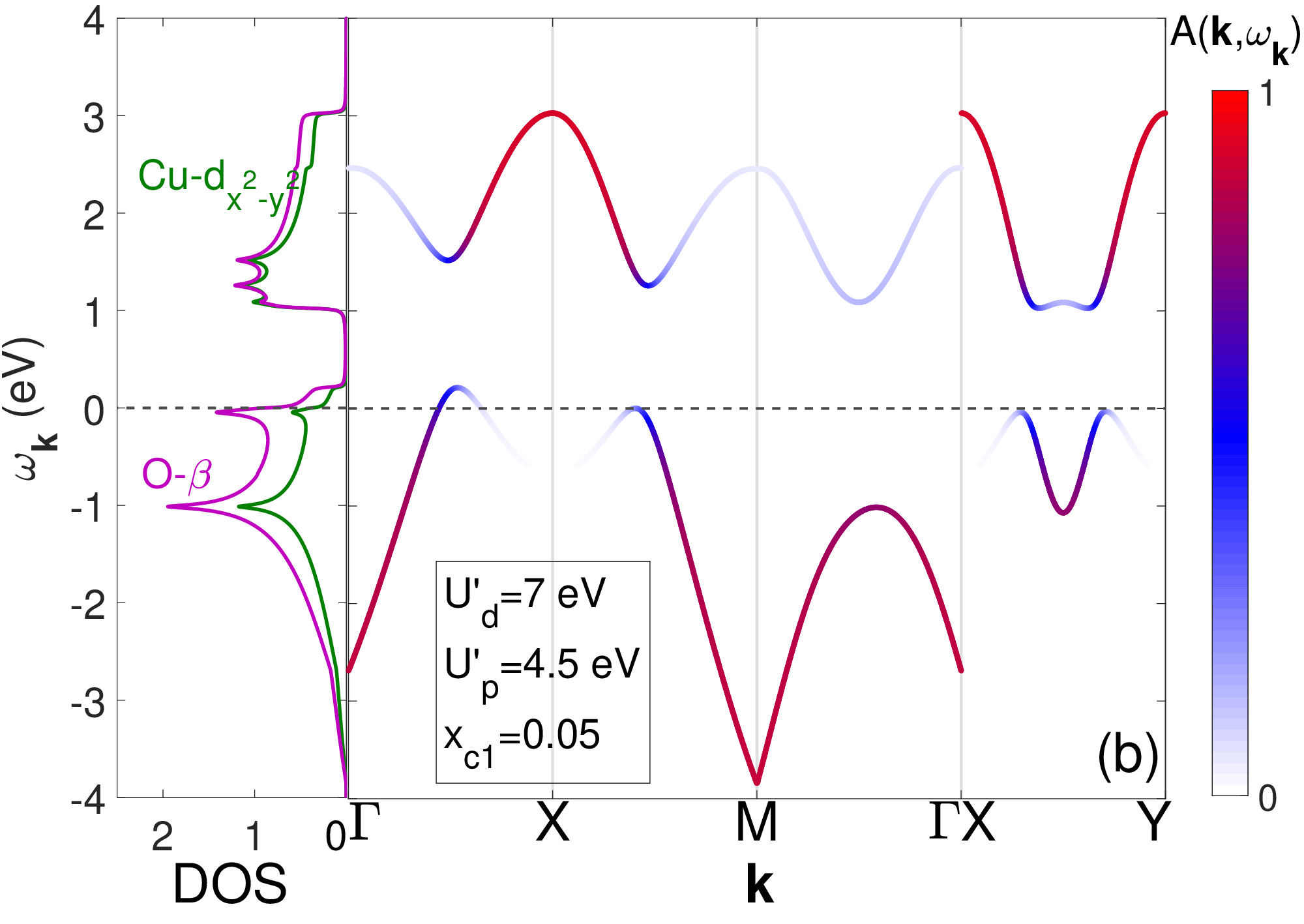}
\includegraphics[width=0.3\linewidth]{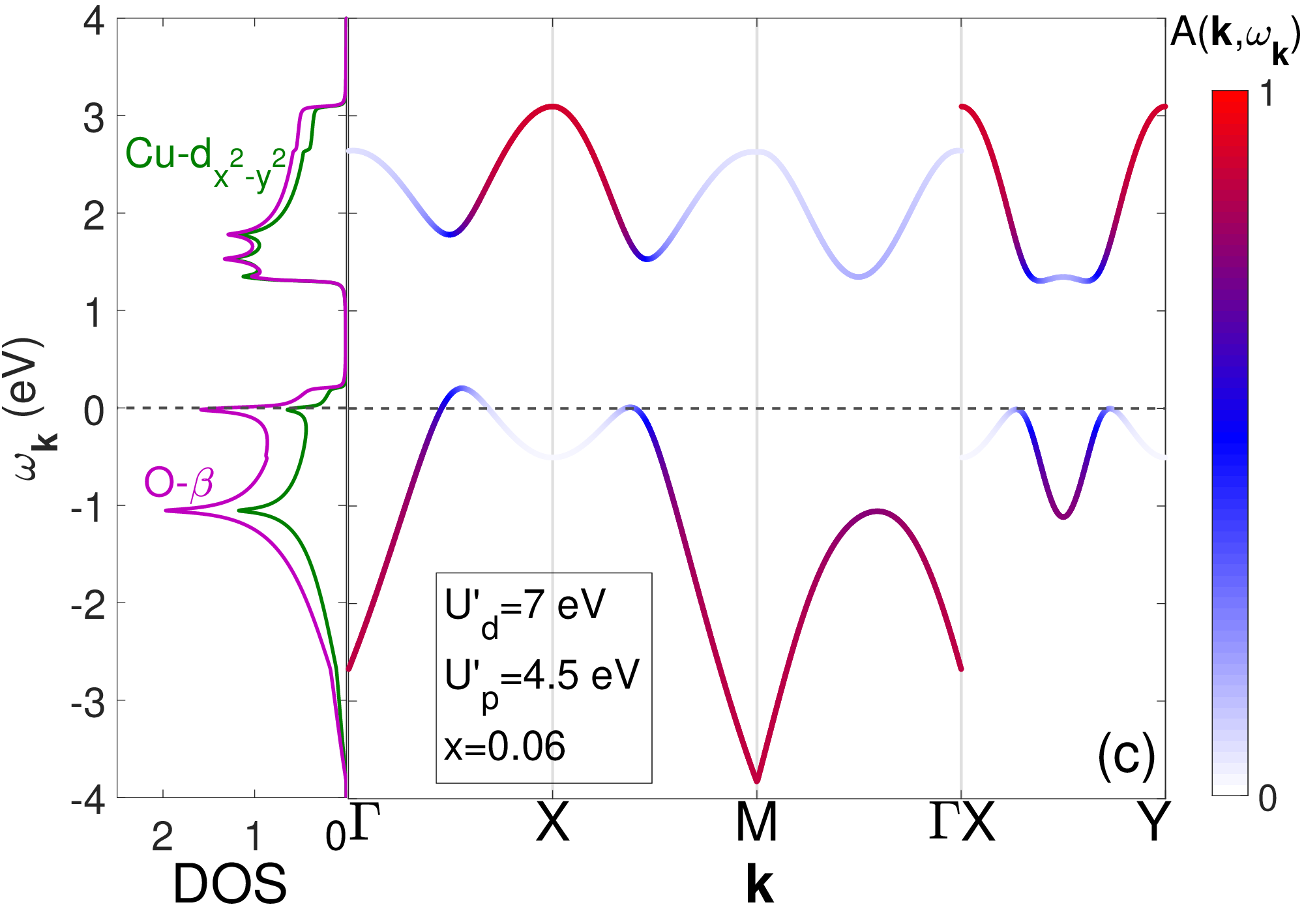}
\includegraphics[width=0.3\linewidth]{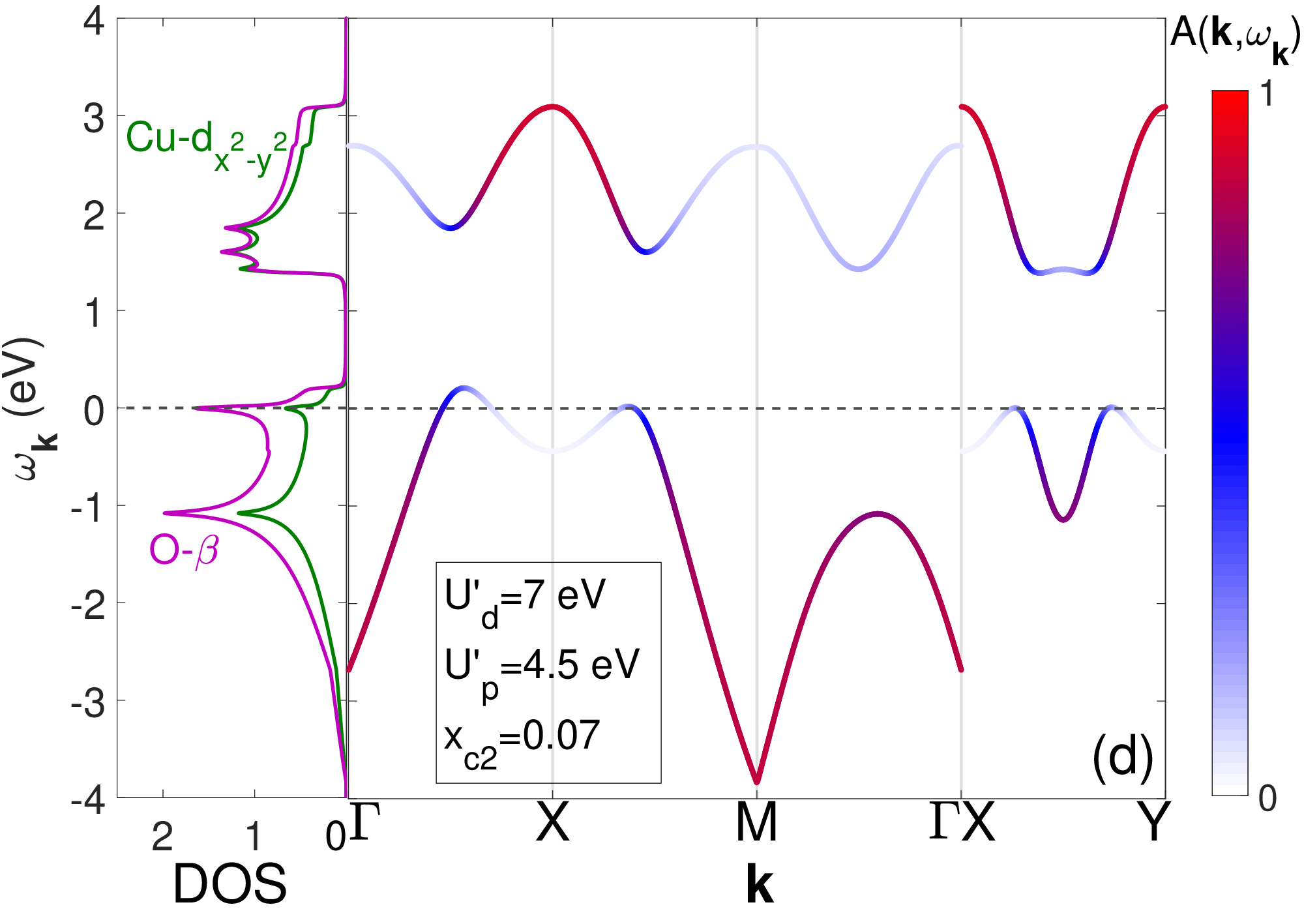}
\includegraphics[width=0.3\linewidth]{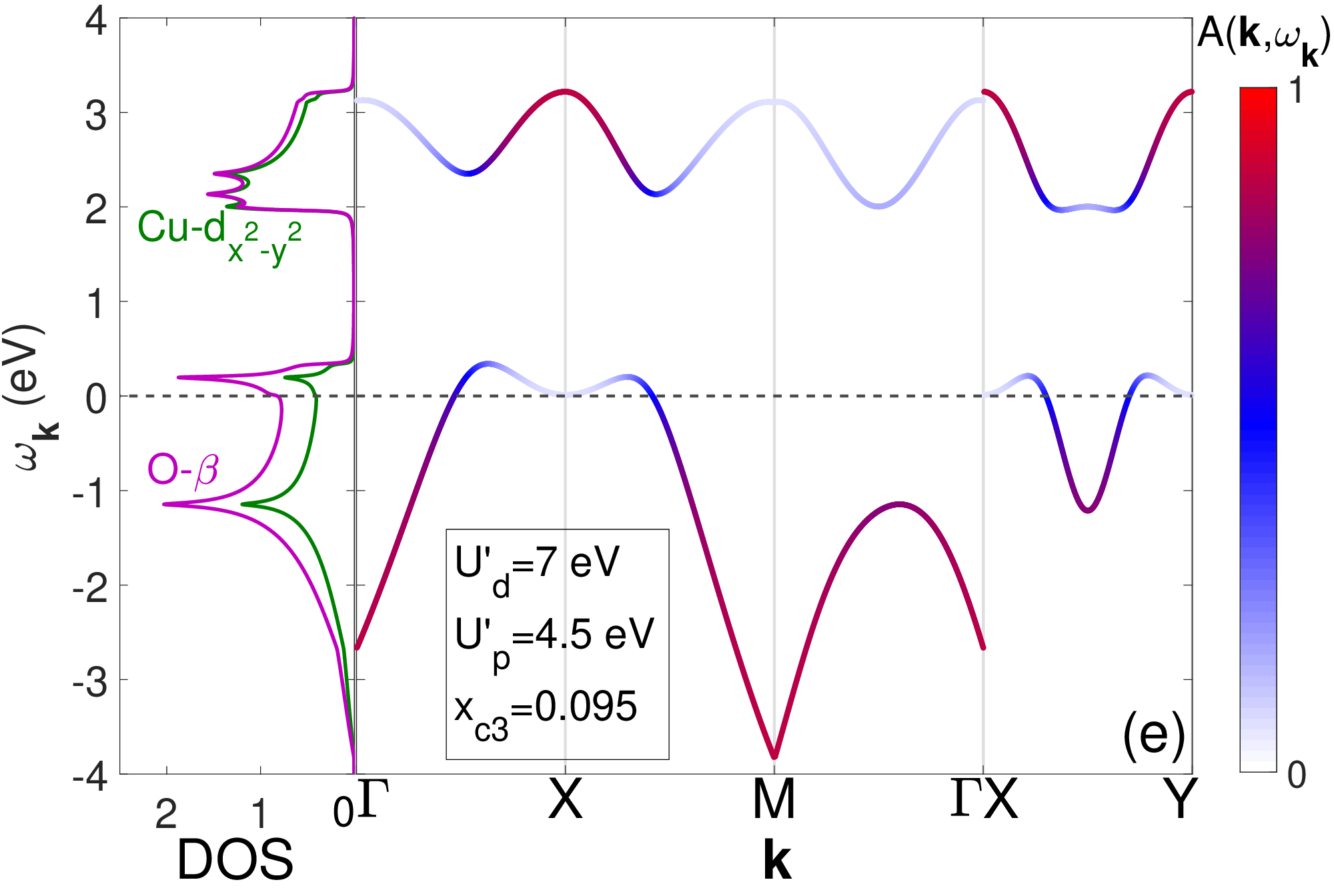}
\includegraphics[width=0.3\linewidth]{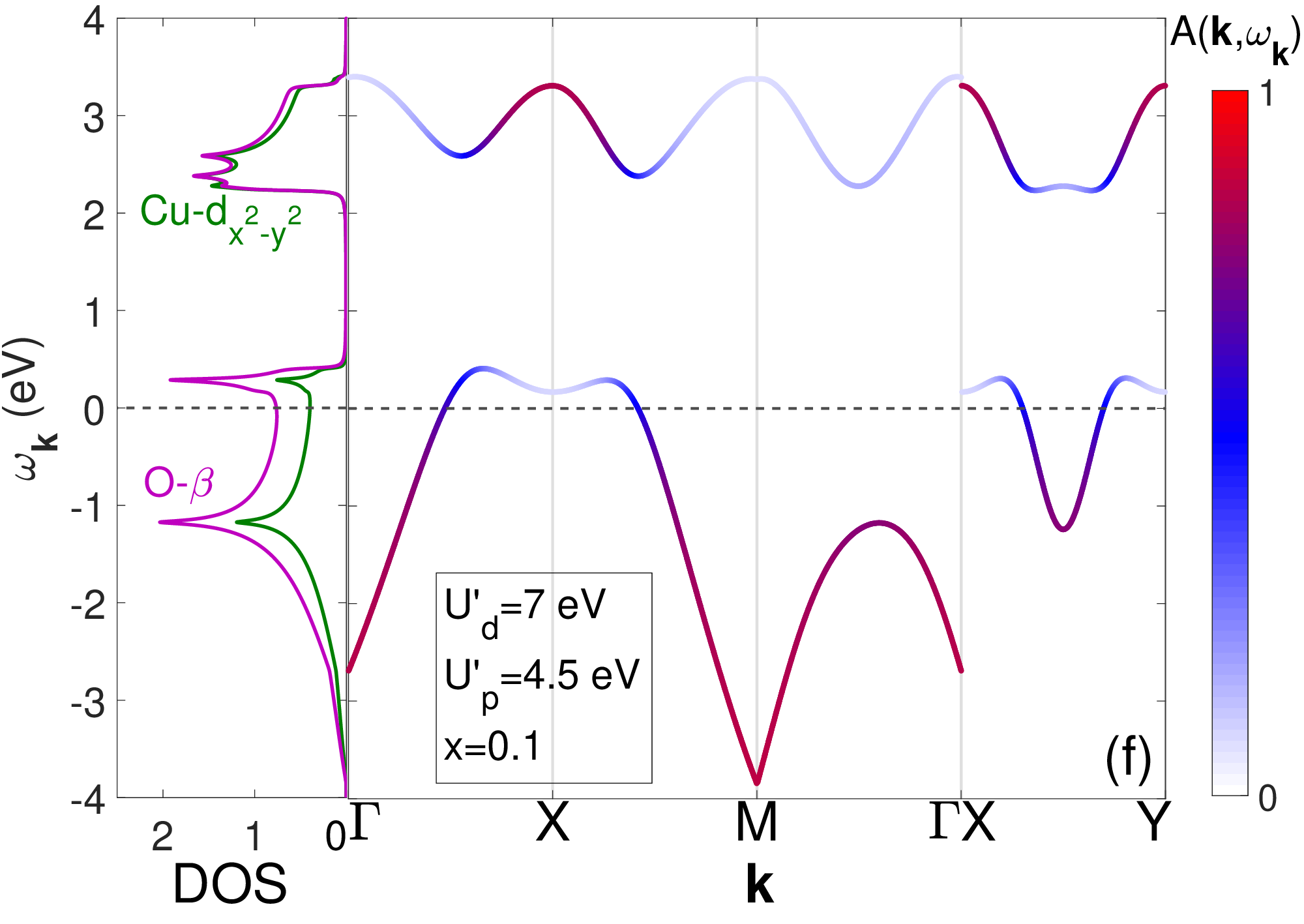}
\includegraphics[width=0.3\linewidth]{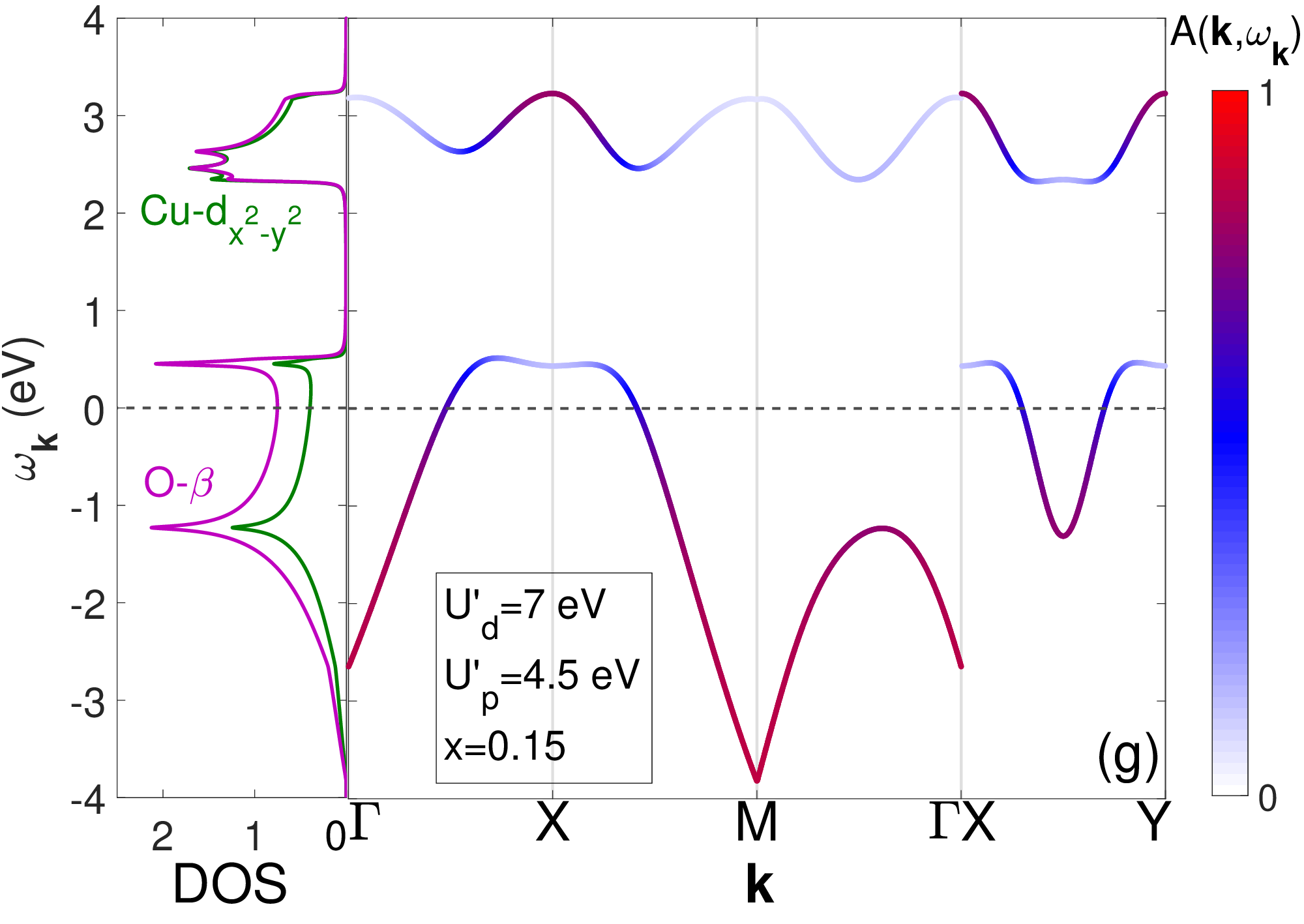}
\includegraphics[width=0.3\linewidth]{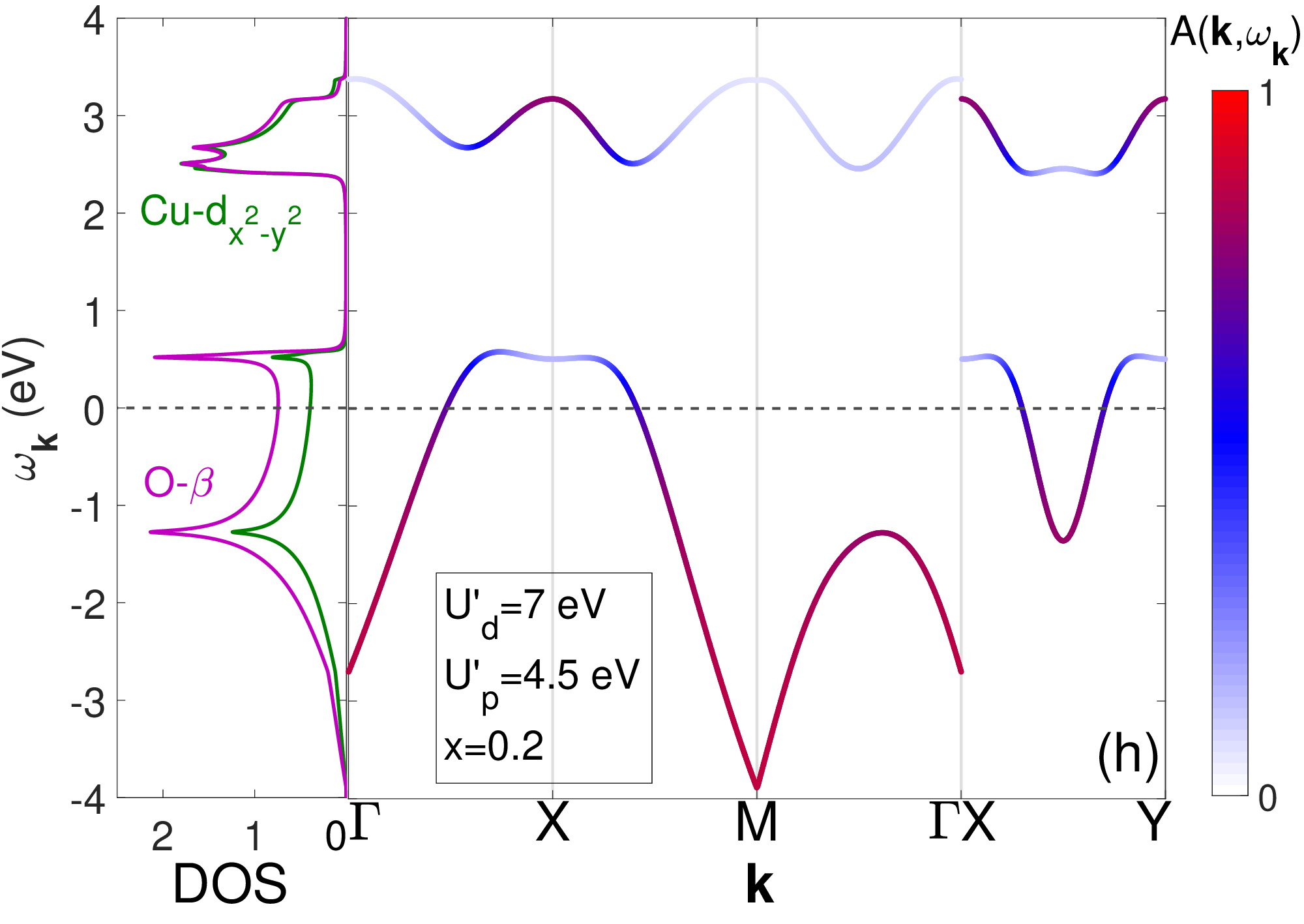}
\includegraphics[width=0.3\linewidth]{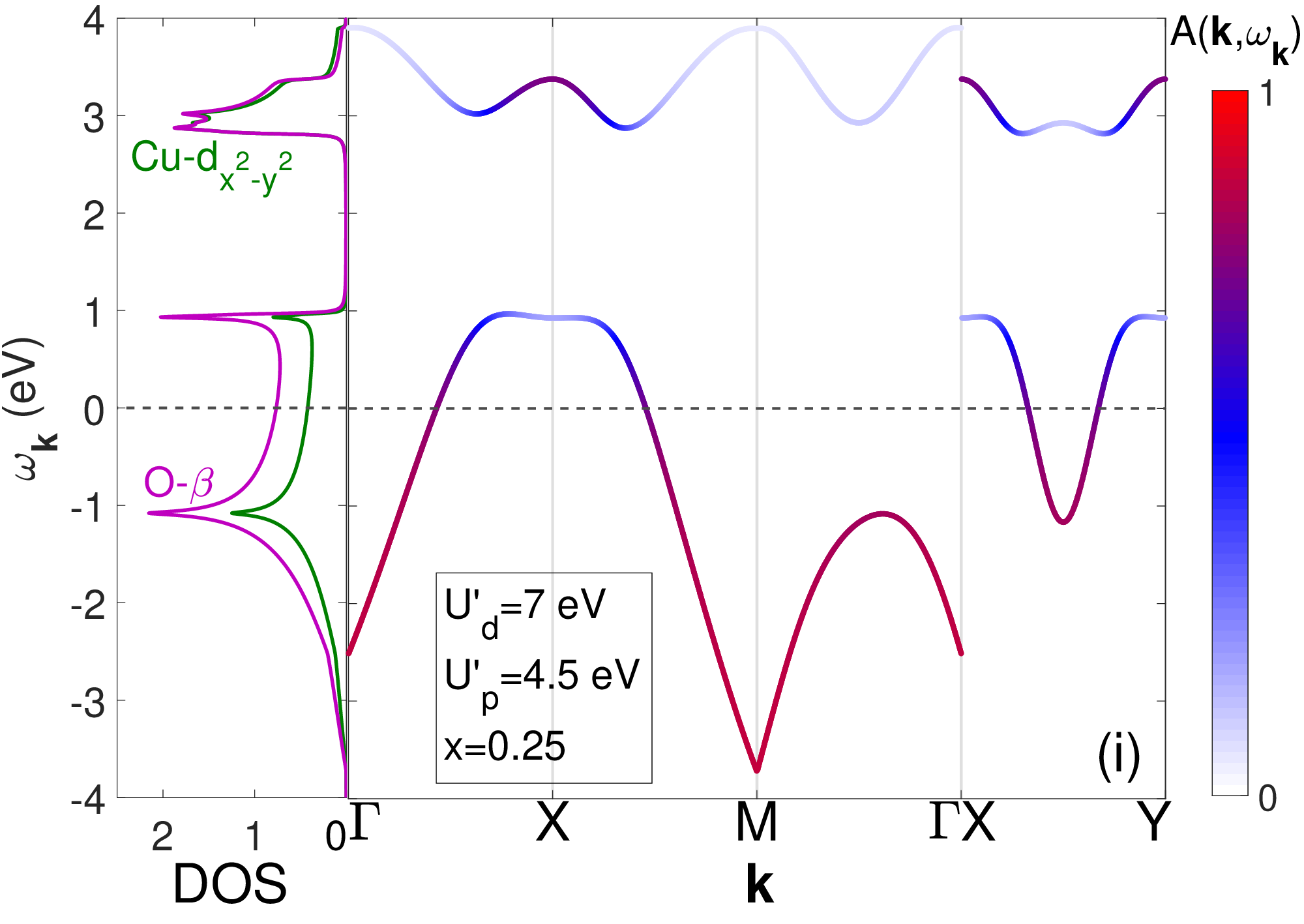}
\includegraphics[width=0.3\linewidth]{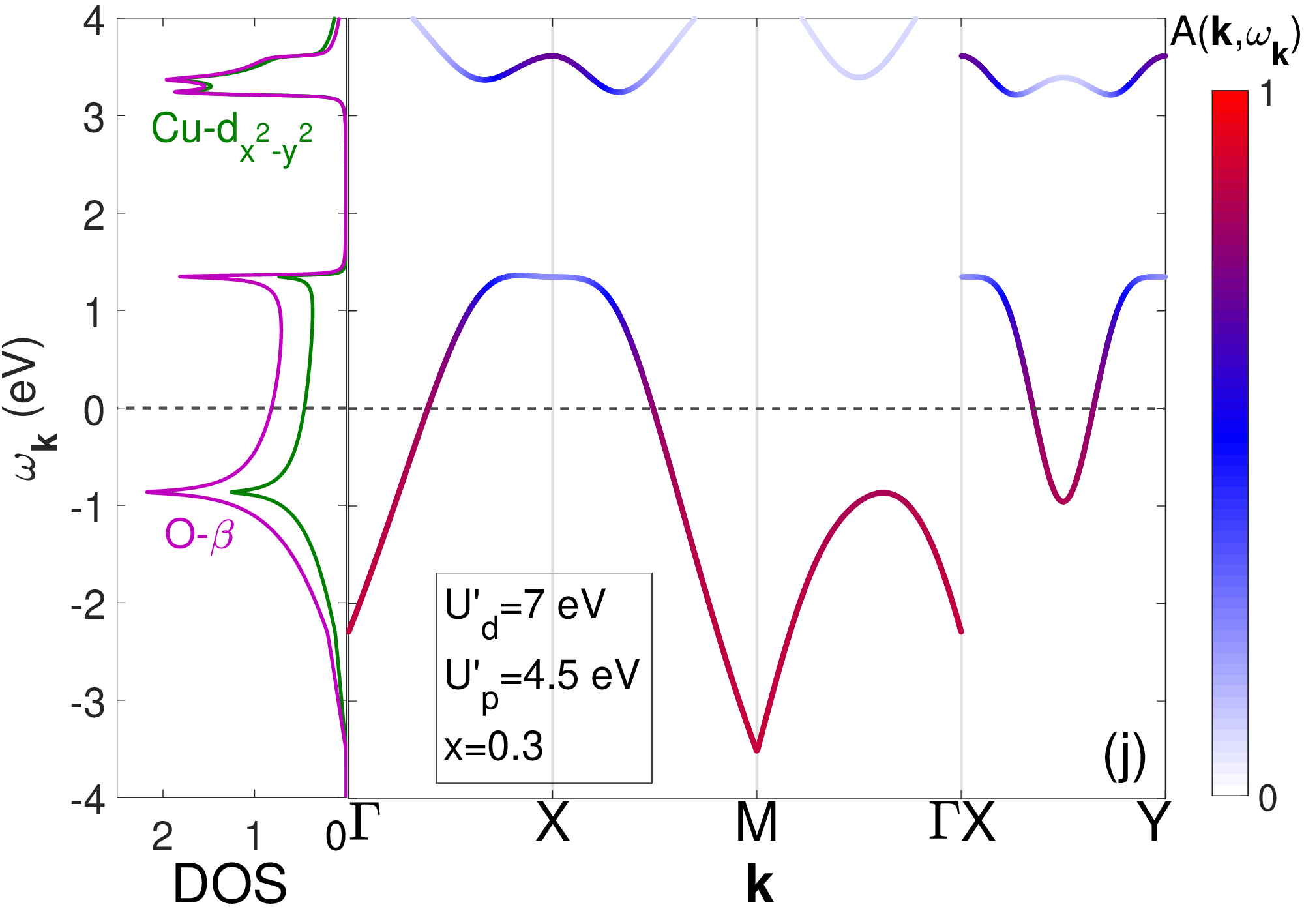}
\includegraphics[width=0.3\linewidth]{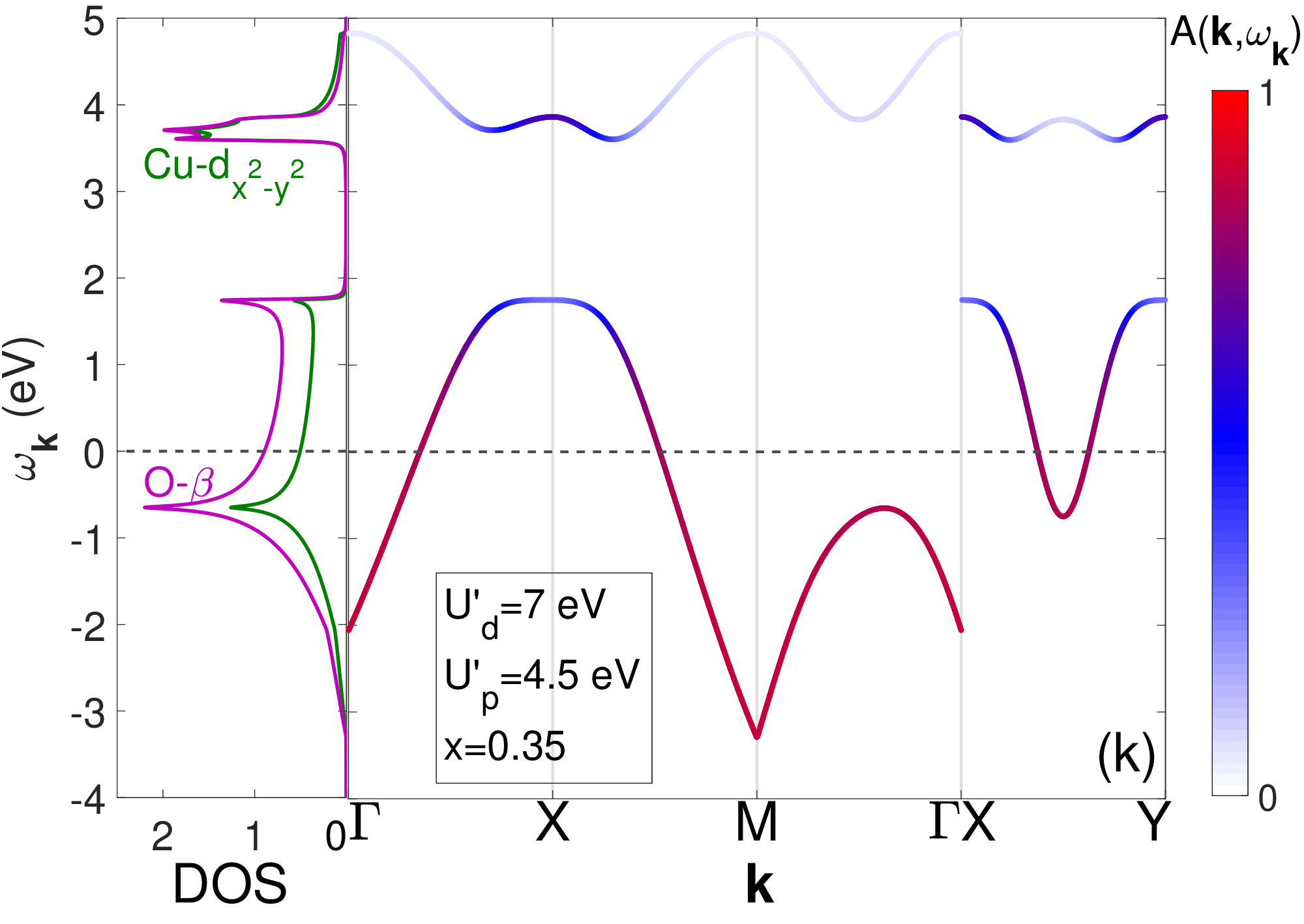}
\includegraphics[width=0.3\linewidth]{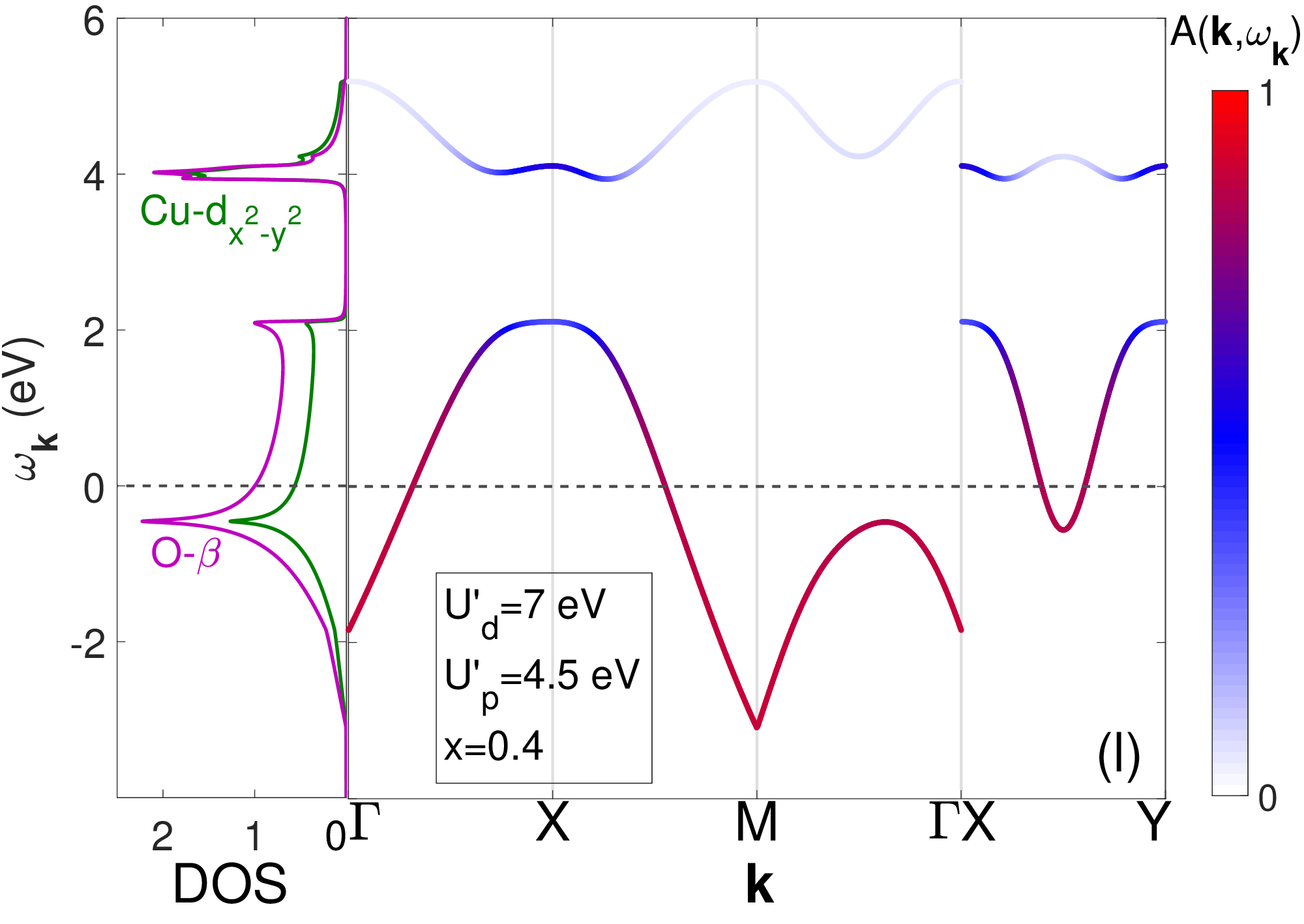}
\includegraphics[width=0.3\linewidth]{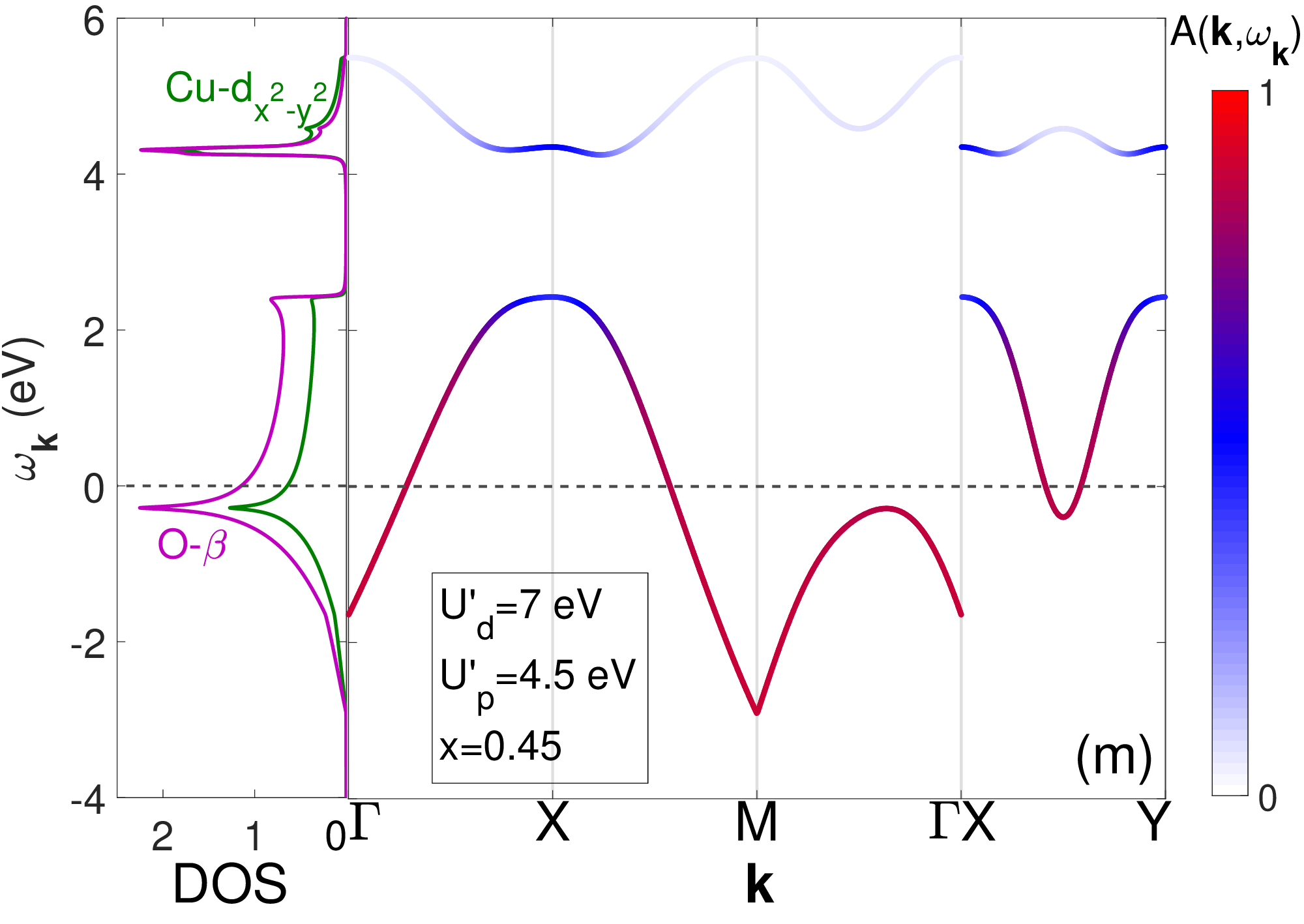}
\includegraphics[width=0.3\linewidth]{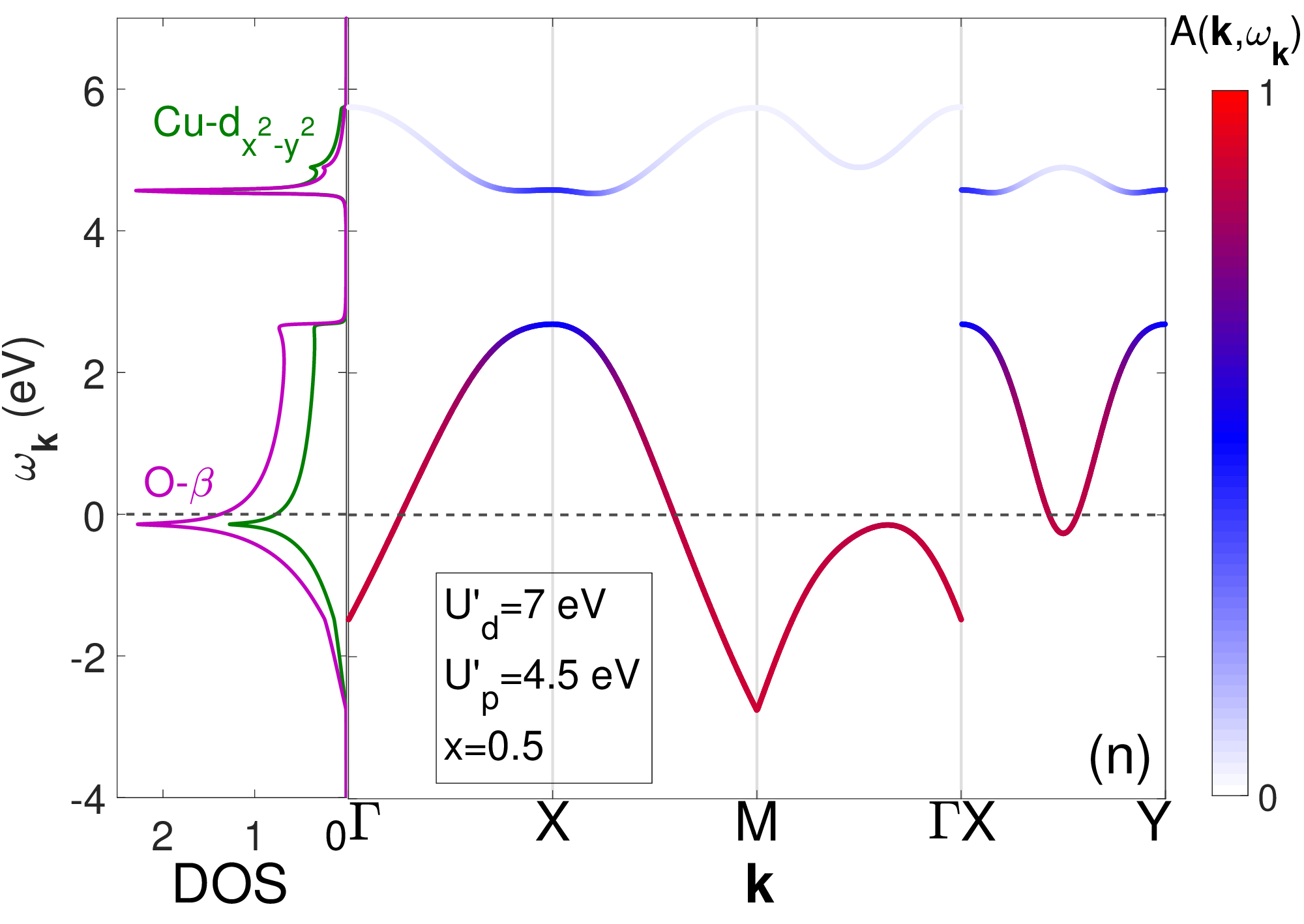}
\includegraphics[width=0.3\linewidth]{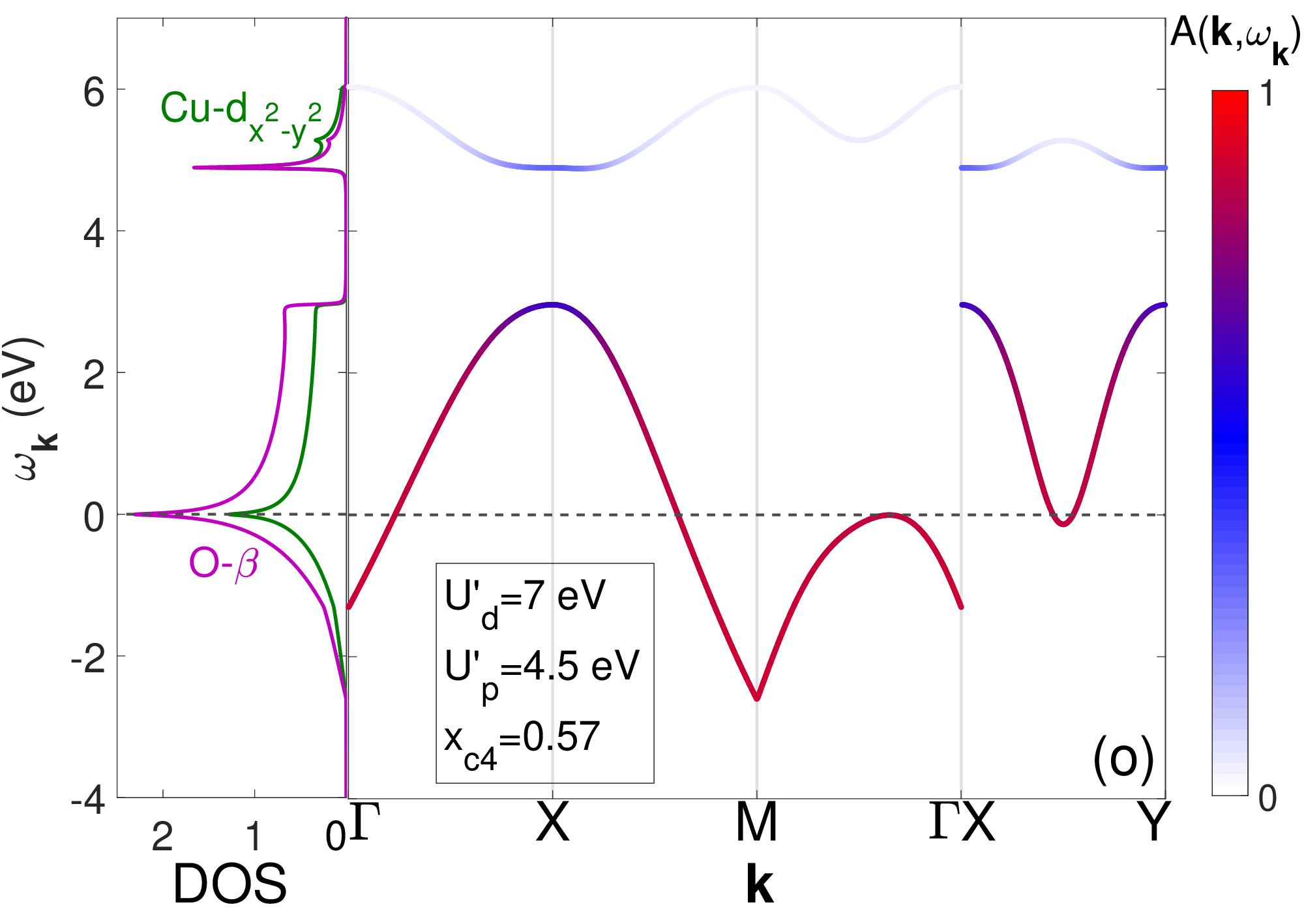}
\caption{\label{fig:S5} (Color online) Band structure of quasiparticle excitations in a CuO monolayer at the points $U'_d = 7$ eV, $U'_p = 4.5$ eV and different hole concentrations $x$. The color scale indicates the total the spectral density $A\left( {{\bf{k}},{\omega _{\bf{k}}}} \right)$ at the wave vector ${\bf{k}}$ and energy ${\omega _{\bf{k}}}$.}
\end{figure*}
\begin{figure*}
\includegraphics[width=0.3\linewidth]{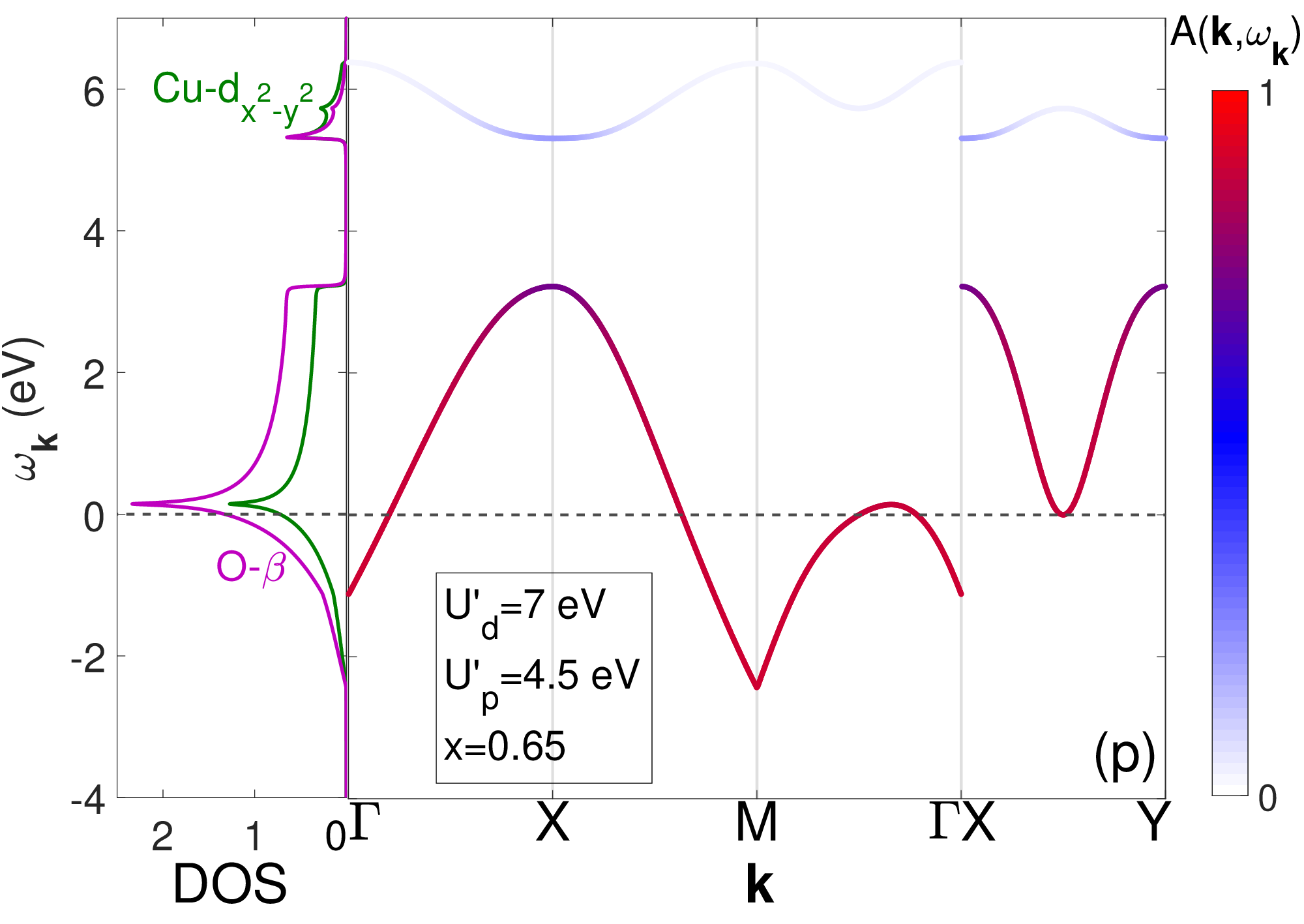}
\includegraphics[width=0.3\linewidth]{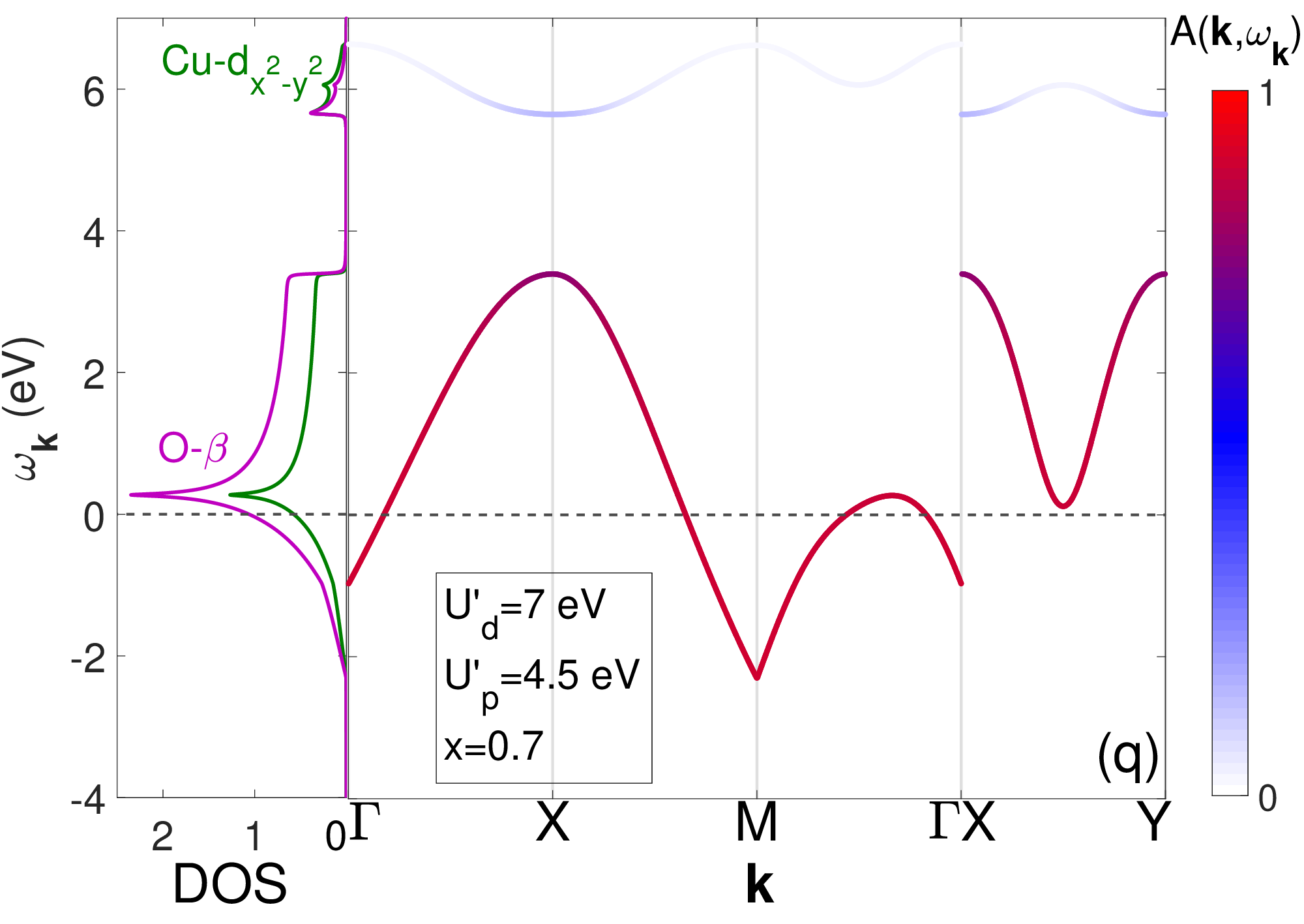}
\includegraphics[width=0.3\linewidth]{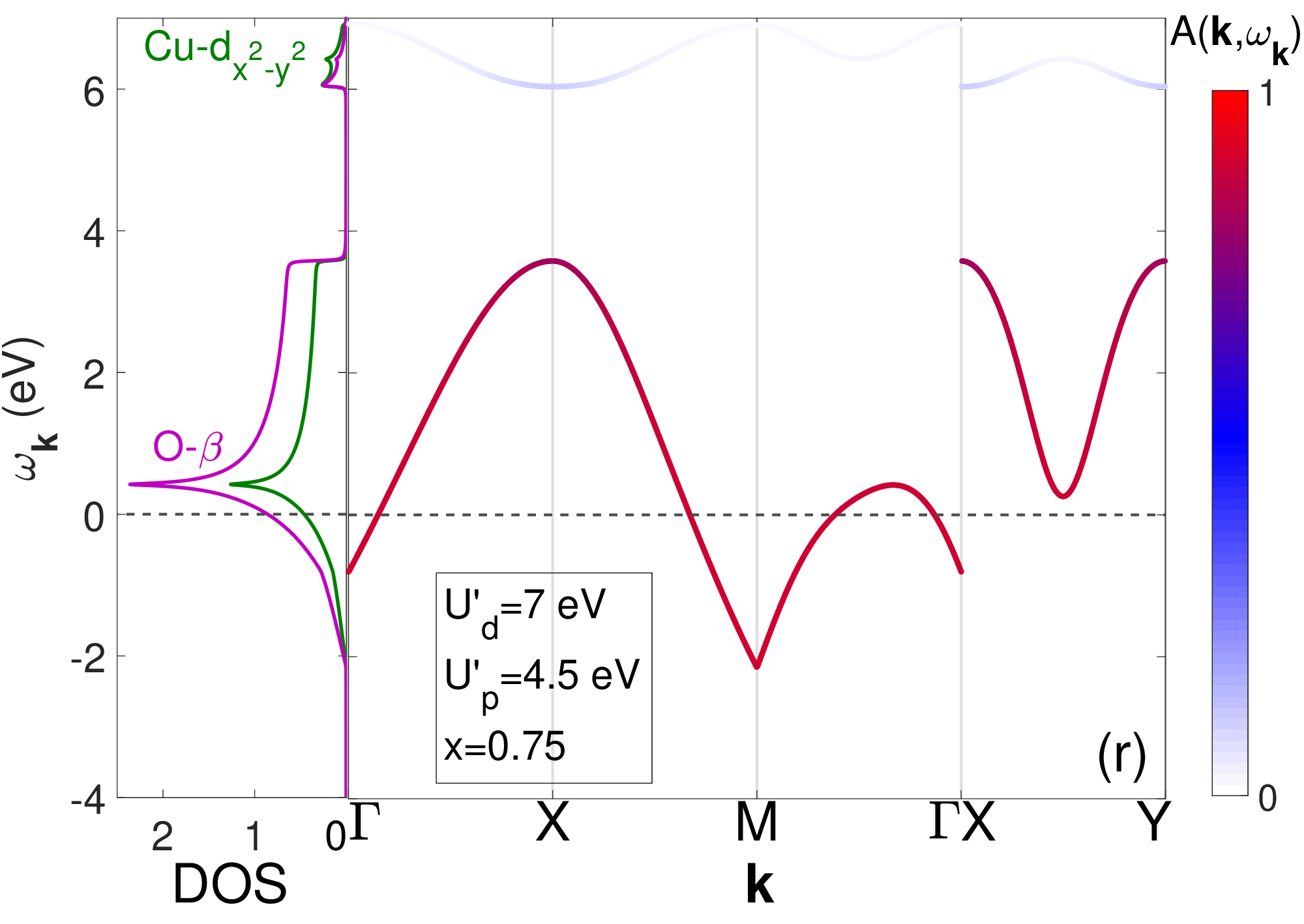}
\includegraphics[width=0.3\linewidth]{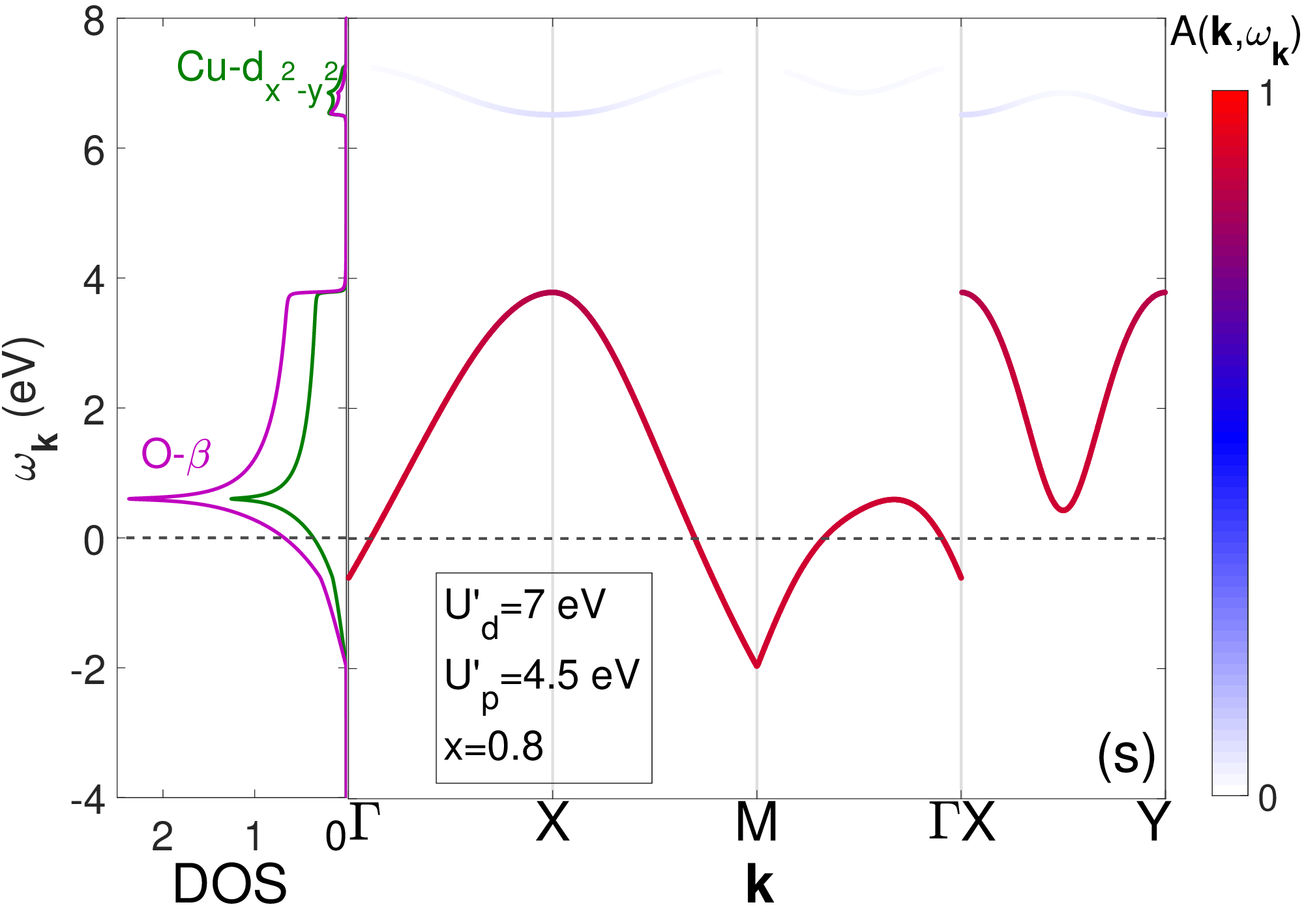}
\includegraphics[width=0.3\linewidth]{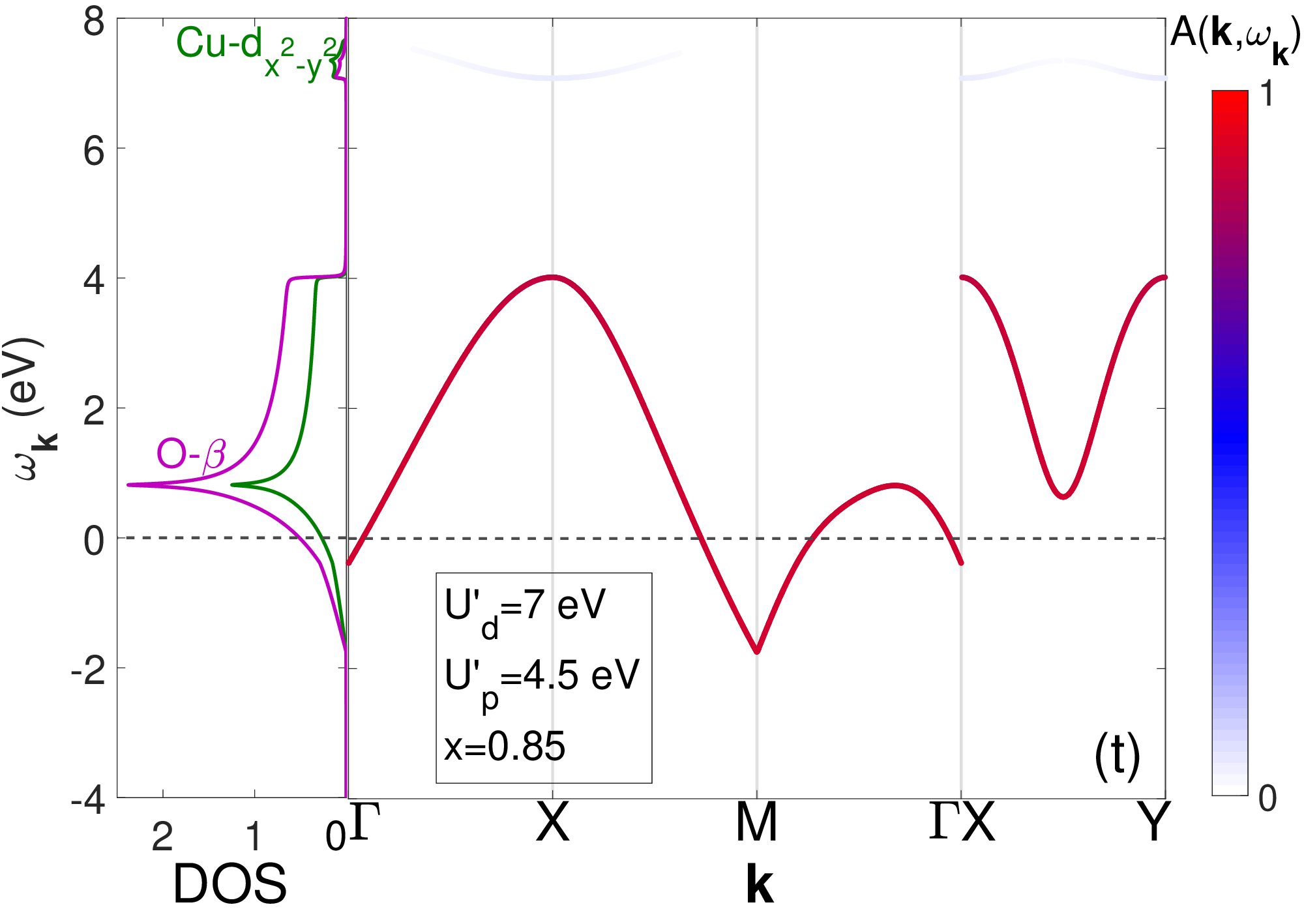}
\includegraphics[width=0.3\linewidth]{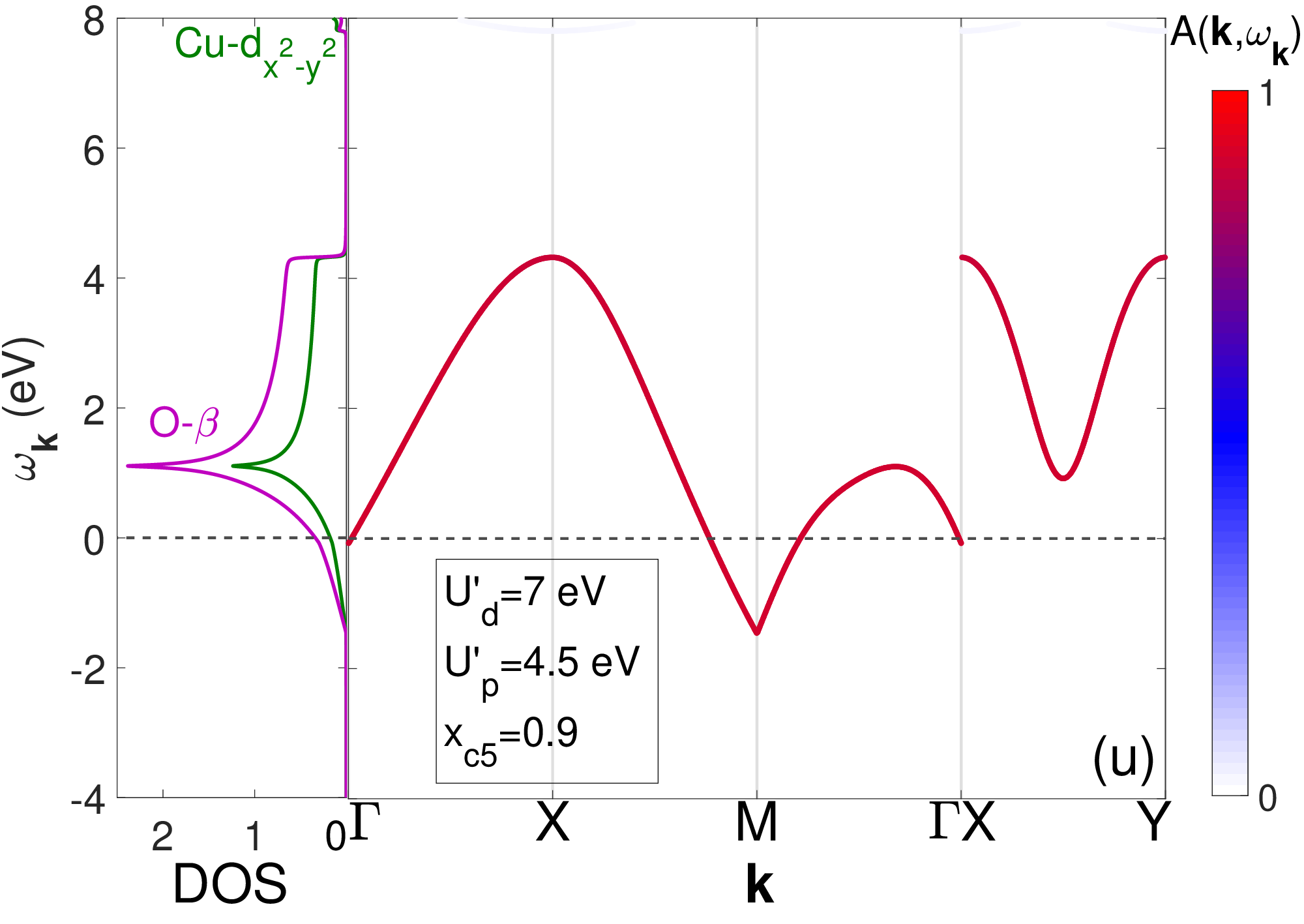}
\caption{\label{fig:S6} (Color online) Band structure of quasiparticle excitations in a CuO monolayer at the points $U'_d = 7$ eV, $U'_p = 4.5$ eV and different hole concentrations $x$. The color scale indicates the total the spectral density $A\left( {{\bf{k}},{\omega _{\bf{k}}}} \right)$ at the wave vector ${\bf{k}}$ and energy ${\omega _{\bf{k}}}$.}
\end{figure*}

\begin{figure*}
\includegraphics[width=0.43\linewidth]{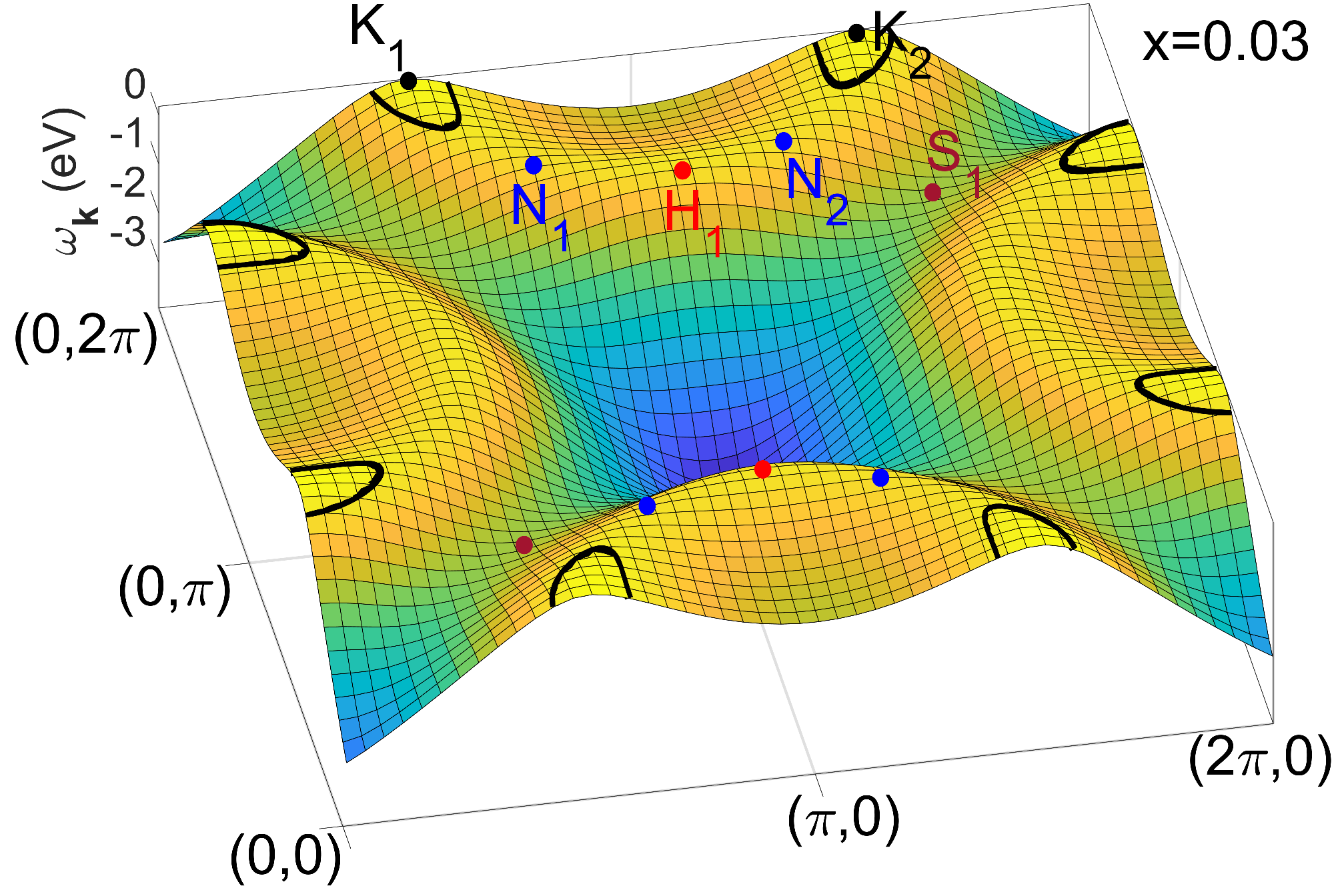}
\includegraphics[width=0.43\linewidth]{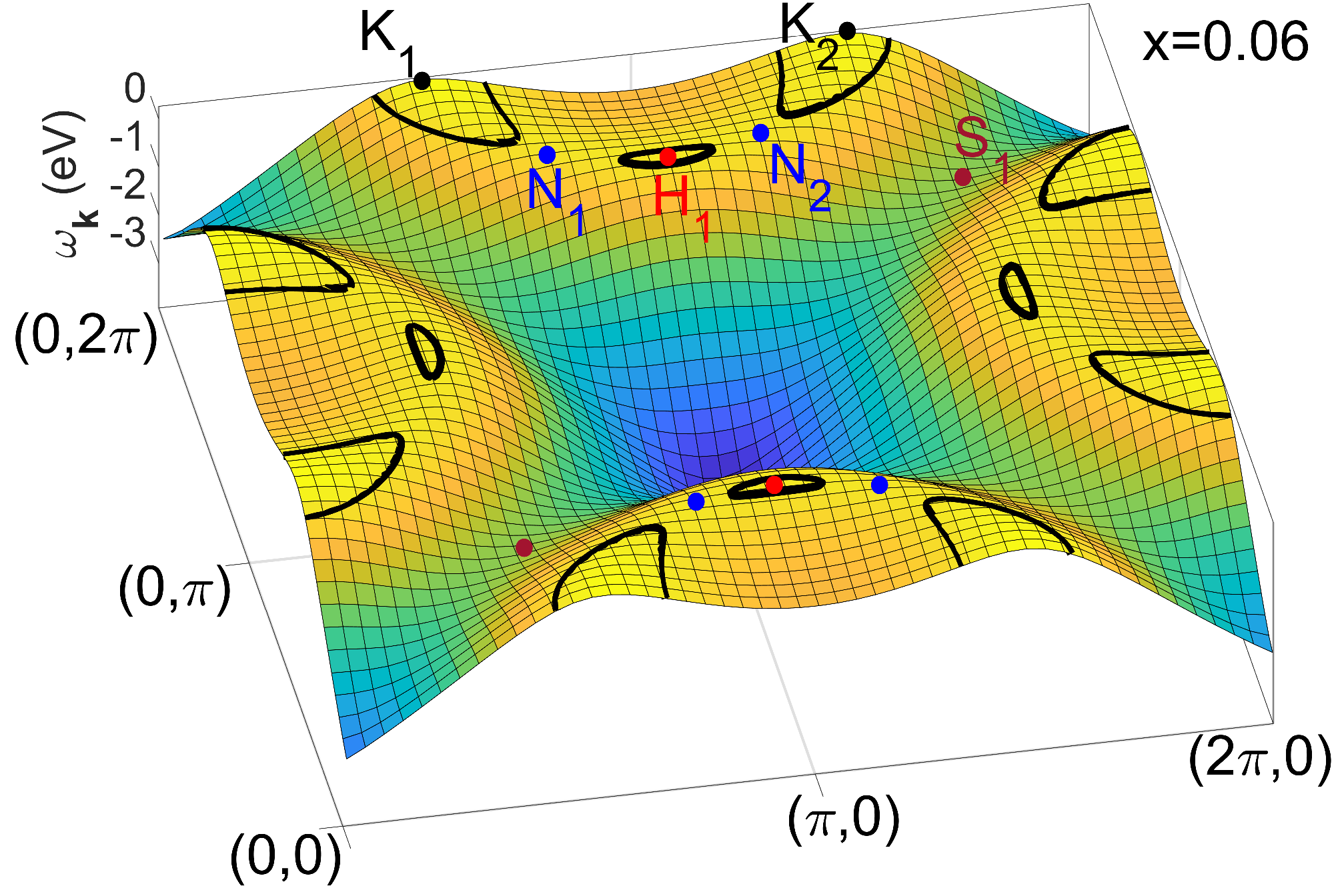}
\includegraphics[width=0.43\linewidth]{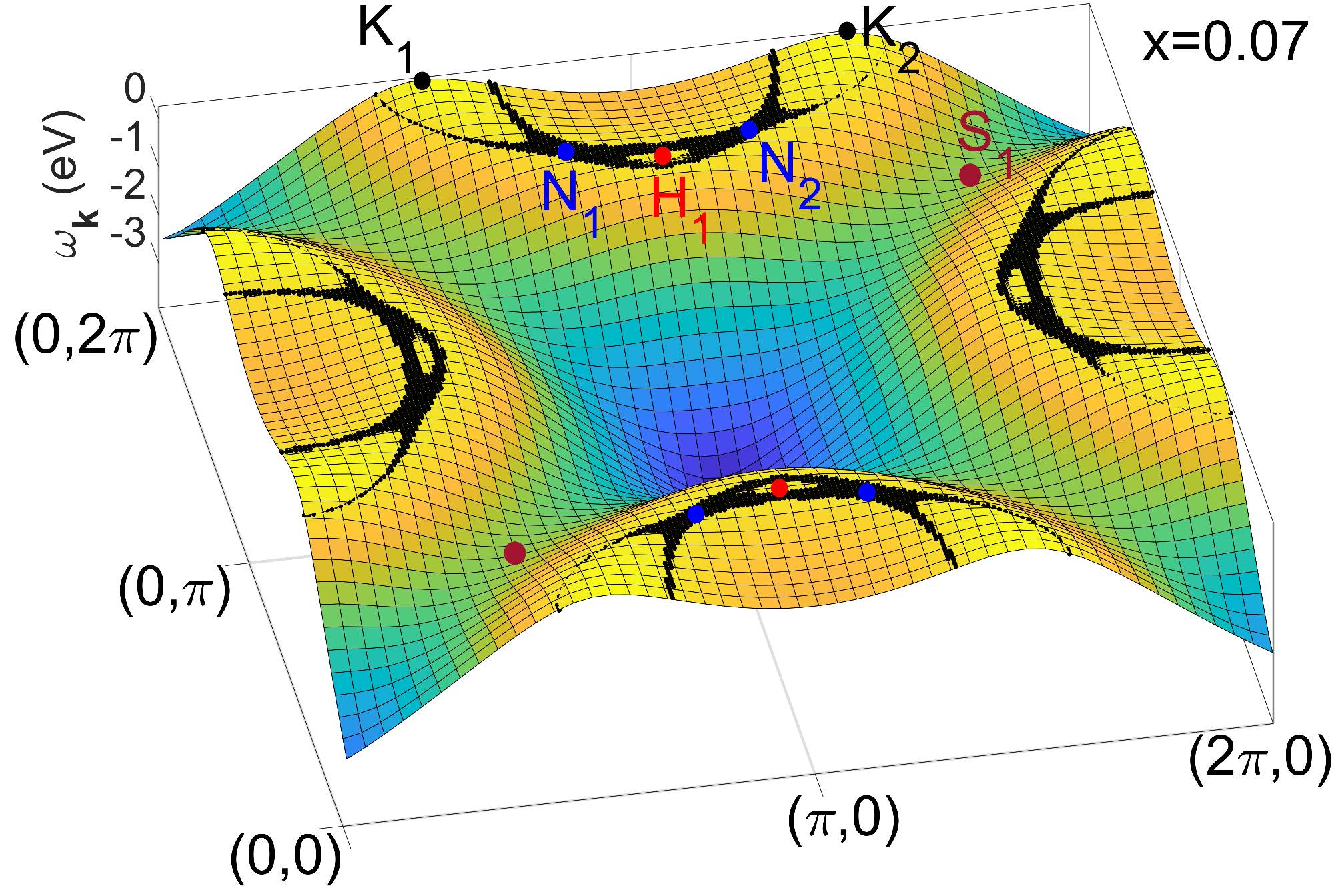}
\includegraphics[width=0.43\linewidth]{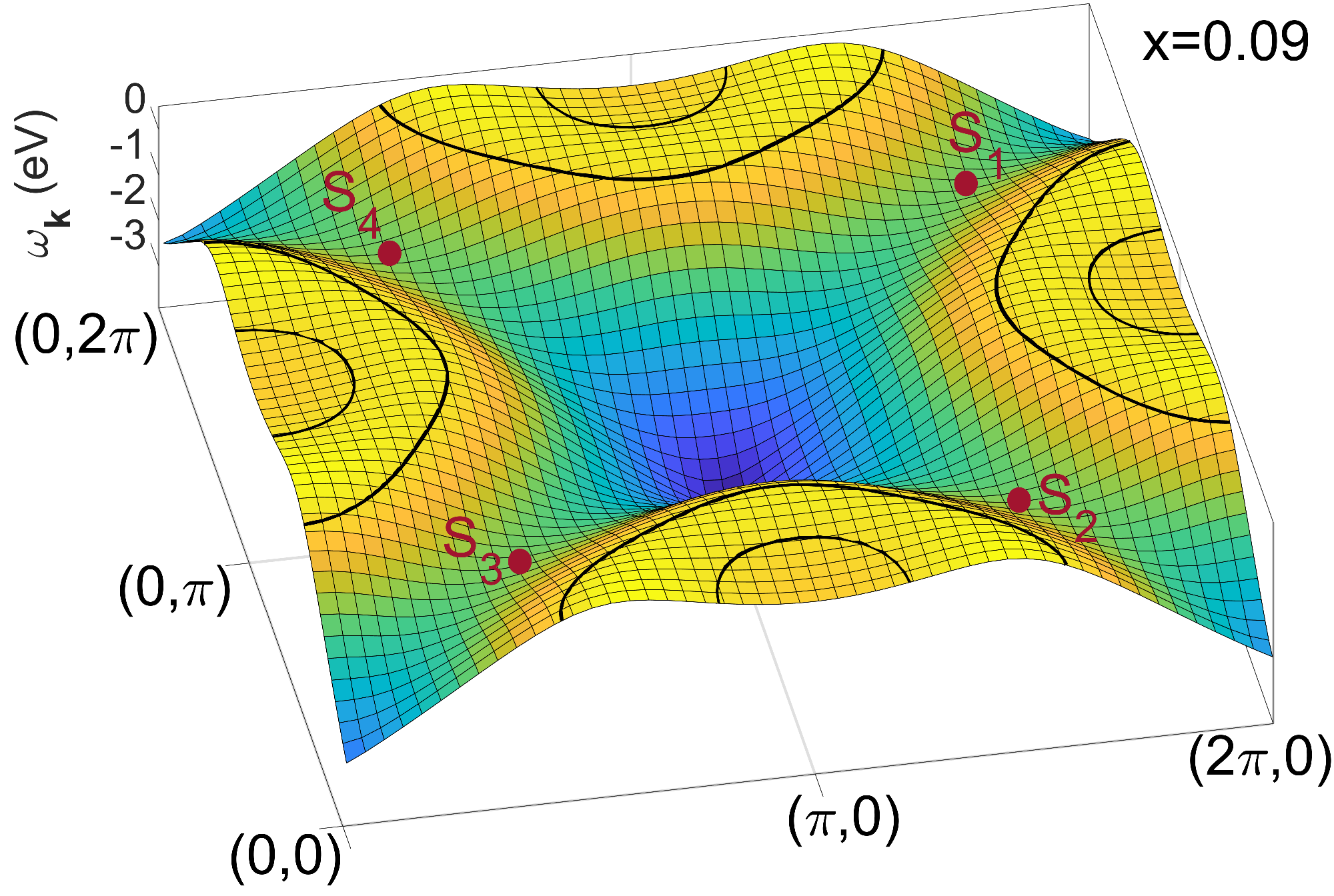}
\includegraphics[width=0.43\linewidth]{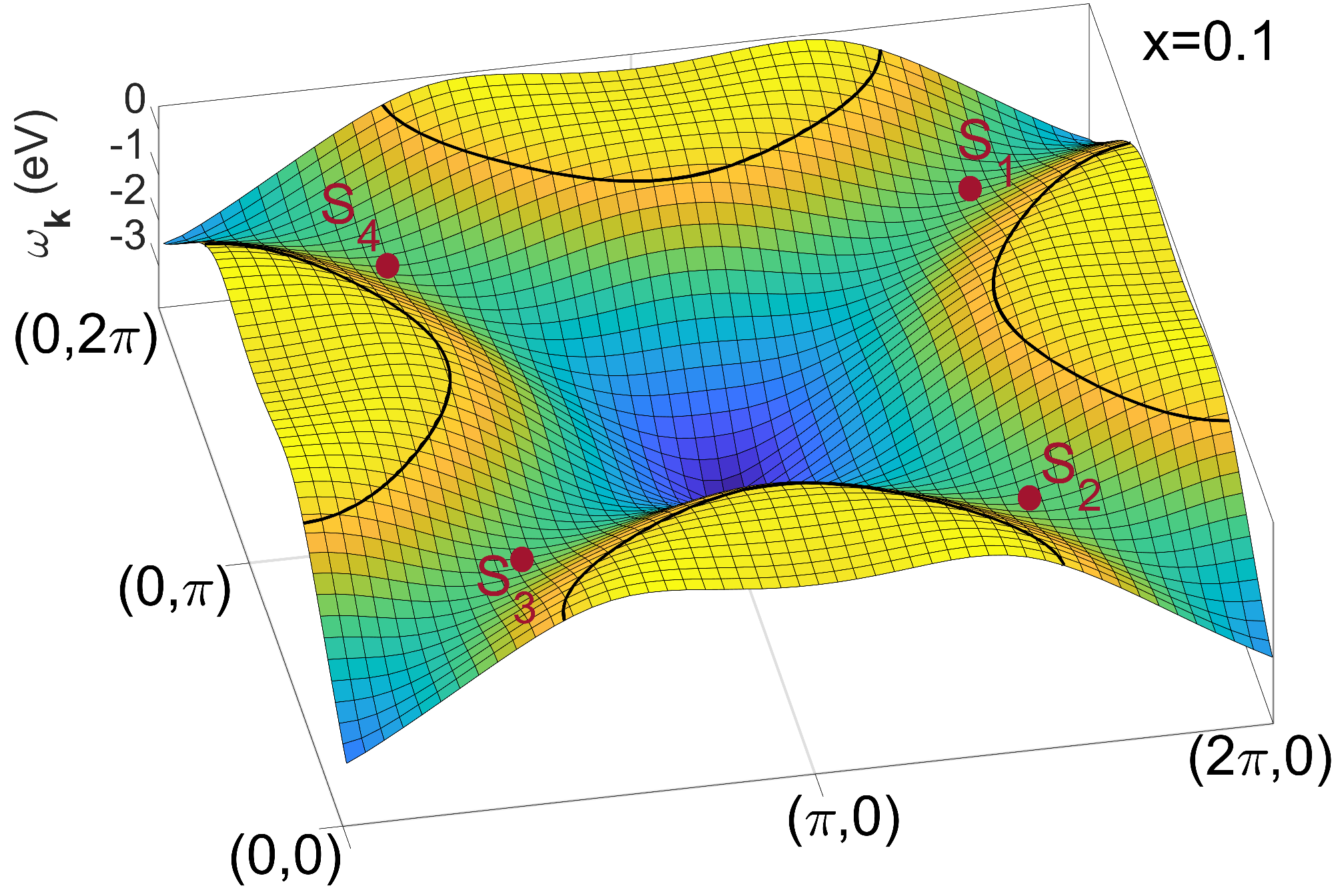}
\includegraphics[width=0.43\linewidth]{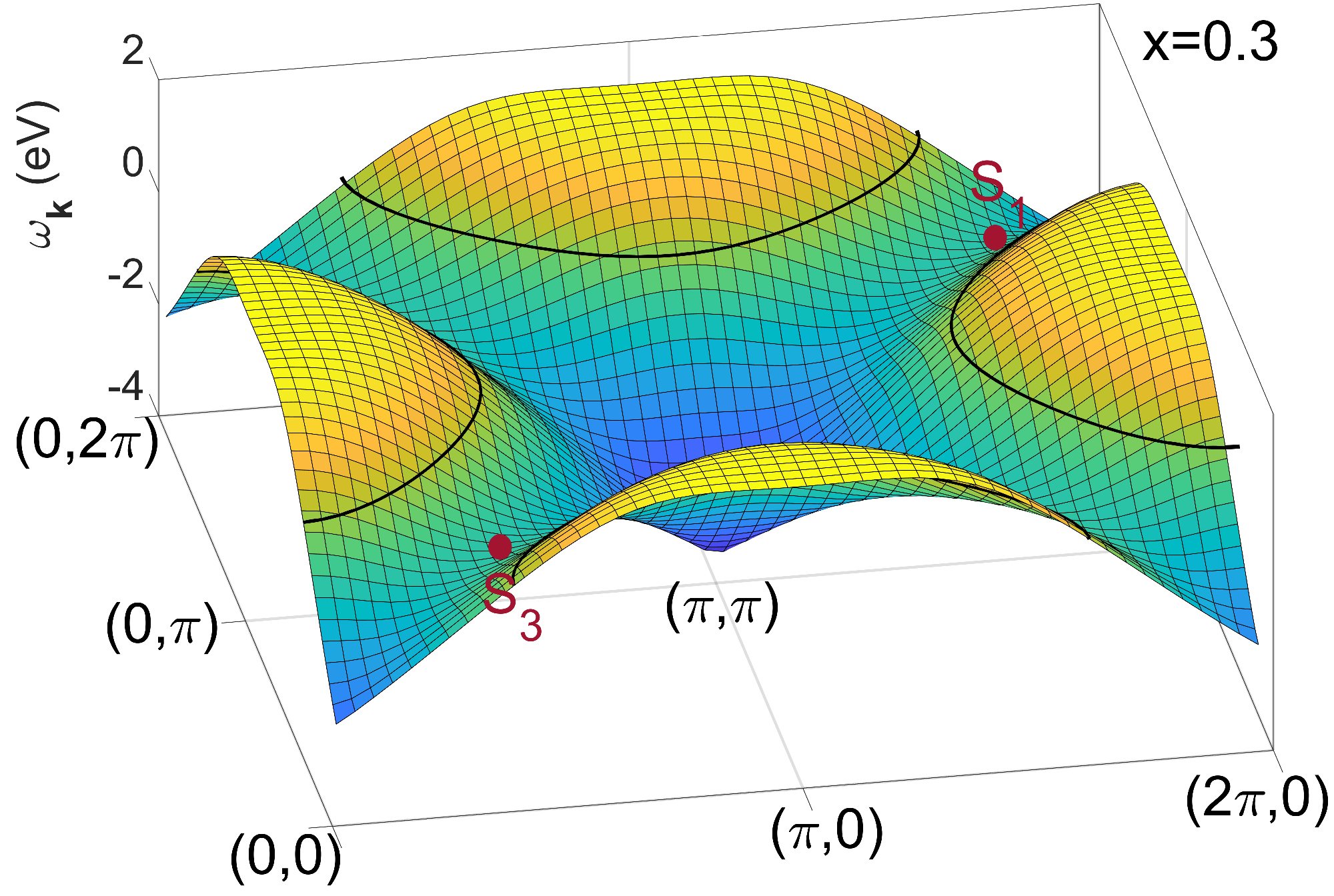}
\includegraphics[width=0.43\linewidth]{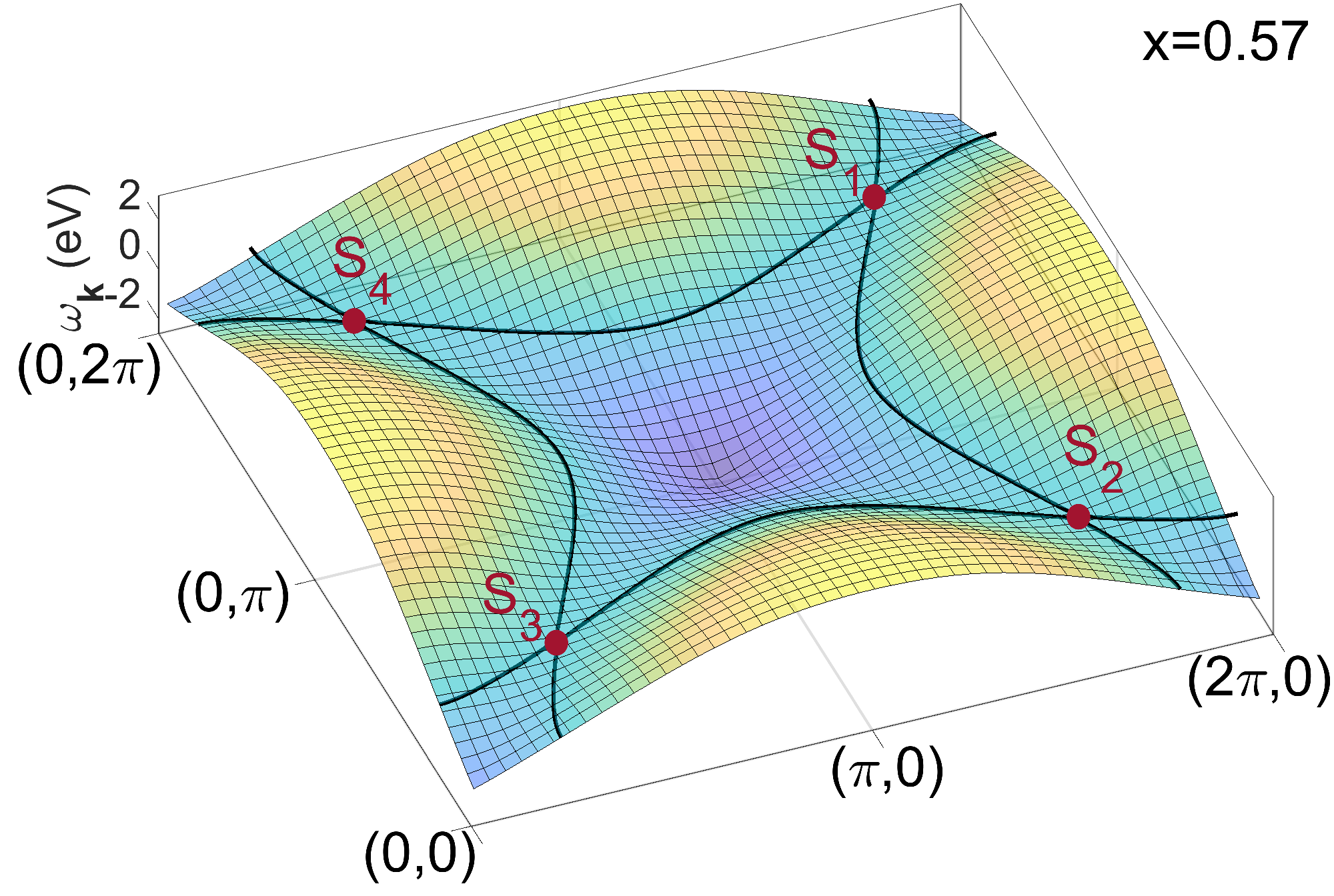}
\includegraphics[width=0.43\linewidth]{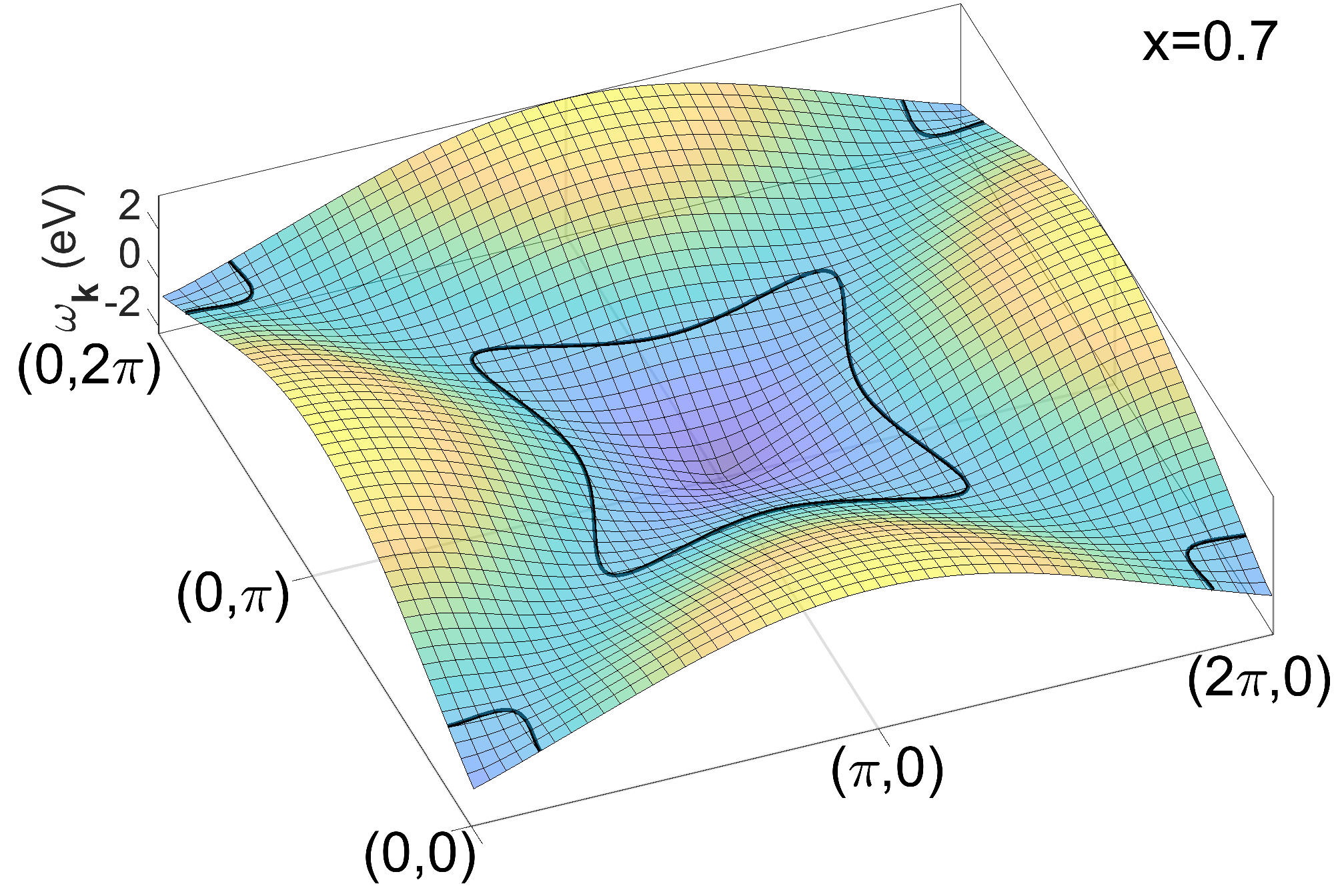}
\includegraphics[width=0.43\linewidth]{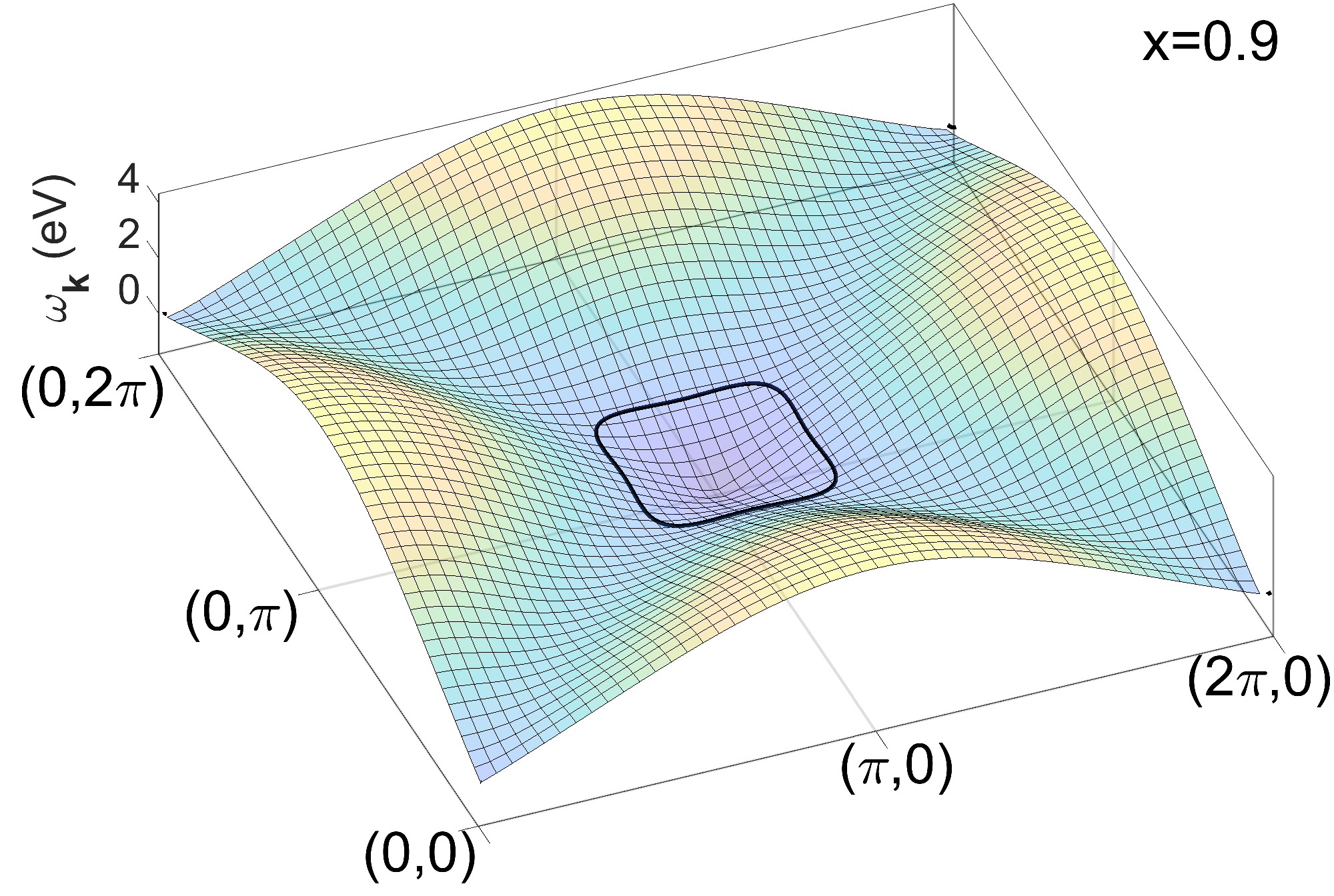}
\caption{\label{fig:S7} (Color online) Evolution of the dispersion of quasiparticle excitations (color surface) and 2D Fermi surface (black contours) at the point (A) ${U'_d} = 7$, ${U'_p} = 4.5$ eV of the region (I) with doping x.}
\end{figure*}
%\begin{figure*}
%\includegraphics[width=0.33\linewidth]{fig_1a}
%\includegraphics[width=0.33\linewidth]{fig_1b}
%\includegraphics[width=0.33\linewidth]{fig_1a}
%\includegraphics[width=0.33\linewidth]{fig_1b}
%\includegraphics[width=0.33\linewidth]{fig_1a}
%\includegraphics[width=0.33\linewidth]{fig_1b}
%\includegraphics[width=0.33\linewidth]{fig_1a}
%\includegraphics[width=0.33\linewidth]{fig_1b}
%\caption{\label{fig:bs_II} (Color online) Band structure of quasiparticle excitations in a CuO monolayer at two points of the region (II): left panel $U'_d = 7$ eV, $U'_p = 2$ eV, right panel $U'_d = 9$ eV, $U'_p = 4$ eV.  The color scale indicates the total the spectral density $A\left( {{\bf{k}},{\omega _{\bf{k}}}} \right)$ at the wave vector ${\bf{k}}$ and energy ${\omega _{\bf{k}}}$.}
%\end{figure*}
%
%\begin{figure*}
%\includegraphics[width=0.33\linewidth]{fig_1a}
%\includegraphics[width=0.33\linewidth]{fig_1b}
%\includegraphics[width=0.33\linewidth]{fig_1a}
%\includegraphics[width=0.33\linewidth]{fig_1b}
%\includegraphics[width=0.33\linewidth]{fig_1a}
%\includegraphics[width=0.33\linewidth]{fig_1b}
%\includegraphics[width=0.33\linewidth]{fig_1a}
%\includegraphics[width=0.33\linewidth]{fig_1b}
%\caption{\label{fig:bs_II} (Color online) Band structure of quasiparticle excitations in a CuO monolayer at two points of the region (II): left panel $U'_d = 7$ eV, $U'_p = 2$ eV, right panel $U'_d = 9$ eV, $U'_p = 4$ eV.  The color scale indicates the total the spectral density $A\left( {{\bf{k}},{\omega _{\bf{k}}}} \right)$ at the wave vector ${\bf{k}}$ and energy ${\omega _{\bf{k}}}$.}
%\end{figure*}
%


\begin{thebibliography}{00}

\bibitem{Kano2017} E. Kano, D.G. Kvashnin, S. Sakai, L.A. Chernozatonskii, P.B. Sorokin, A. Hashimoto, M. Takeguchi, One-atom-thick 2D copper oxide clusters on graphene, Nanoscale 9 (2017) 3980-3985. https://doi.org/10.1039/c6nr06874j.

\bibitem{Yin2017} K. Yin, Y.-Y. Zhang, Y. Zhou, L. Sun, M.F. Chisholm, S.T. Pantelides, W. Zhou, Unsupported single-atom-thick copper oxide monolayers, 2D Mater. 4 (2017) 011001. https://doi.org/10.1088/2053-1583/4/1/011001.

\bibitem{Kvashnin2019} D.G. Kvashnin, A.G. Kvashnin, E. Kano, A. Hashimoto, M. Takeguchi, H. Naramoto, S. Sakai, P. B. Sorokin, Two-Dimensional CuO inside the supportive bilayer graphene matrix, J. Phys. Chem. C 123 (2019) 17459-17465. https://doi.org/10.1021/acs.jpcc.9b05353.

\bibitem{Timusk1999} T. Timusk and B. Statt, The pseudogap in high-temperature superconductors: an experimental survey, Rep. Prog. Phys. 62 (1999) 61-122. https://doi.org/10.1088/0034-4885/62/1/002.

\bibitem{Lee1999} P.A. Lee, Pseudogaps in underdoped cuprates, Physica C 317-318 (1999) 194-204. https://doi.org/10.1016/S0921-4534(99)00059-3.

\bibitem{Sadovskii2001} M.V. Sadovskii, Pseudogap in high-temperature superconductors, Phys. Usp. 44 (2001) 515-539. https://doi.org/10.1070/PU2001v044n05ABEH000902.

\bibitem{Norman2005} M.R. Norman, D. Pines, C. Kallin, The pseudogap: friend or foe of high $T_c$?, Advances in Physics 54 (2005) 715-733. https://doi.org/10.1080/00018730500459906.

\bibitem{Xu2020} K. Xu and S.K Fullerton-Shirey, Electric-double-layer-gated transistors based on two-dimensional crystals: recent approaches and advances, J. Phys. Mater. 3 (2020) 032001. https://doi.org/10.1088/2515-7639/ab8270.

\bibitem{Abbas2023} G. Abbas, F.J. Sonia, Martin Jindra, Ji{\v r}\'i {\v C}ervenka, Martin Kalb{\'a}{\v c}, O. Frank, Mat{\v e}j Velick{\'y}, Electrostatic gating of monolayer graphene by concentrated aqueous electrolytes, J. Phys. Chem. Lett. 14 (2023) 4281–4288. https://doi.org/10.1021/acs.jpclett.3c00814.

\bibitem{Jing2014} Y. Jing, X. Tan, Z. Zhou, P. Shen, Tuning electronic and optical properties of ${MoS_2}$ monolayer via molecular charge transfer, J. Mater. Chem. A 2 (2014) 16892–16897. https://doi.org/10.1039/c4ta03660c.

\bibitem{Le2021} O.K. Le, V. Chihaia, V.V. On, D.N. Son, N-type and p-type molecular doping on monolayer ${MoS_2}$, RSC Adv. 11 (2021) 8033–8041. https://doi.org/10.1039/d0ra10075g.

\bibitem{He2018} H. He, K.H. Kim, A. Danilov, D. Montemurro, L. Yu, Y.W. Park, F. Lombardi, T. Bauch, K. Moth-Poulsen, T. Iakimov, R. Yakimova, P. Malmberg, C. M{\"u}ller, S. Kubatkin, S. Lara-Avila, Uniform doping of graphene close to the Dirac point by polymer-assisted assembly of molecular dopants, Nat. Commun. 9 (2018) 3956. https://doi.org/10.1038/s41467-018-06352-5.

\bibitem{Park2019} S. Park, T. Schultz, X. Xu, B. Wegner, A. Aljarb, A. Han, L.-J. Li, V.C. Tung, P. Amsalem, N. Koch, Demonstration of the key substrate-dependent charge transfer mechanisms between monolayer ${MoS_2}$ and molecular dopants, Commun. Phys. 2 (2019) 109. https://doi.org/10.1038/s42005-019-0212-y.

\bibitem{Ovchinnikov89} S.G. Ovchinnikov, I.S. Sandalov, The band structure of strong-correlated electrons in La$_{2-x}$Sr$_x$CuO$_4$ and YBa$_2$Cu$_3$O$_{7-y}$, Physica C 161 (1989) 607-617. https://doi.org/10.1016/0921-4534(89)90397-3.

\bibitem{Gavrichkov00} V.A. Gavrichkov, S.G. Ovchinnikov, A.A. Borisov, E.G. Goryachev, Evolution of the band structure of quasiparticles with doping in copper oxides on the basis of a generalized tight-binding method, J. Exp. Theor. Phys. 91 (2000) 369-383. https://doi.org/10.1134/1.1311997.

\bibitem{Korshunov05} M.M. Korshunov, V.A. Gavrichkov, S.G. Ovchinnikov, I.A. Nekrasov, Z.V. Pchelkina, V.I. Anisimov, Hybrid LDA and generalized tight-binding method for electronic structure calculations of strongly correlated electron systems, Phys. Rev. B 72 (2005) 165104. https://doi.org/10.1103/PhysRevB.72.165104.

\bibitem{Makarov2025_J} I.A. Makarov, A.A. Slobodchikov, I.A. Nekrasov, L.V. Begunovich, Yu.S. Orlov, M.M. Korshunov, S.G. Ovchinnikov, Electronic structure of a CuO monolayer in the paramagnetic phase considering Coulomb interactions, J. Exp. Theor. Phys. 167 (2025) 685-702. https://doi.org/10.31857/S0044451025050074.

\bibitem{Makarov2025_P} I.A. Makarov, M.M. Korshunov, S.G. Ovchinnikov, Dependence of the energy and orbital structure of local states in CuO monolayer on Coulomb parameters, Physica C 633 (2025) 1354706. https://doi.org/10.1016/j.physc.2025.1354706.

\bibitem{Schluter88} M. Schluter, M.S. Hybertsen, N.E. Christensen, Calculation of the many body interaction parameters in the high ${T_c}$ compound La$_2$CuO$_4$, Physica C 153-155 (1988) 1217-1218. https://doi.org/10.1016/0921-4534(88)90249-3.

\bibitem{Schluter89} M. Schluter and M.S. Hybertsen, The electronic structure of La$_2$CuO$_4$: renormalization from density functional theory to strong coupling models, Physica C 162-164 (1989) 583-586. https://doi.org/10.1016/0921-4534(89)91163-5.

\bibitem{Hybertsen89} M.S. Hybertsen, M. Schluter, N.E. Christensen, Calculation of Coulomb-interaction parameters for ${La_2CuO_4}$ using a constrained-density-functional approach, Phys. Rev. B 39 (1989) 9028-9041. https://doi.org/10.1103/PhysRevB.39.9028

\bibitem{Hybertsen90} M.S. Hybertsen, E.B. Stechel, M. Schluter, D.R. Jennison, Renormalization from density-functional theory to strong-coupling models for electronic states in Cu-O materials, Phys. Rev. B 41, 11068-11072 (1990). https://doi.org/10.1103/PhysRevB.41.11068.

\bibitem{Mahan90} A.K. McMahan, J.F. Annett, R.M. Martin, Cuprate parameters from numerical Wannier function, Phys. Rev. B 42 (1990) 6268-6283. https://doi.org/10.1103/PhysRevB.42.6268.

\bibitem{Grant1992} J.B. Grant and A.K. McMahan, Spin bags and quasiparticles in doped La$_2$CuO$_4$, Phys. Rev. B 46 (1992) 8440-8455. https://doi.org/10.1103/PhysRevB.46.8440.

\bibitem{Gunnarsson1989} O. Gunnarsson, O.K. Andersen, O. Jepsen, J. Zaanen, Density-functional calculation of the parameters in the Anderson model: Application to Mn in CdTe, Phys. Rev. B 39 (1989) 1708-1722. https://doi.org/10.1103/PhysRevB.39.1708.

\bibitem{Anisimov1991} V.I. Anisimov and O. Gunnarsson, Density-functional calculation of effective Coulomb interactions in metals, Phys. Rev. B 43 (1991) 7570-7574. https://doi.org/10.1103/PhysRevB.43.7570.

\bibitem{Shastry89} B.S. Shastry, ${t-J}$ model and nuclear magnetic relaxation in high-${T_c}$ materials, Phys. Rev. Lett. 63 (1989) 1288-1291. https://doi.org/10.1103/PhysRevLett.63.1288.

\bibitem{Plakida2003} N.M. Plakida, L. Anton, S. Adam, G. Adam, Exchange and spin-fluctuation mechanisms of superconductivity in cuprates, J. Exp. Theor. Phys. 97 (2003) 331-342. https://doi.org/10.1134/1.1608998.

\bibitem{Dzebisashvili05} V.V. Val’kov and D.M. Dzebisashvili, The electron energy spectrum and superconducting transition temperature of strongly correlated fermions with three-center interactions, J. Exp. Theor. Phys. 100 (2005) 608-616. https://doi.org/10.1134/1.1901772.

\bibitem{Makarov2026_JSNM} I.A. Makarov and I.A. Nekrasov and M.M. Korshunov, Dependence of the band gap in CuO monolayer on Coulomb interactions and magnitude of the hopping integrals, J. Supercond. Nov. Magn. 39 (2026) 53. https://doi.org/10.1007/s10948-026-07148-1.

\bibitem{Makarov19} I.A. Makarov, V.A. Gavrichkov, E.I. Shneyder, I.A. Nekrasov, A.A. Slobodchikov, S.G. Ovchinnikov, A. Bianconi, Effect of CuO$_2$ lattice strain on the electronic structure and properties of high-${T_c}$ cuprate family, J. Supercond. Nov. Magn. 32 (2019) 1927-1935. https://doi.org/10.1007/s10948-018-4936-9.

\bibitem{Emery1987} V.J. Emery, Theory of high-Tc superconductivity in oxides, Phys. Rev. Lett. 58 (1987) 2794-2797. https://doi.org/10.1103/PhysRevLett.58.2794.

\bibitem{Chao1977} K.A. Chao, J. Spa{\l}ek, A.M. Oles, Kinetic exchange interaction in a narrow S-band, J. Phys. C: Solid State Phys. 10 (1977) L271-L276. https://doi.org/10.1088/0022-3719/10/10/002.

\bibitem{Zhang1988} F.C. Zhang and T.M. Rice, Effective Hamiltonian for the superconducting ${Cu}$ oxides, Phys. Rev. B 37 (1988) 3759-3761. https://doi.org/10.1103/PhysRevB.37.375.

\bibitem{Anderson1987} P.W. Anderson, The resonating valence bond state in ${La_2CuO_4}$ and superconductivity, Science 235 (1987) 1196–1198. https://doi.org/10.1126/science.235.4793.1196.

\bibitem{Spalek1988} J. Spa{\l}ek, Effect of pair hopping and magnitude of intra-atomic interaction on exchange-mediated superconductivity, Phys. Rev. B 37 (1988) 533-536. https://doi.org/10.1103/PhysRevB.37.533.

\bibitem{Scalapino1995} D.J. Scalapino, The case for ${d_{x^2-y^2}}$ pairing in the cuprate superconductor, Phys. Rep. 250 (1995) 329–365. https://doi.org/10.1016/0370-1573(94)00086-73.

\bibitem{Mahony2022} S.M. O'Mahony, W. Ren, W. Chen, Y.X. Chong, X. Liu, H. Eisaki, S. Uchida, M.H. Hamidian, J.C.S. Davis, On the electron pairing mechanism of copper-oxide high temperature superconductivity, Proc. Natl. Acad. Sci. U.S.A. 119 (2022) e2207449. https://doi.org/10.1073/pnas.2207449119.

\bibitem{MakarovCuOx} I.A. Makarov, The set of computer programs for calculating the evolution of the band structure, Fermi surface, and density of states of a CuO monolayer upon hole doping, {V}ersion v1 [software], Zenodo, October 28, 2026. https://doi.org/10.5281/zenodo.23721968.


%\bibitem[Lamport(1994)]{lamport94}
%  Leslie Lamport, \textit{\LaTeX: a document preparation system}, Addison Wesley, Massachusetts, 2nd edition, 1994.

\end{thebibliography}
\end{document}